\pdfoutput=1
\PassOptionsToPackage{table}{xcolor}
\documentclass[sigconf]{acmart}

\copyrightyear{2027}
\acmYear{2027}
\setcopyright{cc}
\setcctype{by}
\acmConference[KDD '27]{Proceedings of the 33rd ACM SIGKDD Conference on Knowledge Discovery and Data Mining V.1}{August 01--05, 2027}{San Jose, CA, USA}
\acmBooktitle{Proceedings of the 33rd ACM SIGKDD Conference on Knowledge Discovery and Data Mining V.1 (KDD '27), August 01--05, 2027, San Jose, CA, USA}
\acmDOI{10.1145/3862868.3871342}
\acmISBN{979-8-4007-3134-1/2027/08}

\ccsdesc[500]{Information systems~Data mining}
\ccsdesc[500]{Theory of computation~Graph algorithms analysis}

\usepackage{thmtools}
\usepackage{thm-restate}
\usepackage{tikz}

\usepackage{algorithm}
\usepackage[noend]{algpseudocode}
\algrenewcommand\algorithmicrequire{\makebox[\widthof{\textbf{Output:}}][l]{\textbf{Input:}}}
\algrenewcommand\algorithmicensure{\textbf{Output:}}
\algrenewcommand\algorithmicindent{1em} %

\algrenewcommand\algorithmiccomment[1]{\hfill\textcolor{blue}{$\triangleright$\ #1}}

\usepackage{balance}
\usepackage{multicol}
\usepackage{mathtools}
\usepackage{adjustbox}
\usepackage{xspace}
\usepackage{dsfont}
\usepackage{tabularx}
\usepackage{wrapfig}

\usepackage[capitalize]{cleveref}
\crefname{figure}{Fig.}{Figs.}
\Crefname{figure}{Fig.}{Figs.}
\crefname{table}{Tab.}{Tabs.}
\Crefname{table}{Tab.}{Tabs.}
\crefname{algorithm}{Alg.}{Algs.}
\Crefname{algorithm}{Alg.}{Algs.}
\crefname{property}{Property}{Properties}
\Crefname{property}{Property}{Properties}
\crefname{proposition}{Prop.}{Props.}
\Crefname{proposition}{Prop.}{Props.}
\crefname{theorem}{Thm.}{Thms.}
\Crefname{theorem}{Thm.}{Thms.}
\crefname{lemma}{Lem.}{Lems.}
\Crefname{lemma}{Lem.}{Lems.}
\crefname{corollary}{Cor.}{Cors.}
\Crefname{corollary}{Cor.}{Cors.}
\crefname{definition}{Def.}{Defs.}
\Crefname{definition}{Def.}{Defs.}

\crefname{section}{\S}{\S\S}
\Crefname{section}{\S}{\S\S}
\crefname{subsection}{\S}{\S\S}
\Crefname{subsection}{\S}{\S\S}

\crefname{appendix}{App.}{Apps.}
\Crefname{appendix}{App.}{Apps.}

\def\mydefbb#1{\expandafter\def\csname bb#1\endcsname{\ensuremath{\mathbb{#1}}}}
\def\mydefallbb#1{\ifx#1\mydefallbb\else\mydefbb#1\expandafter\mydefallbb\fi}
\mydefallbb ABCDEFGHIJKLMNOPQRSTUVWXYZ\mydefallbb

\def\mydefcal#1{\expandafter\def\csname cal#1\endcsname{\ensuremath{\mathcal{#1}}}}
\def\mydefallcal#1{\ifx#1\mydefallcal\else\mydefcal#1\expandafter\mydefallcal\fi}
\mydefallcal ABCDEFGHIJKLMNOPQRSTUVWXYZ\mydefallcal

\newcommand\red[1]{\textcolor{red}{#1}}
\newcommand\blue[1]{\textcolor{blue}{#1}}

\definecolor{kjred}{RGB}{228, 26, 28}
\definecolor{kjblue}{RGB}{55,126,184}
\definecolor{kjgreen}{RGB}{77,175,74}
\definecolor{kjpurple}{RGB}{152,78,163}
\definecolor{kjorange}{RGB}{255,127,0}

\definecolor{Red}{RGB}{244, 124, 124}
\definecolor{Green}{RGB}{162, 222, 147}
\definecolor{Blue}{RGB}{112, 161, 211}

\usepackage{contour}
\usepackage[normalem]{ulem}

\newcommand\bolden[1]{{\boldmath\bfseries#1}}
\contourlength{0.8pt}

\newcommand{\myuline}[1]{%
  \uline{\phantom{#1}}%
  \llap{\contour{white}{#1}}%
}

\newcommand{\smallsection}[1]{{\noindent {\bolden{\myuline{#1.}}}}}

\definecolor{peace}{RGB}{228, 26, 28}
\definecolor{love}{RGB}{55, 126, 184}
\definecolor{joy}{RGB}{77, 175, 74}
\definecolor{kindness}{RGB}{152, 78, 163}



\newcommand{\bus}[1]{\textbf{\underline{\smash{#1}}}}

\def\mydefbb#1{\expandafter\def\csname bb#1\endcsname{\ensuremath{\mathbb{#1}}}}
\def\mydefallbb#1{\ifx#1\mydefallbb\else\mydefbb#1\expandafter\mydefallbb\fi}
\mydefallbb ABCDEFGHIJKLMNOPQRSTUVWXYZ\mydefallbb

\def\mydefcal#1{\expandafter\def\csname cal#1\endcsname{\ensuremath{\mathcal{#1}}}}
\def\mydefallcal#1{\ifx#1\mydefallcal\else\mydefcal#1\expandafter\mydefallcal\fi}
\mydefallcal ABCDEFGHIJKLMNOPQRSTUVWXYZ\mydefallcal

\newcommand{\Ninf}{\bbN_{\infty}}

\newcommand{\abs}[1]{\left|#1\right|}
\newcommand{\set}[1]{\{#1\}}

\makeatletter
\newcommand{\NewNumberedSection}[2]{%
  \newcounter{#1}%
  \setcounter{#1}{0}%
  \expandafter\newcommand\csname #1\endcsname[1]{%
    \refstepcounter{#1}%
    \smallsection{#2\csname the#1\endcsname. ##1}%
  }%
  \expandafter\newcommand\csname #1ref\endcsname[1]{%
    #2\ref{##1}\xspace%
  }%
  \crefname{#1}{}{}%
  \Crefname{#1}{}{}%
  \creflabelformat{#1}{##2#2##1##3}%
}
\makeatother

\NewNumberedSection{prelim}{P}
\NewNumberedSection{trick}{T}
\NewNumberedSection{discussion}{D}
\NewNumberedSection{setup}{S}
\NewNumberedSection{background}{B}
\NewNumberedSection{evidence}{E}

\crefname{prelim}{Prelim.}{Prelims.}
\Crefname{prelim}{Prelim.}{Prelims.}
\crefname{trick}{Trick}{Tricks}
\Crefname{trick}{Trick}{Tricks}
\crefname{discussion}{Disc.}{Discs.}
\Crefname{discussion}{Disc.}{Discs.}
\crefname{setup}{Setup}{Setups}
\Crefname{setup}{Setup}{Setups}
\crefname{background}{Bkg.}{Bkgs.}
\Crefname{background}{Bkg.}{Bkgs.}
\crefname{evidence}{Evid.}{Evids.}
\Crefname{evidence}{Evid.}{Evids.}

\usepackage{enumitem} %

\setlist{leftmargin=*, itemsep=0.2em, topsep=0.2em, parsep=0em, partopsep=0em}

\newcommand{\Vrem}{V_{\mathrm{rem}}}
\newcommand{\vrem}{v_{\mathrm{rem}}}
\newcommand{\Gcur}{G_{\mathrm{cur}}}
\newcommand{\Vcur}{V_{\mathrm{cur}}}

\newcommand{\HBU}{\mathrm{HBU}}
\newcommand{\hGF}{h_{\mathrm{GF}}}
\newcommand{\hLF}{h_{\mathrm{LF}}}
\newcommand{\pFB}{p_{\mathrm{FB}}}
\newcommand{\fdegfunc}{\textsc{CompFDeg}}
\newcommand{\GFfunc}{\textsc{GFilter}}
\newcommand{\LFfunc}{\textsc{LFilter}}

\newcommand{\ours}{\textsc{BiFiPeel}\xspace}
\newcommand{\ourslong}{\bus{Bi}-\bus{Fi}lter \bus{Peel}ing\xspace}

\usepackage{subcaption} %
\usepackage{bigstrut}
\usepackage{multirow}

\usepackage{appendix}

\usepackage[table]{xcolor}

\definecolor{myred}{RGB}{228,26,28}    %
\definecolor{myblue}{RGB}{55,126,184}  %
\definecolor{mygreen}{RGB}{77,175,74}  %
\definecolor{mypurple}{RGB}{152,78,163}  %

\makeatletter

\DeclareRobustCommand{\settingnote}[1]{#1}

\newcommand{\extendedref}[1]{%
  \href{https://github.com/bokveizen/distance-decaying-core}{Extended Appendix~\ref*{#1}}~\citep{bu2027artifact}}

\makeatletter
\patchcmd{\@mkbibcitation}
  {\@article@string\unskip, \ref{TotPages}}
  {\@article@string\unskip, \pageref{appx:proceedings_end}}
  {}{\PackageError{proceedings}{Could not set the ACM citation page count}{}}
\makeatother

\begin{document}

\addtocontents{toc}{\protect\setcounter{tocdepth}{-10}} %

\title{Distance-Decaying Core Decomposition}

\author{Fanchen Bu}
\affiliation{%
  \institution{KAIST}
  \city{Daejeon}
  \country{Republic of Korea}
}
\email{boqvezen97@kaist.ac.kr}

\author{Atsushi Miyauchi}
\affiliation{%
  \institution{Intesa Sanpaolo}
  \city{Turin}
  \country{Italy}
}
\email{atsushi.miyauchi@intesasanpaolo.com}

\author{Yeongho Kim}
\affiliation{%
  \institution{KAIST}
  \city{Seoul}
  \country{Republic of Korea}
}
\email{yeongho@kaist.ac.kr}

\author{Jaewan Chun}
\affiliation{%
  \institution{KAIST}
  \city{Seoul}
  \country{Republic of Korea}
}
\email{jjwpalace@kaist.ac.kr}

\author{Kijung Shin}
\affiliation{%
  \institution{KAIST}
  \city{Seoul}
  \country{Republic of Korea}
}
\email{kijungs@kaist.ac.kr}

\author{Francesco Bonchi}
\affiliation{%
  \institution{Intesa Sanpaolo AI Research}
  \city{Turin}
  \country{Italy}
}
\email{francesco.bonchi@intesasanpaolo.com}

\begin{abstract}
Classical $k$-cores are computationally efficient but capture only immediate connections (i.e., neighbors).
Distance-generalized cores (Bonchi et al., SIGMOD 2019) incorporate multi-hop neighbors but weight all hops equally, contrary to evidence and intuition that influence weakens with distance.
We propose \textit{distance-decaying cores}, a cohesive subgraph model that captures diminishing influence with distance and generalizes both $k$-cores and distance-generalized cores.
We consider the corresponding core decomposition.
To avoid repeatedly computing all-pairs shortest paths, we propose \ours, an exact algorithm that limits recomputation to small subsets of nodes.
Experiments show that distance-decaying cores show more realistic behavior compared to existing models, overall outperforming existing models in downstream applications such as influential node identification, dense subgraph discovery, and shortest path estimation, and \ours achieves significant speedups (on average $46.2\times$ and up to $261.8\times$) compared to the naive algorithm.

\end{abstract}

\keywords{Core decomposition, graph mining, distance decay}

\maketitle \sloppy

\begingroup\small\noindent\raggedright
\textbf{KDD Availability Link:}
The source code and data are available at
\url{https://doi.org/10.5281/zenodo.25184301}.\par
\endgroup

\begingroup
\setlength{\textfloatsep}{0.08cm}
\setlength{\dbltextfloatsep}{0.08cm}
\setlength{\floatsep}{0.08cm}
\setlength{\dblfloatsep}{0.08cm}
\section{Introduction}\label{sec:intro}
Extracting cohesive subgraphs is a fundamental task with applications ranging from community detection to anomaly detection \citep{huang2022cohesive,yan2021anomaly}.
While $k$-cores \citep{seidman1983network} are widely used due to their efficiency, they consider only immediate neighbors.
Distance-generalized $(k,h)$-cores \citep{bonchi2019distance} and related distance-generalized concepts~\citep{alba1973graph,chen2021higher,tan2023higher,kim2025beyond} extend this idea to multi-hop connections, but typically treat all nodes within a distance threshold equally.
This ignores the distance-decay effect: closer nodes tend to exert stronger influence than farther ones, which is well-established in sociology and network science~\citep{granovetter1973strength,marsden1984measuring}, as well as in centrality measures like Katz or harmonic centrality~\citep{katz1953new,opsahl2010node}.

\begin{figure}[t!]
    \centering
    \includegraphics[width=0.9\linewidth]{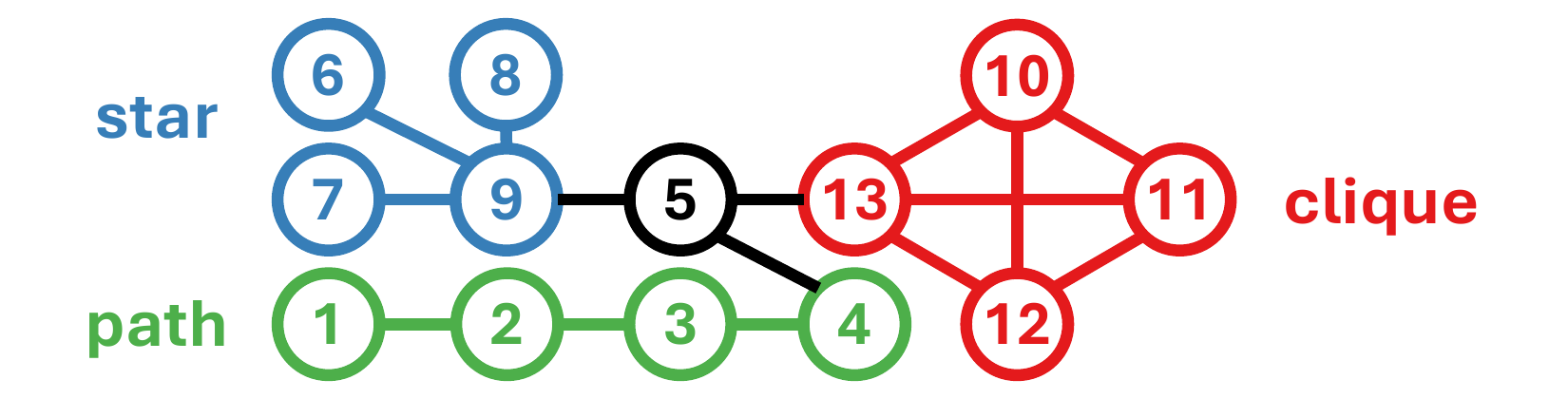}
    \vspace{2mm}

    \renewcommand{\arraystretch}{1.1}
    \setlength{\tabcolsep}{2pt}
    \begin{adjustbox}{max width=\linewidth}
    \begin{tabular}{l|c|c|c|c}
    \hline
    \textbf{Core Model} & \textbf{\textcolor{mygreen}{Path}} & \textbf{Bridge} & \textbf{\textcolor{myblue}{Star}} & \textbf{\textcolor{myred}{Clique}} \\
     & (Nodes \textcolor{mygreen}{1--4}) & (Node 5) & (Nodes \textcolor{myblue}{6--9}) & (Nodes \textcolor{myred}{10--13}) \\
    \hline
    \hline
    $k$-cores ($h=1$) \citep{seidman1983network} & 1 & 1 & 1 & \textbf{3} \\
    \hline
    $(k, h=2)$-cores \citep{bonchi2019distance} & 2--3 & 4 & \textbf{4} & \textbf{4} \\
    $(k, h=3)$-cores \citep{bonchi2019distance} & 3--6 & 6 & \textbf{6} & \textbf{6} \\
    $(k, h=4)$-cores \citep{bonchi2019distance} & 4--10 & 10 & 10 & 10 \\
    $(k, h=5)$-cores \citep{bonchi2019distance} & 6--11 & 11 & 11 & 11 \\
    $(k, h\geq6)$-cores \citep{bonchi2019distance} & 12 & 12 & 12 & 12 \\
    \hline
    \textbf{$(k, f)$-cores (Ours)} & \textbf{1.09 -- 1.20} & \textbf{1.21} & \textbf{1.21} & \textbf{3.0} \\
    \hline
    \end{tabular}
    \end{adjustbox}
    \vspace{2mm}

    \caption{
        \uline{Motivating example: The more flexible definition of the proposed $(k, f)$-core model allows it to generate more realistic core structures.}
        (Top) A subgraph of a real-world graph \textit{web-polblogs}, composed of a \textcolor{mygreen}{path}, a \textcolor{myblue}{star}, and a \textcolor{myred}{clique}, all connected through a bridge node.
        Intuitively, cohesiveness increases as \textcolor{mygreen}{path} $<$ \textcolor{myblue}{star} $<$ \textcolor{myred}{clique}.
        (Bottom) Coreness values assigned by different models.
        Standard $k$-cores fail to distinguish the \textcolor{mygreen}{path} and \textcolor{myblue}{star}.
        Distance-generalized $(k, h)$-cores fail to distinguish the \textcolor{myblue}{star} and \textcolor{myred}{clique}, and for large $h$ (i.e., $h\geq6$), they fail to distinguish any substructure.
        In contrast, our proposed $(k, f)$-cores with a proper distance-decaying function $f$ (e.g., $f(\ell) = \ell^{-4}$) correctly distinguish and rank all three structures: \textcolor{mygreen}{path} $<$ \textcolor{myblue}{star} $<$ \textcolor{myred}{clique}.
    }
    \label{fig:motivating_example}
\end{figure}

Motivated by this, we propose \textit{distance-decaying cores}, which use a distance-decaying function $f$ to assign continuous and flexible weights to multi-hop neighbors.
Such a model not only captures multi-hop influence but also distinguishes closer nodes from farther ones, resolving the ambiguity highlighted in \cref{fig:motivating_example}.
Specifically, we define the $(k, f)$-core as the maximal subgraph where every node's \textit{$f$-degree}---the sum of the values of $f$ applied to its distances to other nodes---is at least $k$ (see \cref{sec:problem_statement_and_properties} for formal definitions), generalizing both the original $k$-cores and distance-generalized $(k,h)$-cores.
This superior structural characterization directly translates to enhanced performance in real-world applications, as detailed in \cref{sec:experiments:evidence}.

While the $(k, f)$-core model offers superior expressiveness, its reliance on global distances poses significant computational challenges, rendering naive peeling strategies impractical.
To reduce this cost, we propose \ours (\ourslong), an exact algorithm that uses theoretically grounded filters to limit distance recomputation during peeling. We validate our approach through comprehensive experiments, showing that \ours makes the extraction of distance-decaying cores practical for large-scale graphs.

Our main contributions are three-fold:
\begin{itemize}
    \item \textbf{Concepts (\cref{sec:problem_statement_and_properties}).}
    We propose the distance-decaying $(k,f)$-cores, a novel cohesive subgraph model that generalizes both $k$-cores and distance-generalized cores. Instead of hard distance thresholds, our model employs a distance-decaying function $f$ to assign continuous, flexible weights to multi-hop neighbors, capturing the diminishing nature of influence in real-world networks.
    \item \textbf{Algorithms (\cref{sec:algo,sec:experiments}).}
    We develop \ours, a fast algorithm that mitigates the high cost of all-pairs shortest path updates. With innovative \textit{global} and \textit{local filters} to identify ``hop-bounded'' updates, \ours drastically reduces computational overhead. Empirical results confirm its efficiency, achieving an average speedup of \textbf{46.2$\times$} (up to 261.8$\times$) over naive peeling. Despite these speedups, full-range exact decomposition can still take days on large graphs. We explore sampling and bounded-hop DDF truncation as two ways to further improve scalability (\cref{sec:experiments:scalability}).
    \item \textbf{Applications (\cref{sec:experiments}).}
    We demonstrate that the superior structural characterization of $(k, f)$-cores translates into performance gains across diverse applications, including influential node identification, dense subgraph discovery, and shortest-path landmark selection, and we provide a real-world case study illustrating the structural distinctions captured by distance-decaying weights.
\end{itemize}

\smallsection{Reproducibility}
We provide the code, data, and full paper with the extended appendix in the
\href{https://github.com/bokveizen/distance-decaying-core}{GitHub repository}~\citep{bu2027artifact}.

\vspace{-1mm}
\section{Background: Preliminaries \& Related Work}
\label{sec:background}\label{sec:prelim}

\vspace{-1mm}
\subsection{Preliminaries}\label{sec:background:prelim}

\smallsection{Graph notation}
A \textit{graph} $G = (V, E)$ is defined by a \textit{node set} $V$ and an \textit{edge set} $E \subseteq \set{V' \subseteq V \colon \abs{V'} = 2}$.
In this work, we focus on simple graphs (undirected, unweighted, no self-loops), consistent with standard core decomposition settings~\citep{seidman1983network,bonchi2019distance,wang2018efficient}.
We denote the induced subgraph on $V' \subseteq V$ as $G[V']$.
The \textit{distance} between two nodes $u, v$ in $G$, denoted $\delta(u, v; G) \in \Ninf$, is the length of the shortest path between them (or $\infty$ if disconnected).

\smallsection{Multi-hop neighbors}
The set of \textit{$h$-hop neighbors} for a node $v$ in $G$ is defined as $N_h(v;G) \coloneqq \set{u \in V \setminus \{v\} : \delta(u, v) = h}$.
For convenience, we define the \textit{up-to-$h$-hop neighborhood} as $N_{\leq h}(v; G) \coloneqq \bigcup_{1 \leq h' \leq h}N_{h'}(v;G)$, and the closed neighborhood as $N_{\leq h}[v;G] \coloneqq N_{\leq h}(v;G) \cup \set{v}$.
Note that $N_1(v;G)$ corresponds to the standard neighborhood.
We omit $G$ from notations when the context is clear.

\subsection{Core Decomposition and Variants}
\label{sec:bkg_cores}

The concept of the \textit{$k$-core}~\citep{seidman1983network} is a fundamental model for cohesive subgraphs.
Formally, a $k$-core $C_k(G)$ is the maximal induced subgraph where every node $v$ has at least $k$ neighbors within the subgraph, i.e., $|N_1(v; C_k(G))| \geq k$.
The computational tractability of $k$-cores was significantly advanced by \citet{batagelj2011fast}, who proposed an $O(|E|)$-time peeling algorithm.

\smallsection{Variants}
Due to its efficiency and utility, the core model has been adapted for diverse graph types, including weighted \citep{garas2012k}, directed \citep{giatsidis2013d}, bipartite \citep{ding2017efficient}, multiplex \citep{azimi2014k}, and temporal graphs \citep{galimberti2020span, galimberti2020core}.
Recent works have also extended cores to hypergraphs \citep{leng2013m, arafat2023neighborhood, bu2023hypercore} and uncertain graphs \citep{bonchi2014core}.
Beyond graph types, constraints have been introduced to enhance relevance, such as heterogeneous thresholds \citep{baxter2011heterogeneous}, user engagement \citep{zhang2018discovering, zhang2017engagement}, and query-driven search \citep{sozio2010community}.

\subsection{Distance-Generalized Cores}
\label{sec:bkg_dist_cores}
While standard $k$-cores capture cohesion based on immediate neighbors, they fail to account for multi-hop influence.
To address this, \citet{bonchi2019distance} proposed the \textit{distance-generalized $(k, h)$-core}.
Formally, the $(k, h)$-core $C_{k,h}(G)$ is the maximal induced subgraph where every node $v$ has at least $k$ nodes within distance $h$ in the subgraph, i.e., $|N_{\leq h}(v; C_{k,h}(G))| \geq k$.
This generalizes the $k$-core, which is equivalent to the case where $h=1$.

Following this definition, several algorithmic improvements have been proposed.
\citet{dai2021scaling} and \citet{liu2021local} developed local algorithms to efficiently maintain or compute $(k,h)$-cores in dynamic and large-scale settings.
More recently, \citet{tatti2023fast} introduced a sampling-based approximation to further reduce the computational burden of exact computation.
However, these models assume that all nodes within distance $h$ contribute equally to cohesion, a limitation our work addresses via distance decay.

\subsection{Other Cohesive Subgraph Models}
\label{sec:bkg_other}
Beyond cores, the $k$-clique \citep{luce1949method} represents the strictest form of cohesion (maximal pairwise connectivity).
Finding a maximum clique is NP-hard, and requiring every pair of nodes to be adjacent can be too restrictive. Common relaxations include $\gamma$-quasi-cliques \citep{abello2002massive}, $k$-trusses \citep{cohen2008trusses}, $k$-peaks \citep{govindan2017k}, $k$-plexes \citep{seidman1978graph}, and $k$-trines \citep{duan2025k}.
See, e.g., \citep{malliaros2020core} and \citep{lanciano2024survey} for comprehensive surveys on core decomposition and general densest subgraph models.

\vspace{-1mm}
\section{Proposed Concepts}\label{sec:problem_statement_and_properties}
We now formally introduce the $(k, f)$-core model, establishing its basic theoretical properties and highlighting its practical utility.

\vspace{-1mm}
\subsection{Distance-Decaying $(k, f)$-Cores}\label{sec:problem_statement_and_properties:PS}

While distance-generalized $(k, h)$-cores capture multi-hop connections, they assign equal importance to all nodes within the hop threshold.
This overlooks the intuitive principle that influence naturally weakens as distance increases.
To capture this, we propose \textit{distance-decaying cores}, which assign decaying weights to distant neighbors.
This decay is formalized by a \textit{distance-decaying function}.

\begin{definition}[Distance-decaying function]\label{def:dist_decay_func}
    A function $f\colon \Ninf \to \bbR$ is a valid \textit{distance-decaying function} (DDF) if
    (1) $f$ is monotonically non-increasing, i.e., $f(\ell') \leq f(\ell), {\forall \ell,\ell' \in \Ninf \text{ with } \ell' \geq \ell}$,
    (2) $f$ is nonnegative, i.e., $f(\ell) \geq 0, \forall \ell \in \Ninf$,
    and (3) $f(\infty)=0$, so disconnected nodes contribute zero.
    Given two DDFs $f_1$ and $f_2$, we say $f_1 \leq f_2$, if $f_1(\ell) \leq f_2(\ell), \forall \ell \in \Ninf$.
\end{definition}

\begin{algorithm}[t]
\renewcommand{\baselinestretch}{0.9}
\small
\caption{Computation of $f$-degrees (\textsc{CompFDeg})}
\label{algo:f_degree}
\begin{algorithmic}[1]
\Require (1) graph $G=(V,E)$; (2) DDF $f$
\Ensure $f$-degrees $d(v;f)$ for all $v\in V$
\State For each $v\in V$, run BFS from $v$ and compute
\Statex \quad $d(v;f)\gets\sum_{u\in V\setminus\{v\}} f(\delta(u,v;G))$
\State \Return $d(v;f)$ for all $v\in V$
\end{algorithmic}
\end{algorithm}

\begin{definition}[Distance-decaying $f$-degree and $(k, f)$-cores]\label{def:kf_core}
    Given a graph $G = (V, E)$ and a DDF $f\colon \Ninf \to \bbR$, the distance-decaying \textit{$f$-degree} of each node $v \in V$ is $d(v; f, G) \coloneqq \sum_{u\in V \setminus \{v\}} f(\delta(u, v; G))$.
    Further, given $k \in \bbR_{\geq 0}$,
    the \textit{$f$-decaying $k$-core}, or \textit{$(k, f)$-core} in short, is the maximal subgraph $C_{k;f}(G) \coloneqq G[V_{k;f}]$ induced on a node subset $V_{k;f} \subseteq V$ such that each node in $V_{k;f}$ has $f$-degree at least $k$, i.e., $d(v; f, C_{k;f}) \geq k, \forall v \in V_{k;f}$.
    When the context is clear, we may omit the DDF $f$ and the input graph $G$ in the notations.
\end{definition}

\vspace{-2mm}
\subsection{Theoretical Properties}\label{sec:problem_statement_and_properties:props}

Here, we discuss several theoretical properties of the proposed $(k, f)$-cores.
First, we show that $(k, f)$-cores are well-defined.
\begin{restatable}[$(k, f)$-cores are unique and can be obtained by peeling]{property}{propertyWellDefined}\label{property:well_defined}
    Given $G$ and $f$, for any $k \geq 0$, there is a unique node set $V_{k;f} \subseteq V$ defining the $(k, f)$-core $C_{k;f}$. This core is obtained by repeatedly removing nodes with $f$-degrees below $k$ until every remaining node has $f$-degree at least $k$.
\end{restatable}
\begin{proof}[Note on proofs]
    We defer all proofs to Appendix~\ref{appx:proofs}.
\end{proof}

{Next, we show that the core structures are nested along two dimensions: the strictness of the threshold ($k$) and the ``generosity'' of the decay function ($f$).}
\begin{restatable}[$(k, f)$-cores have two-way containment]{property}{propertyTwoWayContainment}\label{property:two_way_containment}
    Given $G$, for any $f_1 \leq f_2$ (see \cref{def:dist_decay_func}) and $k_1 \leq k_2$, we have
    (1) $V_{k_2;f_1} \subseteq V_{k_1;f_1}$, and
    (2) $V_{k_1;f_1} \subseteq V_{k_1;f_2}$.
\end{restatable}

Finally, we demonstrate that our model also provides a generalization of the existing core models.
\begin{restatable}[$(k, f)$-cores generalize existing core models]{property}{propertyGeneralizeExistingCores}\label{property:generalize_existing_cores}
    Given $k$, the $k$-core (see \cref{sec:bkg_cores}) is a special case of $(k, f)$-core with $f(1) = 1$ and $f(\ell) = 0, \forall \ell \geq 2$, and
    the distance-generalized $(k, h)$-core (see \cref{sec:bkg_dist_cores}) is also a special case of $(k, f)$-core with $f(\ell) = 1, \forall \ell \leq h$ and $f(\ell') = 0, \forall \ell' \geq h + 1$.
\end{restatable}

\vspace{-2mm}
\subsection{Related Concepts}\label{sec:problem_statement_and_properties:related_concepts}

By the well-definedness of the proposed $(k,f)$-cores, we define the concept of \textit{distance-decaying $f$-coreness}.

\begin{definition}[Distance-decaying $f$-coreness]\label{def:f_coreness}
    Given a graph $G = (V, E)$ and a DDF $f\colon \Ninf \to \bbR$, the distance-decaying \textit{$f$-coreness} $c(v; f, G)$ of each node $v \in V$ is the maximum $k^*$ such that $v$ is in the $(k^*, f)$-core, i.e., $c(v; f, G) \coloneqq \max\{k^* \mid v \in V_{k^*;f}(G)\}$.
\end{definition}

We define the problem of \textit{distance-decaying core decomposition}, where we compute the $f$-coreness of each node in a given graph.

\begin{problem}[Distance-decaying core decomposition]\label{prob:kf_core_decomp}~\\[-3mm]
    \begin{itemize}
        \item \textbf{Given:} a graph $G = (V, E)$ and a DDF $f \colon \Ninf \to \bbR$;
        \item \textbf{Find:} the $f$-coreness of each node in $G$, i.e., $\left(c(v; f, G) \right)_{v \in V}$.
    \end{itemize}
\end{problem}

\subsection{Flexibility and Practical Utility}\label{sec:problem_statement_and_properties:applications}

The DDF $f$ controls how quickly distant nodes lose influence, creating a continuum between two limiting cases:
(1) with infinite decay (i.e., $f(1) = 1$ and $f(\ell) = 0$ for $\ell > 1$), the model reduces to the classical $k$-core;
(2) with no decay at finite distances (i.e., $f(\ell)=1$ for finite $\ell$), each node's $f$-coreness equals the size of its connected component minus one.
Intermediate decays capture structural distinctions that hard distance thresholds can miss (see \cref{fig:motivating_example}).
This flexibility is useful in practice.
As detailed in \cref{sec:experiments:evidence}, the $(k, f)$-{cores} provide stronger structural signals for diverse tasks, including influential node identification, dense subgraph discovery, and shortest path estimation.

\vspace{-1mm}
\section{Computational Algorithms}\label{sec:algo}
In this section, we discuss computational algorithms for the following question:
How can we efficiently perform the distance-decaying core decomposition (i.e., solve \cref{prob:kf_core_decomp}) for a given graph?

\begin{algorithm}[t!]
\renewcommand{\baselinestretch}{0.9}
\small
\caption{Naive peeling (\textsc{NaivePeel})}
\label{algo:naive_peeling}
\begin{algorithmic}[1]
\Require (1) graph $G=(V,E)$; (2) DDF $f$
\Ensure $f$-coreness: $c(v; f, G), \forall v \in V$
\State $\boldsymbol{d} \coloneqq \left(d(v;f)\right)_{v \in V} \gets \textsc{CompFDeg}(G[V], f)$ \Comment{\cref{algo:f_degree}}
\State $V_{\mathrm{cur}} \gets V$, $G_{\mathrm{cur}} \gets G$
\While{$V_{\mathrm{cur}} \neq \emptyset$}
  \State $k \gets \min_{v \in V_{\mathrm{cur}}} d(v;f)$
  \State $V_{\mathrm{rem}} \gets \set{v \in V_{\mathrm{cur}} \mid d(v;f) \leq k}$
  \While{$V_{\mathrm{rem}} \neq \emptyset$}
    \State $c(\vrem) \gets k, \forall \vrem \in \Vrem$
    \State $V_{\mathrm{cur}} \gets V_{\mathrm{cur}} \setminus V_{\mathrm{rem}}$, $G_{\mathrm{cur}} \gets G_{\mathrm{cur}} \setminus V_{\mathrm{rem}}$
    \State $\boldsymbol{d} \gets \textsc{CompFDeg}(G_{\mathrm{cur}}, f)$ \Comment{Update $f$-degrees}\label{line:naive_peeling:update_f_deg}
    \State $V_{\mathrm{rem}} \gets \set{v \in V_{\mathrm{cur}} \mid d(v;f) \leq k}$
  \EndWhile
\EndWhile
\State \Return $c(v), \forall v \in V$
\end{algorithmic}
\end{algorithm}

\vspace{-2mm}
\subsection{Naive Peeling Algorithm \& Challenges}\label{sec:algo:naive_algo}

Distance-decaying core decomposition can be performed via a standard peeling process: repeatedly removing nodes with $f$-degrees below $k$ and updating those of the remaining nodes (\cref{algo:naive_peeling}).
The bottleneck lies in the update step (Line~\ref{line:naive_peeling:update_f_deg} of \cref{algo:naive_peeling}).
Because removing a node can alter distances between any remaining pair, naive peeling necessitates recomputing all-pairs shortest paths (APSP) upon each removal.
Using BFS, this incurs a complexity of $O(|V|^2(|E|+|V|))$, which is computationally expensive for large graphs.

\vspace{-2mm}
\subsection{Overview of Proposed Algorithm \ours}\label{sec:algo:overview}

To address the APSP bottleneck, we propose \ours (\ourslong), which leverages theoretical insights to replace these re-computations with efficient local updates (\cref{algo:overview}).
\ours identifies nodes that have \textit{hop bounded updates} (HBUs) w.r.t. the removed node $\vrem$---that is, nodes whose distance updates are confined to targets within a local neighborhood of $\vrem$.

\begin{definition}[Hop bounded updates]\label{def:locally_restricted_updates}
    Given $G = (V, E)$, $v_{\mathrm{rem}} \in V$, and $h \in \bbN_{\geq 0}$, we say $s \in V \setminus \set{\vrem}$ has \textit{$h$-hop bounded updates} ($h$-HBUs) w.r.t. $\vrem$, denoted by $s \in \mathrm{HBU}_{h}(\vrem; G)$, if the distance between $s$ and \textit{any} node $t$ outside the up-to-$h$-hop closed neighborhood (see \cref{sec:background:prelim}) of $\vrem$ does not change after the removal, i.e., $\delta(s, t; G) = \delta(s, t; G \setminus \set{\vrem}), \forall t \notin N_{\leq h}[\vrem; G]$.
\end{definition}

Let $G'=G\setminus\set{\vrem}$. If $s$ has $h$-HBUs, only $\vrem$ and its up-to-$h$-hop neighbors can affect the $f$-degree of $s$. Thus, $d(s;f,G')$ is
\begingroup
\abovedisplayskip=3pt
\belowdisplayskip=3pt
\begin{equation}\label{eq:hbu_update}
d(s;f,G)-f(\delta(s,\vrem;G))-
\sum\nolimits_{t\in N_{\le h}(\vrem;G)\setminus\set{s}} \Delta_f(s,t),
\end{equation}
\endgroup
where $\Delta_f(s,t)\coloneqq f(\delta(s,t;G))-f(\delta(s,t;G'))$ is the loss in the contribution of $t$ to the $f$-degree of $s$.

\begin{algorithm}[t!]
\renewcommand{\baselinestretch}{0.9}
\small
\caption{Proposed: \ourslong (\ours) \Comment{See \cref{sec:algo:overview}}}
\label{algo:overview}
\begin{algorithmic}[1]
\Require
    \begin{tabular}[t]{@{}l@{}}
        (1) input graph: $G = (V, E)$;
        (2) distance-decaying function: $f$;\\
        (3) global filter threshold: $h_{\mathrm{GF}}$;
        (4) local filter threshold: $h_{\mathrm{LF}}$;\\
        (5) fallback threshold: $p_{\mathrm{FB}}$
    \end{tabular}
\Ensure $f$-coreness: $c(v; f, G), \forall v \in V$
\State $\boldsymbol{d} \coloneqq \left(d(v;f)\right)_{v \in V} \gets \fdegfunc(G[V], f)$ \Comment{APSP; \cref{algo:f_degree}}
\State $V_{\mathrm{cur}} \gets V$, $G_{\mathrm{cur}} \gets G$ \Comment{Initialization}
\While{$V_{\mathrm{cur}} \neq \emptyset$}
  \State $k \gets \min_{v \in V_{\mathrm{cur}}} d(v; f)$ \Comment{Set next coreness level}
  \State $V_{\mathrm{rem}} \gets \set{v \in V_{\mathrm{cur}} \mid d(v;f) \leq k}$ \Comment{Collect nodes to remove}
  \While{$V_{\mathrm{rem}} \neq \emptyset$}
    \State $c(\vrem) \gets k, \forall \vrem \in \Vrem$ \Comment{Assign coreness}\label{line:overview:assign_coreness}
    \vspace{0.5mm}
    \Statex \quad \blue{$\triangleright$ \textbf{\myuline{Strategy 1}: Fall back to from-scratch with large $\Vrem$}}
    \vspace{0.5mm}
    \If{$|\Vrem| \geq \pFB |\Vcur|$}%
    \label{line:overview:if_fallback_condition}
        \State $V_{\mathrm{cur}} \gets V_{\mathrm{cur}} \setminus V_{\mathrm{rem}}$, $G_{\mathrm{cur}} \gets G_{\mathrm{cur}} \setminus V_{\mathrm{rem}}$ \Comment{Remove nodes}
        \State $\boldsymbol{d} \gets \textsc{CompFDeg}(G_{\mathrm{cur}}, f)$ \Comment{Update $f$-degrees}\label{line:overview:update_f_deg}
        \State $V_{\mathrm{rem}} \gets \set{v \in V_{\mathrm{cur}} \mid d(v;f) \leq k}$ \Comment{Re-collect nodes}
        \State \textbf{continue} \label{line:overview:fallback_continue}
    \EndIf
    \Statex \quad \blue{$\triangleright$ \textbf{Otherwise (with small $\Vrem$), process each node}}
    \For {$\vrem \in \Vrem$} \label{line:for_each_vrem}
        \State $V_{\mathrm{new}} \gets V_{\mathrm{cur}} \setminus \{v_{\mathrm{rem}}\}$, $G_{\mathrm{new}} \gets \Gcur \setminus \set{\vrem}$ \label{line:overview:compute_G_new}

        \vspace{0.5mm}
        \Statex \quad \quad \blue{\bf $\triangleright$ \myuline{Strategy 2}: Apply global filter (\cref{sec:algo:global_filters}); \cref{algo:global_filters}}
        \vspace{0.5mm}

        \State $\boldsymbol{d}, \mathrm{hitGF} \gets \GFfunc(\Gcur, f, \boldsymbol{d}, \vrem, \hGF)$\label{line:overview:apply_GF}
        \If {$\mathrm{hitGF} = \mathrm{True}$} \Comment{Global filter hit}\label{line:overview:if_GF_hit}
            \State $\Vcur \gets \Vcur \setminus \set{\vrem}$, $\Gcur \gets G_{\mathrm{new}}$ \label{line:overview:remove_node}\Comment{Remove node}
            \State \textbf{continue} \label{line:overview:GF_continue}
        \EndIf
        \Statex \quad \quad \blue{$\triangleright$ \bf \myuline{Strategy 3}: Apply local filter (\cref{sec:algo:local_filters}); \cref{algo:local_filters}}

        \Statex \quad\quad\quad \blue{\textbf{\textsf{\myuline{Step 3a}: Precompute \& update for local neighbors}}}
        \State $S \gets \Vcur \setminus N_{\leq \hLF}[\vrem; \Gcur]$\label{line:overview:S_exclude_local_nbrs} \Comment{Distant nodes}
        \For {$u \in N_{\leq \hLF}[\vrem; \Gcur]$} \label{line:overview:local_filter_for_each_nbr}
            \State Compute $\boldsymbol{\delta}(u) \coloneqq (\delta(u, s; \Gcur))_{s \in S}$ \label{line:overview:prepare_for_each_nbr}
            \If {$u \neq \vrem$}
                \State Compute $\boldsymbol{\delta}'(u) \coloneqq (\delta(u, s; G_{\mathrm{new}}))_{s \in S}$ \label{line:overview:prepare_for_each_nbr_new}
                \State {$d(u;f) \gets \sum_{t \in \Vcur \setminus \set{u, \vrem}} f(\delta(u, t; G_{\mathrm{new}}))$}\label{line:overview:update_local_nbrs_f_deg}
            \EndIf
        \EndFor

        \Statex \quad\quad\quad \blue{\textbf{\textsf{\myuline{Step 3b}: Apply local filters to distant nodes}}}
        \For{$s \in S$}\label{line:overview:for_each_s}
            \State {$d(s;f), \mathrm{hitLF}(s) \gets$} \label{line:overview:apply_LF}
            \Statex \hspace{10mm}{$\LFfunc(\Gcur, f, s, d(s;f), \vrem, \boldsymbol{\delta}, \boldsymbol{\delta}', \hLF)$}
        \EndFor

        \Statex \quad \quad \blue{$\triangleright$ \bf Naive updates when both types of filters fail}
        \State $S_{\mathrm{rem}} \gets \set{s \in S \mid \mathrm{hitLF}(s) = \mathrm{False}}$ \Comment{Remaining nodes}\label{line:overview:collect_Srem}
        \For{$s \in S_{\mathrm{rem}}$} \label{line:overview:for_each_s_in_Srem}
            \State Compute $\delta(s, t; G_{\mathrm{new}}), \forall t \in V_{\mathrm{new}} \setminus \set{s}$\label{line:overview:compute_dist_for_Srem}
            \State $d(s;f) \gets \sum_{t \in V_{\mathrm{new}} \setminus \set{s}} f(\delta(s, t; G_{\mathrm{new}}))$\label{line:overview:update_fdeg_for_Srem}
        \EndFor
        \State $\Vcur \gets \Vcur \setminus \set{\vrem}$, $\Gcur \gets G_{\mathrm{new}}$ \label{line:overview:remove_node_after_LF}\Comment{Remove node}
    \EndFor
    \State $V_{\mathrm{rem}} \gets \set{v \in V_{\mathrm{cur}} \mid d(v;f) \leq k}$ \Comment{Re-collect nodes to remove}
  \EndWhile
\EndWhile
\State \Return $c(v), \forall v \in V$ \label{line:overview:return}
\end{algorithmic}
\end{algorithm}

Following a standard peeling framework,
we deal with each removed node $\vrem$ one by one.
For each $\vrem$,
\ours operates by sequentially checking two types of filters.
First, it checks \textit{global filters} (Lines~\ref{line:overview:apply_GF} to \ref{line:overview:GF_continue}); if hit, almost all nodes have HBUs globally.
If not, it applies \textit{local filters} (Lines \ref{line:overview:S_exclude_local_nbrs} to \ref{line:overview:apply_LF}) to nodes individually.
For distant nodes, we recompute their $f$-degrees from scratch only when both filters fail, unless the fallback strategy is triggered.

We next present the theoretical foundations and algorithms for global (\cref{sec:algo:global_filters}) and local filters (\cref{sec:algo:local_filters}).
We further improve efficiency through fallback recomputation and parallelization (\cref{sec:algo:tricks}).

\begin{figure}[t!]
    \centering
    \begin{subfigure}[b]{0.32\linewidth}
        \centering
        \includegraphics[width=0.8\textwidth]{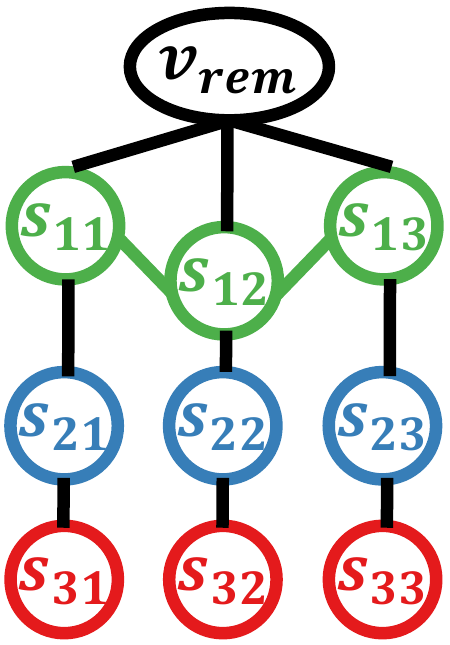}
        \caption{GF with $h=1$ hit.}
        \label{fig:sub1}
    \end{subfigure}
    \hfill %
    \begin{subfigure}[b]{0.32\linewidth}
        \centering
        \includegraphics[width=0.8\textwidth]{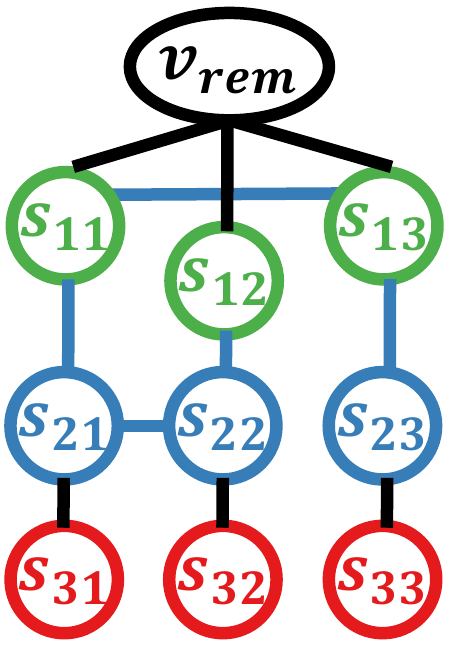}
        \caption{GF with $h=2$ hit.}
        \label{fig:sub2}
    \end{subfigure}
    \hfill %
    \begin{subfigure}[b]{0.32\linewidth}
        \centering
        \includegraphics[width=0.8\textwidth]{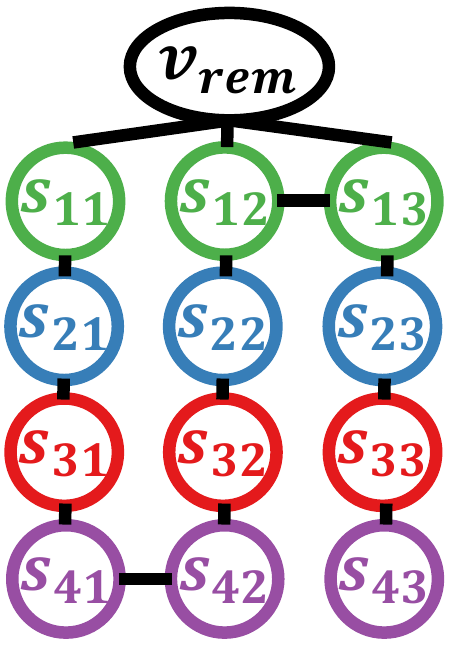}
        \caption{GF not hit.}
        \label{fig:sub3}
    \end{subfigure}

    \caption{{\uline{Illustrative examples of filter conditions.}
    (a \& b) Cases when global filters (GFs) are hit, where sufficient connectivity around $\vrem$ (at hops $h=1$ and $h=2$, respectively) guarantees HBUs w.r.t. $\vrem$ for all nodes (except for a local neighborhood).
    (c) A case where GFs with $h \in \{1, 2,3\}$ are not hit, but local filters are hit.}}
    \label{fig:filter_illustration}
\end{figure}

\vspace{-1.5mm}

\subsection{Global Filters (\cref{algo:global_filters})}\label{sec:algo:global_filters}

The first type of filters is \textit{global filters}.
With them, we aim to answer the following question: When we remove a node $v_{\mathrm{rem}}$ from a graph $G = (V, E)$, under what condition(s) can we \textit{globally} guarantee that (almost) \textit{all} other nodes have HBUs?
{Our key idea in global filters is to identify cases where shortest paths between (almost) all node pairs can bypass $\vrem$ without increasing their length.}

\begin{restatable}[Conditions for global filters]{theorem}{thmGlobalFilters}\label{thm:global_filters}
    {Given a graph $G = (V, E)$ and a node $\vrem \in V$ to remove, if the distance between any two $h$-hop neighbors of $\vrem$ is at most $2h$ after the removal of $\vrem$, then every node $s$ outside the up-to-$(h-1)$-hop closed neighborhood of $\vrem$ has $(h - 1)$-HBUs w.r.t. $\vrem$.
    Formally, if $\delta(u_1, u_2; G \setminus \{\vrem\}) \leq 2h, \forall u_1, u_2 \in N_h(\vrem; G)$, then $s \in \HBU_{h-1}(\vrem; G), \forall s \in V \setminus N_{\leq h - 1}[\vrem; G]$.}
\end{restatable}

\begin{example}
In \cref{fig:filter_illustration}(a), the global filter with $h=1$ is hit since any two \textcolor{mygreen}{$1$-hop neighbors} remain within distance $2h=2$ after removing $\vrem$,
implying that any path through $\vrem$ can bypass it via two \textcolor{mygreen}{$1$-hop neighbors}, e.g., instead of $\textcolor{mygreen}{s_{11}} \to \vrem \to \textcolor{mygreen}{s_{13}} \to \textcolor{myblue}{s_{23}}$, we can choose $\textcolor{mygreen}{s_{11}} \to \textcolor{mygreen}{s_{12}} \to \textcolor{mygreen}{s_{13}} \to \textcolor{myblue}{s_{23}}$.
Similarly, \cref{fig:filter_illustration}(b) shows a hit of global filter with $h=2$, where any two \textcolor{myblue}{$2$-hop neighbors} remain within distance $2h=4$ after the removal of $\vrem$, and any path between two nodes at distance at least $2$ to $\vrem$ can bypass $\vrem$ via two \textcolor{myblue}{$2$-hop neighbors}, e.g., instead of
$\textcolor{myred}{s_{32}} \to \textcolor{myblue}{s_{22}} \to \textcolor{mygreen}{s_{12}} \to \vrem \to \textcolor{mygreen}{s_{13}} \to \textcolor{myblue}{s_{23}}$,
we can choose
$\textcolor{myred}{s_{32}} \to \textcolor{myblue}{s_{22}} \to \textcolor{myblue}{s_{21}} \to \textcolor{mygreen}{s_{11}} \to \textcolor{mygreen}{s_{13}} \to \textcolor{myblue}{s_{23}}$.
\end{example}

By \cref{def:locally_restricted_updates}, it is easy to see the containment of HBUs. That is, if a node $s$ has $h$-HBUs w.r.t. $\vrem$, then $s$ also has $h'$-HBUs w.r.t. $\vrem$ for any $h' \geq h$, i.e., $\HBU_h(\vrem) \subseteq \HBU_{h'}(\vrem), \forall h' \geq h$.
Hence, we aim to find the minimum $h$ to satisfy the conditions in \cref{thm:global_filters}, by checking from small $h$ values to large ones.
{In practice, we iterate $h$ from $1$ up to a threshold $\hGF$ to bound the search cost.}

\begin{algorithm}[t!]
\renewcommand{\baselinestretch}{0.9}
\small
\caption{Global filters (\GFfunc) \Comment{See \cref{sec:algo:global_filters}}}
\label{algo:global_filters}
\begin{algorithmic}[1]
\Require
    \begin{tabular}[t]{@{}l@{}}
        (1) graph $\Gcur$; (2) DDF $f$;\\
        (3) degrees $\boldsymbol{d}$; (4) removed node $\vrem$; (5) threshold $\hGF$
    \end{tabular}
\Ensure $\boldsymbol{d}$ (updated on hit) and flag $\mathrm{hitGF}$
\State $\mathrm{hitGF} \gets \mathrm{False}$
\For {$h = 1, 2, \ldots, \hGF$}
    \State Find $h$-hop neighbors $N_h \coloneqq N_h(\vrem; \Gcur)$ \label{line:global_filters:find_h_hop_nbrs}
    \State $V_{\mathrm{new}} \gets \Vcur \setminus \set{\vrem}$, $G_{\mathrm{new}} \gets \Gcur \setminus \set{\vrem}$
    \State Compute $\delta(u_1, u_2; G_{\mathrm{new}}), \forall u_1, u_2 \in N_h$ \label{line:global_filters:compute_distances_between_h_hop_nbrs}
    \State $\mathrm{hitGF} \gets \bigwedge_{u_1, u_2 \in N_h} \mathds{1}[\delta(u_1, u_2; G_{\mathrm{new}}) \leq 2h]$ \Comment{\cref{thm:global_filters}} \label{line:global_filters:condition_check}
    \If {$\mathrm{hitGF} = \mathrm{True}$} \label{line:global_filters:condition_met}
        \State Compute $\delta(\vrem, s; \Gcur), \forall s \in V_{\mathrm{new}}$
        \For {$u \in \tilde{N} \coloneqq N_{\leq h - 1}(\vrem; \Gcur)$} \Comment{Parallel (\cref{sec:algo:tricks})}\label{line:global_filters:for_each_local_nbr}
            \State Compute $\delta(u, s; G_{\mathrm{cur}})$ and $\delta(u, s; G_{\mathrm{new}}), \forall s \in V_{\mathrm{new}}$ \label{line:global_filters:compute_local_nbrs_new_old_distances}
            \State $d(u;f) \gets \sum_{t \in V_{\mathrm{new}} \setminus \set{u}} f(\delta(u, t; G_{\mathrm{new}}))$ \label{line:global_filters:update_local_nbrs_f_deg}
        \EndFor
        \For {$s \in V_{\mathrm{new}} \setminus \tilde{N}$} \Comment{Parallel (\cref{sec:algo:tricks})}\label{line:global_filters:LRUs_for}
            \State $\begin{aligned}[t]
                &d(s;f) \gets d(s;f) - f(\delta(\vrem, s; \Gcur)) \\
                    &\quad \textstyle - \sum_{u \in \tilde{N}}
                    \bigl(f(\delta(u, s; G_{\mathrm{cur}})) - f(\delta(u, s; G_{\mathrm{new}}))\bigr)
            \end{aligned}$%
            \label{line:global_filters:LRUs_update_vrem}
            \label{line:global_filters:LRUs_update_local_nbrs}
        \EndFor
        \State \textbf{break}
    \EndIf
\EndFor
\State \Return $(\boldsymbol{d}, \mathrm{hitGF})$
\end{algorithmic}
\end{algorithm}

See \cref{algo:global_filters} for the pseudo-code of our implementation of global filters.
For each considered hop $h$, it collects the $h$-hop neighbors of $\vrem$ and checks the conditions in \cref{thm:global_filters}.
When the filter hits, it updates local neighbors directly and all other nodes via the HBU update in \cref{eq:hbu_update}.

\subsection{Local Filters (\cref{algo:local_filters})}\label{sec:algo:local_filters}

While global filters offer massive savings by exempting nearly all nodes from BFS, their conditions are stringent. Often, the global condition in \cref{thm:global_filters} fails, yet many individual nodes still have HBUs. \textit{Local filters} are proposed for this, aiming to answer: When we remove a node $v_{\mathrm{rem}}$ from a graph $G = (V, E)$, for each \textit{individual} node $s$, under what condition(s) can we guarantee that $s$ has HBUs?

We design local filters based on a desirable theoretical property of HBUs: Although HBUs are defined regarding \textit{all} hops beyond a local neighborhood (see \cref{def:locally_restricted_updates}), we can check only \textit{a single} hop (specifically, the $h$-hop neighborhood) to examine whether a node $s$ has $(h-1)$-hop HBUs.
Intuitively, when the cascading of distance updates is blocked at a hop, it cannot spread to further hops.

\begin{restatable}[Conditions for local filters]{theorem}{thmLocalFilters}\label{thm:local_filters}
    Given a graph $G = (V, E)$, a node $\vrem \in V$ to remove, another node $s \in V \setminus \set{\vrem}$, and an integer $h \geq 1$, if the distance between $s$ and every $h$-hop neighbor $t$ of $\vrem$ does not change after the removal of $\vrem$, then $s$ has $(h-1)$-HBUs w.r.t. $\vrem$.
    Formally, if $\delta(s, t; G) = \delta(s, t; G \setminus \set{\vrem}), \forall t \in N_h(\vrem; G)$, then $s \in \HBU_{h-1}(\vrem; G)$.
\end{restatable}

\begin{example}
    In \cref{fig:filter_illustration}(c), global filters with $h \in \{1,2,3\}$ fail because the local neighbors of $\vrem$ are sparsely connected after the removal of $\vrem$.
    However, local filters are still hit.
    {For $\textcolor{mypurple}{s_{41}}$ and $\textcolor{mypurple}{s_{42}}$, one can validate that their distances to all the \textcolor{mygreen}{$1$-hop neighbors} of $\vrem$ do not change after $\vrem$ is removed. Thus, the local filter with shell index $h=1$ is hit and certifies $0$-HBUs for both nodes.}
\end{example}

Similar to global filters, we iterate $h$ from $1$ up to a threshold $\hLF$, aiming to find the minimum $h$ satisfying \cref{thm:local_filters}.
As shown in \cref{algo:overview},
before applying local filters,
we precompute the distances in the current graph and the graph after the removal for the local neighbors (Lines \ref{line:overview:local_filter_for_each_nbr} to \ref{line:overview:prepare_for_each_nbr_new}) and update their $f$-degrees directly (\cref{line:overview:update_local_nbrs_f_deg}),
and collect the other nodes (\cref{line:overview:S_exclude_local_nbrs}).

\begin{algorithm}[t]
\renewcommand{\baselinestretch}{0.9}
\small
\caption{Local filters (\LFfunc) \Comment{See \cref{sec:algo:local_filters}}}
\label{algo:local_filters}
\begin{algorithmic}[1]
\Require
    \begin{tabular}[t]{@{}l@{}}
        (1) graph $\Gcur$; (2) DDF $f$; (3) node $s$;\\
        (4) degree $d(s;f)$; (5) removed node $\vrem$;\\
        (6) distances $\boldsymbol{\delta},\boldsymbol{\delta}'$ (\cref{algo:overview}); (7) threshold $\hLF$
    \end{tabular}
\Ensure $d(s;f)$ (updated on hit) and flag $\mathrm{hitLF}$
\State $\mathrm{hitLF} \gets \mathrm{False}$
\For {{$h = 1, 2, \ldots, \hLF$}}
    \State {Find $h$-hop neighbors $N_h \coloneqq N_h(\vrem; \Gcur)$}  \label{line:local_filters:find_h_hop_nbrs}
    \State {$\mathrm{hitLF} \gets \bigwedge_{u \in N_h} \mathds{1}[\boldsymbol{\delta}(u, s) = \boldsymbol{\delta}'(u, s)]$} \Comment{\cref{thm:local_filters}}\label{line:local_filters:condition_check}
    \If {$\mathrm{hitLF} = \mathrm{True}$}\label{line:local_filters:condition_met}
        \State $\begin{aligned}[t]
            &d(s;f) \gets d(s;f) - f(\boldsymbol{\delta}(\vrem, s)) \\
                &\quad \textstyle - \sum_{u \in N_{\leq h - 1}(\vrem; \Gcur)}
                \bigl(f(\boldsymbol{\delta}(u, s)) - f(\boldsymbol{\delta}'(u, s))\bigr)
        \end{aligned}$%
        \label{line:local_filters:LRUs_update_vrem}
        \label{line:local_filters:LRUs_update_local_nbrs}
        \State \textbf{break}
    \EndIf
\EndFor
\State \Return $(d(s;f), \mathrm{hitLF})$
\end{algorithmic}
\end{algorithm}

For each node $s$ and for each considered hop $h$, we collect the $h$-hop neighbors of $\vrem$ and use the precomputed distances to check the condition in \cref{thm:local_filters}.
If the condition is met, $s$ is updated using \cref{eq:hbu_update}, and updated from scratch otherwise.

\subsection{Other Enhancements}\label{sec:algo:tricks}

\smallsection{Fallback from-scratch update}\label{trick:fallback_from_scratch}
As discussed in \cref{sec:algo:overview}, \ours deals with the removal of each \textit{individual} node $\vrem$.
This may incur overhead when dealing with a large set $\Vrem$.
To this end, we propose an intuitive yet effective enhancement, \textit{fallback from-scratch update}:
if the proportion of nodes to be removed in a round reaches a threshold $\pFB$ (a hyperparameter), we bypass the filters and revert to the standard peeling (see Lines \ref{line:overview:if_fallback_condition} to \ref{line:overview:fallback_continue} in \cref{algo:overview}).

\smallsection{Parallelization}\label{trick:parallel}
We apply \textit{parallelization} to calculations that are independent across nodes, specifically the distance calculations and $f$-degree updates (Lines \ref{line:overview:local_filter_for_each_nbr}, \ref{line:overview:for_each_s}, \ref{line:overview:for_each_s_in_Srem} in \cref{algo:overview}).
This maximizes resource utilization without altering the algorithmic logic.

\begingroup
\setlength{\tabcolsep}{3pt}
\renewcommand{\arraystretch}{0.7}
\begin{table*}[t!]
	\centering
		\caption{\uline{Q1 : Speed of \textsc{BiFiPeel}} \& \uline{Q2: Contribution of each component.}
        We report the running time (in seconds) of different algorithms for distance-decaying core decomposition.
        The Init. column reports the time used for the initial $f$-degree computation (shared by both Naive and \ours).
        An algorithm is marked as O.O.T. (out of time) if it did not terminate within 72 hours.
        We also report the speedup (SU) of \ours (i.e., Naive / \ours) and each component (e.g., No GF / \ours).
        The proposed algorithm \ours was significantly faster than the naive peeling algorithm (both parallelized), achieving a speedup of up to $261.8\times$.
        Moreover, each component in \ours appeared clearly helpful in improving the speed.
        }
		\label{tab:main_running_time}
			\resizebox{\linewidth}{!}{%
        \begin{tabular}{cccc|cccr|crcrcrcr}
    \hline
    \multirow{2}[2]{*}{Dataset} & \multicolumn{1}{c|}{\multirow{2}[2]{*}{Abbr.}} & \multicolumn{1}{r}{\multirow{2}[2]{*}{$|V|$}} & \multicolumn{1}{r|}{\multirow{2}[2]{*}{$|E|$}} & \multicolumn{4}{c|}{\textbf{Q1}} & \multicolumn{8}{c}{\textbf{Q2}} \bigstrut[t]\\
          & \multicolumn{1}{c|}{} &       &       & \multicolumn{1}{r}{Init.} & \multicolumn{1}{r}{Naive} & \multicolumn{1}{r}{\ours} & \cellcolor[rgb]{ .816,  .808,  .808}SU & \multicolumn{1}{r}{No GF} & \cellcolor[rgb]{ .816,  .808,  .808}SU & \multicolumn{1}{r}{No LF} & \cellcolor[rgb]{ .816,  .808,  .808}SU & \multicolumn{1}{r}{No FB} & \cellcolor[rgb]{ .816,  .808,  .808}SU & \multicolumn{1}{r}{No PR} & \cellcolor[rgb]{ .816,  .808,  .808}SU \bigstrut[b]\\
    \hline
    \hline
    web-polblogs \citep{adamic2005political} & \multicolumn{1}{c|}{\texttt{PBLG}} & \multicolumn{1}{r}{643} & \multicolumn{1}{r|}{2,280} & \multicolumn{1}{r}{0.001} & \multicolumn{1}{r}{0.069} & \multicolumn{1}{r}{0.039} & \cellcolor[rgb]{ .816,  .808,  .808}1.8 & \multicolumn{1}{r}{0.055} & \cellcolor[rgb]{ .816,  .808,  .808}1.4 & \multicolumn{1}{r}{0.040} & \cellcolor[rgb]{ .816,  .808,  .808}1.0 & \multicolumn{1}{r}{0.219} & \cellcolor[rgb]{ .816,  .808,  .808}5.6 & \multicolumn{1}{r}{0.096} & \cellcolor[rgb]{ .816,  .808,  .808}2.4 \bigstrut[t]\\
    web-google \citep{leskovec2009community} & \multicolumn{1}{c|}{\texttt{GGLE}} & \multicolumn{1}{r}{1,299} & \multicolumn{1}{r|}{2,773} & \multicolumn{1}{r}{0.003} & \multicolumn{1}{r}{0.175} & \multicolumn{1}{r}{0.109} & \cellcolor[rgb]{ .816,  .808,  .808}1.6 & \multicolumn{1}{r}{0.166} & \cellcolor[rgb]{ .816,  .808,  .808}1.5 & \multicolumn{1}{r}{0.206} & \cellcolor[rgb]{ .816,  .808,  .808}1.9 & \multicolumn{1}{r}{0.383} & \cellcolor[rgb]{ .816,  .808,  .808}3.5 & \multicolumn{1}{r}{0.213} & \cellcolor[rgb]{ .816,  .808,  .808}2.0 \\
    soc-wiki-Vote \citep{leskovec2010signed} & \multicolumn{1}{c|}{\texttt{WKVT}} & \multicolumn{1}{r}{889} & \multicolumn{1}{r|}{2,914} & \multicolumn{1}{r}{0.003} & \multicolumn{1}{r}{0.214} & \multicolumn{1}{r}{0.061} & \cellcolor[rgb]{ .816,  .808,  .808}3.5 & \multicolumn{1}{r}{0.086} & \cellcolor[rgb]{ .816,  .808,  .808}1.4 & \multicolumn{1}{r}{0.074} & \cellcolor[rgb]{ .816,  .808,  .808}1.2 & \multicolumn{1}{r}{0.455} & \cellcolor[rgb]{ .816,  .808,  .808}7.5 & \multicolumn{1}{r}{0.272} & \cellcolor[rgb]{ .816,  .808,  .808}4.5 \\
    web-edu \citep{gleich2004fast} & \multicolumn{1}{c|}{\texttt{WEDU}} & \multicolumn{1}{r}{3,031} & \multicolumn{1}{r|}{6,474} & \multicolumn{1}{r}{0.012} & \multicolumn{1}{r}{0.596} & \multicolumn{1}{r}{0.266} & \cellcolor[rgb]{ .816,  .808,  .808}2.2 & \multicolumn{1}{r}{0.457} & \cellcolor[rgb]{ .816,  .808,  .808}1.7 & \multicolumn{1}{r}{0.276} & \cellcolor[rgb]{ .816,  .808,  .808}1.0 & \multicolumn{1}{r}{1.739} & \cellcolor[rgb]{ .816,  .808,  .808}6.5 & \multicolumn{1}{r}{0.567} & \cellcolor[rgb]{ .816,  .808,  .808}2.1 \\
    web-BerkStan \citep{rossi2015network} & \multicolumn{1}{c|}{\texttt{BKST}} & \multicolumn{1}{r}{12,305} & \multicolumn{1}{r|}{19,500} & \multicolumn{1}{r}{0.268} & \multicolumn{1}{r}{170.494} & \multicolumn{1}{r}{10.094} & \cellcolor[rgb]{ .816,  .808,  .808}16.9 & \multicolumn{1}{r}{16.757} & \cellcolor[rgb]{ .816,  .808,  .808}1.7 & \multicolumn{1}{r}{19.944} & \cellcolor[rgb]{ .816,  .808,  .808}2.0 & \multicolumn{1}{r}{34.629} & \cellcolor[rgb]{ .816,  .808,  .808}3.4 & \multicolumn{1}{r}{25.389} & \cellcolor[rgb]{ .816,  .808,  .808}2.5 \\
    web-webbase-2001 \citep{boldi2004ubicrawler} & \multicolumn{1}{c|}{\texttt{WBBS}} & \multicolumn{1}{r}{16,062} & \multicolumn{1}{r|}{25,593} & \multicolumn{1}{r}{0.361} & \multicolumn{1}{r}{41.529} & \multicolumn{1}{r}{6.293} & \cellcolor[rgb]{ .816,  .808,  .808}6.6 & \multicolumn{1}{r}{10.574} & \cellcolor[rgb]{ .816,  .808,  .808}1.7 & \multicolumn{1}{r}{8.013} & \cellcolor[rgb]{ .816,  .808,  .808}1.3 & \multicolumn{1}{r}{48.783} & \cellcolor[rgb]{ .816,  .808,  .808}7.8 & \multicolumn{1}{r}{19.952} & \cellcolor[rgb]{ .816,  .808,  .808}3.2 \\
    web-spam \citep{castillo2008web} & \multicolumn{1}{c|}{\texttt{SPAM}} & \multicolumn{1}{r}{4,767} & \multicolumn{1}{r|}{37,375} & \multicolumn{1}{r}{0.197} & \multicolumn{1}{r}{95.496} & \multicolumn{1}{r}{6.527} & \cellcolor[rgb]{ .816,  .808,  .808}14.6 & \multicolumn{1}{r}{9.717} & \cellcolor[rgb]{ .816,  .808,  .808}1.5 & \multicolumn{1}{r}{16.393} & \cellcolor[rgb]{ .816,  .808,  .808}2.5 & \multicolumn{1}{r}{47.374} & \cellcolor[rgb]{ .816,  .808,  .808}7.3 & \multicolumn{1}{r}{12.572} & \cellcolor[rgb]{ .816,  .808,  .808}1.9 \\
    web-indochina-2004 \citep{boldi2004ubicrawler} & \multicolumn{1}{c|}{\texttt{IDCN}} & \multicolumn{1}{r}{11,358} & \multicolumn{1}{r|}{47,606} & \multicolumn{1}{r}{0.393} & \multicolumn{1}{r}{52.347} & \multicolumn{1}{r}{4.333} & \cellcolor[rgb]{ .816,  .808,  .808}12.1 & \multicolumn{1}{r}{7.461} & \cellcolor[rgb]{ .816,  .808,  .808}1.7 & \multicolumn{1}{r}{4.479} & \cellcolor[rgb]{ .816,  .808,  .808}1.0 & \multicolumn{1}{r}{46.070} & \cellcolor[rgb]{ .816,  .808,  .808}10.6 & \multicolumn{1}{r}{11.642} & \cellcolor[rgb]{ .816,  .808,  .808}2.7 \\
    ca-CondMat \citep{rossi2015network}  & \multicolumn{1}{c|}{\texttt{CDMT}} & \multicolumn{1}{r}{21,363} & \multicolumn{1}{r|}{91,286} & \multicolumn{1}{r}{2.461} & \multicolumn{1}{r}{2,855.3} & \multicolumn{1}{r}{52.2} & \cellcolor[rgb]{ .816,  .808,  .808}54.7 & \multicolumn{1}{r}{112.4} & \cellcolor[rgb]{ .816,  .808,  .808}2.2 & \multicolumn{1}{r}{211.9} & \cellcolor[rgb]{ .816,  .808,  .808}4.1 & \multicolumn{1}{r}{239.6} & \cellcolor[rgb]{ .816,  .808,  .808}4.6 & \multicolumn{1}{r}{157.0} & \cellcolor[rgb]{ .816,  .808,  .808}3.0 \\
    soc-epinions \citep{richardson2003trust} & \multicolumn{1}{c|}{\texttt{EPNN}} & \multicolumn{1}{r}{26,588} & \multicolumn{1}{r|}{100,120} & \multicolumn{1}{r}{3.630} & \multicolumn{1}{r}{6,096.6} & \multicolumn{1}{r}{73.3} & \cellcolor[rgb]{ .816,  .808,  .808}83.2 & \multicolumn{1}{r}{122.8} & \cellcolor[rgb]{ .816,  .808,  .808}1.7 & \multicolumn{1}{r}{226.3} & \cellcolor[rgb]{ .816,  .808,  .808}3.1 & \multicolumn{1}{r}{653.0} & \cellcolor[rgb]{ .816,  .808,  .808}8.9 & \multicolumn{1}{r}{199.6} & \cellcolor[rgb]{ .816,  .808,  .808}2.7 \\
    ca-HepPh \citep{rossi2015network} & \multicolumn{1}{c|}{\texttt{HPPH}} & \multicolumn{1}{r}{11,203} & \multicolumn{1}{r|}{117,618} & \multicolumn{1}{r}{1.409} & \multicolumn{1}{r}{855.1} & \multicolumn{1}{r}{28.5} & \cellcolor[rgb]{ .816,  .808,  .808}30.0 & \multicolumn{1}{r}{53.9} & \cellcolor[rgb]{ .816,  .808,  .808}1.9 & \multicolumn{1}{r}{62.9} & \cellcolor[rgb]{ .816,  .808,  .808}2.2 & \multicolumn{1}{r}{207.4} & \cellcolor[rgb]{ .816,  .808,  .808}7.3 & \multicolumn{1}{r}{70.7} & \cellcolor[rgb]{ .816,  .808,  .808}2.5 \\
    ca-AstroPh \citep{rossi2015network} & \multicolumn{1}{c|}{\texttt{ASPH}} & \multicolumn{1}{r}{17,903} & \multicolumn{1}{r|}{196,972} & \multicolumn{1}{r}{4.666} & \multicolumn{1}{r}{5,095.6} & \multicolumn{1}{r}{91.6} & \cellcolor[rgb]{ .816,  .808,  .808}55.6 & \multicolumn{1}{r}{186.1} & \cellcolor[rgb]{ .816,  .808,  .808}2.0 & \multicolumn{1}{r}{554.7} & \cellcolor[rgb]{ .816,  .808,  .808}6.1 & \multicolumn{1}{r}{764.7} & \cellcolor[rgb]{ .816,  .808,  .808}8.3 & \multicolumn{1}{r}{267.8} & \cellcolor[rgb]{ .816,  .808,  .808}2.9 \\
    soc-brightkite \citep{cho2011friendship} & \multicolumn{1}{c|}{\texttt{BRKT}} & \multicolumn{1}{r}{56,739} & \multicolumn{1}{r|}{212,945} & \multicolumn{1}{r}{24.9} & \multicolumn{1}{r}{97,752.2} & \multicolumn{1}{r}{373.4} & \cellcolor[rgb]{ .816,  .808,  .808}261.8 & \multicolumn{1}{r}{765.8} & \cellcolor[rgb]{ .816,  .808,  .808}2.1 & \multicolumn{1}{r}{4,804.4} & \cellcolor[rgb]{ .816,  .808,  .808}12.9 & \multicolumn{1}{r}{3,601.9} & \cellcolor[rgb]{ .816,  .808,  .808}9.6 & \multicolumn{1}{r}{1,263.9} & \cellcolor[rgb]{ .816,  .808,  .808}3.4 \\
    soc-douban \citep{zafarani2014users} & \multicolumn{1}{c|}{\texttt{DOBN}} & \multicolumn{1}{r}{154,908} & \multicolumn{1}{r|}{327,162} & \multicolumn{1}{r}{222.8} & \multicolumn{1}{r}{120,297.8} & \multicolumn{1}{r}{1,178.1} & \cellcolor[rgb]{ .816,  .808,  .808}102.1 & \multicolumn{1}{r}{2,640.8} & \cellcolor[rgb]{ .816,  .808,  .808}2.2 & \multicolumn{1}{r}{12,167.3} & \cellcolor[rgb]{ .816,  .808,  .808}10.3 & \multicolumn{1}{r}{10,147.7} & \cellcolor[rgb]{ .816,  .808,  .808}8.6 & \multicolumn{1}{r}{6,328.4} & \cellcolor[rgb]{ .816,  .808,  .808}5.4 \\
    web-sk-2005 \citep{boldi2004ubicrawler} & \multicolumn{1}{c|}{\texttt{WBSK}} & \multicolumn{1}{r}{121,422} & \multicolumn{1}{r|}{334,419} & \multicolumn{1}{r}{81.9} & \multicolumn{1}{r}{O.O.T.} & \multicolumn{1}{r}{2,414.1} & \cellcolor[rgb]{ .816,  .808,  .808}N/A & \multicolumn{1}{r}{4,089.8} & \cellcolor[rgb]{ .816,  .808,  .808}1.7 & \multicolumn{1}{r}{207,325.6} & \cellcolor[rgb]{ .816,  .808,  .808}85.9 & \multicolumn{1}{r}{5,711.1} & \cellcolor[rgb]{ .816,  .808,  .808}2.4 & \multicolumn{1}{r}{7,463.4} & \cellcolor[rgb]{ .816,  .808,  .808}3.1 \\
    soc-slashdot \citep{leskovec2009community} & \multicolumn{1}{c|}{\texttt{SLDT}} & \multicolumn{1}{r}{70,068} & \multicolumn{1}{r|}{358,647} & \multicolumn{1}{r}{85.8} & \multicolumn{1}{r}{O.O.T.} & \multicolumn{1}{r}{743.3} & \cellcolor[rgb]{ .816,  .808,  .808}N/A & \multicolumn{1}{r}{1,658.4} & \cellcolor[rgb]{ .816,  .808,  .808}2.2 & \multicolumn{1}{r}{9,853.2} & \cellcolor[rgb]{ .816,  .808,  .808}13.3 & \multicolumn{1}{r}{4,566.8} & \cellcolor[rgb]{ .816,  .808,  .808}6.1 & \multicolumn{1}{r}{3,240.4} & \cellcolor[rgb]{ .816,  .808,  .808}4.4 \\
    soc-Slashdot0811 \citep{rossi2015network} & \multicolumn{1}{c|}{\texttt{S811}} & \multicolumn{1}{r}{77,360} & \multicolumn{1}{r|}{469,180} & \multicolumn{1}{r}{153.5} & \multicolumn{1}{r}{O.O.T.} & \multicolumn{1}{r}{1,094.0} & \cellcolor[rgb]{ .816,  .808,  .808}N/A & \multicolumn{1}{r}{2,367.7} & \cellcolor[rgb]{ .816,  .808,  .808}2.2 & \multicolumn{1}{r}{18,964.3} & \cellcolor[rgb]{ .816,  .808,  .808}17.3 & \multicolumn{1}{r}{30,529.4} & \cellcolor[rgb]{ .816,  .808,  .808}27.9 & \multicolumn{1}{r}{5,226.9} & \cellcolor[rgb]{ .816,  .808,  .808}4.8 \\
    ca-dblp-2010 \citep{BoVWFI} & \multicolumn{1}{c|}{\texttt{DBLP}} & \multicolumn{1}{r}{226,413} & \multicolumn{1}{r|}{716,460} & \multicolumn{1}{r}{841.4} & \multicolumn{1}{r}{O.O.T.} & \multicolumn{1}{r}{7,388.5} & \cellcolor[rgb]{ .816,  .808,  .808}N/A & \multicolumn{1}{r}{17,307.1} & \cellcolor[rgb]{ .816,  .808,  .808}2.3 & \multicolumn{1}{r}{O.O.T.} & \cellcolor[rgb]{ .816,  .808,  .808}N/A & \multicolumn{1}{r}{52,562.0} & \cellcolor[rgb]{ .816,  .808,  .808}7.1 & \multicolumn{1}{r}{34,584.8} & \cellcolor[rgb]{ .816,  .808,  .808}4.7 \\
    soc-gowalla \citep{cho2011friendship} & \multicolumn{1}{c|}{\texttt{GWLL}} & \multicolumn{1}{r}{196,591} & \multicolumn{1}{r|}{950,327} & \multicolumn{1}{r}{1,234.0} & \multicolumn{1}{r}{O.O.T.} & \multicolumn{1}{r}{8,848.5} & \cellcolor[rgb]{ .816,  .808,  .808}N/A & \multicolumn{1}{r}{15,130.2} & \cellcolor[rgb]{ .816,  .808,  .808}1.7 & \multicolumn{1}{r}{O.O.T.} & \cellcolor[rgb]{ .816,  .808,  .808}N/A & \multicolumn{1}{r}{O.O.T.} & \cellcolor[rgb]{ .816,  .808,  .808}N/A & \multicolumn{1}{r}{46,764.7} & \cellcolor[rgb]{ .816,  .808,  .808}5.3 \\
    soc-delicious \citep{zafarani2014users} & \multicolumn{1}{c|}{\texttt{DLCS}} & \multicolumn{1}{r}{536,108} & \multicolumn{1}{r|}{1,365,961} & \multicolumn{1}{r}{5,590.3} & \multicolumn{1}{r}{O.O.T.} & \multicolumn{1}{r}{35,782.4} & \cellcolor[rgb]{ .816,  .808,  .808}N/A & \multicolumn{1}{r}{66,190.5} & \cellcolor[rgb]{ .816,  .808,  .808}1.8 & \multicolumn{1}{r}{O.O.T.} & \cellcolor[rgb]{ .816,  .808,  .808}N/A & \multicolumn{1}{r}{O.O.T.} & \cellcolor[rgb]{ .816,  .808,  .808}N/A & \multicolumn{1}{r}{153,055.0} & \cellcolor[rgb]{ .816,  .808,  .808}4.3 \\
    soc-youtube \citep{mislove-2007-socialnetworks} & \multicolumn{1}{c|}{\texttt{YOTB}} & \multicolumn{1}{r}{495,957} & \multicolumn{1}{r|}{1,936,748} & \multicolumn{1}{r}{7,997.7} & \multicolumn{1}{r}{O.O.T.} & \multicolumn{1}{r}{49,461.0} & \cellcolor[rgb]{ .816,  .808,  .808}N/A & \multicolumn{1}{r}{85,977.5} & \cellcolor[rgb]{ .816,  .808,  .808}1.7 & \multicolumn{1}{r}{O.O.T.} & \cellcolor[rgb]{ .816,  .808,  .808}N/A & \multicolumn{1}{r}{O.O.T.} & \cellcolor[rgb]{ .816,  .808,  .808}N/A & \multicolumn{1}{r}{219,516.3} & \cellcolor[rgb]{ .816,  .808,  .808}4.4 \\
    soc-flickr \citep{rossi2014pmc-www} & \multicolumn{1}{c|}{\texttt{FLKR}} & \multicolumn{1}{r}{513,969} & \multicolumn{1}{r|}{3,190,452} & \multicolumn{1}{r}{12,666.3} & \multicolumn{1}{r}{O.O.T.} & \multicolumn{1}{r}{64,132.3} & \cellcolor[rgb]{ .816,  .808,  .808}N/A & \multicolumn{1}{r}{117,985.8} & \cellcolor[rgb]{ .816,  .808,  .808}1.8 & \multicolumn{1}{r}{O.O.T.} & \cellcolor[rgb]{ .816,  .808,  .808}N/A & \multicolumn{1}{r}{O.O.T.} & \cellcolor[rgb]{ .816,  .808,  .808}N/A & \multicolumn{1}{r}{O.O.T.} & \cellcolor[rgb]{ .816,  .808,  .808}N/A \\
    soc-lastfm \citep{konstas2009social} & \multicolumn{1}{c|}{\texttt{LSFM}} & \multicolumn{1}{r}{1,191,805} & \multicolumn{1}{r|}{4,519,330} & \multicolumn{1}{r}{45,984.0} & \multicolumn{1}{r}{O.O.T.} & \multicolumn{1}{r}{199,691.8} & \cellcolor[rgb]{ .816,  .808,  .808}N/A & \multicolumn{1}{r}{O.O.T.} & \cellcolor[rgb]{ .816,  .808,  .808}N/A & \multicolumn{1}{r}{O.O.T.} & \cellcolor[rgb]{ .816,  .808,  .808}N/A & \multicolumn{1}{r}{O.O.T.} & \cellcolor[rgb]{ .816,  .808,  .808}N/A & \multicolumn{1}{r}{O.O.T.} & \cellcolor[rgb]{ .816,  .808,  .808}N/A \bigstrut[b]\\
    \hline
    \hline
    \multicolumn{4}{c|}{Average Speedup} & -     & -     & -     & 46.2  & -     & 1.8   & -     & 9.8   & -     & 8.0   & -     & 3.4 \bigstrut\\
    \hline
    \end{tabular}%
    }
\end{table*}
\endgroup

\subsection{Discussion on Time and Space Complexities}\label{sec:algo:complexity}

\smallsection{Time complexity}
The initial $f$-degree computation runs one BFS from every node and takes $O(|V|(|V|+|E|))$ time, independently of the DDF.
For fixed filter thresholds, each node removal requires at most $O(n)$ BFS traversals, including at most one BFS per source for checking the global filter condition.
Thus, the worst-case time complexity of \ours is $O(n^2(n+m))$, matching that of naive peeling.
In practice, peeling typically removes peripheral nodes whose removal rarely affects distant shortest paths, making HBUs and filter hits common and yielding up to $261.8\times$ speedup in \cref{sec:experiments}.

{
\smallsection{Space complexity}
Let $n=|V|$, $m=|E|$, and $p$ be the number of parallel BFS workers. During an update, let $L$ be the number of local nodes whose old and new distance vectors \ours retains. The working space is $O(n+m+pn+nL)$.
The filter overhead thus depends on the actual number of local nodes involved in an update.
Practically,  the local filter typically touches only a small fraction of the graph, so $L$ is small relative to $n$.
That said, the worst-case space bound is still $O(n^2+m+pn)$, since an update can involve up to $L = \Theta(n)$ local nodes.
See Appendix~\ref{appx:proceedings_space} for the space derivation.
}

\section{Experiments}\label{sec:experiments}
In this section, we aim to show the empirical benefits of the proposed distance-decaying $(k,f)$-cores and \ours:
\begin{itemize}
    \item \textbf{Q1:} How \textit{fast} is \ours for core decomposition?
    \item \textbf{Q2:} How much does \textit{each component} contribute to its speed?
    \item \textbf{Q3:} How do distance-decaying cores provide a \textit{more realistic and flexible characterization than existing core models}?
    \item \textbf{Q4:} How far does exact \ours scale, and what trade-offs do approximate versions offer between runtime and accuracy?
    \item \textbf{Q5:} How do \textit{different choices of hyperparameters} affect the speed of \ours, and which settings are \textit{recommended}?
\end{itemize}

\subsection{Experimental Setups}\label{sec:experiments:setup}

\setup{Datasets}\label{setup:datasets}
We used 23 real-world graphs of various sizes from three different domains: Web networks (\textit{web}), social networks (\textit{soc}), and collaboration networks (\textit{ca}).\footnote{Data source: \url{https://networkrepository.com/} \citep{rossi2015network}}
For each dataset, the basic statistics including the number of nodes ($|V|$) and edges ($|E|$) are provided in \cref{tab:main_running_time}.
All the graphs are simple graphs (i.e., undirected unweighted graphs without self-loops and multiple edges).
We took the largest connected component of each dataset.

\setup{Distance-decaying function}\label{setup:DDF}
{We restricted our evaluation to six DDFs to ensure a fair comparison with the six hop thresholds of $(k, h)$-cores ($h \in \{1, \dots, 6\}$).
Specifically, we used three polynomial DDFs ($f^{\mathrm{poly}}_{\alpha}(\ell) = \ell^{-\alpha}$ with $\alpha \in \{1, 5, 10\}$) and three exponential DDFs ($f^{\mathrm{exp}}_{\beta}(\ell) = \beta^{-(\ell - 1)}$ with $\beta \in \{2, 5, 10\}$).}

\setup{Hyperparameters of \ours}\label{setup:hyperparam}
There are three hyperparameters in \ours:
the global filter threshold $\hGF$ (see \cref{sec:algo:global_filters}),
the local filter threshold $\hLF$ (see \cref{sec:algo:local_filters}),
and the fallback threshold $\pFB$ (see \cref{trick:fallback_from_scratch}).
By default, we used the values $\hGF = \hLF = 2$ and $\pFB = 1\%$.
See \cref{sec:experiments:hyperparam} for the impact of different hyperparameters.

\setup{Computational environment}\label{setup:compt_env}
We conducted all experiments on a machine equipped with an Intel\textsuperscript{\textregistered} Core\texttrademark{} i9-10900K CPU (10 cores and 20 threads) and 64 GB of RAM.
All algorithms were implemented in C++ and compiled with G++ using \texttt{-O3} optimization. Parallelization via OpenMP was enabled for both \ours and the naive peeling algorithm.

\subsection{Q1: Speed of \ours(\cref{tab:main_running_time})}\label{sec:experiments:speed}

First, we evaluated the empirical speed of \ours.
Since we are the first to propose distance-decaying $(k, f)$-cores and consider the corresponding core decomposition problem, no existing baselines are directly available.
Therefore, we compared \ours (\cref{algo:overview}) with naive peeling (\cref{algo:naive_peeling}).
Both \ours and naive peeling are parallelized using OpenMP (see \cref{setup:compt_env}).
For the results regarding running time (including \cref{sec:experiments:speed,sec:experiments:ablation,sec:experiments:hyperparam}), we present the results with $f = f^{\mathrm{poly}}_{1}$ (i.e., $f(\ell) = \frac{1}{\ell}$), while similar trends were consistently observed with other DDFs (see \extendedref{appx:time_other_DDFs}).

As shown in \cref{tab:main_running_time}, the proposed algorithm \ours significantly outperformed the naive peeling algorithm, achieving a speedup of up to $261.8 \times$ and an average speedup of $46.2 \times$.
Notably, the overall speedup ratio increased with larger input graph sizes.
{
As indicated by the Init. column in \cref{tab:main_running_time}, the initial $f$-degree computation becomes a meaningful cost on large graphs. On the largest dataset, \texttt{LSFM}, initialization accounts for $23.0\%$ of \ours's total runtime. Thus, the one-time initialization constitutes an important scalability floor, but most runtime remains in the peeling process targeted by \ours.

We also measured peak memory usage for \ours (\cref{tab:proceedings_peak_memory} in Appendix~\ref{appx:proceedings_space}). All completed runs fit within 64 GB of RAM.
}

\vspace{-2mm}
\subsection{Q2: Component Ablation (\cref{tab:main_running_time})}\label{sec:experiments:ablation}

Next, we evaluated the contribution of each individual component (filter or enhancement) in \ours to its overall speed.
Specifically, we measured the performance impact when separately excluding each of the following components: global filter (GF; \cref{sec:algo:global_filters}), local filter (LF; \cref{sec:algo:local_filters}), fallback from-scratch update (FB; \cref{trick:fallback_from_scratch}), and parallelization (PR; \cref{trick:parallel}).
By comparing these reduced versions to the full-fledged \ours (i.e., with all components enabled), we quantified the speed gains attributable to each.

\begingroup
{
\setlength{\tabcolsep}{14pt}
\renewcommand{\arraystretch}{.6}
\begin{table}[t!]
  \centering
  \caption{\uline{Q3-E\ref{evid:influence}: High-influence indicators.}
  We report Spearman correlation (higher is better) between metrics and influences.
  Bold and underline mark the best and second-best values, respectively.}
  \begin{adjustbox}{max width=\linewidth}
    \begin{tabular}{c|cc|cc}
    \hline
    \multirow{2}[2]{*}{\shortstack{Data-\\set}} & \multicolumn{2}{c|}{Fixed baselines} & \multicolumn{2}{c}{Semi-supervised} \bigstrut[t]\\
          & $k$-truss & $k$-clique & $(k,h)$ & $(k,f)$ \bigstrut\\
    \hline
    \hline
    \texttt{PBLG} & .877 & .874 & \uline{.931} & \textbf{.962} \bigstrut[t]\\
    \texttt{GGLE} & .792 & .792 & \uline{.836} & \textbf{.917} \\
    \texttt{WKVT} & .815 & .812 & \uline{.927} & \textbf{.974} \\
    \texttt{WEDU} & .409 & .409 & \textbf{.666} & \uline{.601} \\
    \texttt{BKST} & .713 & .713 & \uline{.785} & \textbf{.836} \\
    \texttt{WBBS} & .429 & .429 & \uline{.846} & \textbf{.920} \\
    \texttt{SPAM} & .853 & .844 & \uline{.943} & \textbf{.982} \\
    \texttt{IDCN} & .632 & .632 & \uline{.671} & \textbf{.842} \\
    \texttt{CDMT} & .743 & .743 & \uline{.943} & \textbf{.966} \\
    \texttt{EPNN} & .613 & .611 & \uline{.948} & \textbf{.971} \bigstrut[b]\\
    \hline
    \hline
    Avg. & .688 & .686 & \uline{.850} & \textbf{.897} \bigstrut\\
    \hline
    \end{tabular}%
  \label{tab:influence_IC}%
    \end{adjustbox}
\end{table}%
}
\endgroup

\begingroup
\setlength{\tabcolsep}{5pt}
\renewcommand{\arraystretch}{.6}
\begin{table}[t!]
  \centering
  {
  \caption{\uline{Q3-E\ref{evid:influence}: High-influence indicators.}
    Case study on \texttt{IDCN} with $p=.08$.
  Among the 103 nodes tied at $c_h=2040$, we report averages for the ten most and ten least influential nodes under IC.
  Their $(k,f)$-coreness reflects differences in both neighbor counts and influence.}
  \begin{adjustbox}{max width=\linewidth}
    \begin{tabular}{l|rrrr|rrr}
    \hline
    \multirow{2}[2]{*}{Node(s)} & \multicolumn{4}{c|}{Neighbor counts} & \multicolumn{3}{c}{Scores} \bigstrut\\
        & $N_1$ & $N_2$ & $N_3$ & $N_{4:6}$ & $c_h$ & $c_f$ & Influence \bigstrut[b]\\
    \hline
    \hline
    node 5211 & 24 & 164 & 1,174 & 6,732 & 2040 & 23.30 & 478.25 \bigstrut[t]\\
    node 6179 & 1 & 109 & 1,110 & 5,356 & 2040 & 9.91 & 59.88 \\
    top-10 avg. & 24.9 & -- & -- & -- & 2040 & 23.30 & 470.86 \\
    bottom-10 avg. & 6.0 & -- & -- & -- & 2040 & 10.42 & 60.61 \bigstrut[b]\\
    \hline
    \end{tabular}
  \end{adjustbox}
  \label{tab:idcn_case_study}
  }
\end{table}
\endgroup

As shown in \cref{tab:main_running_time},
each component appeared noticeably helpful in improving the speed of \ours.
Removing GF, LF, FB, or PR increased the average running time by factors of $1.8\times$, $9.8\times$, $8.0\times$, and $3.4\times$, respectively.
Overall, each component, especially local filters (LF), was more helpful (i.e., yielded higher speedup ratios) on larger datasets in line with our observations about Q1 in \cref{sec:experiments:speed}.
To interpret the ablation, we compare each mechanism's removals and wall time. In one exact Pokec-320K run with $f^{\mathrm{poly}}_1$, fallback removed $78.2\%$ of all nodes, while its batch recomputation took $6.9\%$ of total runtime. Explicit filter checks took $1.6\%$ (see \cref{tab:proceedings_wall_clock} in Appendix~\ref{appx:proceedings_wall_clock}).

Filter effectiveness also varies during peeling. On \texttt{WKVT} with $f^{\mathrm{poly}}_{10}$, the one-hop global filter accepted $100\%$, $58.9\%$, and $50.0\%$ of attempted checks in the first $20\%$, middle $60\%$, and last $20\%$ of peeling, respectively.

\begingroup
{
\setlength{\tabcolsep}{14pt}
\renewcommand{\arraystretch}{.6}
\begin{table}[t!]
  \centering
  \caption{\uline{Q3-E\ref{evid:influence}: High-influence indicators.}
  We report held-out RR spread improvement relative to running the same finite-sample RR-greedy seed-selection procedure without candidate filtering, i.e., on the full graph.
  Each metric keeps the top 30\% nodes as candidates.
  Avg. weights the three seed budgets equally.
  Bold and underline mark the best and second-best values, respectively.}
  \begin{adjustbox}{max width=\linewidth}
    \begin{tabular}{c|cc|cc}
    \hline
    \multirow{2}[2]{*}{\shortstack{Seed\\budget}} & \multicolumn{2}{c|}{Fixed baselines} & \multicolumn{2}{c}{Semi-supervised} \bigstrut\\
          & $k$-truss & $k$-clique & $(k,h)$ & $(k,f)$ \bigstrut[b]\\
    \hline
    \hline
    5  & 2.87\% & 2.87\% & \uline{5.19\%} & \textbf{5.42\%} \bigstrut[t]\\
    10 & 3.92\% & 3.92\% & \uline{5.73\%} & \textbf{6.08\%} \\
    20 & 2.74\% & 2.75\% & \uline{4.65\%} & \textbf{5.02\%}\\
    Avg. & 3.18\% & 3.18\% & \uline{5.19\%} & \textbf{5.51\%} \bigstrut[b]\\
    \hline
    \end{tabular}%
  \label{tab:influence_pipeline}%
    \end{adjustbox}
\end{table}%
}
\endgroup

\begingroup
{
\setlength{\tabcolsep}{12pt}
\renewcommand{\arraystretch}{.6}
\begin{table}[t!]
  \centering
  \caption{\uline{Q3-E\ref{evid:dense_subgraph}: Dense-subgraph detectors.}
  We report AUROC (\%; higher is better) for identifying nodes in planted dense subgraphs.
  Bold and underline mark the best and second-best values, respectively.}
  \begin{adjustbox}{max width=\linewidth}
    \begin{tabular}{cc|cc|cc}
    \hline
    \multicolumn{1}{c|}{\multirow{2}[2]{*}{$|V'|$}} & \multirow{2}[2]{*}{$p_b$} & \multicolumn{2}{c|}{Fixed baselines} & \multicolumn{2}{c}{Semi-supervised} \bigstrut[t]\\
    \multicolumn{1}{c|}{} &       & $k$-truss & $k$-clique & $(k,h)$ & $(k,f)$ \bigstrut\\
    \hline
    \hline
    \multicolumn{1}{c|}{\multirow{3}[2]{*}{100}} & .001 & 61.4 & 61.4 & \uline{93.7} & \textbf{94.1} \bigstrut[t]\\
    \multicolumn{1}{c|}{} & .003 & 58.2 & 58.2 & \uline{62.2} & \textbf{65.1} \\
    \multicolumn{1}{c|}{} & .005 & 58.0 & 58.0 & \uline{58.2} & \textbf{60.2} \bigstrut[b]\\
    \hline
    \multicolumn{1}{c|}{\multirow{3}[2]{*}{200}} & .001 & 71.8 & 71.8 & \uline{99.5} & \textbf{99.6} \bigstrut[t]\\
    \multicolumn{1}{c|}{} & .003 & \uline{69.7} & \uline{69.7} & 68.1 & \textbf{72.5} \\
    \multicolumn{1}{c|}{} & .005 & \textbf{68.5} & \textbf{68.5} & 60.7 & \uline{64.0} \bigstrut[b]\\
    \hline
    \multicolumn{1}{c|}{\multirow{3}[2]{*}{300}} & .001 & \uline{82.7} & \uline{82.7} & \textbf{100.0} & \textbf{100.0} \bigstrut[t]\\
    \multicolumn{1}{c|}{} & .003 & 80.3 & 80.3 & \textbf{99.5} & \uline{99.2} \\
    \multicolumn{1}{c|}{} & .005 & \textbf{76.2} & \textbf{76.2} & 62.5 & \uline{66.8} \bigstrut[b]\\
    \hline
    \multicolumn{1}{c|}{\multirow{3}[2]{*}{400}} & .001 & \uline{91.2} & \uline{91.2} & \textbf{100.0} & \textbf{100.0} \bigstrut[t]\\
    \multicolumn{1}{c|}{} & .003 & \uline{88.2} & \uline{88.2} & \textbf{99.9} & \textbf{99.9} \\
    \multicolumn{1}{c|}{} & .005 & 82.1 & 82.1 & \uline{95.5} & \textbf{97.1} \bigstrut[b]\\
    \hline
    \hline
    \multicolumn{2}{c|}{Avg.} & 74.0 & 74.0 & \uline{83.3} & \textbf{84.9} \bigstrut\\
    \hline
    \end{tabular}%
  \label{tab:dense_subgraph_ER}%
    \end{adjustbox}
\end{table}%
}
\endgroup

\subsection{Q3: Realism of $(k, f)$-Cores (Tabs.~\ref{tab:influence_IC} to \ref{tab:landmark_avg})}\label{sec:experiments:evidence}
{
Now, we provide empirical evidence showing that distance-decaying weights make the proposed core model more flexible and realistic.
We use three probes where coreness is expected to be meaningful: identifying influential nodes, detecting dense subgraphs, and selecting shortest-path landmarks.
These probes test whether the structural signals produced by $(k,f)$-cores better match task-relevant evidence.
Across the probes, we fairly compare with $(k,h)$-cores under semi-supervised protocols,
selecting the best $f$ or $h$ from limited training signals.
We also compare with two other cohesive subgraph models, $k$-truss and $k$-clique.
Details are provided below for each probe.
}

\setcounter{evidence}{-1}
\evidence{Fine-grained coreness scores}\label{evid:unique_coreness}
The proposed $(k, f)$-cores generate substantially more unique coreness values than $(k, h)$-cores (see \cref{tab:proceedings_unique_coreness} in Appendix~\ref{appx:proceedings_unique_coreness}).
This indicates that the proposed model can capture more nuanced and fine-grained core structures.

\evidence{High-influence indicators}\label{evid:influence}
Both $k$-cores and $(k,h)$-cores have been used to identify influential nodes~\citep{kitsak2010identification,calio2020cores}.
Ideally, coreness should indicate a node's structural influence.
{
On datasets where simulations are tractable, we measure Spearman rank correlation between node scores and simulated influence under the Independent Cascade (IC) model~\citep{kempe2003maximizing}.
We use uniform activation probabilities $p \in \set{.01,.02,\ldots,.10}$.
For each dataset-probability setting, influences are obtained from 10,000 simulations.
{We select the $(k,h)$ and $(k,f)$ configurations on $5\%$ of the nodes and evaluate every method on the same remaining $95\%$.}
Reported values are averaged over the ten activation probabilities and five sampled-label seeds.
In \cref{tab:influence_IC}, tuned $(k,f)$-cores have higher mean correlation than tuned $(k,h)$-cores on 9 of 10 graphs.
The mean paired difference is $.047$ (graph-bootstrap $95\%$ interval $[.014,.083]$).
See Appendix~\ref{appx:proceedings_paired_bootstrap} for how we computed the intervals and \cref{tab:influence_SIR} in Appendix~\ref{appx:proceedings_sir} for the SIR results.

As a case study, we inspect the \texttt{IDCN} dataset with $p=.08$.
The semi-supervised protocol consistently selects $h=4$ for $(k,h)$-cores and $f^{\mathrm{poly}}_5$ for $(k,f)$-cores.
The selected $(k,h)$-cores still leave large ties: 103 nodes have the same coreness $2040$.
Within this tied group, the $(k,f)$-coreness ranges from $9.91$ to $23.30$ and correlates strongly with IC influence ($\rho=.982$).
\Cref{tab:idcn_case_study} shows representative tied nodes: node 5211 has many more close neighbors than node 6179 and much higher influence, although both have the same $(k,h)$-coreness.

We further integrate the metrics into an end-to-end influence-maximization pipeline.
For each metric, we keep the top 30\% of nodes by score, breaking ties by ascending node ID, and run reverse-reachable greedy on this candidate pool to choose the final seed set, which is a commonly used scalable method for influence maximization~\citep{tang2015influence}.
We use independent sets of $2{,}000$ RR samples for greedy seed selection, $5{,}000$ to choose the $(k,h)$ or $(k,f)$ configuration, and $20{,}000$ to estimate held-out spread. Greedy stops at the requested seed budget or when candidates are exhausted.
As shown in \cref{tab:influence_pipeline}, across the three seed budgets, $(k,f)$-core filtering improves mean held-out spread by $5.0$--$6.1\%$ over unrestricted RR-greedy, with paired $95\%$ confidence intervals above zero at each budget.
Tuned $(k,f)$-core filtering also yields slightly higher mean spread than tuned $(k,h)$-core filtering, with paired $95\%$ confidence intervals that include zero at all three budgets.
Detailed dataset-level results are provided in \extendedref{appx:influence_other_models}.
}

\begingroup
{
\setlength{\tabcolsep}{13pt}
\renewcommand{\arraystretch}{.6}
\begin{table}[t!]
  \centering
  \caption{\uline{Q3-E\ref{evid:dense_subgraph}: Dense-subgraph detectors.}
  We report the percentage change in average degree when using each metric to break ties, relative to degree-primary Charikar peeling with the default tie-break.
  Avg. weights the three output ratios equally.
  Bold and underline mark the best and second-best values, respectively.}
  \begin{adjustbox}{max width=\linewidth}
    \begin{tabular}{c|cc|cc}
    \hline
    \multirow{2}[2]{*}{\shortstack{Output\\ratio}} & \multicolumn{2}{c|}{Fixed baselines} & \multicolumn{2}{c}{Semi-supervised} \bigstrut\\
          & $k$-truss & $k$-clique & $(k,h)$ & $(k,f)$ \bigstrut[b]\\
    \hline
    \hline
    5\%  & -1.83\% & -1.61\% & \uline{2.68\%} & \textbf{3.82\%} \bigstrut[t]\\
    10\% & -2.31\% & -2.30\% & \uline{0.40\%} & \textbf{2.78\%} \\
    20\% & -4.67\% & -4.67\% & \uline{1.44\%} & \textbf{1.86\%}\\
    Avg. & -2.94\% & -2.86\% & \uline{1.50\%} & \textbf{2.82\%} \bigstrut[b]\\
    \hline
    \end{tabular}%
  \label{tab:dense_subgraph_pipeline}%
    \end{adjustbox}
\end{table}%
}
\endgroup

\begingroup
{
\setlength{\tabcolsep}{14pt}
\renewcommand{\arraystretch}{.6}
\begin{table}[t!]
  \centering
  \caption{\uline{Q3-E\ref{evid:landmark}: Shortest-path landmarks.}
  We report relative distance-estimation error (lower is better).
  Bold and underline mark the best and second-best values, respectively.}
  \begin{adjustbox}{max width=\linewidth}
    \begin{tabular}{c|cc|cc}
    \hline
    \multirow{2}[2]{*}{\shortstack{Data-\\set}} & \multicolumn{2}{c|}{Fixed baselines} & \multicolumn{2}{c}{Semi-supervised} \bigstrut\\
          & $k$-truss & $k$-clique & $(k,h)$ & $(k,f)$ \bigstrut[b]\\
    \hline
    \hline
    \texttt{PBLG} & {.233} & {.237} & \textbf{.139} & \uline{.140} \bigstrut[t]\\
    \texttt{GGLE} & .232 & .232 & \uline{.132} & {\textbf{.122}} \\
    \texttt{WKVT} & .183 & .183 & \uline{.145} & \textbf{.144} \\
    \texttt{WEDU} & .201 & .201 & \textbf{.068} & \uline{.070} \\
    \texttt{BKST} & .193 & .193 & \uline{.168} & \textbf{.128} \\
    \texttt{WBBS} & .377 & .377 & \uline{.301} & \textbf{.080} \\
    \texttt{SPAM} & .214 & \uline{.185} & \textbf{.138} & \textbf{.138} \\
    \texttt{IDCN} & .307 & .307 & \uline{.172} & \textbf{.095} \\
    \texttt{CDMT} & \uline{.164} & \uline{.164} & \textbf{.125} & \textbf{.125} \\
    \texttt{EPNN} & .158 & .156 & \uline{.130} & \textbf{.129} \bigstrut[b]\\
    \hline
    \hline
    Avg. & .226 & .224 & \uline{.152} & \textbf{.117} \bigstrut\\
    \hline
    \end{tabular}%
  \label{tab:landmark_avg}%
    \end{adjustbox}
\end{table}%
}
\endgroup

\evidence{Dense-subgraph detectors}\label{evid:dense_subgraph}
Both $k$-cores and $(k,h)$-cores have been used to detect dense subgraphs \citep{fang2019efficient,bonchi2019distance}.
Intuitively, nodes within dense regions should have higher coreness compared to nodes outside these regions.
We first evaluate this signal on synthetic graphs with planted dense subgraphs.
Each graph has $|V|=2000$ nodes and a planted subgraph with internal edge probability $p_{\mathrm{in}}=.03$; we vary the planted size $|V'| \in \set{100,200,300,400}$ and background probability $p_b \in \set{.001,.003,.005}$.
For each $(|V'|,p_b)$ setting, we use 10 training graphs to select the best configuration within each model family and evaluate on 10 held-out test graphs.
\Cref{tab:dense_subgraph_ER} shows that $(k,f)$-cores achieve the highest average AUROC.

We further integrate the scores into an end-to-end dense-subgraph discovery pipeline on real-world graphs.
For each graph, we split edges into 70\% training, 10\% validation, and 20\% test edges, run degree-primary Charikar peeling~\citep{charikar2000greedy} on the training graph, and use each metric to break same-degree ties.
For $(k,h)$-cores and $(k,f)$-cores, we select the configuration with the highest validation-edge density and evaluate the output set by test average degree.
For an output ratio $r$, the returned subgraph contains $\lceil r|V|\rceil$ nodes from the resulting peeling order.
Here, we focus on small output ratios: 5\%, 10\%, and 20\%.
\Cref{tab:dense_subgraph_pipeline} shows that $(k,f)$-core tie-breaking gives the largest mean gain in held-out average degree at all three output sizes. At the $5\%$ output size, the paired $95\%$ intervals for the gain over both the default tie-break and tuned $(k,h)$-core tie-breaking lie above zero. The pooled interval against tuned $(k,h)$-cores includes zero.
Detailed results are provided in \extendedref{appx:dense_subgraph_details}.

\begin{table}[t!]
  \centering
  \small
  \caption{\uline{Q3: Label-free ensembles.}
  We compare the unsupervised six-DDF ensemble and semi-supervised $(k,f)$-cores with the strongest baseline among $k$-truss, $k$-clique, and tuned $(k,h)$-cores. Bold and underline mark the best and second-best values, respectively.}
  \label{tab:ddf_ensemble_summary}
  \setlength{\tabcolsep}{2.5pt}
  \begin{adjustbox}{max width=\linewidth}
  \begin{tabular}{@{}lccc@{}}
    \toprule
    Application &
    \begin{tabular}[c]{@{}c@{}}Best\\baseline\end{tabular} &
    \begin{tabular}[c]{@{}c@{}}Ensemble\\(unsupervised)\end{tabular} &
    \begin{tabular}[c]{@{}c@{}}Semi-\\supervised\end{tabular} \\
    \midrule
    Influence identification (\cref{tab:influence_IC}) & \uline{.850} & .812 & \textbf{.897} \\
    Influence maximization (\cref{tab:influence_pipeline}) & \uline{5.19\%} & 4.84\% & \textbf{5.51\%} \\
    Planted dense-subgraph detection (\cref{tab:dense_subgraph_ER}) & \uline{83.3} & \textbf{84.9} & \textbf{84.9} \\
    Real dense-subgraph discovery (\cref{tab:dense_subgraph_pipeline}) & \uline{1.50\%} & 0.17\% & \textbf{2.82\%} \\
    Shortest-path landmarks (\cref{tab:landmark_avg}) & \uline{.152} & .229 & \textbf{.117} \\
    \bottomrule
  \end{tabular}
  \end{adjustbox}
\end{table}

\evidence{Shortest-path landmarks}\label{evid:landmark}
\citet{bonchi2019distance} showed that nodes from the maximum $(k,h)$-core can serve as effective landmarks for shortest-path distance estimation.
{
We select the $b$ highest-coreness nodes ($b \in \set{5,10,20,50,100}$) as landmarks, break score ties by a seeded random shuffle, and measure relative distance-estimation error (see detailed definition in Appendix~\ref{appx:proceedings_landmark_details}).
For each dataset and landmark budget, we select the best configuration within each model family using five samples of 5,000 reachable node pairs.
On each dataset, all methods share an evaluation set disjoint from the tuning pairs across all budgets and seeds.
\Cref{tab:landmark_avg} shows that $(k,f)$-cores achieve the lowest average error and outperform tuned $(k,h)$-cores on seven of ten datasets.
}

\smallsection{Discussion}
{
Our downstream experiments focus on comparing cohesive subgraph models under the same task protocols. Across E0--E3, $(k,f)$-cores distinguish more nodes by coreness and provide useful signals for influence identification, dense-subgraph discovery, and landmark selection.
A compact set of six DDFs works well with limited task-specific feedback.
The preferred decay varies by task (see \cref{tab:proceedings_ddf_selection} in Appendix~\ref{appx:proceedings_ddf_sensitivity}). For influence identification under IC, the three most frequently selected DDFs are steeply decaying ($f^{\mathrm{poly}}_{5}$, $f^{\mathrm{poly}}_{10}$, and $f^{\mathrm{exp}}_{10}$), accounting for $99.2\%$ of selections. For landmark selection, the slowly decaying $f^{\mathrm{poly}}_{1}$ accounts for $76.4\%$ of selections.
Small perturbations to the selected decay rates generally preserve performance (see \cref{tab:proceedings_ddf_sensitivity} in Appendix~\ref{appx:proceedings_ddf_sensitivity}).
When task labels are unavailable, we can use a label-free (i.e., unsupervised) ensemble. Let $\mathcal{F}$ be the six DDFs used in our experiments. For each $f\in\mathcal{F}$, we divide the coreness scores by the maximum coreness $M_f=\max_{u\in V}c(u;f,G)$ on the same graph. We rank nodes by the mean normalized score $s(v)=\frac{1}{6}\sum_{f\in\mathcal{F}} c(v;f,G)/M_f$. \Cref{tab:ddf_ensemble_summary} compares this label-free ensemble with the strongest baseline and semi-supervised $(k,f)$-cores.
The label-free ensemble matches semi-supervised selection at the reported AUROC precision for planted dense-subgraph detection, while semi-supervised selection leads on the other four tasks.

}

\subsection{{Q4: Scalability and Approximation}}\label{sec:experiments:scalability}

\smallsection{Exact decomposition}
We evaluate exact \ours with $f^{\mathrm{poly}}_{1}$ on subgraphs of \texttt{soc-pokec} \citep{bonchi2019distance}, from $10{,}000$ to $1{,}280{,}000$ nodes, with a seven-day limit per run.
Exact naive peeling exceeds the limit at $80{,}000$ nodes.
On the three subgraphs completed by all methods in \cref{fig:scala_pokec}, exact \ours is $19.3\times$--$96.2\times$ faster than naive peeling.
It completes the $320{,}000$-node subgraph ($5.39$M edges) in $5.8$ days and exceeds the limit on the $640{,}000$-node subgraph ($12.61$M edges).

\begin{figure}[t!]
    \centering
    \includegraphics[width=\linewidth]{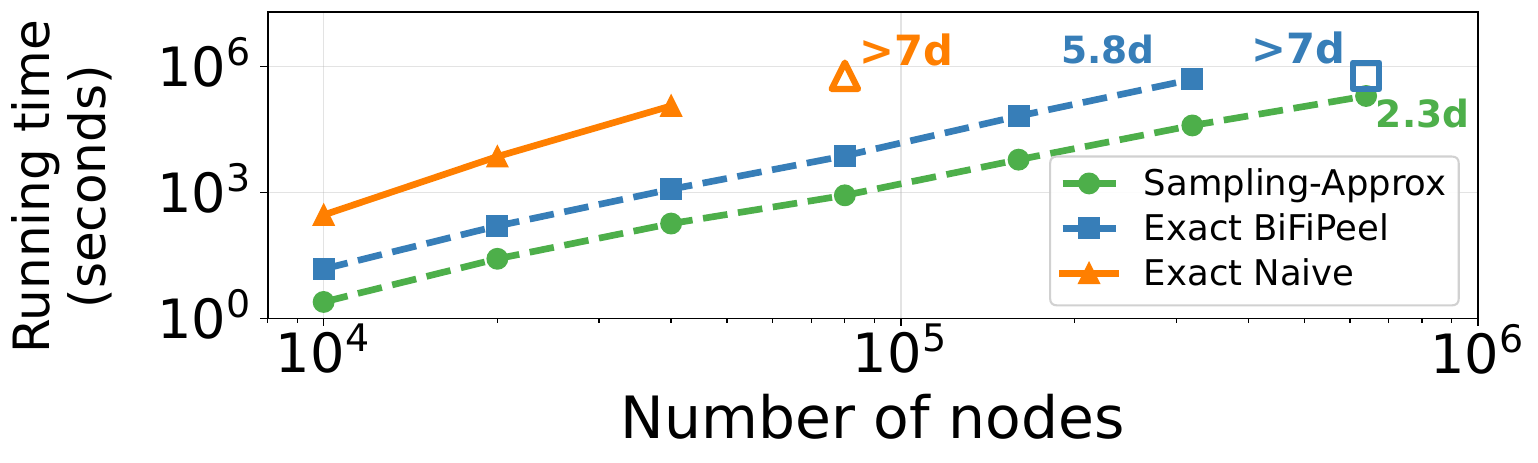}
    \caption{\uline{Q4: Scalability and approximation.}
    We report the running times of exact naive peeling, exact \ours, and \textsc{Sampling-Approx} as the input graph size increases (log-log scale).
    With a seven-day time limit, exact naive peeling exceeds it at $80{,}000$ nodes, and exact \ours exceeds it at $640{,}000$ nodes.
    \textsc{Sampling-Approx} completes on the $640{,}000$-node subgraph, while larger such runs go out of memory.}
    \label{fig:scala_pokec}
\end{figure}

\smallsection{Further scalability}
We explored two ways to further reduce computation via approximation.
\textsc{Sampling-Approx} estimates $f$-degrees from sampled targets and refreshes sampled distances selectively during peeling.
For $f^{\mathrm{poly}}_{1}$, it completes the $12.61$M-edge subgraph in $2.3$ days.
On the five largest graphs where both methods completed with this DDF, it is $23.8\times$--$37.0\times$ faster than exact \ours and closely preserves coreness rankings.
At a fixed sampling rate, its distance state remains quadratic in the number of nodes, and accuracy can degrade under steep decay (see \extendedref{appx:approx_methods}).

Under steep decay, truncating contributions beyond $H$ hops offers a complementary approximation.
We set $f_H(d)=f(d)$ for $d\leq H$ and zero otherwise, then use bounded BFS to compute exact coreness under $f_H$ as an approximation to full-range coreness.
\Cref{tab:truncation_delicious} illustrates the trade-off on \texttt{DLCS} with $f^{\mathrm{poly}}_{10}$.
In this steep-decay setting, \textsc{Sampling-Approx} remains costly and only moderately agrees with the full-range coreness ranking. Truncation at $H=2$ finishes much faster and closely preserves that ranking.
See \extendedref{appx:approx_methods} for more details.

\begin{table}[t!]
    \centering
    \small
    \caption{\uline{Q4: Scalability and approximation.}
    Runtime and Spearman correlation with exact coreness on \texttt{DLCS} ($f^{\mathrm{poly}}_{10}$).}
    \label{tab:truncation_delicious}
    \begin{tabular}{lrr}
        \toprule
        {Method} & {Runtime} & {Spearman} \\
        \midrule
        {Full-range exact \ours} & {$123.8$ h} & {$1.000$} \\
        {\textsc{Sampling-Approx} ($1\%$)} & {$15.3$ h} & {$0.662$} \\
        {Truncation ($H=2$)} & {$153$ s} & {$0.987$} \\
        \bottomrule
    \end{tabular}
\end{table}

\subsection{Q5: Impact of Hyperparameters (\cref{fig:hyperparam})}\label{sec:experiments:hyperparam}

We varied one hyperparameter at a time, keeping the others at their defaults.
We tested $\hGF,\hLF\in\{1,2,3\}$ (default $2$) and $\pFB\in\{0.1\%,1\%,10\%\}$ (default $1\%$).\footnote{\settingnote{The two extreme settings, $\pFB=0\%$ and $\pFB=100\%$, correspond to \textit{Naive} and \textit{No FB} in \cref{tab:main_running_time}, respectively.}}
The defaults performed best, and varying the settings had a small effect on runtime relative to the speedup over naive peeling (\cref{fig:hyperparam,tab:main_running_time}).

\begin{figure}[t!]
    \centering
    \includegraphics[width=\linewidth]{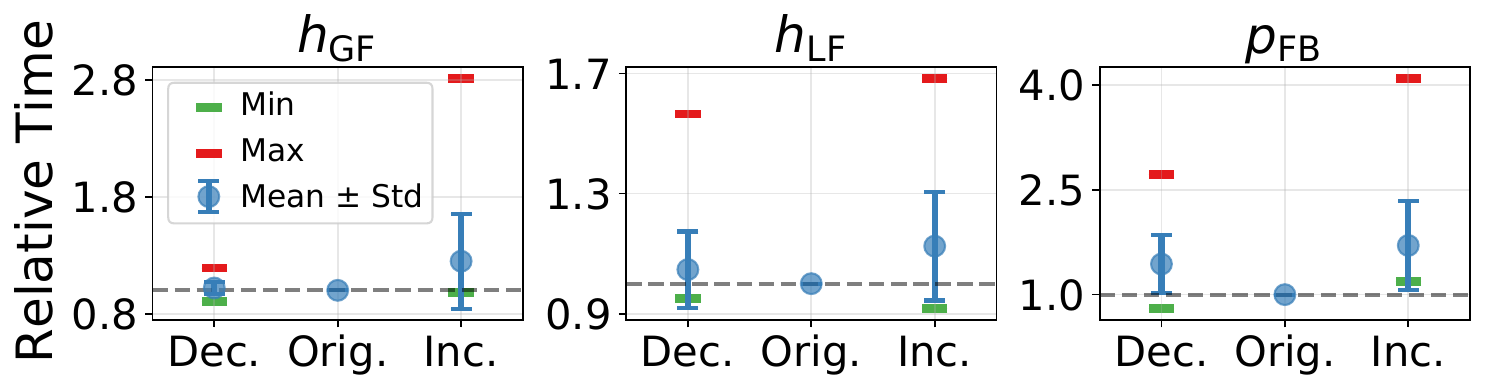}
    \caption{\uline{Q5: Impact of hyperparameters.}
    We vary the global filter threshold $\hGF$, local filter threshold $\hLF$, and fallback threshold $\pFB$.
    We normalize the running time of \ours with the default hyperparameters to $1$.
    The default hyperparameter setting gave the best performance.}
    \label{fig:hyperparam}
\end{figure}

\section{Conclusion and Discussions}\label{sec:conclusion}
Distance-decaying cores generalize classical $k$-cores and distance-generalized $(k,h)$-cores by weighting node contributions with a non-increasing function of distance (\cref{sec:problem_statement_and_properties}).
To compute these cores efficiently, we developed \ours, an exact peeling algorithm that uses global and local filters to identify which distances can be reused after a node is removed (\cref{sec:algo}).
On graphs where \ours and naive peeling both finished, \ours achieved an average speedup of $46.2\times$ and a maximum speedup of $261.8\times$ (\cref{sec:experiments:speed}).
We timed \ours with the global filter, local filter, fallback recomputation, and parallelization disabled one at a time.
Turning off the local filter resulted in the largest average slowdown ($9.8\times$) across completed runs (\cref{sec:experiments:ablation}).

We evaluated distance-decaying coreness as a signal for identifying influential nodes, detecting dense subgraphs, and selecting landmarks for shortest-path estimation (\cref{sec:experiments:evidence}).
Across these tasks, tuned $(k,f)$-cores achieved better overall performance than tuned $(k,h)$-cores under the same tuning budget (\cref{sec:experiments:evidence}).
The preferred decay rate varied by task. When task labels are unavailable, averaging normalized coreness scores across several decay functions provides a label-free alternative (\cref{tab:ddf_ensemble_summary}).

Exact decomposition can still take a long time on large graphs.
Our scalability experiments suggest two ways to reduce this cost when approximate scores suffice. Sampling performed well under slow decay, and bounded-hop truncation closely preserved the coreness ranking under steep decay (\cref{sec:experiments:scalability}).
An open question is how the decay function and graph structure determine whether these approximations preserve coreness rankings and core membership.

Future work could learn decay functions from limited task feedback without restricting the search to a fixed set of candidates. Another direction is to maintain distance-decaying coreness as edges are inserted or deleted, so that scores can be reused on evolving graphs. It would also be useful to determine which filter guarantees carry over to weighted and directed networks.

\begin{acks}
This work was partly supported by the National Research Foundation of Korea (NRF) grant funded by the Korea government (MSIT) (No. RS-2024-0040698, 50\%).
    This work was partly supported by Institute of Information \& Communications Technology Planning \& Evaluation (IITP) grant funded by the Korea government (MSIT)
    (No. RS-2024-00438638, EntireDB2AI: Foundations and Software for Comprehensive Deep Representation Learning and Prediction on Entire Relational Databases, 40\%)
    (No. RS-2019-II190075, Artificial Intelligence Graduate School Program (KAIST), 10\%).
\end{acks}

\clearpage
\endgroup

\balance

\clearpage

\appendix

\section{Proofs (Supplementing \S\S~\ref{sec:problem_statement_and_properties} and \ref{sec:algo})}\label{appx:proofs}

\subsection{Proof of Property~\ref{property:well_defined}}

\begin{proof}
    First, it is easy to see that each $(k, f)$-core is an induced subgraph, since including more edges between nodes never increases distances and thus never decreases $f$-degrees.
    By Thm. 2.1 in \cite{batagelj2011fast}, it suffices to show $d(v; f, G[V_1]) \leq d(v; f, G[V_2]), \forall v \in V_1 \subseteq V_2$.
    By nonnegativity, $d(v; f, G[V_2]) \geq \sum_{u \in V_1 \setminus \{v\}} f(\delta(u, v; G[V_2]))$.
    For each such $u$, $\delta(u, v; G[V_2]) \leq \delta(u, v; G[V_1])$, so by monotonicity of $f$ the sum is at least $d(v; f, G[V_1])$.
\end{proof}

\subsection{Proof of Property~\ref{property:two_way_containment}}

\begin{proof}
    For statement (1), suppose the opposite, i.e., $V_{k_2;f_1}$ is not a subset of $V_{k_1;f_1}$, then we take the union $V' = V_{k_2;f_1} \cup V_{k_1;f_1} \supsetneq V_{k_1;f_1}$ and it is easy to see that the induced subgraph $G[V']$ satisfies the condition of $(k_1, f_1)$-core, which contradicts the maximality and completes the proof.
    A similar argument applies to statement (2) by looking at the union $V'' = V_{k_1;f_1} \cup V_{k_1;f_2} \supsetneq V_{k_1;f_2}$.
\end{proof}

\subsection{Proof of Property~\ref{property:generalize_existing_cores}}

\begin{proof}
    The $f$-degrees in those two cases reduce to the degree measures in those two models (i.e., degrees and the counts of nodes within $h$ hops), respectively.
\end{proof}

\subsection{Preparation for Theorems~\ref{thm:global_filters} \& \ref{thm:local_filters}}

\begin{restatable}[Necessary and sufficient condition for maintaining distances]{lemma}{lemSameDistIff}\label{lem:same_dist_iff}
    Let $G=(V,E)$, let $V_{\mathrm{rem}}$ be the set of nodes to remove, and let $s,t \in V \setminus V_{\mathrm{rem}}$ with $s\neq t$ be connected in $G$. Then $\delta(s,t;G)=\delta(s,t;G\setminus V_{\mathrm{rem}})$ if and only if at least one shortest $s$--$t$ path in $G$ avoids $V_{\mathrm{rem}}$.
\end{restatable}
\begin{proof}
    $\Leftarrow$) Suppose there exists such a path.
    After the removal, the distance between $s$ and $t$ cannot decrease, and the path still remains, so the distance does not increase either. \\
    $\Rightarrow$) Suppose there does not exist such a path, i.e., \textit{every} shortest path between $s$ and $t$ in $G$ (of length $\delta(s,t; G)$) uses at least one node in $V_{\mathrm{rem}}$, hence all such paths do not remain in $G\setminus V_{\mathrm{rem}}$.
    Therefore, any path that remains in $G\setminus V_{\mathrm{rem}}$ must have length strictly larger than $\delta(s,t; G)$ (or no path between $s$ and $t$ remains).
\end{proof}

\begin{restatable}{proposition}{propSPIffTE}\label{prop:sp_iff_triangle_equality}
    For nodes $s$ and $t$ connected in $G$, a shortest $s$--$t$ path passes through $\vrem$ if and only if $\delta(\vrem,s)+\delta(\vrem,t)=\delta(s,t)$.
\end{restatable}
\begin{proof}
    $\Leftarrow$) We can concatenate a shortest path between $s$ and $\vrem$ of length $\delta(\vrem, s)$, and a shortest path between $\vrem$ and $t$ of length $\delta(\vrem, t)$, to get a shortest path between $s$ and $t$ of length $\delta(\vrem, s) + \delta(\vrem, t) = \delta(s, t)$ passing $\vrem$. \\
    $\Rightarrow$)
    By triangle inequality, we have $\delta(\vrem, s) + \delta(\vrem, t) \geq  \delta(s, t)$, so it suffices to show $\delta(\vrem, s) + \delta(\vrem, t) \leq  \delta(s, t)$.
    Let $P = (s, \ldots, \vrem, \ldots, t)$ be such a shortest path passing $\vrem$.
    Taking the two segments $P_1 = (s, \ldots, \vrem)$ and $P_2 = (\vrem, \ldots, t)$, we have $\delta(s, t) = \text{length of $P$} = \text{length of $P_1$} + \text{length of $P_2$} \geq \delta(\vrem, s) + \delta(\vrem, t)$, which completes the proof.
\end{proof}

\subsection{Proof of Theorem~\ref{thm:global_filters}}

\begin{proof}
    By \cref{def:locally_restricted_updates}, we need to show that $\delta(s, t; G) = \delta(s, t; G \setminus \set{\vrem}), \forall t \in V\setminus N_{\leq h - 1}[\vrem; G]$.
    If $s$ and $t$ are disconnected in $G$, their distance remains infinite after deletion.
    By \cref{lem:same_dist_iff}, it suffices to show that at least one shortest path between $s$ and $t$ avoids
    $\vrem$.
    Suppose the opposite, i.e., \textit{all} shortest paths between $s$ and $t$ pass $\vrem$; then each shortest path has to be in the form $(s, \ldots, u_{h}, u_{h-1}, \ldots, u_{1}, \vrem, w_{1}, \ldots, w_{h-1}, w_{h}, \ldots, t)$, where $u_{i}, w_{i} \in N_i(\vrem; G), \forall i = 1,\dots, h$.
    However, by the condition, the segment $(u_{h}, u_{h-1}, \ldots, u_{1}, \vrem, w_{1}, \ldots, w_{h-1}, w_{h})$ between $u_{h}$ and $w_{h}$ of length $2h$ can be replaced by a path of length at most $2h$ that does not involve $\vrem$, completing the proof by contradiction.
\end{proof}

\subsection{Proof of Theorem~\ref{thm:local_filters}}

\begin{proof}
    By \cref{def:locally_restricted_updates}, we need to show that $\delta(s, t'; G) = \delta(s, t'; G \setminus \set{\vrem})$ for every node $t'$ outside $N_{\leq h-1}[\vrem;G]$.
    If $\delta(\vrem,t';G)=\infty$, no path to $t'$ can pass through $\vrem$, so its distance from $s$ is unchanged.
    It remains to consider $h'\coloneqq\delta(\vrem,t';G)\geq h$.
    The case $h'=h$ holds by the given condition.
    Fix a node $t'$ with $h'>h$.
    If $\vrem$ is not involved in any shortest path between $s$ and $t'$ in $G$, then we are done.
    Otherwise, take a shortest path involving $\vrem$, consider its segment $P$ between $\vrem$ and $t'$, and let $t$ be the node at distance $h$ from $\vrem$ on $P$.
    This shortest path passes from $s$ through $\vrem$, $t$, and $t'$, so \cref{prop:sp_iff_triangle_equality} gives
    $\delta(s, t'; G) = \delta(s, t; G) + \delta(t, t'; G)$.
    The segment of $P$ between $t$ and $t'$ does not involve $\vrem$ and remains valid after removing $\vrem$; hence, $\delta(t, t'; G \setminus \set{\vrem}) = \delta(t, t'; G)$.
    By the triangle inequality and the theorem condition,
    $\delta(s, t'; G \setminus \set{\vrem})
    \leq \delta(s, t; G \setminus \set{\vrem}) + \delta(t, t'; G \setminus \set{\vrem})
    = \delta(s, t; G) + \delta(t, t'; G)
    = \delta(s, t'; G)$.
    Removing a node cannot decrease distance, so the reverse inequality also holds, completing the proof.
\end{proof}

\section{\ours Runtime and Memory}

\subsection{Working Space and Peak Memory (Supplementing~\S\S~\ref{sec:algo:complexity} and \ref{sec:experiments:speed})}\label{appx:proceedings_space}
For a graph with $n=|V|$ nodes and $m=|E|$ edges, the graph, $f$-degrees, coreness values, and node sets maintained during peeling use $O(n+m)$ space.
Each of $p$ BFS workers aggregates distances directly into $f$-degrees using one length-$n$ array. This takes $O(pn)$ space without storing the full distance matrix.

\noindent\begin{minipage}{\columnwidth}
\setlength{\columnsep}{8pt}
\setlength{\intextsep}{4pt}
\begin{wraptable}{r}{.52\columnwidth}
  \centering
  \small
  \caption{Peak memory (RSS).}
  \label{tab:proceedings_peak_memory}
  \begin{tabular}{lrr}
    \toprule
    Dataset & DDF & Peak RSS (MB) \\
    \midrule
    \texttt{YOTB} & $f^{\mathrm{poly}}_1$ & 3,101.20 \\
    \texttt{YOTB} & $f^{\mathrm{exp}}_2$ & 36,643.91 \\
    \texttt{LSFM} & $f^{\mathrm{poly}}_1$ & 4,677.17 \\
    \bottomrule
  \end{tabular}
\end{wraptable}

The filters retain old and new distance vectors for $L$ local nodes, where $L=|N_{\leq \hLF}(\vrem;\Gcur)|$ for a local update and $L=|N_{\leq h-1}(\vrem;\Gcur)|$ for a global hit at hop $h$. These vectors use $O(nL)$ space only during the update, so the largest $L$ determines peak filter space. Total space is $O(n+m+pn+nL)$, or $O(n^2+m+pn)$ in the worst case since $L\leq n$.

\Cref{tab:proceedings_peak_memory} reports the peak resident set size (RSS), i.e., the maximum RAM used by the process.
With $f^{\mathrm{poly}}_1$, \ours uses only $3.1$ and $4.7$ GB on \texttt{YOTB} and \texttt{LSFM}, respectively.
Peak memory can vary substantially even on the same graph. On \texttt{YOTB}, switching to $f^{\mathrm{exp}}_2$ increases peak RSS more than tenfold, to $36.6$ GB.
This is because the DDF affects the peeling order and, consequently, the size of the local neighborhoods involved in filter updates.
See \extendedref{appx:space_memory} for all measurements.
\par\end{minipage}

\subsection{Runtime and Filter Breakdown (Supplementing~\S~\ref{sec:experiments:ablation})}\label{appx:proceedings_wall_clock}
\noindent\begin{minipage}{\columnwidth}
\setlength{\columnsep}{8pt}
\setlength{\intextsep}{4pt}
\begin{wraptable}{r}{.52\columnwidth}
  \centering
  \small
  \caption{Pokec-320K wall time.}
  \label{tab:proceedings_wall_clock}
  \begin{tabular}{lr}
    \toprule
    Component & Share (\%) \\
    \midrule
    Initialization & 2.9 \\
    Filter checks & 1.6 \\
    Batch recomputation & 6.9 \\
    Other peeling work & 88.6 \\
    \bottomrule
  \end{tabular}
\end{wraptable}

\raggedright
\Cref{tab:proceedings_wall_clock} breaks down the runtime of exact \ours on Pokec-320K with $f^{\mathrm{poly}}_1$.
Although fallback removed $78.2\%$ of all nodes, its batch recomputation took only $6.9\%$ of the total runtime, illustrating the benefit of sharing a single recomputation across multiple removals.
Explicit filter checks incurred little overhead ($1.6\%$).
Most runtime ($88.6\%$) was spent on other peeling operations, primarily maintaining and recomputing shortest-path distances, suggesting that further accelerating distance updates is a promising direction for improving scalability.
\par\end{minipage}

\section{Coreness and DDF Choice (Supplementing~\S~\ref{sec:experiments:evidence})}

\subsection{Distinct Coreness Values}\label{appx:proceedings_unique_coreness}
\noindent\begin{minipage}{\columnwidth}
\setlength{\columnsep}{8pt}
\setlength{\intextsep}{2pt}
\begin{wraptable}{r}{.44\columnwidth}
  \centering
  \small
  \setlength{\tabcolsep}{4pt}
  \caption{Distinct coreness values.}
  \label{tab:proceedings_unique_coreness}
  \begin{tabular}{@{}lrr@{}}
    \toprule
    Dataset & $(k,h)$ & $(k,f)$ \\
    \midrule
    \texttt{PBLG} & 106 & 288 \\
    \texttt{GGLE} & 73 & 272 \\
    \texttt{WKVT} & 182 & 500 \\
    \texttt{WEDU} & 66 & 157 \\
    \texttt{BKST} & 295 & 2,990 \\
    \texttt{WBBS} & 289 & 1,132 \\
    \texttt{SPAM} & 992 & 2,915 \\
    \texttt{IDCN} & 224 & 993 \\
    \texttt{CDMT} & 3,453 & 9,183 \\
    \texttt{EPNN} & 5,136 & 12,326 \\
    \bottomrule
  \end{tabular}
\end{wraptable}
\raggedright
Nodes with the same coreness are tied in a ranking based on coreness alone.
Before counting distinct values, we round only $(k,f)$-coreness to six significant digits.
For each dataset, \cref{tab:proceedings_unique_coreness} reports the largest count across six hop thresholds for $(k,h)$-cores and six DDFs for $(k,f)$-cores.
On all ten graphs, $(k,f)$-cores yield more than twice as many distinct values, allowing for finer distinctions among nodes.
\par\end{minipage}

\subsection{DDF Selection and Sensitivity}\label{appx:proceedings_ddf_sensitivity}
\noindent\begin{minipage}{\columnwidth}
\setlength{\columnsep}{8pt}
\setlength{\intextsep}{2pt}
\begin{wraptable}{r}{.58\columnwidth}
  \centering
  \small
  \setlength{\tabcolsep}{3pt}
  \caption{DDF selection frequencies.}
  \label{tab:proceedings_ddf_selection}
  \begin{tabular}{@{}lccc@{}}
    \toprule
    Task & First & Second & Third \\
    \midrule
    \multirow{2}{*}{\Cref{tab:influence_IC}} & $f^{\mathrm{poly}}_5$ & $f^{\mathrm{poly}}_{10}$ & $f^{\mathrm{exp}}_{10}$ \\
    & 50.6\% & 29.8\% & 18.8\% \\
    \multirow{2}{*}{\Cref{tab:influence_SIR}} & $f^{\mathrm{poly}}_{10}$ & $f^{\mathrm{poly}}_5$ & $f^{\mathrm{exp}}_{10}$ \\
    & 41.4\% & 33.6\% & 14.6\% \\
    \multirow{2}{*}{\Cref{tab:dense_subgraph_pipeline}} & $f^{\mathrm{poly}}_5$ & $f^{\mathrm{poly}}_1$ & $f^{\mathrm{poly}}_{10}$ \\
    & 39.2\% & 30.8\% & 15.0\% \\
    \multirow{2}{*}{\Cref{tab:landmark_avg}} & $f^{\mathrm{poly}}_1$ & $f^{\mathrm{exp}}_2$ & $f^{\mathrm{exp}}_5$ \\
    & 76.4\% & 13.6\% & 10.0\% \\
    \bottomrule
  \end{tabular}
\end{wraptable}
\raggedright
\Cref{tab:proceedings_ddf_selection} shows how often tuning selects each task's top three DDFs.
The same three steeply decaying DDFs dominate influence identification under IC and SIR.
Landmark selection favors slow decay. Both slow and steep decay are common in real dense-subgraph discovery (DSD).
\par\end{minipage}
\par\medskip
\noindent\begin{minipage}{\columnwidth}
\setlength{\columnsep}{8pt}
\setlength{\intextsep}{2pt}
\begin{wraptable}{r}{.61\columnwidth}
  \centering
  \small
  \setlength{\tabcolsep}{2pt}
  \caption{Sensitivity to the decay rate.}
  \label{tab:proceedings_ddf_sensitivity}
  \begin{tabular}{@{}lrrrrr@{}}
    \toprule
    & \multicolumn{3}{c}{Performance} & \multicolumn{2}{c}{Spearman $\rho$} \\
    \cmidrule(lr){2-4}\cmidrule(l){5-6}
    Task & Tuned & $-5\%$ & $+5\%$ & $-5\%$ & $+5\%$ \\
    \midrule
    \Cref{tab:influence_IC} & .897 & .895 & .895 & .997 & .995 \\
    \Cref{tab:influence_pipeline} & 5.51 & 5.18 & 5.39 & .994 & .995 \\
    \Cref{tab:dense_subgraph_ER} & 84.87 & 84.81 & 84.88 & .997 & .999 \\
    \Cref{tab:dense_subgraph_pipeline} & 2.82 & 2.77 & 2.77 & .991 & .991 \\
    \Cref{tab:landmark_avg} & .117 & .117 & .117 & .977 & .988 \\
    \bottomrule
  \end{tabular}
\end{wraptable}
\raggedright
Varying the selected decay rate by $\pm5\%$ has little effect on performance (\cref{tab:proceedings_ddf_sensitivity}).
Spearman correlations between the original and perturbed rankings remain at least $.977$.
Pipeline gains and planted-subgraph AUROC are percentages.
\par\end{minipage}

\section{Downstream Evaluation Details (Supplementing~\S~\ref{sec:experiments:evidence})}

\subsection{Paired Bootstrap Protocol}\label{appx:proceedings_paired_bootstrap}
We compute $95\%$ percentile intervals from $10{,}000$ paired bootstrap resamples. For real graphs, we average paired differences within each graph, then resample graphs, keeping probabilities, budgets, and seeds together. For planted dense subgraphs, we resample matched results from the same test graph within each setting.

\noindent\begin{minipage}{\columnwidth}
\setlength{\columnsep}{8pt}
\setlength{\intextsep}{2pt}
\begin{wraptable}{r}{.53\columnwidth}
  \centering
  \small
  \setlength{\tabcolsep}{2.5pt}
  \caption{Paired differences.}
  \label{tab:proceedings_paired_differences}
  \begin{tabular}{@{}lrrr@{}}
    \toprule
    Task & $b$ & $\Delta$ & $95\%$ CI \\
    \midrule
    \multirow{3}{*}{\Cref{tab:influence_pipeline}} & 5 & $.0023$ & $[-.0090,.0135]$ \\
    & 10 & $.0034$ & $[-.0004,.0079]$ \\
    & 20 & $.0037$ & $[-.0006,.0086]$ \\
    \midrule
    \Cref{tab:dense_subgraph_pipeline} & -- & $.0131$ & $[-.0011,.0320]$ \\
    \Cref{tab:landmark_avg} & -- & $-.0346$ & $[-.0828,-.0024]$ \\
    \bottomrule
  \end{tabular}
\end{wraptable}
\raggedright
\Cref{tab:proceedings_paired_differences} reports mean paired differences $\Delta$ (tuned $(k,f)$ minus tuned $(k,h)$) in normalized spread by seed budget $b$, normalized test average degree across output sizes, and relative landmark error.
Only the interval for landmark error excludes zero, indicating lower error for $(k,f)$-cores.
\par\end{minipage}

\subsection{Influence Identification under SIR}\label{appx:proceedings_sir}
To check whether the trend under IC (\cref{tab:influence_IC}) also holds under the susceptible--infected--recovered (SIR) model, we repeat the influence identification experiment with recovery probability $\gamma=1$ and infection probabilities $\beta\in\{.01,.03,.05,.08,.12,.17,.25,.35,.50,.75\}$.

\noindent\begin{minipage}{\columnwidth}
\setlength{\columnsep}{8pt}
\setlength{\intextsep}{2pt}
\begin{wraptable}{r}{.60\columnwidth}
  \centering
  \small
  \setlength{\tabcolsep}{2pt}
  \caption{Spearman correlations under SIR. Formatting follows \cref{tab:influence_IC}.}
  \label{tab:influence_SIR}
  \begin{tabular}{@{}lrrrr@{}}
    \toprule
    Dataset & $k$-truss & $k$-clique & $(k,h)$ & $(k,f)$ \\
    \midrule
    \texttt{PBLG} & .885 & .882 & \uline{.953} & \textbf{.970} \\
    \texttt{GGLE} & .695 & .695 & \uline{.752} & \textbf{.878} \\
    \texttt{WKVT} & .829 & .827 & \uline{.942} & \textbf{.968} \\
    \texttt{WEDU} & .377 & .377 & \textbf{.665} & \uline{.525} \\
    \texttt{BKST} & .566 & .566 & \uline{.733} & \textbf{.817} \\
    \texttt{WBBS} & .424 & .424 & \uline{.784} & \textbf{.814} \\
    \texttt{SPAM} & .872 & .864 & \uline{.947} & \textbf{.967} \\
    \texttt{IDCN} & .699 & .699 & \uline{.719} & \textbf{.829} \\
    \texttt{CDMT} & .797 & .797 & \uline{.925} & \textbf{.950} \\
    \texttt{EPNN} & .678 & .676 & \uline{.921} & \textbf{.959} \\
    \midrule
    Avg. & .682 & .681 & \uline{.834} & \textbf{.868} \\
    \bottomrule
  \end{tabular}
\end{wraptable}

\raggedright
As under IC, we run $10{,}000$ simulations per seed node. For each infection probability, we tune on $5\%$ of the nodes and evaluate on the remaining $95\%$. We average correlations over the ten probabilities and five random splits.

In \cref{tab:influence_SIR}, tuned $(k,f)$-cores achieve higher correlations than tuned $(k,h)$-cores on the same nine of ten graphs as under IC.
The mean paired difference is $.034$ (graph-bootstrap $95\%$ interval $[-.013,.073]$).
\par\end{minipage}

\subsection{Landmark Error and Held-Out Pairs}\label{appx:proceedings_landmark_details}
In \cref{tab:landmark_avg}, each landmark $w$ reachable from both nodes bounds their distance as $|\delta(u,w)-\delta(v,w)|\leq\delta(u,v)\leq\delta(u,w)+\delta(v,w)$. We take the midpoint $\widehat d$ of the largest lower and smallest upper bounds. Relative error is $|\widehat d-\delta(u,v)|/\delta(u,v)$.

\noindent\begin{minipage}[c]{.52\columnwidth}
\raggedright
From $50{,}000$ reachable pairs per graph, we drop all tuning pairs across budgets and seeds. All methods share the rest (\cref{tab:proceedings_landmark_pairs}). We average error over pairs with a reachable landmark, then over five tuning and ten tie-breaking seeds.
\end{minipage}\hfill%
\begin{minipage}[c]{.46\columnwidth}
  \centering
  \small
  \setlength{\tabcolsep}{2pt}
  \renewcommand{\arraystretch}{.9}
  \captionsetup{skip=2pt}\captionof{table}{Held-out pairs.}
  \label{tab:proceedings_landmark_pairs}
  \begin{tabular}{@{}lr@{\hspace{.8em}}lr@{}}
    \toprule
    Dataset & Pairs & Dataset & Pairs \\
    \midrule
    \texttt{PBLG} & 27,090 & \texttt{WBBS} & 49,944 \\
    \texttt{GGLE} & 43,199 & \texttt{SPAM} & 49,457 \\
    \texttt{WKVT} & 36,485 & \texttt{IDCN} & 49,916 \\
    \texttt{WEDU} & 48,665 & \texttt{CDMT} & 49,981 \\
    \texttt{BKST} & 49,925 & \texttt{EPNN} & 49,980 \\
    \bottomrule
  \end{tabular}
\end{minipage}
\par

\phantomsection\label{appx:proceedings_end}
\onecolumn
\phantomsection\label{appx:extended_start}
\begin{center}
    {\Large\bfseries Extended Appendix}
\end{center}

{\linespread{0.86}\selectfont\tableofcontents}
\vspace{-3\baselineskip} %
\addtocontents{toc}{\protect\setcounter{tocdepth}{2}}

\begingroup
\setlength{\tabcolsep}{8pt}
\renewcommand{\arraystretch}{0.70}
\begin{table}[H]
\centering
\caption{Peak memory usage of \ours (MB). A dash indicates an unavailable measurement.}
\label{tab:memory_all_ddfs}
\resizebox{\linewidth}{!}{%
\begin{tabular}{llrrrrrrrr}
\hline
Dataset & Abbr. & $|V|$ & $|E|$
& $f^{\mathrm{poly}}_{1}$ & $f^{\mathrm{poly}}_{5}$ & $f^{\mathrm{poly}}_{10}$
& $f^{\mathrm{exp}}_{2}$ & $f^{\mathrm{exp}}_{5}$ & $f^{\mathrm{exp}}_{10}$ \\
\hline
\hline
web-polblogs & \texttt{PBLG} & 643 & 2,280 & 5.27 & 5.67 & 5.59 & 5.13 & 5.43 & 5.45 \\
web-google & \texttt{GGLE} & 1,299 & 2,773 & 5.61 & 5.80 & 6.00 & 5.68 & 5.66 & 5.98 \\
soc-wiki-Vote & \texttt{WKVT} & 889 & 2,914 & 5.49 & 5.90 & 6.01 & 5.60 & 5.53 & 5.71 \\
web-edu & \texttt{WEDU} & 3,031 & 6,474 & 6.89 & 7.39 & 7.32 & 6.97 & 7.14 & 7.40 \\
web-BerkStan & \texttt{BKST} & 12,305 & 19,500 & 15.58 & 14.46 & 18.89 & 14.32 & 14.28 & 13.99 \\
web-webbase-2001 & \texttt{WBBS} & 16,062 & 25,593 & 18.32 & 25.88 & 35.73 & 18.39 & 19.62 & 26.38 \\
web-spam & \texttt{SPAM} & 4,767 & 37,375 & 14.11 & 14.33 & 62.56 & 14.17 & 13.88 & 14.23 \\
web-indochina-2004 & \texttt{IDCN} & 11,358 & 47,606 & 17.58 & 26.37 & 52.09 & 17.58 & 23.17 & 24.19 \\
ca-CondMat & \texttt{CDMT} & 21,363 & 91,286 & 37.51 & 105.48 & 148.39 & 52.71 & 67.41 & 69.94 \\
soc-epinions & \texttt{EPNN} & 26,588 & 100,120 & 50.40 & 208.39 & 350.18 & 92.69 & 134.86 & 137.01 \\
ca-HepPh & \texttt{HPPH} & 11,203 & 117,618 & 37.04 & 107.52 & 177.95 & 50.35 & 57.24 & 69.25 \\
ca-AstroPh & \texttt{ASPH} & 17,903 & 196,972 & 75.35 & 240.06 & 319.61 & 98.93 & 115.23 & 116.67 \\
soc-brightkite & \texttt{BRKT} & 56,739 & 212,945 & 127.24 & 510.14 & 1,196.77 & 267.35 & 491.46 & 495.80 \\
soc-douban & \texttt{DOBN} & 154,908 & 327,162 & 284.46 & 351.27 & 1,739.03 & 357.63 & 459.87 & 776.25 \\
web-sk-2005 & \texttt{WBSK} & 121,422 & 334,419 & 250.70 & 494.42 & 517.29 & 246.62 & 220.29 & 409.16 \\
soc-slashdot & \texttt{SLDT} & 70,068 & 358,647 & 155.84 & 453.67 & 1,623.77 & 369.12 & 456.53 & 446.22 \\
soc-Slashdot0811 & \texttt{S811} & 77,360 & 469,180 & 201.76 & 556.68 & 1,329.38 & 426.66 & 555.61 & 577.19 \\
ca-dblp-2010 & \texttt{DBLP} & 226,413 & 716,460 & 382.46 & 1,451.03 & 1,732.36 & 612.24 & 774.73 & 1,214.20 \\
soc-gowalla & \texttt{GWLL} & 196,591 & 950,327 & 1,640.43 & 3,132.82 & 16,507.19 & 2,443.50 & 3,526.26 & 2,670.23 \\
soc-delicious & \texttt{DLCS} & 536,108 & 1,365,961 & 1,488.44 & 5,177.68 & 21,508.41 & 3,830.66 & 6,063.75 & 8,957.00 \\
soc-youtube & \texttt{YOTB} & 495,957 & 1,936,748 & 3,101.20 & 35,066.99 & -- & 36,643.91 & 35,456.84 & -- \\
soc-flickr & \texttt{FLKR} & 513,969 & 3,190,452 & 1,442.72 & 15,264.88 & -- & 2,836.14 & 15,182.20 & -- \\
soc-lastfm & \texttt{LSFM} & 1,191,805 & 4,519,330 & 4,677.17 & -- & -- & -- & -- & -- \\
\hline
\end{tabular}%
}
\end{table}
\endgroup

\begin{multicols}{2}
\begingroup
\section{Space and Memory Usage (Supplementing~\S\S~\ref{sec:algo:complexity} and \ref{sec:experiments:speed})}\label{appx:space_memory}

\subsection{Peak Working Space}\label{appx:space_complexity}
In a filter update, \ours stores old and new distance vectors for $L$ local nodes (Appendix~\ref{appx:proceedings_space}). Each vector keeps its original length $n$ as the graph shrinks.
Since \ours discards the vectors after each update, peak filter space depends on the largest $L$ encountered during peeling, denoted by $L_{\max}$.
With $p$ BFS workers, peak working space is $O(n+m+pn+nL_{\max})$.
Even a one-hop neighborhood can contain $n-1$ nodes, as at the center of a star.

\subsection{Peak Memory across DDFs}\label{appx:empirical_memory}
\Cref{tab:memory_all_ddfs} reports the peak resident set size (RSS) of \ours.
Among the six DDFs, $f^{\mathrm{poly}}_1$ yielded the lowest peak RSS on 16 of the 20 graphs with complete results.
On all 20 graphs, peak RSS was higher for $f^{\mathrm{poly}}_{10}$ than for $f^{\mathrm{poly}}_1$, but the size of the increase varied considerably.
On \texttt{PBLG}, peak RSS rose by only $6\%$ (from $5.27$ to $5.59$ MB), whereas on \texttt{DLCS} it rose more than fourteenfold (from $1.49$ to $21.51$ GB).
The DDF can affect the peeling order, which may in turn change $L_{\max}$.

The \texttt{YOTB} runs for $f^{\mathrm{poly}}_{10}$ and $f^{\mathrm{exp}}_{10}$ predate profiling. We did not retain the exact scores or repeat these costly runs to measure memory and filter usage.
\par\endgroup
\end{multicols}

\clearpage

\begin{multicols}{2}
\begingroup
\section{Runtime and Component Ablations across DDFs (Supplementing~\S\S~\ref{sec:experiments:speed} and \ref{sec:experiments:ablation})}\label{appx:time_other_DDFs}

\Cref{tab:time_poly_5,tab:time_poly_10,tab:time_exp_2,tab:time_exp_5,tab:time_exp_10} extend the runtime comparisons in \cref{tab:main_running_time} from $f^{\mathrm{poly}}_1$ to the other five DDFs.
For each DDF, we compare \ours with naive peeling and with four variants of \ours, each with one component disabled.
Each speedup is the runtime of the comparison method divided by that of \ours on the same graph.
The average speedup over naive peeling ranges from $26.7\times$ for $f^{\mathrm{poly}}_{10}$ to $40.8\times$ for $f^{\mathrm{exp}}_2$.

For all five DDFs, disabling the local filter causes the largest average slowdown, ranging from $6.0\times$ to $19.4\times$.
The benefit of fallback recomputation varies more sharply with the decay rate.
For example, disabling fallback increases runtime by a factor of $8.0$ on average for $f^{\mathrm{poly}}_1$ (\cref{tab:main_running_time}), compared with $1.4$ for $f^{\mathrm{poly}}_5$ and $1.1$ for $f^{\mathrm{poly}}_{10}$.
These averages cover different sets of graphs because some runs time out.
\par\endgroup
\end{multicols}

\begingroup
\setlength{\tabcolsep}{3pt}
\renewcommand{\arraystretch}{0.7}
\begin{table*}[t!]
	\begin{center}
		\caption{\uline{Q1 : Speed of \textsc{BiFiPeel}} \& \uline{Q2: Contribution of each component.}
        We report the running time (in seconds) of different algorithms for distance-decaying core decomposition with the DDF $f = f^{\mathrm{poly}}_{5}$ (i.e., $f(\ell) = \ell^{-5}$).
        The Init. column reports the time used for the initial $f$-degree computation (shared by both Naive and \ours).
        An algorithm is marked as O.O.T. (out of time) if it did not terminate within 72 hours (259,200 seconds).
        Note that certain values exceeding this limit are still reported and are marked in red.
        We also report the speedup (SU) of \ours (i.e., Naive / \ours) and each component (e.g., No GF / \ours).
        The proposed algorithm \ours was significantly faster than the naive peeling algorithm, and each component in \ours appeared clearly helpful in improving the speed.}
		\label{tab:time_poly_5}
			\resizebox{\linewidth}{!}{%
        \begin{tabular}{cccc|cccr|crcrcrcr}
    \hline
    \multirow{2}[2]{*}{Dataset} & \multicolumn{1}{c|}{\multirow{2}[2]{*}{Abbr.}} & \multicolumn{1}{r}{\multirow{2}[2]{*}{$|V|$}} & \multicolumn{1}{r|}{\multirow{2}[2]{*}{$|E|$}} & \multicolumn{4}{c|}{\textbf{Q1}} & \multicolumn{8}{c}{\textbf{Q2}} \bigstrut[t]\\
          & \multicolumn{1}{c|}{} &       &       & \multicolumn{1}{r}{Init.} & \multicolumn{1}{r}{Naive} & \multicolumn{1}{r}{\ours} & \cellcolor[rgb]{ .816,  .808,  .808}SU & \multicolumn{1}{r}{No GF} & \cellcolor[rgb]{ .816,  .808,  .808}SU & \multicolumn{1}{r}{No LF} & \cellcolor[rgb]{ .816,  .808,  .808}SU & \multicolumn{1}{r}{No FB} & \cellcolor[rgb]{ .816,  .808,  .808}SU & \multicolumn{1}{r}{No PR} & \cellcolor[rgb]{ .816,  .808,  .808}SU \bigstrut[b]\\
    \hline
    \hline
    web-polblogs \citep{adamic2005political} & \multicolumn{1}{c|}{\texttt{PBLG}} & \multicolumn{1}{r}{643} & \multicolumn{1}{r|}{2,280} & \multicolumn{1}{r}{0.001} & \multicolumn{1}{r}{0.190} & \multicolumn{1}{r}{0.176} & \cellcolor[rgb]{ .816,  .808,  .808}1.1 & \multicolumn{1}{r}{0.201} & \cellcolor[rgb]{ .816,  .808,  .808}1.1 & \multicolumn{1}{r}{0.183} & \cellcolor[rgb]{ .816,  .808,  .808}1.0 & \multicolumn{1}{r}{0.328} & \cellcolor[rgb]{ .816,  .808,  .808}1.9 & \multicolumn{1}{r}{0.432} & \cellcolor[rgb]{ .816,  .808,  .808}2.5 \bigstrut[t]\\
    web-google \citep{leskovec2009community} & \multicolumn{1}{c|}{\texttt{GGLE}} & \multicolumn{1}{r}{1,299} & \multicolumn{1}{r|}{2,773} & \multicolumn{1}{r}{0.003} & \multicolumn{1}{r}{0.483} & \multicolumn{1}{r}{0.306} & \cellcolor[rgb]{ .816,  .808,  .808}1.6 & \multicolumn{1}{r}{0.507} & \cellcolor[rgb]{ .816,  .808,  .808}1.7 & \multicolumn{1}{r}{0.318} & \cellcolor[rgb]{ .816,  .808,  .808}1.0 & \multicolumn{1}{r}{0.467} & \cellcolor[rgb]{ .816,  .808,  .808}1.5 & \multicolumn{1}{r}{0.474} & \cellcolor[rgb]{ .816,  .808,  .808}1.5 \\
    soc-wiki-Vote \citep{leskovec2010signed} & \multicolumn{1}{c|}{\texttt{WKVT}} & \multicolumn{1}{r}{889} & \multicolumn{1}{r|}{2,914} & \multicolumn{1}{r}{0.003} & \multicolumn{1}{r}{0.646} & \multicolumn{1}{r}{0.460} & \cellcolor[rgb]{ .816,  .808,  .808}1.4 & \multicolumn{1}{r}{0.489} & \cellcolor[rgb]{ .816,  .808,  .808}1.1 & \multicolumn{1}{r}{0.505} & \cellcolor[rgb]{ .816,  .808,  .808}1.1 & \multicolumn{1}{r}{0.536} & \cellcolor[rgb]{ .816,  .808,  .808}1.2 & \multicolumn{1}{r}{0.974} & \cellcolor[rgb]{ .816,  .808,  .808}2.1 \\
    web-edu \citep{gleich2004fast} & \multicolumn{1}{c|}{\texttt{WEDU}} & \multicolumn{1}{r}{3,031} & \multicolumn{1}{r|}{6,474} & \multicolumn{1}{r}{0.012} & \multicolumn{1}{r}{2.405} & \multicolumn{1}{r}{0.681} & \cellcolor[rgb]{ .816,  .808,  .808}3.5 & \multicolumn{1}{r}{1.110} & \cellcolor[rgb]{ .816,  .808,  .808}1.6 & \multicolumn{1}{r}{0.657} & \cellcolor[rgb]{ .816,  .808,  .808}1.0 & \multicolumn{1}{r}{1.917} & \cellcolor[rgb]{ .816,  .808,  .808}2.8 & \multicolumn{1}{r}{1.246} & \cellcolor[rgb]{ .816,  .808,  .808}1.8 \\
    web-BerkStan \citep{rossi2015network} & \multicolumn{1}{c|}{\texttt{BKST}} & \multicolumn{1}{r}{12,305} & \multicolumn{1}{r|}{19,500} & \multicolumn{1}{r}{0.267} & \multicolumn{1}{r}{783.9} & \multicolumn{1}{r}{37.285} & \cellcolor[rgb]{ .816,  .808,  .808}21.0 & \multicolumn{1}{r}{56.0} & \cellcolor[rgb]{ .816,  .808,  .808}1.5 & \multicolumn{1}{r}{57.2} & \cellcolor[rgb]{ .816,  .808,  .808}1.5 & \multicolumn{1}{r}{39.2} & \cellcolor[rgb]{ .816,  .808,  .808}1.1 & \multicolumn{1}{r}{142.4} & \cellcolor[rgb]{ .816,  .808,  .808}3.8 \\
    web-webbase-2001 \citep{boldi2004ubicrawler} & \multicolumn{1}{c|}{\texttt{WBBS}} & \multicolumn{1}{r}{16,062} & \multicolumn{1}{r|}{25,593} & \multicolumn{1}{r}{0.389} & \multicolumn{1}{r}{420.6} & \multicolumn{1}{r}{37.584} & \cellcolor[rgb]{ .816,  .808,  .808}11.2 & \multicolumn{1}{r}{64.5} & \cellcolor[rgb]{ .816,  .808,  .808}1.7 & \multicolumn{1}{r}{57.8} & \cellcolor[rgb]{ .816,  .808,  .808}1.5 & \multicolumn{1}{r}{49.0} & \cellcolor[rgb]{ .816,  .808,  .808}1.3 & \multicolumn{1}{r}{61.1} & \cellcolor[rgb]{ .816,  .808,  .808}1.6 \\
    web-spam \citep{castillo2008web} & \multicolumn{1}{c|}{\texttt{SPAM}} & \multicolumn{1}{r}{4,767} & \multicolumn{1}{r|}{37,375} & \multicolumn{1}{r}{0.194} & \multicolumn{1}{r}{359.5} & \multicolumn{1}{r}{54.705} & \cellcolor[rgb]{ .816,  .808,  .808}6.6 & \multicolumn{1}{r}{49.7} & \cellcolor[rgb]{ .816,  .808,  .808}0.9 & \multicolumn{1}{r}{86.8} & \cellcolor[rgb]{ .816,  .808,  .808}1.6 & \multicolumn{1}{r}{61.8} & \cellcolor[rgb]{ .816,  .808,  .808}1.1 & \multicolumn{1}{r}{375.5} & \cellcolor[rgb]{ .816,  .808,  .808}6.9 \\
    web-indochina-2004 \citep{boldi2004ubicrawler} & \multicolumn{1}{c|}{\texttt{IDCN}} & \multicolumn{1}{r}{11,358} & \multicolumn{1}{r|}{47,606} & \multicolumn{1}{r}{0.380} & \multicolumn{1}{r}{403.7} & \multicolumn{1}{r}{32.457} & \cellcolor[rgb]{ .816,  .808,  .808}12.4 & \multicolumn{1}{r}{56.7} & \cellcolor[rgb]{ .816,  .808,  .808}1.7 & \multicolumn{1}{r}{33.1} & \cellcolor[rgb]{ .816,  .808,  .808}1.0 & \multicolumn{1}{r}{48.6} & \cellcolor[rgb]{ .816,  .808,  .808}1.5 & \multicolumn{1}{r}{54.4} & \cellcolor[rgb]{ .816,  .808,  .808}1.7 \\
    ca-CondMat \citep{rossi2015network}  & \multicolumn{1}{c|}{\texttt{CDMT}} & \multicolumn{1}{r}{21,363} & \multicolumn{1}{r|}{91,286} & \multicolumn{1}{r}{2.427} & \multicolumn{1}{r}{17,430.6} & \multicolumn{1}{r}{268.9} & \cellcolor[rgb]{ .816,  .808,  .808}64.8 & \multicolumn{1}{r}{454.1} & \cellcolor[rgb]{ .816,  .808,  .808}1.7 & \multicolumn{1}{r}{2,372.6} & \cellcolor[rgb]{ .816,  .808,  .808}8.8 & \multicolumn{1}{r}{279.4} & \cellcolor[rgb]{ .816,  .808,  .808}1.0 & \multicolumn{1}{r}{575.8} & \cellcolor[rgb]{ .816,  .808,  .808}2.1 \\
    soc-epinions \citep{richardson2003trust} & \multicolumn{1}{c|}{\texttt{EPNN}} & \multicolumn{1}{r}{26,588} & \multicolumn{1}{r|}{100,120} & \multicolumn{1}{r}{3.600} & \multicolumn{1}{r}{28,980.4} & \multicolumn{1}{r}{577.7} & \cellcolor[rgb]{ .816,  .808,  .808}50.2 & \multicolumn{1}{r}{782.5} & \cellcolor[rgb]{ .816,  .808,  .808}1.4 & \multicolumn{1}{r}{3,426.2} & \cellcolor[rgb]{ .816,  .808,  .808}5.9 & \multicolumn{1}{r}{602.3} & \cellcolor[rgb]{ .816,  .808,  .808}1.0 & \multicolumn{1}{r}{1,934.1} & \cellcolor[rgb]{ .816,  .808,  .808}3.3 \\
    ca-HepPh \citep{rossi2015network} & \multicolumn{1}{c|}{\texttt{HPPH}} & \multicolumn{1}{r}{11,203} & \multicolumn{1}{r|}{117,618} & \multicolumn{1}{r}{1.408} & \multicolumn{1}{r}{6,177.6} & \multicolumn{1}{r}{220.4} & \cellcolor[rgb]{ .816,  .808,  .808}28.0 & \multicolumn{1}{r}{283.4} & \cellcolor[rgb]{ .816,  .808,  .808}1.3 & \multicolumn{1}{r}{800.5} & \cellcolor[rgb]{ .816,  .808,  .808}3.6 & \multicolumn{1}{r}{238.3} & \cellcolor[rgb]{ .816,  .808,  .808}1.1 & \multicolumn{1}{r}{1,031.8} & \cellcolor[rgb]{ .816,  .808,  .808}4.7 \\
    ca-AstroPh \citep{rossi2015network} & \multicolumn{1}{c|}{\texttt{ASPH}} & \multicolumn{1}{r}{17,903} & \multicolumn{1}{r|}{196,972} & \multicolumn{1}{r}{4.601} & \multicolumn{1}{r}{29,133.7} & \multicolumn{1}{r}{759.3} & \cellcolor[rgb]{ .816,  .808,  .808}38.4 & \multicolumn{1}{r}{1,015.0} & \cellcolor[rgb]{ .816,  .808,  .808}1.3 & \multicolumn{1}{r}{4,228.2} & \cellcolor[rgb]{ .816,  .808,  .808}5.6 & \multicolumn{1}{r}{826.5} & \cellcolor[rgb]{ .816,  .808,  .808}1.1 & \multicolumn{1}{r}{5,435.9} & \cellcolor[rgb]{ .816,  .808,  .808}7.2 \\
    soc-brightkite \citep{cho2011friendship} & \multicolumn{1}{c|}{\texttt{BRKT}} & \multicolumn{1}{r}{56,739} & \multicolumn{1}{r|}{212,945} & \multicolumn{1}{r}{24.8} & \multicolumn{1}{r}{\red{400,977.1}} & \multicolumn{1}{r}{2,427.0} & \cellcolor[rgb]{ .816,  .808,  .808}165.2 & \multicolumn{1}{r}{3,810.6} & \cellcolor[rgb]{ .816,  .808,  .808}1.6 & \multicolumn{1}{r}{50,758.1} & \cellcolor[rgb]{ .816,  .808,  .808}20.9 & \multicolumn{1}{r}{3,058.8} & \cellcolor[rgb]{ .816,  .808,  .808}1.3 & \multicolumn{1}{r}{10,286.6} & \cellcolor[rgb]{ .816,  .808,  .808}4.2 \\
    soc-douban \citep{zafarani2014users} & \multicolumn{1}{c|}{\texttt{DOBN}} & \multicolumn{1}{r}{154,908} & \multicolumn{1}{r|}{327,162} & \multicolumn{1}{r}{222.5} & \multicolumn{1}{r}{O.O.T.} & \multicolumn{1}{r}{4,634.7} & \cellcolor[rgb]{ .816,  .808,  .808}N/A & \multicolumn{1}{r}{10,292.0} & \cellcolor[rgb]{ .816,  .808,  .808}2.2 & \multicolumn{1}{r}{252,798.1} & \cellcolor[rgb]{ .816,  .808,  .808}54.5 & \multicolumn{1}{r}{11,823.3} & \cellcolor[rgb]{ .816,  .808,  .808}2.6 & \multicolumn{1}{r}{12,816.9} & \cellcolor[rgb]{ .816,  .808,  .808}2.8 \\
    web-sk-2005 \citep{boldi2004ubicrawler} & \multicolumn{1}{c|}{\texttt{WBSK}} & \multicolumn{1}{r}{121,422} & \multicolumn{1}{r|}{334,419} & \multicolumn{1}{r}{81.8} & \multicolumn{1}{r}{O.O.T.} & \multicolumn{1}{r}{15,009.6} & \cellcolor[rgb]{ .816,  .808,  .808}N/A & \multicolumn{1}{r}{20,008.2} & \cellcolor[rgb]{ .816,  .808,  .808}1.3 & \multicolumn{1}{r}{59,745.9} & \cellcolor[rgb]{ .816,  .808,  .808}4.0 & \multicolumn{1}{r}{15,174.0} & \cellcolor[rgb]{ .816,  .808,  .808}1.0 & \multicolumn{1}{r}{135,324.1} & \cellcolor[rgb]{ .816,  .808,  .808}9.0 \\
    soc-slashdot \citep{leskovec2009community} & \multicolumn{1}{c|}{\texttt{SLDT}} & \multicolumn{1}{r}{70,068} & \multicolumn{1}{r|}{358,647} & \multicolumn{1}{r}{85.8} & \multicolumn{1}{r}{O.O.T.} & \multicolumn{1}{r}{9,434.5} & \cellcolor[rgb]{ .816,  .808,  .808}N/A & \multicolumn{1}{r}{12,451.9} & \cellcolor[rgb]{ .816,  .808,  .808}1.3 & \multicolumn{1}{r}{230,709.7} & \cellcolor[rgb]{ .816,  .808,  .808}24.5 & \multicolumn{1}{r}{15,064.2} & \cellcolor[rgb]{ .816,  .808,  .808}1.6 & \multicolumn{1}{r}{74,879.5} & \cellcolor[rgb]{ .816,  .808,  .808}7.9 \\
    soc-Slashdot0811 \citep{rossi2015network} & \multicolumn{1}{c|}{\texttt{S811}} & \multicolumn{1}{r}{77,360} & \multicolumn{1}{r|}{469,180} & \multicolumn{1}{r}{153.8} & \multicolumn{1}{r}{O.O.T.} & \multicolumn{1}{r}{20,672.9} & \cellcolor[rgb]{ .816,  .808,  .808}N/A & \multicolumn{1}{r}{25,921.1} & \cellcolor[rgb]{ .816,  .808,  .808}1.3 & \multicolumn{1}{r}{\red{485,759.9}} & \cellcolor[rgb]{ .816,  .808,  .808}23.5 & \multicolumn{1}{r}{30,678.1} & \cellcolor[rgb]{ .816,  .808,  .808}1.5 & \multicolumn{1}{r}{172,717.8} & \cellcolor[rgb]{ .816,  .808,  .808}8.4 \\
    ca-dblp-2010 \citep{BoVWFI} & \multicolumn{1}{c|}{\texttt{DBLP}} & \multicolumn{1}{r}{226,413} & \multicolumn{1}{r|}{716,460} & \multicolumn{1}{r}{842.9} & \multicolumn{1}{r}{O.O.T.} & \multicolumn{1}{r}{44,360.4} & \cellcolor[rgb]{ .816,  .808,  .808}N/A & \multicolumn{1}{r}{82,793.2} & \cellcolor[rgb]{ .816,  .808,  .808}1.9 & \multicolumn{1}{r}{O.O.T.} & \cellcolor[rgb]{ .816,  .808,  .808}N/A & \multicolumn{1}{r}{46,192.0} & \cellcolor[rgb]{ .816,  .808,  .808}1.0 & \multicolumn{1}{r}{227,084.0} & \cellcolor[rgb]{ .816,  .808,  .808}5.1 \\
    soc-gowalla \citep{cho2011friendship} & \multicolumn{1}{c|}{\texttt{GWLL}} & \multicolumn{1}{r}{196,591} & \multicolumn{1}{r|}{950,327} & \multicolumn{1}{r}{1,235.2} & \multicolumn{1}{r}{O.O.T.} & \multicolumn{1}{r}{112,326.1} & \cellcolor[rgb]{ .816,  .808,  .808}N/A & \multicolumn{1}{r}{145,955.1} & \cellcolor[rgb]{ .816,  .808,  .808}1.3 & \multicolumn{1}{r}{O.O.T.} & \cellcolor[rgb]{ .816,  .808,  .808}N/A & \multicolumn{1}{r}{154,009.4} & \cellcolor[rgb]{ .816,  .808,  .808}1.4 & \multicolumn{1}{r}{\red{734,461.8}} & \cellcolor[rgb]{ .816,  .808,  .808}6.5 \\
    soc-delicious \citep{zafarani2014users} & \multicolumn{1}{c|}{\texttt{DLCS}} & \multicolumn{1}{r}{536,108} & \multicolumn{1}{r|}{1,365,961} & \multicolumn{1}{r}{5,576.2} & \multicolumn{1}{r}{O.O.T.} & \multicolumn{1}{r}{209,478.5} & \cellcolor[rgb]{ .816,  .808,  .808}N/A & \multicolumn{1}{r}{\red{442,234.6}} & \cellcolor[rgb]{ .816,  .808,  .808}2.1 & \multicolumn{1}{r}{O.O.T.} & \cellcolor[rgb]{ .816,  .808,  .808}N/A & \multicolumn{1}{r}{\red{319,242.4}} & \cellcolor[rgb]{ .816,  .808,  .808}1.5 & \multicolumn{1}{r}{O.O.T.} & \cellcolor[rgb]{ .816,  .808,  .808}N/A \\
    soc-youtube \citep{mislove-2007-socialnetworks} & \multicolumn{1}{c|}{\texttt{YOTB}} & \multicolumn{1}{r}{495,957} & \multicolumn{1}{r|}{1,936,748} & \multicolumn{1}{r}{7,970.7} & \multicolumn{1}{r}{O.O.T.} & \multicolumn{1}{r}{\red{899,281.2}} & \cellcolor[rgb]{ .816,  .808,  .808}N/A & \multicolumn{1}{r}{O.O.T.} & \cellcolor[rgb]{ .816,  .808,  .808}N/A & \multicolumn{1}{r}{O.O.T.} & \cellcolor[rgb]{ .816,  .808,  .808}N/A & \multicolumn{1}{r}{O.O.T.} & \cellcolor[rgb]{ .816,  .808,  .808}N/A & \multicolumn{1}{r}{O.O.T.} & \cellcolor[rgb]{ .816,  .808,  .808}N/A \\
    soc-flickr \citep{rossi2014pmc-www} & \multicolumn{1}{c|}{\texttt{FLKR}} & \multicolumn{1}{r}{513,969} & \multicolumn{1}{r|}{3,190,452} & \multicolumn{1}{r}{12,657.6} & \multicolumn{1}{r}{O.O.T.} & \multicolumn{1}{r}{\red{1,526,157.7}} & \cellcolor[rgb]{ .816,  .808,  .808}N/A & \multicolumn{1}{r}{O.O.T.} & \cellcolor[rgb]{ .816,  .808,  .808}N/A & \multicolumn{1}{r}{O.O.T.} & \cellcolor[rgb]{ .816,  .808,  .808}N/A & \multicolumn{1}{r}{O.O.T.} & \cellcolor[rgb]{ .816,  .808,  .808}N/A & \multicolumn{1}{r}{O.O.T.} & \cellcolor[rgb]{ .816,  .808,  .808}N/A \\
    soc-lastfm \citep{konstas2009social} & \multicolumn{1}{c|}{\texttt{LSFM}} & \multicolumn{1}{r}{1,191,805} & \multicolumn{1}{r|}{4,519,330} & \multicolumn{1}{r}{45,858.9} & \multicolumn{1}{r}{O.O.T.} & \multicolumn{1}{r}{O.O.T.} & \cellcolor[rgb]{ .816,  .808,  .808}N/A & \multicolumn{1}{r}{O.O.T.} & \cellcolor[rgb]{ .816,  .808,  .808}N/A & \multicolumn{1}{r}{O.O.T.} & \cellcolor[rgb]{ .816,  .808,  .808}N/A & \multicolumn{1}{r}{O.O.T.} & \cellcolor[rgb]{ .816,  .808,  .808}N/A & \multicolumn{1}{r}{O.O.T.} & \cellcolor[rgb]{ .816,  .808,  .808}N/A \bigstrut[b]\\
    \hline
    \hline
    \multicolumn{4}{c|}{Average Speedup} & -     & -     & -     & 31.2 & -     & 1.5   & -     & 9.5   & -     & 1.4   & -     & 4.4 \bigstrut\\
    \hline
\end{tabular}%
    }
	\end{center}
\end{table*}
\endgroup

\begingroup
\setlength{\tabcolsep}{3pt}
\renewcommand{\arraystretch}{0.7}
\begin{table*}[t!]
	\begin{center}
		\caption{\uline{Q1 : Speed of \textsc{BiFiPeel}} \& \uline{Q2: Contribution of each component.}
        We report the running time (in seconds) of different algorithms for distance-decaying core decomposition with the DDF $f = f^{\mathrm{poly}}_{10}$ (i.e., $f(\ell) = \ell^{-10}$).
        The Init. column reports the time used for the initial $f$-degree computation (shared by both Naive and \ours).
        An algorithm is marked as O.O.T. (out of time) if it did not terminate within 72 hours (259,200 seconds).
        Note that certain values exceeding this limit are still reported and are marked in red.
        We also report the speedup (SU) of \ours (i.e., Naive / \ours) and each component (e.g., No GF / \ours).
        The proposed algorithm \ours was significantly faster than the naive peeling algorithm, and each component in \ours appeared clearly helpful in improving the speed.}
		\label{tab:time_poly_10}
			\resizebox{\linewidth}{!}{%
        \begin{tabular}{cccc|cccr|crcrcrcr}
    \hline
    \multirow{2}[2]{*}{Dataset} & \multicolumn{1}{c|}{\multirow{2}[2]{*}{Abbr.}} & \multicolumn{1}{r}{\multirow{2}[2]{*}{$|V|$}} & \multicolumn{1}{r|}{\multirow{2}[2]{*}{$|E|$}} & \multicolumn{4}{c|}{\textbf{Q1}} & \multicolumn{8}{c}{\textbf{Q2}} \bigstrut[t]\\
          & \multicolumn{1}{c|}{} &       &       & \multicolumn{1}{r}{Init.} & \multicolumn{1}{r}{Naive} & \multicolumn{1}{r}{\ours} & \cellcolor[rgb]{ .816,  .808,  .808}SU & \multicolumn{1}{r}{No GF} & \cellcolor[rgb]{ .816,  .808,  .808}SU & \multicolumn{1}{r}{No LF} & \cellcolor[rgb]{ .816,  .808,  .808}SU & \multicolumn{1}{r}{No FB} & \cellcolor[rgb]{ .816,  .808,  .808}SU & \multicolumn{1}{r}{No PR} & \cellcolor[rgb]{ .816,  .808,  .808}SU \bigstrut[b]\\
    \hline
    \hline
    web-polblogs \citep{adamic2005political} & \multicolumn{1}{c|}{\texttt{PBLG}} & \multicolumn{1}{r}{643} & \multicolumn{1}{r|}{2,280} & \multicolumn{1}{r}{0.001} & \multicolumn{1}{r}{0.187} & \multicolumn{1}{r}{0.194} & \cellcolor[rgb]{ .816,  .808,  .808}1.0 & \multicolumn{1}{r}{0.224} & \cellcolor[rgb]{ .816,  .808,  .808}1.2 & \multicolumn{1}{r}{0.201} & \cellcolor[rgb]{ .816,  .808,  .808}1.0 & \multicolumn{1}{r}{0.274} & \cellcolor[rgb]{ .816,  .808,  .808}1.4 & \multicolumn{1}{r}{0.551} & \cellcolor[rgb]{ .816,  .808,  .808}2.8 \bigstrut[t]\\
    web-google \citep{leskovec2009community} & \multicolumn{1}{c|}{\texttt{GGLE}} & \multicolumn{1}{r}{1,299} & \multicolumn{1}{r|}{2,773} & \multicolumn{1}{r}{0.003} & \multicolumn{1}{r}{0.477} & \multicolumn{1}{r}{0.321} & \cellcolor[rgb]{ .816,  .808,  .808}1.5 & \multicolumn{1}{r}{0.524} & \cellcolor[rgb]{ .816,  .808,  .808}1.6 & \multicolumn{1}{r}{0.330} & \cellcolor[rgb]{ .816,  .808,  .808}1.0 & \multicolumn{1}{r}{0.441} & \cellcolor[rgb]{ .816,  .808,  .808}1.4 & \multicolumn{1}{r}{0.503} & \cellcolor[rgb]{ .816,  .808,  .808}1.6 \\
    soc-wiki-Vote \citep{leskovec2010signed} & \multicolumn{1}{c|}{\texttt{WKVT}} & \multicolumn{1}{r}{889} & \multicolumn{1}{r|}{2,914} & \multicolumn{1}{r}{0.003} & \multicolumn{1}{r}{0.665} & \multicolumn{1}{r}{0.471} & \cellcolor[rgb]{ .816,  .808,  .808}1.4 & \multicolumn{1}{r}{0.498} & \cellcolor[rgb]{ .816,  .808,  .808}1.1 & \multicolumn{1}{r}{0.526} & \cellcolor[rgb]{ .816,  .808,  .808}1.1 & \multicolumn{1}{r}{0.501} & \cellcolor[rgb]{ .816,  .808,  .808}1.1 & \multicolumn{1}{r}{1.030} & \cellcolor[rgb]{ .816,  .808,  .808}2.2 \\
    web-edu \citep{gleich2004fast} & \multicolumn{1}{c|}{\texttt{WEDU}} & \multicolumn{1}{r}{3,031} & \multicolumn{1}{r|}{6,474} & \multicolumn{1}{r}{0.012} & \multicolumn{1}{r}{3.347} & \multicolumn{1}{r}{1.400} & \cellcolor[rgb]{ .816,  .808,  .808}2.4 & \multicolumn{1}{r}{2.319} & \cellcolor[rgb]{ .816,  .808,  .808}1.7 & \multicolumn{1}{r}{1.402} & \cellcolor[rgb]{ .816,  .808,  .808}1.0 & \multicolumn{1}{r}{1.904} & \cellcolor[rgb]{ .816,  .808,  .808}1.4 & \multicolumn{1}{r}{2.180} & \cellcolor[rgb]{ .816,  .808,  .808}1.6 \\
    web-BerkStan \citep{rossi2015network} & \multicolumn{1}{c|}{\texttt{BKST}} & \multicolumn{1}{r}{12,305} & \multicolumn{1}{r|}{19,500} & \multicolumn{1}{r}{0.268} & \multicolumn{1}{r}{777.2} & \multicolumn{1}{r}{36.762} & \cellcolor[rgb]{ .816,  .808,  .808}21.1 & \multicolumn{1}{r}{56.1} & \cellcolor[rgb]{ .816,  .808,  .808}1.5 & \multicolumn{1}{r}{52.3} & \cellcolor[rgb]{ .816,  .808,  .808}1.4 & \multicolumn{1}{r}{38.5} & \cellcolor[rgb]{ .816,  .808,  .808}1.0 & \multicolumn{1}{r}{131.5} & \cellcolor[rgb]{ .816,  .808,  .808}3.6 \\
    web-webbase-2001 \citep{boldi2004ubicrawler} & \multicolumn{1}{c|}{\texttt{WBBS}} & \multicolumn{1}{r}{16,062} & \multicolumn{1}{r|}{25,593} & \multicolumn{1}{r}{0.388} & \multicolumn{1}{r}{350.0} & \multicolumn{1}{r}{39.070} & \cellcolor[rgb]{ .816,  .808,  .808}9.0 & \multicolumn{1}{r}{71.2} & \cellcolor[rgb]{ .816,  .808,  .808}1.8 & \multicolumn{1}{r}{48.3} & \cellcolor[rgb]{ .816,  .808,  .808}1.2 & \multicolumn{1}{r}{50.3} & \cellcolor[rgb]{ .816,  .808,  .808}1.3 & \multicolumn{1}{r}{50.3} & \cellcolor[rgb]{ .816,  .808,  .808}1.3 \\
    web-spam \citep{castillo2008web} & \multicolumn{1}{c|}{\texttt{SPAM}} & \multicolumn{1}{r}{4,767} & \multicolumn{1}{r|}{37,375} & \multicolumn{1}{r}{0.195} & \multicolumn{1}{r}{362.3} & \multicolumn{1}{r}{55.596} & \cellcolor[rgb]{ .816,  .808,  .808}6.5 & \multicolumn{1}{r}{53.3} & \cellcolor[rgb]{ .816,  .808,  .808}1.0 & \multicolumn{1}{r}{85.0} & \cellcolor[rgb]{ .816,  .808,  .808}1.5 & \multicolumn{1}{r}{58.5} & \cellcolor[rgb]{ .816,  .808,  .808}1.1 & \multicolumn{1}{r}{376.1} & \cellcolor[rgb]{ .816,  .808,  .808}6.8 \\
    web-indochina-2004 \citep{boldi2004ubicrawler} & \multicolumn{1}{c|}{\texttt{IDCN}} & \multicolumn{1}{r}{11,358} & \multicolumn{1}{r|}{47,606} & \multicolumn{1}{r}{0.385} & \multicolumn{1}{r}{518.4} & \multicolumn{1}{r}{45.035} & \cellcolor[rgb]{ .816,  .808,  .808}11.5 & \multicolumn{1}{r}{82.8} & \cellcolor[rgb]{ .816,  .808,  .808}1.8 & \multicolumn{1}{r}{53.9} & \cellcolor[rgb]{ .816,  .808,  .808}1.2 & \multicolumn{1}{r}{50.4} & \cellcolor[rgb]{ .816,  .808,  .808}1.1 & \multicolumn{1}{r}{54.4} & \cellcolor[rgb]{ .816,  .808,  .808}1.2 \\
    ca-CondMat \citep{rossi2015network}  & \multicolumn{1}{c|}{\texttt{CDMT}} & \multicolumn{1}{r}{21,363} & \multicolumn{1}{r|}{91,286} & \multicolumn{1}{r}{2.444} & \multicolumn{1}{r}{18,854.8} & \multicolumn{1}{r}{310.8} & \cellcolor[rgb]{ .816,  .808,  .808}60.7 & \multicolumn{1}{r}{488.8} & \cellcolor[rgb]{ .816,  .808,  .808}1.6 & \multicolumn{1}{r}{2,527.9} & \cellcolor[rgb]{ .816,  .808,  .808}8.1 & \multicolumn{1}{r}{309.8} & \cellcolor[rgb]{ .816,  .808,  .808}1.0 & \multicolumn{1}{r}{933.5} & \cellcolor[rgb]{ .816,  .808,  .808}3.0 \\
    soc-epinions \citep{richardson2003trust} & \multicolumn{1}{c|}{\texttt{EPNN}} & \multicolumn{1}{r}{26,588} & \multicolumn{1}{r|}{100,120} & \multicolumn{1}{r}{3.702} & \multicolumn{1}{r}{29,493.1} & \multicolumn{1}{r}{633.9} & \cellcolor[rgb]{ .816,  .808,  .808}46.5 & \multicolumn{1}{r}{876.9} & \cellcolor[rgb]{ .816,  .808,  .808}1.4 & \multicolumn{1}{r}{2,934.1} & \cellcolor[rgb]{ .816,  .808,  .808}4.6 & \multicolumn{1}{r}{638.1} & \cellcolor[rgb]{ .816,  .808,  .808}1.0 & \multicolumn{1}{r}{2,343.3} & \cellcolor[rgb]{ .816,  .808,  .808}3.7 \\
    ca-HepPh \citep{rossi2015network} & \multicolumn{1}{c|}{\texttt{HPPH}} & \multicolumn{1}{r}{11,203} & \multicolumn{1}{r|}{117,618} & \multicolumn{1}{r}{1.410} & \multicolumn{1}{r}{6,256.0} & \multicolumn{1}{r}{222.3} & \cellcolor[rgb]{ .816,  .808,  .808}28.1 & \multicolumn{1}{r}{295.8} & \cellcolor[rgb]{ .816,  .808,  .808}1.3 & \multicolumn{1}{r}{780.8} & \cellcolor[rgb]{ .816,  .808,  .808}3.5 & \multicolumn{1}{r}{242.2} & \cellcolor[rgb]{ .816,  .808,  .808}1.1 & \multicolumn{1}{r}{1,066.4} & \cellcolor[rgb]{ .816,  .808,  .808}4.8 \\
    ca-AstroPh \citep{rossi2015network} & \multicolumn{1}{c|}{\texttt{ASPH}} & \multicolumn{1}{r}{17,903} & \multicolumn{1}{r|}{196,972} & \multicolumn{1}{r}{4.625} & \multicolumn{1}{r}{31,478.0} & \multicolumn{1}{r}{875.6} & \cellcolor[rgb]{ .816,  .808,  .808}36.0 & \multicolumn{1}{r}{1,143.5} & \cellcolor[rgb]{ .816,  .808,  .808}1.3 & \multicolumn{1}{r}{4,490.4} & \cellcolor[rgb]{ .816,  .808,  .808}5.1 & \multicolumn{1}{r}{883.9} & \cellcolor[rgb]{ .816,  .808,  .808}1.0 & \multicolumn{1}{r}{6,856.0} & \cellcolor[rgb]{ .816,  .808,  .808}7.8 \\
    soc-brightkite \citep{cho2011friendship} & \multicolumn{1}{c|}{\texttt{BRKT}} & \multicolumn{1}{r}{56,739} & \multicolumn{1}{r|}{212,945} & \multicolumn{1}{r}{24.8} & \multicolumn{1}{r}{\textcolor[rgb]{1,0,0}{428,851.1}} & \multicolumn{1}{r}{3,542.3} & \cellcolor[rgb]{ .816,  .808,  .808}121.1 & \multicolumn{1}{r}{5,204.5} & \cellcolor[rgb]{ .816,  .808,  .808}1.5 & \multicolumn{1}{r}{42,742.2} & \cellcolor[rgb]{ .816,  .808,  .808}12.1 & \multicolumn{1}{r}{3,544.6} & \cellcolor[rgb]{ .816,  .808,  .808}1.0 & \multicolumn{1}{r}{19,943.6} & \cellcolor[rgb]{ .816,  .808,  .808}5.6 \\
    soc-douban \citep{zafarani2014users} & \multicolumn{1}{c|}{\texttt{DOBN}} & \multicolumn{1}{r}{154,908} & \multicolumn{1}{r|}{327,162} & \multicolumn{1}{r}{222.5} & \multicolumn{1}{r}{O.O.T.} & \multicolumn{1}{r}{12,032.8} & \cellcolor[rgb]{ .816,  .808,  .808}N/A & \multicolumn{1}{r}{19,687.3} & \cellcolor[rgb]{ .816,  .808,  .808}1.6 & \multicolumn{1}{r}{\textcolor[rgb]{1,0,0}{377,497.6}} & \cellcolor[rgb]{ .816,  .808,  .808}31.4 & \multicolumn{1}{r}{12,060.5} & \cellcolor[rgb]{ .816,  .808,  .808}1.0 & \multicolumn{1}{r}{40,326.0} & \cellcolor[rgb]{ .816,  .808,  .808}3.4 \\
    web-sk-2005 \citep{boldi2004ubicrawler} & \multicolumn{1}{c|}{\texttt{WBSK}} & \multicolumn{1}{r}{121,422} & \multicolumn{1}{r|}{334,419} & \multicolumn{1}{r}{82.1} & \multicolumn{1}{r}{O.O.T.} & \multicolumn{1}{r}{9,956.3} & \cellcolor[rgb]{ .816,  .808,  .808}N/A & \multicolumn{1}{r}{15,501.4} & \cellcolor[rgb]{ .816,  .808,  .808}1.6 & \multicolumn{1}{r}{30,753.5} & \cellcolor[rgb]{ .816,  .808,  .808}3.1 & \multicolumn{1}{r}{10,254.9} & \cellcolor[rgb]{ .816,  .808,  .808}1.0 & \multicolumn{1}{r}{77,711.8} & \cellcolor[rgb]{ .816,  .808,  .808}7.8 \\
    soc-slashdot \citep{leskovec2009community} & \multicolumn{1}{c|}{\texttt{SLDT}} & \multicolumn{1}{r}{70,068} & \multicolumn{1}{r|}{358,647} & \multicolumn{1}{r}{85.5} & \multicolumn{1}{r}{O.O.T.} & \multicolumn{1}{r}{17,544.0} & \cellcolor[rgb]{ .816,  .808,  .808}N/A & \multicolumn{1}{r}{22,786.3} & \cellcolor[rgb]{ .816,  .808,  .808}1.3 & \multicolumn{1}{r}{207,207.5} & \cellcolor[rgb]{ .816,  .808,  .808}11.8 & \multicolumn{1}{r}{17,286.4} & \cellcolor[rgb]{ .816,  .808,  .808}1.0 & \multicolumn{1}{r}{155,114.7} & \cellcolor[rgb]{ .816,  .808,  .808}8.8 \\
    soc-Slashdot0811 \citep{rossi2015network} & \multicolumn{1}{c|}{\texttt{S811}} & \multicolumn{1}{r}{77,360} & \multicolumn{1}{r|}{469,180} & \multicolumn{1}{r}{153.7} & \multicolumn{1}{r}{O.O.T.} & \multicolumn{1}{r}{34,232.7} & \cellcolor[rgb]{ .816,  .808,  .808}N/A & \multicolumn{1}{r}{42,418.2} & \cellcolor[rgb]{ .816,  .808,  .808}1.2 & \multicolumn{1}{r}{\textcolor[rgb]{1,0,0}{451,710.6}} & \cellcolor[rgb]{ .816,  .808,  .808}13.2 & \multicolumn{1}{r}{34,222.3} & \cellcolor[rgb]{ .816,  .808,  .808}1.0 & \multicolumn{1}{r}{\textcolor[rgb]{1,0,0}{304,672.1}} & \cellcolor[rgb]{ .816,  .808,  .808}8.9 \\
    ca-dblp-2010 \citep{BoVWFI} & \multicolumn{1}{c|}{\texttt{DBLP}} & \multicolumn{1}{r}{226,413} & \multicolumn{1}{r|}{716,460} & \multicolumn{1}{r}{843.4} & \multicolumn{1}{r}{O.O.T.} & \multicolumn{1}{r}{206,285.2} & \cellcolor[rgb]{ .816,  .808,  .808}N/A & \multicolumn{1}{r}{242,526.1} & \cellcolor[rgb]{ .816,  .808,  .808}1.2 & \multicolumn{1}{r}{O.O.T.} & \cellcolor[rgb]{ .816,  .808,  .808}N/A & \multicolumn{1}{r}{204,346.0} & \cellcolor[rgb]{ .816,  .808,  .808}1.0 & \multicolumn{1}{r}{O.O.T.} & \cellcolor[rgb]{ .816,  .808,  .808}N/A \\
    soc-gowalla \citep{cho2011friendship} & \multicolumn{1}{c|}{\texttt{GWLL}} & \multicolumn{1}{r}{196,591} & \multicolumn{1}{r|}{950,327} & \multicolumn{1}{r}{1,232.4} & \multicolumn{1}{r}{O.O.T.} & \multicolumn{1}{r}{193,726.4} & \cellcolor[rgb]{ .816,  .808,  .808}N/A & \multicolumn{1}{r}{\textcolor[rgb]{1,0,0}{268,456.6}} & \cellcolor[rgb]{ .816,  .808,  .808}1.4 & \multicolumn{1}{r}{O.O.T.} & \cellcolor[rgb]{ .816,  .808,  .808}N/A & \multicolumn{1}{r}{\textcolor[rgb]{1,0,0}{294,986.3}} & \cellcolor[rgb]{ .816,  .808,  .808}1.5 & \multicolumn{1}{r}{O.O.T.} & \cellcolor[rgb]{ .816,  .808,  .808}N/A \\
    soc-delicious \citep{zafarani2014users} & \multicolumn{1}{c|}{\texttt{DLCS}} & \multicolumn{1}{r}{536,108} & \multicolumn{1}{r|}{1,365,961} & \multicolumn{1}{r}{5,588.8} & \multicolumn{1}{r}{O.O.T.} & \multicolumn{1}{r}{\textcolor[rgb]{1,0,0}{445,547.4}} & \cellcolor[rgb]{ .816,  .808,  .808}N/A & \multicolumn{1}{r}{\textcolor[rgb]{1,0,0}{960,760.2}} & \cellcolor[rgb]{ .816,  .808,  .808}2.2 & \multicolumn{1}{r}{O.O.T.} & \cellcolor[rgb]{ .816,  .808,  .808}N/A & \multicolumn{1}{r}{\textcolor[rgb]{1,0,0}{445,845.7}} & \cellcolor[rgb]{ .816,  .808,  .808}1.0 & \multicolumn{1}{r}{O.O.T.} & \cellcolor[rgb]{ .816,  .808,  .808}N/A \\
    soc-youtube \citep{mislove-2007-socialnetworks} & \multicolumn{1}{c|}{\texttt{YOTB}} & \multicolumn{1}{r}{495,957} & \multicolumn{1}{r|}{1,936,748} & \multicolumn{1}{r}{7,970.1} & \multicolumn{1}{r}{O.O.T.} & \multicolumn{1}{r}{\textcolor[rgb]{1,0,0}{1,997,951.5}} & \cellcolor[rgb]{ .816,  .808,  .808}N/A & \multicolumn{1}{r}{O.O.T.} & \cellcolor[rgb]{ .816,  .808,  .808}N/A & \multicolumn{1}{r}{O.O.T.} & \cellcolor[rgb]{ .816,  .808,  .808}N/A & \multicolumn{1}{r}{O.O.T.} & \cellcolor[rgb]{ .816,  .808,  .808}N/A & \multicolumn{1}{r}{O.O.T.} & \cellcolor[rgb]{ .816,  .808,  .808}N/A \\
    soc-flickr \citep{rossi2014pmc-www} & \multicolumn{1}{c|}{\texttt{FLKR}} & \multicolumn{1}{r}{513,969} & \multicolumn{1}{r|}{3,190,452} & \multicolumn{1}{r}{12,645.3} & \multicolumn{1}{r}{O.O.T.} & \multicolumn{1}{r}{O.O.T.} & \cellcolor[rgb]{ .816,  .808,  .808}N/A & \multicolumn{1}{r}{O.O.T.} & \cellcolor[rgb]{ .816,  .808,  .808}N/A & \multicolumn{1}{r}{O.O.T.} & \cellcolor[rgb]{ .816,  .808,  .808}N/A & \multicolumn{1}{r}{O.O.T.} & \cellcolor[rgb]{ .816,  .808,  .808}N/A & \multicolumn{1}{r}{O.O.T.} & \cellcolor[rgb]{ .816,  .808,  .808}N/A \\
    soc-lastfm \citep{konstas2009social} & \multicolumn{1}{c|}{\texttt{LSFM}} & \multicolumn{1}{r}{1,191,805} & \multicolumn{1}{r|}{4,519,330} & \multicolumn{1}{r}{45,882.3} & \multicolumn{1}{r}{O.O.T.} & \multicolumn{1}{r}{O.O.T.} & \cellcolor[rgb]{ .816,  .808,  .808}N/A & \multicolumn{1}{r}{O.O.T.} & \cellcolor[rgb]{ .816,  .808,  .808}N/A & \multicolumn{1}{r}{O.O.T.} & \cellcolor[rgb]{ .816,  .808,  .808}N/A & \multicolumn{1}{r}{O.O.T.} & \cellcolor[rgb]{ .816,  .808,  .808}N/A & \multicolumn{1}{r}{O.O.T.} & \cellcolor[rgb]{ .816,  .808,  .808}N/A \bigstrut[b]\\
    \hline
    \hline
    \multicolumn{4}{c|}{Average Speedup} & -     & -     & -     & 26.7 & -     & 1.5   & -     & 6.0   & -     & 1.1   & -     & 4.4 \bigstrut\\
    \hline
    \end{tabular}%
    }
	\end{center}
\end{table*}
\endgroup

\begingroup
\setlength{\tabcolsep}{3pt}
\renewcommand{\arraystretch}{0.7}
\begin{table*}[t!]
	\begin{center}
		\caption{\uline{Q1 : Speed of \textsc{BiFiPeel}} \& \uline{Q2: Contribution of each component.}
        We report the running time (in seconds) of different algorithms for distance-decaying core decomposition with the DDF $f = f^{\mathrm{exp}}_{2}$ (i.e., $f(\ell) = 2^{-(\ell-1)}$).
        The Init. column reports the time used for the initial $f$-degree computation (shared by both Naive and \ours).
        An algorithm is marked as O.O.T. (out of time) if it did not terminate within 72 hours (259,200 seconds).
        Note that certain values exceeding this limit are still reported and are marked in red.
        We also report the speedup (SU) of \ours (i.e., Naive / \ours) and each component (e.g., No GF / \ours).
        The proposed algorithm \ours was significantly faster than the naive peeling algorithm, and each component in \ours appeared clearly helpful in improving the speed.}
		\label{tab:time_exp_2}
			\resizebox{\linewidth}{!}{%
        \begin{tabular}{cccc|cccr|crcrcrcr}
    \hline
    \multirow{2}[2]{*}{Dataset} & \multicolumn{1}{c|}{\multirow{2}[2]{*}{Abbr.}} & \multicolumn{1}{r}{\multirow{2}[2]{*}{$|V|$}} & \multicolumn{1}{r|}{\multirow{2}[2]{*}{$|E|$}} & \multicolumn{4}{c|}{\textbf{Q1}} & \multicolumn{8}{c}{\textbf{Q2}} \bigstrut[t]\\
          & \multicolumn{1}{c|}{} &       &       & \multicolumn{1}{r}{Init.} & \multicolumn{1}{r}{Naive} & \multicolumn{1}{r}{\ours} & \cellcolor[rgb]{ .816,  .808,  .808}SU & \multicolumn{1}{r}{No GF} & \cellcolor[rgb]{ .816,  .808,  .808}SU & \multicolumn{1}{r}{No LF} & \cellcolor[rgb]{ .816,  .808,  .808}SU & \multicolumn{1}{r}{No FB} & \cellcolor[rgb]{ .816,  .808,  .808}SU & \multicolumn{1}{r}{No PR} & \cellcolor[rgb]{ .816,  .808,  .808}SU \bigstrut[b]\\
    \hline
    \hline
    web-polblogs \citep{adamic2005political} & \multicolumn{1}{c|}{\texttt{PBLG}} & \multicolumn{1}{r}{643} & \multicolumn{1}{r|}{2,280} & \multicolumn{1}{r}{0.001} & \multicolumn{1}{r}{0.113} & \multicolumn{1}{r}{0.071} & \cellcolor[rgb]{ .816,  .808,  .808}1.6 & \multicolumn{1}{r}{0.092} & \cellcolor[rgb]{ .816,  .808,  .808}1.3 & \multicolumn{1}{r}{0.075} & \cellcolor[rgb]{ .816,  .808,  .808}1.1 & \multicolumn{1}{r}{0.235} & \cellcolor[rgb]{ .816,  .808,  .808}3.3 & \multicolumn{1}{r}{0.204} & \cellcolor[rgb]{ .816,  .808,  .808}2.9 \bigstrut[t]\\
    web-google \citep{leskovec2009community} & \multicolumn{1}{c|}{\texttt{GGLE}} & \multicolumn{1}{r}{1,299} & \multicolumn{1}{r|}{2,773} & \multicolumn{1}{r}{0.003} & \multicolumn{1}{r}{0.306} & \multicolumn{1}{r}{0.231} & \cellcolor[rgb]{ .816,  .808,  .808}1.3 & \multicolumn{1}{r}{0.356} & \cellcolor[rgb]{ .816,  .808,  .808}1.5 & \multicolumn{1}{r}{0.332} & \cellcolor[rgb]{ .816,  .808,  .808}1.4 & \multicolumn{1}{r}{0.384} & \cellcolor[rgb]{ .816,  .808,  .808}1.7 & \multicolumn{1}{r}{0.349} & \cellcolor[rgb]{ .816,  .808,  .808}1.5 \\
    soc-wiki-Vote \citep{leskovec2010signed} & \multicolumn{1}{c|}{\texttt{WKVT}} & \multicolumn{1}{r}{889} & \multicolumn{1}{r|}{2,914} & \multicolumn{1}{r}{0.003} & \multicolumn{1}{r}{0.498} & \multicolumn{1}{r}{0.247} & \cellcolor[rgb]{ .816,  .808,  .808}2.0 & \multicolumn{1}{r}{0.317} & \cellcolor[rgb]{ .816,  .808,  .808}1.3 & \multicolumn{1}{r}{0.303} & \cellcolor[rgb]{ .816,  .808,  .808}1.2 & \multicolumn{1}{r}{0.459} & \cellcolor[rgb]{ .816,  .808,  .808}1.9 & \multicolumn{1}{r}{0.389} & \cellcolor[rgb]{ .816,  .808,  .808}1.6 \\
    web-edu \citep{gleich2004fast} & \multicolumn{1}{c|}{\texttt{WEDU}} & \multicolumn{1}{r}{3,031} & \multicolumn{1}{r|}{6,474} & \multicolumn{1}{r}{0.012} & \multicolumn{1}{r}{0.914} & \multicolumn{1}{r}{0.313} & \cellcolor[rgb]{ .816,  .808,  .808}2.9 & \multicolumn{1}{r}{0.512} & \cellcolor[rgb]{ .816,  .808,  .808}1.6 & \multicolumn{1}{r}{0.312} & \cellcolor[rgb]{ .816,  .808,  .808}1.0 & \multicolumn{1}{r}{1.754} & \cellcolor[rgb]{ .816,  .808,  .808}5.6 & \multicolumn{1}{r}{0.827} & \cellcolor[rgb]{ .816,  .808,  .808}2.6 \\
    web-BerkStan \citep{rossi2015network} & \multicolumn{1}{c|}{\texttt{BKST}} & \multicolumn{1}{r}{12,305} & \multicolumn{1}{r|}{19,500} & \multicolumn{1}{r}{0.268} & \multicolumn{1}{r}{560.6} & \multicolumn{1}{r}{28.822} & \cellcolor[rgb]{ .816,  .808,  .808}19.5 & \multicolumn{1}{r}{45.211} & \cellcolor[rgb]{ .816,  .808,  .808}1.6 & \multicolumn{1}{r}{68.017} & \cellcolor[rgb]{ .816,  .808,  .808}2.4 & \multicolumn{1}{r}{32.754} & \cellcolor[rgb]{ .816,  .808,  .808}1.1 & \multicolumn{1}{r}{67.239} & \cellcolor[rgb]{ .816,  .808,  .808}2.3 \\
    web-webbase-2001 \citep{boldi2004ubicrawler} & \multicolumn{1}{c|}{\texttt{WBBS}} & \multicolumn{1}{r}{16,062} & \multicolumn{1}{r|}{25,593} & \multicolumn{1}{r}{0.359} & \multicolumn{1}{r}{189.2} & \multicolumn{1}{r}{23.977} & \cellcolor[rgb]{ .816,  .808,  .808}7.9 & \multicolumn{1}{r}{42.828} & \cellcolor[rgb]{ .816,  .808,  .808}1.8 & \multicolumn{1}{r}{33.554} & \cellcolor[rgb]{ .816,  .808,  .808}1.4 & \multicolumn{1}{r}{47.606} & \cellcolor[rgb]{ .816,  .808,  .808}2.0 & \multicolumn{1}{r}{49.106} & \cellcolor[rgb]{ .816,  .808,  .808}2.0 \\
    web-spam \citep{castillo2008web} & \multicolumn{1}{c|}{\texttt{SPAM}} & \multicolumn{1}{r}{4,767} & \multicolumn{1}{r|}{37,375} & \multicolumn{1}{r}{0.196} & \multicolumn{1}{r}{186.1} & \multicolumn{1}{r}{13.223} & \cellcolor[rgb]{ .816,  .808,  .808}14.1 & \multicolumn{1}{r}{16.681} & \cellcolor[rgb]{ .816,  .808,  .808}1.3 & \multicolumn{1}{r}{36.046} & \cellcolor[rgb]{ .816,  .808,  .808}2.7 & \multicolumn{1}{r}{57.736} & \cellcolor[rgb]{ .816,  .808,  .808}4.4 & \multicolumn{1}{r}{35.626} & \cellcolor[rgb]{ .816,  .808,  .808}2.7 \\
    web-indochina-2004 \citep{boldi2004ubicrawler} & \multicolumn{1}{c|}{\texttt{IDCN}} & \multicolumn{1}{r}{11,358} & \multicolumn{1}{r|}{47,606} & \multicolumn{1}{r}{0.386} & \multicolumn{1}{r}{86.649} & \multicolumn{1}{r}{10.355} & \cellcolor[rgb]{ .816,  .808,  .808}8.4 & \multicolumn{1}{r}{15.853} & \cellcolor[rgb]{ .816,  .808,  .808}1.5 & \multicolumn{1}{r}{10.793} & \cellcolor[rgb]{ .816,  .808,  .808}1.0 & \multicolumn{1}{r}{41.111} & \cellcolor[rgb]{ .816,  .808,  .808}4.0 & \multicolumn{1}{r}{41.027} & \cellcolor[rgb]{ .816,  .808,  .808}4.0 \\
    ca-CondMat \citep{rossi2015network}  & \multicolumn{1}{c|}{\texttt{CDMT}} & \multicolumn{1}{r}{21,363} & \multicolumn{1}{r|}{91,286} & \multicolumn{1}{r}{2.435} & \multicolumn{1}{r}{9,195.1} & \multicolumn{1}{r}{152.4} & \cellcolor[rgb]{ .816,  .808,  .808}60.3 & \multicolumn{1}{r}{305.0} & \cellcolor[rgb]{ .816,  .808,  .808}2.0 & \multicolumn{1}{r}{1,411.4} & \cellcolor[rgb]{ .816,  .808,  .808}9.3 & \multicolumn{1}{r}{270.3} & \cellcolor[rgb]{ .816,  .808,  .808}1.8 & \multicolumn{1}{r}{257.0} & \cellcolor[rgb]{ .816,  .808,  .808}1.7 \\
    soc-epinions \citep{richardson2003trust} & \multicolumn{1}{c|}{\texttt{EPNN}} & \multicolumn{1}{r}{26,588} & \multicolumn{1}{r|}{100,120} & \multicolumn{1}{r}{3.575} & \multicolumn{1}{r}{18,324.2} & \multicolumn{1}{r}{228.3} & \cellcolor[rgb]{ .816,  .808,  .808}80.2 & \multicolumn{1}{r}{398.8} & \cellcolor[rgb]{ .816,  .808,  .808}1.7 & \multicolumn{1}{r}{1,829.4} & \cellcolor[rgb]{ .816,  .808,  .808}8.0 & \multicolumn{1}{r}{608.4} & \cellcolor[rgb]{ .816,  .808,  .808}2.7 & \multicolumn{1}{r}{364.6} & \cellcolor[rgb]{ .816,  .808,  .808}1.6 \\
    ca-HepPh \citep{rossi2015network} & \multicolumn{1}{c|}{\texttt{HPPH}} & \multicolumn{1}{r}{11,203} & \multicolumn{1}{r|}{117,618} & \multicolumn{1}{r}{1.405} & \multicolumn{1}{r}{3,000.6} & \multicolumn{1}{r}{93.5} & \cellcolor[rgb]{ .816,  .808,  .808}32.1 & \multicolumn{1}{r}{147.4} & \cellcolor[rgb]{ .816,  .808,  .808}1.6 & \multicolumn{1}{r}{475.8} & \cellcolor[rgb]{ .816,  .808,  .808}5.1 & \multicolumn{1}{r}{222.8} & \cellcolor[rgb]{ .816,  .808,  .808}2.4 & \multicolumn{1}{r}{181.8} & \cellcolor[rgb]{ .816,  .808,  .808}1.9 \\
    ca-AstroPh \citep{rossi2015network} & \multicolumn{1}{c|}{\texttt{ASPH}} & \multicolumn{1}{r}{17,903} & \multicolumn{1}{r|}{196,972} & \multicolumn{1}{r}{4.696} & \multicolumn{1}{r}{13,930.1} & \multicolumn{1}{r}{215.8} & \cellcolor[rgb]{ .816,  .808,  .808}64.5 & \multicolumn{1}{r}{367.3} & \cellcolor[rgb]{ .816,  .808,  .808}1.7 & \multicolumn{1}{r}{1,982.1} & \cellcolor[rgb]{ .816,  .808,  .808}9.2 & \multicolumn{1}{r}{745.8} & \cellcolor[rgb]{ .816,  .808,  .808}3.5 & \multicolumn{1}{r}{709.1} & \cellcolor[rgb]{ .816,  .808,  .808}3.3 \\
    soc-brightkite \citep{cho2011friendship} & \multicolumn{1}{c|}{\texttt{BRKT}} & \multicolumn{1}{r}{56,739} & \multicolumn{1}{r|}{212,945} & \multicolumn{1}{r}{24.9} & \multicolumn{1}{r}{\textcolor[rgb]{1,0,0}{278,215.0}} & \multicolumn{1}{r}{1,178.1} & \cellcolor[rgb]{ .816,  .808,  .808}236.2 & \multicolumn{1}{r}{2,297.1} & \cellcolor[rgb]{ .816,  .808,  .808}1.9 & \multicolumn{1}{r}{33,273.7} & \cellcolor[rgb]{ .816,  .808,  .808}28.2 & \multicolumn{1}{r}{2,576.8} & \cellcolor[rgb]{ .816,  .808,  .808}2.2 & \multicolumn{1}{r}{3,017.4} & \cellcolor[rgb]{ .816,  .808,  .808}2.6 \\
    soc-douban \citep{zafarani2014users} & \multicolumn{1}{c|}{\texttt{DOBN}} & \multicolumn{1}{r}{154,908} & \multicolumn{1}{r|}{327,162} & \multicolumn{1}{r}{222.9} & \multicolumn{1}{r}{O.O.T.} & \multicolumn{1}{r}{3,347.8} & \cellcolor[rgb]{ .816,  .808,  .808}N/A & \multicolumn{1}{r}{7,428.0} & \cellcolor[rgb]{ .816,  .808,  .808}2.2 & \multicolumn{1}{r}{135,750.2} & \cellcolor[rgb]{ .816,  .808,  .808}40.5 & \multicolumn{1}{r}{10,715.6} & \cellcolor[rgb]{ .816,  .808,  .808}3.2 & \multicolumn{1}{r}{11,278.4} & \cellcolor[rgb]{ .816,  .808,  .808}3.4 \\
    web-sk-2005 \citep{boldi2004ubicrawler} & \multicolumn{1}{c|}{\texttt{WBSK}} & \multicolumn{1}{r}{121,422} & \multicolumn{1}{r|}{334,419} & \multicolumn{1}{r}{81.7} & \multicolumn{1}{r}{O.O.T.} & \multicolumn{1}{r}{5,908.7} & \cellcolor[rgb]{ .816,  .808,  .808}N/A & \multicolumn{1}{r}{8,860.5} & \cellcolor[rgb]{ .816,  .808,  .808}1.5 & \multicolumn{1}{r}{240,343.1} & \cellcolor[rgb]{ .816,  .808,  .808}40.7 & \multicolumn{1}{r}{6,599.4} & \cellcolor[rgb]{ .816,  .808,  .808}1.1 & \multicolumn{1}{r}{30,264.3} & \cellcolor[rgb]{ .816,  .808,  .808}5.1 \\
    soc-slashdot \citep{leskovec2009community} & \multicolumn{1}{c|}{\texttt{SLDT}} & \multicolumn{1}{r}{70,068} & \multicolumn{1}{r|}{358,647} & \multicolumn{1}{r}{85.7} & \multicolumn{1}{r}{O.O.T.} & \multicolumn{1}{r}{1,760.6} & \cellcolor[rgb]{ .816,  .808,  .808}N/A & \multicolumn{1}{r}{3,584.3} & \cellcolor[rgb]{ .816,  .808,  .808}2.0 & \multicolumn{1}{r}{73,399.7} & \cellcolor[rgb]{ .816,  .808,  .808}41.7 & \multicolumn{1}{r}{14,166.7} & \cellcolor[rgb]{ .816,  .808,  .808}8.0 & \multicolumn{1}{r}{6,184.3} & \cellcolor[rgb]{ .816,  .808,  .808}3.5 \\
    soc-Slashdot0811 \citep{rossi2015network} & \multicolumn{1}{c|}{\texttt{S811}} & \multicolumn{1}{r}{77,360} & \multicolumn{1}{r|}{469,180} & \multicolumn{1}{r}{153.9} & \multicolumn{1}{r}{O.O.T.} & \multicolumn{1}{r}{2,291.1} & \cellcolor[rgb]{ .816,  .808,  .808}N/A & \multicolumn{1}{r}{4,637.8} & \cellcolor[rgb]{ .816,  .808,  .808}2.0 & \multicolumn{1}{r}{119,810.9} & \cellcolor[rgb]{ .816,  .808,  .808}52.3 & \multicolumn{1}{r}{28,908.0} & \cellcolor[rgb]{ .816,  .808,  .808}12.6 & \multicolumn{1}{r}{8,759.7} & \cellcolor[rgb]{ .816,  .808,  .808}3.8 \\
    ca-dblp-2010 \citep{BoVWFI} & \multicolumn{1}{c|}{\texttt{DBLP}} & \multicolumn{1}{r}{226,413} & \multicolumn{1}{r|}{716,460} & \multicolumn{1}{r}{841.2} & \multicolumn{1}{r}{O.O.T.} & \multicolumn{1}{r}{23,454.7} & \cellcolor[rgb]{ .816,  .808,  .808}N/A & \multicolumn{1}{r}{57,384.3} & \cellcolor[rgb]{ .816,  .808,  .808}2.4 & \multicolumn{1}{r}{\textcolor[rgb]{1,0,0}{2,371,712.2}} & \cellcolor[rgb]{ .816,  .808,  .808}101.1 & \multicolumn{1}{r}{30,766.8} & \cellcolor[rgb]{ .816,  .808,  .808}1.3 & \multicolumn{1}{r}{80,471.3} & \cellcolor[rgb]{ .816,  .808,  .808}3.4 \\
    soc-gowalla \citep{cho2011friendship} & \multicolumn{1}{c|}{\texttt{GWLL}} & \multicolumn{1}{r}{196,591} & \multicolumn{1}{r|}{950,327} & \multicolumn{1}{r}{1,230.6} & \multicolumn{1}{r}{O.O.T.} & \multicolumn{1}{r}{26,547.0} & \cellcolor[rgb]{ .816,  .808,  .808}N/A & \multicolumn{1}{r}{44,855.9} & \cellcolor[rgb]{ .816,  .808,  .808}1.7 & \multicolumn{1}{r}{O.O.T.} & \cellcolor[rgb]{ .816,  .808,  .808}N/A & \multicolumn{1}{r}{227,571.0} & \cellcolor[rgb]{ .816,  .808,  .808}8.6 & \multicolumn{1}{r}{117,334.2} & \cellcolor[rgb]{ .816,  .808,  .808}4.4 \\
    soc-delicious \citep{zafarani2014users} & \multicolumn{1}{c|}{\texttt{DLCS}} & \multicolumn{1}{r}{536,108} & \multicolumn{1}{r|}{1,365,961} & \multicolumn{1}{r}{5,579.6} & \multicolumn{1}{r}{O.O.T.} & \multicolumn{1}{r}{99,093.7} & \cellcolor[rgb]{ .816,  .808,  .808}N/A & \multicolumn{1}{r}{225,349.9} & \cellcolor[rgb]{ .816,  .808,  .808}2.3 & \multicolumn{1}{r}{O.O.T.} & \cellcolor[rgb]{ .816,  .808,  .808}N/A & \multicolumn{1}{r}{\textcolor[rgb]{1,0,0}{355,510.7}} & \cellcolor[rgb]{ .816,  .808,  .808}3.6 & \multicolumn{1}{r}{323,285.8} & \cellcolor[rgb]{ .816,  .808,  .808}3.3 \\
    soc-youtube \citep{mislove-2007-socialnetworks} & \multicolumn{1}{c|}{\texttt{YOTB}} & \multicolumn{1}{r}{495,957} & \multicolumn{1}{r|}{1,936,748} & \multicolumn{1}{r}{7,967.4} & \multicolumn{1}{r}{O.O.T.} & \multicolumn{1}{r}{\textcolor[rgb]{1,0,0}{411,818.3}} & \cellcolor[rgb]{ .816,  .808,  .808}N/A & \multicolumn{1}{r}{\textcolor[rgb]{1,0,0}{857,194.2}} & \cellcolor[rgb]{ .816,  .808,  .808}2.1 & \multicolumn{1}{r}{O.O.T.} & \cellcolor[rgb]{ .816,  .808,  .808}N/A & \multicolumn{1}{r}{O.O.T.} & \cellcolor[rgb]{ .816,  .808,  .808}N/A & \multicolumn{1}{r}{O.O.T.} & \cellcolor[rgb]{ .816,  .808,  .808}N/A \\
    soc-flickr \citep{rossi2014pmc-www} & \multicolumn{1}{c|}{\texttt{FLKR}} & \multicolumn{1}{r}{513,969} & \multicolumn{1}{r|}{3,190,452} & \multicolumn{1}{r}{12,658.6} & \multicolumn{1}{r}{O.O.T.} & \multicolumn{1}{r}{148,678.5} & \cellcolor[rgb]{ .816,  .808,  .808}N/A & \multicolumn{1}{r}{\textcolor[rgb]{1,0,0}{336,691.4}} & \cellcolor[rgb]{ .816,  .808,  .808}2.3 & \multicolumn{1}{r}{O.O.T.} & \cellcolor[rgb]{ .816,  .808,  .808}N/A & \multicolumn{1}{r}{O.O.T.} & \cellcolor[rgb]{ .816,  .808,  .808}N/A & \multicolumn{1}{r}{O.O.T.} & \cellcolor[rgb]{ .816,  .808,  .808}N/A \\
    soc-lastfm \citep{konstas2009social} & \multicolumn{1}{c|}{\texttt{LSFM}} & \multicolumn{1}{r}{1,191,805} & \multicolumn{1}{r|}{4,519,330} & \multicolumn{1}{r}{45,919.7} & \multicolumn{1}{r}{O.O.T.} & \multicolumn{1}{r}{O.O.T.} & \cellcolor[rgb]{ .816,  .808,  .808}N/A & \multicolumn{1}{r}{O.O.T.} & \cellcolor[rgb]{ .816,  .808,  .808}N/A & \multicolumn{1}{r}{O.O.T.} & \cellcolor[rgb]{ .816,  .808,  .808}N/A & \multicolumn{1}{r}{O.O.T.} & \cellcolor[rgb]{ .816,  .808,  .808}N/A & \multicolumn{1}{r}{O.O.T.} & \cellcolor[rgb]{ .816,  .808,  .808}N/A \bigstrut[b]\\
    \hline
    \hline
    \multicolumn{4}{c|}{Average Speedup} & -     & -     & -     & 40.8  & -     & 1.8   & -     & 19.4  & -     & 3.7   & -     & 2.9 \bigstrut\\
    \hline
    \end{tabular}%
    }
	\end{center}
\end{table*}
\endgroup

\begingroup
\setlength{\tabcolsep}{3pt}
\renewcommand{\arraystretch}{0.7}
\begin{table*}[t!]
	\begin{center}
		\caption{\uline{Q1 : Speed of \textsc{BiFiPeel}} \& \uline{Q2: Contribution of each component.}
        We report the running time (in seconds) of different algorithms for distance-decaying core decomposition with the DDF $f = f^{\mathrm{exp}}_{5}$ (i.e., $f(\ell) = 5^{-(\ell-1)}$).
        The Init. column reports the time used for the initial $f$-degree computation (shared by both Naive and \ours).
        An algorithm is marked as O.O.T. (out of time) if it did not terminate within 72 hours (259,200 seconds).
        Note that certain values exceeding this limit are still reported and are marked in red.
        We also report the speedup (SU) of \ours (i.e., Naive / \ours) and each component (e.g., No GF / \ours).
        The proposed algorithm \ours was significantly faster than the naive peeling algorithm, and each component in \ours appeared clearly helpful in improving the speed.}
		\label{tab:time_exp_5}
			\resizebox{\linewidth}{!}{%
    \begin{tabular}{cccc|cccr|crcrcrcr}
    \hline
    \multirow{2}[2]{*}{Dataset} & \multicolumn{1}{c|}{\multirow{2}[2]{*}{Abbr.}} & \multicolumn{1}{r}{\multirow{2}[2]{*}{$|V|$}} & \multicolumn{1}{r|}{\multirow{2}[2]{*}{$|E|$}} & \multicolumn{4}{c|}{\textbf{Q1}} & \multicolumn{8}{c}{\textbf{Q2}} \bigstrut[t]\\
          & \multicolumn{1}{c|}{} &       &       & \multicolumn{1}{r}{Init.} & \multicolumn{1}{r}{Naive} & \multicolumn{1}{r}{\ours} & \cellcolor[rgb]{ .816,  .808,  .808}SU & \multicolumn{1}{r}{No GF} & \cellcolor[rgb]{ .816,  .808,  .808}SU & \multicolumn{1}{r}{No LF} & \cellcolor[rgb]{ .816,  .808,  .808}SU & \multicolumn{1}{r}{No FB} & \cellcolor[rgb]{ .816,  .808,  .808}SU & \multicolumn{1}{r}{No PR} & \cellcolor[rgb]{ .816,  .808,  .808}SU \bigstrut[b]\\
    \hline
    \hline
    web-polblogs \citep{adamic2005political} & \multicolumn{1}{c|}{\texttt{PBLG}} & \multicolumn{1}{r}{643} & \multicolumn{1}{r|}{2,280} & \multicolumn{1}{r}{0.001} & \multicolumn{1}{r}{0.188} & \multicolumn{1}{r}{0.176} & \cellcolor[rgb]{ .816,  .808,  .808}1.1 & \multicolumn{1}{r}{0.175} & \cellcolor[rgb]{ .816,  .808,  .808}1.0 & \multicolumn{1}{r}{0.176} & \cellcolor[rgb]{ .816,  .808,  .808}1.0 & \multicolumn{1}{r}{0.251} & \cellcolor[rgb]{ .816,  .808,  .808}1.4 & \multicolumn{1}{r}{0.415} & \cellcolor[rgb]{ .816,  .808,  .808}2.4 \bigstrut[t]\\
    web-google \citep{leskovec2009community} & \multicolumn{1}{c|}{\texttt{GGLE}} & \multicolumn{1}{r}{1,299} & \multicolumn{1}{r|}{2,773} & \multicolumn{1}{r}{0.003} & \multicolumn{1}{r}{0.627} & \multicolumn{1}{r}{0.314} & \cellcolor[rgb]{ .816,  .808,  .808}2.0 & \multicolumn{1}{r}{0.511} & \cellcolor[rgb]{ .816,  .808,  .808}1.6 & \multicolumn{1}{r}{0.340} & \cellcolor[rgb]{ .816,  .808,  .808}1.1 & \multicolumn{1}{r}{0.434} & \cellcolor[rgb]{ .816,  .808,  .808}1.4 & \multicolumn{1}{r}{0.426} & \cellcolor[rgb]{ .816,  .808,  .808}1.4 \\
    soc-wiki-Vote \citep{leskovec2010signed} & \multicolumn{1}{c|}{\texttt{WKVT}} & \multicolumn{1}{r}{889} & \multicolumn{1}{r|}{2,914} & \multicolumn{1}{r}{0.003} & \multicolumn{1}{r}{0.612} & \multicolumn{1}{r}{0.387} & \cellcolor[rgb]{ .816,  .808,  .808}1.6 & \multicolumn{1}{r}{0.439} & \cellcolor[rgb]{ .816,  .808,  .808}1.1 & \multicolumn{1}{r}{0.497} & \cellcolor[rgb]{ .816,  .808,  .808}1.3 & \multicolumn{1}{r}{0.467} & \cellcolor[rgb]{ .816,  .808,  .808}1.2 & \multicolumn{1}{r}{0.726} & \cellcolor[rgb]{ .816,  .808,  .808}1.9 \\
    web-edu \citep{gleich2004fast} & \multicolumn{1}{c|}{\texttt{WEDU}} & \multicolumn{1}{r}{3,031} & \multicolumn{1}{r|}{6,474} & \multicolumn{1}{r}{0.013} & \multicolumn{1}{r}{1.657} & \multicolumn{1}{r}{0.476} & \cellcolor[rgb]{ .816,  .808,  .808}3.5 & \multicolumn{1}{r}{0.835} & \cellcolor[rgb]{ .816,  .808,  .808}1.8 & \multicolumn{1}{r}{0.490} & \cellcolor[rgb]{ .816,  .808,  .808}1.0 & \multicolumn{1}{r}{1.801} & \cellcolor[rgb]{ .816,  .808,  .808}3.8 & \multicolumn{1}{r}{1.092} & \cellcolor[rgb]{ .816,  .808,  .808}2.3 \\
    web-BerkStan \citep{rossi2015network} & \multicolumn{1}{c|}{\texttt{BKST}} & \multicolumn{1}{r}{12,305} & \multicolumn{1}{r|}{19,500} & \multicolumn{1}{r}{0.270} & \multicolumn{1}{r}{775.9} & \multicolumn{1}{r}{37.949} & \cellcolor[rgb]{ .816,  .808,  .808}20.4 & \multicolumn{1}{r}{52.301} & \cellcolor[rgb]{ .816,  .808,  .808}1.4 & \multicolumn{1}{r}{63.134} & \cellcolor[rgb]{ .816,  .808,  .808}1.7 & \multicolumn{1}{r}{40.030} & \cellcolor[rgb]{ .816,  .808,  .808}1.1 & \multicolumn{1}{r}{158.5} & \cellcolor[rgb]{ .816,  .808,  .808}4.2 \\
    web-webbase-2001 \citep{boldi2004ubicrawler} & \multicolumn{1}{c|}{\texttt{WBBS}} & \multicolumn{1}{r}{16,062} & \multicolumn{1}{r|}{25,593} & \multicolumn{1}{r}{0.385} & \multicolumn{1}{r}{413.2} & \multicolumn{1}{r}{31.073} & \cellcolor[rgb]{ .816,  .808,  .808}13.3 & \multicolumn{1}{r}{53.376} & \cellcolor[rgb]{ .816,  .808,  .808}1.7 & \multicolumn{1}{r}{44.812} & \cellcolor[rgb]{ .816,  .808,  .808}1.4 & \multicolumn{1}{r}{47.440} & \cellcolor[rgb]{ .816,  .808,  .808}1.5 & \multicolumn{1}{r}{52.262} & \cellcolor[rgb]{ .816,  .808,  .808}1.7 \\
    web-spam \citep{castillo2008web} & \multicolumn{1}{c|}{\texttt{SPAM}} & \multicolumn{1}{r}{4,767} & \multicolumn{1}{r|}{37,375} & \multicolumn{1}{r}{0.196} & \multicolumn{1}{r}{319.4} & \multicolumn{1}{r}{34.097} & \cellcolor[rgb]{ .816,  .808,  .808}9.4 & \multicolumn{1}{r}{33.965} & \cellcolor[rgb]{ .816,  .808,  .808}1.0 & \multicolumn{1}{r}{68.420} & \cellcolor[rgb]{ .816,  .808,  .808}2.0 & \multicolumn{1}{r}{60.733} & \cellcolor[rgb]{ .816,  .808,  .808}1.8 & \multicolumn{1}{r}{185.3} & \cellcolor[rgb]{ .816,  .808,  .808}5.4 \\
    web-indochina-2004 \citep{boldi2004ubicrawler} & \multicolumn{1}{c|}{\texttt{IDCN}} & \multicolumn{1}{r}{11,358} & \multicolumn{1}{r|}{47,606} & \multicolumn{1}{r}{0.388} & \multicolumn{1}{r}{308.8} & \multicolumn{1}{r}{28.554} & \cellcolor[rgb]{ .816,  .808,  .808}10.8 & \multicolumn{1}{r}{48.155} & \cellcolor[rgb]{ .816,  .808,  .808}1.7 & \multicolumn{1}{r}{28.305} & \cellcolor[rgb]{ .816,  .808,  .808}1.0 & \multicolumn{1}{r}{41.387} & \cellcolor[rgb]{ .816,  .808,  .808}1.4 & \multicolumn{1}{r}{46.119} & \cellcolor[rgb]{ .816,  .808,  .808}1.6 \\
    ca-CondMat \citep{rossi2015network}  & \multicolumn{1}{c|}{\texttt{CDMT}} & \multicolumn{1}{r}{21,363} & \multicolumn{1}{r|}{91,286} & \multicolumn{1}{r}{2.456} & \multicolumn{1}{r}{16,724.1} & \multicolumn{1}{r}{248.9} & \cellcolor[rgb]{ .816,  .808,  .808}67.2 & \multicolumn{1}{r}{424.6} & \cellcolor[rgb]{ .816,  .808,  .808}1.7 & \multicolumn{1}{r}{2,362.8} & \cellcolor[rgb]{ .816,  .808,  .808}9.5 & \multicolumn{1}{r}{267.0} & \cellcolor[rgb]{ .816,  .808,  .808}1.1 & \multicolumn{1}{r}{491.3} & \cellcolor[rgb]{ .816,  .808,  .808}2.0 \\
    soc-epinions \citep{richardson2003trust} & \multicolumn{1}{c|}{\texttt{EPNN}} & \multicolumn{1}{r}{26,588} & \multicolumn{1}{r|}{100,120} & \multicolumn{1}{r}{3.642} & \multicolumn{1}{r}{28,906.5} & \multicolumn{1}{r}{419.3} & \cellcolor[rgb]{ .816,  .808,  .808}68.9 & \multicolumn{1}{r}{603.7} & \cellcolor[rgb]{ .816,  .808,  .808}1.4 & \multicolumn{1}{r}{3,472.3} & \cellcolor[rgb]{ .816,  .808,  .808}8.3 & \multicolumn{1}{r}{600.5} & \cellcolor[rgb]{ .816,  .808,  .808}1.4 & \multicolumn{1}{r}{1,101.1} & \cellcolor[rgb]{ .816,  .808,  .808}2.6 \\
    ca-HepPh \citep{rossi2015network} & \multicolumn{1}{c|}{\texttt{HPPH}} & \multicolumn{1}{r}{11,203} & \multicolumn{1}{r|}{117,618} & \multicolumn{1}{r}{1.410} & \multicolumn{1}{r}{5,700.9} & \multicolumn{1}{r}{201.2} & \cellcolor[rgb]{ .816,  .808,  .808}28.3 & \multicolumn{1}{r}{260.7} & \cellcolor[rgb]{ .816,  .808,  .808}1.3 & \multicolumn{1}{r}{781.6} & \cellcolor[rgb]{ .816,  .808,  .808}3.9 & \multicolumn{1}{r}{236.7} & \cellcolor[rgb]{ .816,  .808,  .808}1.2 & \multicolumn{1}{r}{890.0} & \cellcolor[rgb]{ .816,  .808,  .808}4.4 \\
    ca-AstroPh \citep{rossi2015network} & \multicolumn{1}{c|}{\texttt{ASPH}} & \multicolumn{1}{r}{17,903} & \multicolumn{1}{r|}{196,972} & \multicolumn{1}{r}{4.622} & \multicolumn{1}{r}{26,734.7} & \multicolumn{1}{r}{485.4} & \cellcolor[rgb]{ .816,  .808,  .808}55.1 & \multicolumn{1}{r}{731.9} & \cellcolor[rgb]{ .816,  .808,  .808}1.5 & \multicolumn{1}{r}{3,694.7} & \cellcolor[rgb]{ .816,  .808,  .808}7.6 & \multicolumn{1}{r}{785.8} & \cellcolor[rgb]{ .816,  .808,  .808}1.6 & \multicolumn{1}{r}{2,945.4} & \cellcolor[rgb]{ .816,  .808,  .808}6.1 \\
    soc-brightkite \citep{cho2011friendship} & \multicolumn{1}{c|}{\texttt{BRKT}} & \multicolumn{1}{r}{56,739} & \multicolumn{1}{r|}{212,945} & \multicolumn{1}{r}{24.8} & \multicolumn{1}{r}{\textcolor[rgb]{1,0,0}{404,836.0}} & \multicolumn{1}{r}{2,369.6} & \cellcolor[rgb]{ .816,  .808,  .808}170.8 & \multicolumn{1}{r}{3,682.7} & \cellcolor[rgb]{ .816,  .808,  .808}1.6 & \multicolumn{1}{r}{52,629.2} & \cellcolor[rgb]{ .816,  .808,  .808}22.2 & \multicolumn{1}{r}{2,961.2} & \cellcolor[rgb]{ .816,  .808,  .808}1.2 & \multicolumn{1}{r}{9,722.0} & \cellcolor[rgb]{ .816,  .808,  .808}4.1 \\
    soc-douban \citep{zafarani2014users} & \multicolumn{1}{c|}{\texttt{DOBN}} & \multicolumn{1}{r}{154,908} & \multicolumn{1}{r|}{327,162} & \multicolumn{1}{r}{223.5} & \multicolumn{1}{r}{O.O.T.} & \multicolumn{1}{r}{7,434.0} & \cellcolor[rgb]{ .816,  .808,  .808}N/A & \multicolumn{1}{r}{14,556.7} & \cellcolor[rgb]{ .816,  .808,  .808}2.0 & \multicolumn{1}{r}{\textcolor[rgb]{1,0,0}{601,094.6}} & \cellcolor[rgb]{ .816,  .808,  .808}80.9 & \multicolumn{1}{r}{11,989.3} & \cellcolor[rgb]{ .816,  .808,  .808}1.6 & \multicolumn{1}{r}{21,873.2} & \cellcolor[rgb]{ .816,  .808,  .808}2.9 \\
    web-sk-2005 \citep{boldi2004ubicrawler} & \multicolumn{1}{c|}{\texttt{WBSK}} & \multicolumn{1}{r}{121,422} & \multicolumn{1}{r|}{334,419} & \multicolumn{1}{r}{82.5} & \multicolumn{1}{r}{O.O.T.} & \multicolumn{1}{r}{15,639.6} & \cellcolor[rgb]{ .816,  .808,  .808}N/A & \multicolumn{1}{r}{20,378.2} & \cellcolor[rgb]{ .816,  .808,  .808}1.3 & \multicolumn{1}{r}{73,598.9} & \cellcolor[rgb]{ .816,  .808,  .808}4.7 & \multicolumn{1}{r}{15,818.6} & \cellcolor[rgb]{ .816,  .808,  .808}1.0 & \multicolumn{1}{r}{144,543.5} & \cellcolor[rgb]{ .816,  .808,  .808}9.2 \\
    soc-slashdot \citep{leskovec2009community} & \multicolumn{1}{c|}{\texttt{SLDT}} & \multicolumn{1}{r}{70,068} & \multicolumn{1}{r|}{358,647} & \multicolumn{1}{r}{86.3} & \multicolumn{1}{r}{O.O.T.} & \multicolumn{1}{r}{7,991.6} & \cellcolor[rgb]{ .816,  .808,  .808}N/A & \multicolumn{1}{r}{10,958.4} & \cellcolor[rgb]{ .816,  .808,  .808}1.4 & \multicolumn{1}{r}{225,496.6} & \cellcolor[rgb]{ .816,  .808,  .808}28.2 & \multicolumn{1}{r}{14,901.8} & \cellcolor[rgb]{ .816,  .808,  .808}1.9 & \multicolumn{1}{r}{62,604.7} & \cellcolor[rgb]{ .816,  .808,  .808}7.8 \\
    soc-Slashdot0811 \citep{rossi2015network} & \multicolumn{1}{c|}{\texttt{S811}} & \multicolumn{1}{r}{77,360} & \multicolumn{1}{r|}{469,180} & \multicolumn{1}{r}{154.4} & \multicolumn{1}{r}{O.O.T.} & \multicolumn{1}{r}{13,173.3} & \cellcolor[rgb]{ .816,  .808,  .808}N/A & \multicolumn{1}{r}{18,223.6} & \cellcolor[rgb]{ .816,  .808,  .808}1.4 & \multicolumn{1}{r}{\textcolor[rgb]{1,0,0}{453,224.2}} & \cellcolor[rgb]{ .816,  .808,  .808}34.4 & \multicolumn{1}{r}{30,143.1} & \cellcolor[rgb]{ .816,  .808,  .808}2.3 & \multicolumn{1}{r}{102,551.2} & \cellcolor[rgb]{ .816,  .808,  .808}7.8 \\
    ca-dblp-2010 \citep{BoVWFI} & \multicolumn{1}{c|}{\texttt{DBLP}} & \multicolumn{1}{r}{226,413} & \multicolumn{1}{r|}{716,460} & \multicolumn{1}{r}{846.5} & \multicolumn{1}{r}{O.O.T.} & \multicolumn{1}{r}{39,406.4} & \cellcolor[rgb]{ .816,  .808,  .808}N/A & \multicolumn{1}{r}{77,573.2} & \cellcolor[rgb]{ .816,  .808,  .808}2.0 & \multicolumn{1}{r}{O.O.T.} & \cellcolor[rgb]{ .816,  .808,  .808}N/A & \multicolumn{1}{r}{40,227.8} & \cellcolor[rgb]{ .816,  .808,  .808}1.0 & \multicolumn{1}{r}{184,405.1} & \cellcolor[rgb]{ .816,  .808,  .808}4.7 \\
    soc-gowalla \citep{cho2011friendship} & \multicolumn{1}{c|}{\texttt{GWLL}} & \multicolumn{1}{r}{196,591} & \multicolumn{1}{r|}{950,327} & \multicolumn{1}{r}{1,237.1} & \multicolumn{1}{r}{O.O.T.} & \multicolumn{1}{r}{110,142.2} & \cellcolor[rgb]{ .816,  .808,  .808}N/A & \multicolumn{1}{r}{140,521.7} & \cellcolor[rgb]{ .816,  .808,  .808}1.3 & \multicolumn{1}{r}{O.O.T.} & \cellcolor[rgb]{ .816,  .808,  .808}N/A & \multicolumn{1}{r}{150,506.7} & \cellcolor[rgb]{ .816,  .808,  .808}1.4 & \multicolumn{1}{r}{\textcolor[rgb]{1,0,0}{724,347.2}} & \cellcolor[rgb]{ .816,  .808,  .808}6.6 \\
    soc-delicious \citep{zafarani2014users} & \multicolumn{1}{c|}{\texttt{DLCS}} & \multicolumn{1}{r}{536,108} & \multicolumn{1}{r|}{1,365,961} & \multicolumn{1}{r}{5,603.2} & \multicolumn{1}{r}{O.O.T.} & \multicolumn{1}{r}{217,898.5} & \cellcolor[rgb]{ .816,  .808,  .808}N/A & \multicolumn{1}{r}{\textcolor[rgb]{1,0,0}{481,486.1}} & \cellcolor[rgb]{ .816,  .808,  .808}2.2 & \multicolumn{1}{r}{O.O.T.} & \cellcolor[rgb]{ .816,  .808,  .808}N/A & \multicolumn{1}{r}{\textcolor[rgb]{1,0,0}{319,330.2}} & \cellcolor[rgb]{ .816,  .808,  .808}1.5 & \multicolumn{1}{r}{O.O.T.} & \cellcolor[rgb]{ .816,  .808,  .808}N/A \\
    soc-youtube \citep{mislove-2007-socialnetworks} & \multicolumn{1}{c|}{\texttt{YOTB}} & \multicolumn{1}{r}{495,957} & \multicolumn{1}{r|}{1,936,748} & \multicolumn{1}{r}{8,006.4} & \multicolumn{1}{r}{O.O.T.} & \multicolumn{1}{r}{\textcolor[rgb]{1,0,0}{1,020,900.0}} & \cellcolor[rgb]{ .816,  .808,  .808}N/A & \multicolumn{1}{r}{\textcolor[rgb]{1,0,0}{1,681,945.9}} & \cellcolor[rgb]{ .816,  .808,  .808}1.6 & \multicolumn{1}{r}{O.O.T.} & \cellcolor[rgb]{ .816,  .808,  .808}N/A & \multicolumn{1}{r}{O.O.T.} & \cellcolor[rgb]{ .816,  .808,  .808}N/A & \multicolumn{1}{r}{O.O.T.} & \cellcolor[rgb]{ .816,  .808,  .808}N/A \\
    soc-flickr \citep{rossi2014pmc-www} & \multicolumn{1}{c|}{\texttt{FLKR}} & \multicolumn{1}{r}{513,969} & \multicolumn{1}{r|}{3,190,452} & \multicolumn{1}{r}{12,720.6} & \multicolumn{1}{r}{O.O.T.} & \multicolumn{1}{r}{\textcolor[rgb]{1,0,0}{707,813.0}} & \cellcolor[rgb]{ .816,  .808,  .808}N/A & \multicolumn{1}{r}{O.O.T.} & \cellcolor[rgb]{ .816,  .808,  .808}N/A & \multicolumn{1}{r}{O.O.T.} & \cellcolor[rgb]{ .816,  .808,  .808}N/A & \multicolumn{1}{r}{O.O.T.} & \cellcolor[rgb]{ .816,  .808,  .808}N/A & \multicolumn{1}{r}{O.O.T.} & \cellcolor[rgb]{ .816,  .808,  .808}N/A \\
    soc-lastfm \citep{konstas2009social} & \multicolumn{1}{c|}{\texttt{LSFM}} & \multicolumn{1}{r}{1,191,805} & \multicolumn{1}{r|}{4,519,330} & \multicolumn{1}{r}{45,907.0} & \multicolumn{1}{r}{O.O.T.} & \multicolumn{1}{r}{O.O.T.} & \cellcolor[rgb]{ .816,  .808,  .808}N/A & \multicolumn{1}{r}{O.O.T.} & \cellcolor[rgb]{ .816,  .808,  .808}N/A & \multicolumn{1}{r}{O.O.T.} & \cellcolor[rgb]{ .816,  .808,  .808}N/A & \multicolumn{1}{r}{O.O.T.} & \cellcolor[rgb]{ .816,  .808,  .808}N/A & \multicolumn{1}{r}{O.O.T.} & \cellcolor[rgb]{ .816,  .808,  .808}N/A \bigstrut[b]\\
    \hline
    \hline
    \multicolumn{4}{c|}{Average Speedup} & -     & -     & -     & 34.8  & -     & 1.5   & -     & 12.4  & -     & 1.5   & -     & 4.2 \bigstrut\\
    \hline
    \end{tabular}%
    }
	\end{center}
\end{table*}
\endgroup

\begingroup
\setlength{\tabcolsep}{3pt}
\renewcommand{\arraystretch}{0.7}
\begin{table*}[t!]
	\begin{center}
		\caption{\uline{Q1 : Speed of \textsc{BiFiPeel}} \& \uline{Q2: Contribution of each component.}
        We report the running time (in seconds) of different algorithms for distance-decaying core decomposition with the DDF $f = f^{\mathrm{exp}}_{10}$ (i.e., $f(\ell) = 10^{-(\ell-1)}$).
        The Init. column reports the time used for the initial $f$-degree computation (shared by both Naive and \ours).
        An algorithm is marked as O.O.T. (out of time) if it did not terminate within 72 hours (259,200 seconds).
        Note that certain values exceeding this limit are still reported and are marked in red.
        We also report the speedup (SU) of \ours (i.e., Naive / \ours) and each component (e.g., No GF / \ours).
        The proposed algorithm \ours was significantly faster than the naive peeling algorithm, and each component in \ours appeared clearly helpful in improving the speed.}
		\label{tab:time_exp_10}
			\resizebox{\linewidth}{!}{%
        \begin{tabular}{cccc|cccr|crcrcrcr}
    \hline
    \multirow{2}[2]{*}{Dataset} & \multicolumn{1}{c|}{\multirow{2}[2]{*}{Abbr.}} & \multicolumn{1}{r}{\multirow{2}[2]{*}{$|V|$}} & \multicolumn{1}{r|}{\multirow{2}[2]{*}{$|E|$}} & \multicolumn{4}{c|}{\textbf{Q1}} & \multicolumn{8}{c}{\textbf{Q2}} \bigstrut[t]\\
          & \multicolumn{1}{c|}{} &       &       & \multicolumn{1}{r}{Init.} & \multicolumn{1}{r}{Naive} & \multicolumn{1}{r}{\ours} & \cellcolor[rgb]{ .816,  .808,  .808}SU & \multicolumn{1}{r}{No GF} & \cellcolor[rgb]{ .816,  .808,  .808}SU & \multicolumn{1}{r}{No LF} & \cellcolor[rgb]{ .816,  .808,  .808}SU & \multicolumn{1}{r}{No FB} & \cellcolor[rgb]{ .816,  .808,  .808}SU & \multicolumn{1}{r}{No PR} & \cellcolor[rgb]{ .816,  .808,  .808}SU \bigstrut[b]\\
    \hline
    \hline
    web-polblogs \citep{adamic2005political} & \multicolumn{1}{c|}{\texttt{PBLG}} & \multicolumn{1}{r}{643} & \multicolumn{1}{r|}{2,280} & \multicolumn{1}{r}{0.001} & \multicolumn{1}{r}{0.204} & \multicolumn{1}{r}{0.221} & \cellcolor[rgb]{ .816,  .808,  .808}0.9 & \multicolumn{1}{r}{0.203} & \cellcolor[rgb]{ .816,  .808,  .808}0.9 & \multicolumn{1}{r}{0.214} & \cellcolor[rgb]{ .816,  .808,  .808}1.0 & \multicolumn{1}{r}{0.272} & \cellcolor[rgb]{ .816,  .808,  .808}1.2 & \multicolumn{1}{r}{0.497} & \cellcolor[rgb]{ .816,  .808,  .808}2.3 \bigstrut[t]\\
    web-google \citep{leskovec2009community} & \multicolumn{1}{c|}{\texttt{GGLE}} & \multicolumn{1}{r}{1,299} & \multicolumn{1}{r|}{2,773} & \multicolumn{1}{r}{0.022} & \multicolumn{1}{r}{0.525} & \multicolumn{1}{r}{0.330} & \cellcolor[rgb]{ .816,  .808,  .808}1.6 & \multicolumn{1}{r}{0.527} & \cellcolor[rgb]{ .816,  .808,  .808}1.6 & \multicolumn{1}{r}{0.333} & \cellcolor[rgb]{ .816,  .808,  .808}1.0 & \multicolumn{1}{r}{0.701} & \cellcolor[rgb]{ .816,  .808,  .808}2.1 & \multicolumn{1}{r}{0.435} & \cellcolor[rgb]{ .816,  .808,  .808}1.3 \\
    soc-wiki-Vote \citep{leskovec2010signed} & \multicolumn{1}{c|}{\texttt{WKVT}} & \multicolumn{1}{r}{889} & \multicolumn{1}{r|}{2,914} & \multicolumn{1}{r}{0.003} & \multicolumn{1}{r}{0.653} & \multicolumn{1}{r}{0.418} & \cellcolor[rgb]{ .816,  .808,  .808}1.6 & \multicolumn{1}{r}{0.459} & \cellcolor[rgb]{ .816,  .808,  .808}1.1 & \multicolumn{1}{r}{0.481} & \cellcolor[rgb]{ .816,  .808,  .808}1.1 & \multicolumn{1}{r}{0.570} & \cellcolor[rgb]{ .816,  .808,  .808}1.4 & \multicolumn{1}{r}{0.816} & \cellcolor[rgb]{ .816,  .808,  .808}2.0 \\
    web-edu \citep{gleich2004fast} & \multicolumn{1}{c|}{\texttt{WEDU}} & \multicolumn{1}{r}{3,031} & \multicolumn{1}{r|}{6,474} & \multicolumn{1}{r}{0.013} & \multicolumn{1}{r}{2.370} & \multicolumn{1}{r}{0.614} & \cellcolor[rgb]{ .816,  .808,  .808}3.9 & \multicolumn{1}{r}{1.102} & \cellcolor[rgb]{ .816,  .808,  .808}1.8 & \multicolumn{1}{r}{0.610} & \cellcolor[rgb]{ .816,  .808,  .808}1.0 & \multicolumn{1}{r}{1.927} & \cellcolor[rgb]{ .816,  .808,  .808}3.1 & \multicolumn{1}{r}{1.342} & \cellcolor[rgb]{ .816,  .808,  .808}2.2 \\
    web-BerkStan \citep{rossi2015network} & \multicolumn{1}{c|}{\texttt{BKST}} & \multicolumn{1}{r}{12,305} & \multicolumn{1}{r|}{19,500} & \multicolumn{1}{r}{0.273} & \multicolumn{1}{r}{828.3} & \multicolumn{1}{r}{38.885} & \cellcolor[rgb]{ .816,  .808,  .808}21.3 & \multicolumn{1}{r}{55.524} & \cellcolor[rgb]{ .816,  .808,  .808}1.4 & \multicolumn{1}{r}{59.985} & \cellcolor[rgb]{ .816,  .808,  .808}1.5 & \multicolumn{1}{r}{40.394} & \cellcolor[rgb]{ .816,  .808,  .808}1.0 & \multicolumn{1}{r}{153.4} & \cellcolor[rgb]{ .816,  .808,  .808}3.9 \\
    web-webbase-2001 \citep{boldi2004ubicrawler} & \multicolumn{1}{c|}{\texttt{WBBS}} & \multicolumn{1}{r}{16,062} & \multicolumn{1}{r|}{25,593} & \multicolumn{1}{r}{0.360} & \multicolumn{1}{r}{489.5} & \multicolumn{1}{r}{38.133} & \cellcolor[rgb]{ .816,  .808,  .808}12.8 & \multicolumn{1}{r}{65.875} & \cellcolor[rgb]{ .816,  .808,  .808}1.7 & \multicolumn{1}{r}{59.842} & \cellcolor[rgb]{ .816,  .808,  .808}1.6 & \multicolumn{1}{r}{49.227} & \cellcolor[rgb]{ .816,  .808,  .808}1.3 & \multicolumn{1}{r}{49.669} & \cellcolor[rgb]{ .816,  .808,  .808}1.3 \\
    web-spam \citep{castillo2008web} & \multicolumn{1}{c|}{\texttt{SPAM}} & \multicolumn{1}{r}{4,767} & \multicolumn{1}{r|}{37,375} & \multicolumn{1}{r}{0.195} & \multicolumn{1}{r}{349.3} & \multicolumn{1}{r}{48.837} & \cellcolor[rgb]{ .816,  .808,  .808}7.2 & \multicolumn{1}{r}{44.744} & \cellcolor[rgb]{ .816,  .808,  .808}0.9 & \multicolumn{1}{r}{82.564} & \cellcolor[rgb]{ .816,  .808,  .808}1.7 & \multicolumn{1}{r}{61.536} & \cellcolor[rgb]{ .816,  .808,  .808}1.3 & \multicolumn{1}{r}{319.180} & \cellcolor[rgb]{ .816,  .808,  .808}6.5 \\
    web-indochina-2004 \citep{boldi2004ubicrawler} & \multicolumn{1}{c|}{\texttt{IDCN}} & \multicolumn{1}{r}{11,358} & \multicolumn{1}{r|}{47,606} & \multicolumn{1}{r}{0.384} & \multicolumn{1}{r}{413.8} & \multicolumn{1}{r}{32.015} & \cellcolor[rgb]{ .816,  .808,  .808}12.9 & \multicolumn{1}{r}{54.445} & \cellcolor[rgb]{ .816,  .808,  .808}1.7 & \multicolumn{1}{r}{31.930} & \cellcolor[rgb]{ .816,  .808,  .808}1.0 & \multicolumn{1}{r}{46.882} & \cellcolor[rgb]{ .816,  .808,  .808}1.5 & \multicolumn{1}{r}{52.123} & \cellcolor[rgb]{ .816,  .808,  .808}1.6 \\
    ca-CondMat \citep{rossi2015network}  & \multicolumn{1}{c|}{\texttt{CDMT}} & \multicolumn{1}{r}{21,363} & \multicolumn{1}{r|}{91,286} & \multicolumn{1}{r}{2.437} & \multicolumn{1}{r}{18,006.7} & \multicolumn{1}{r}{270.2} & \cellcolor[rgb]{ .816,  .808,  .808}66.6 & \multicolumn{1}{r}{454.3} & \cellcolor[rgb]{ .816,  .808,  .808}1.7 & \multicolumn{1}{r}{2,371.0} & \cellcolor[rgb]{ .816,  .808,  .808}8.8 & \multicolumn{1}{r}{277.7} & \cellcolor[rgb]{ .816,  .808,  .808}1.0 & \multicolumn{1}{r}{542.5} & \cellcolor[rgb]{ .816,  .808,  .808}2.0 \\
    soc-epinions \citep{richardson2003trust} & \multicolumn{1}{c|}{\texttt{EPNN}} & \multicolumn{1}{r}{26,588} & \multicolumn{1}{r|}{100,120} & \multicolumn{1}{r}{3.592} & \multicolumn{1}{r}{30,777.9} & \multicolumn{1}{r}{546.0} & \cellcolor[rgb]{ .816,  .808,  .808}56.4 & \multicolumn{1}{r}{728.5} & \cellcolor[rgb]{ .816,  .808,  .808}1.3 & \multicolumn{1}{r}{3,508.0} & \cellcolor[rgb]{ .816,  .808,  .808}6.4 & \multicolumn{1}{r}{656.8} & \cellcolor[rgb]{ .816,  .808,  .808}1.2 & \multicolumn{1}{r}{1,687.2} & \cellcolor[rgb]{ .816,  .808,  .808}3.1 \\
    ca-HepPh \citep{rossi2015network} & \multicolumn{1}{c|}{\texttt{HPPH}} & \multicolumn{1}{r}{11,203} & \multicolumn{1}{r|}{117,618} & \multicolumn{1}{r}{1.412} & \multicolumn{1}{r}{6,151.4} & \multicolumn{1}{r}{218.0} & \cellcolor[rgb]{ .816,  .808,  .808}28.2 & \multicolumn{1}{r}{280.6} & \cellcolor[rgb]{ .816,  .808,  .808}1.3 & \multicolumn{1}{r}{800.4} & \cellcolor[rgb]{ .816,  .808,  .808}3.7 & \multicolumn{1}{r}{240.1} & \cellcolor[rgb]{ .816,  .808,  .808}1.1 & \multicolumn{1}{r}{1,008.4} & \cellcolor[rgb]{ .816,  .808,  .808}4.6 \\
    ca-AstroPh \citep{rossi2015network} & \multicolumn{1}{c|}{\texttt{ASPH}} & \multicolumn{1}{r}{17,903} & \multicolumn{1}{r|}{196,972} & \multicolumn{1}{r}{4.593} & \multicolumn{1}{r}{28,964.7} & \multicolumn{1}{r}{641.1} & \cellcolor[rgb]{ .816,  .808,  .808}45.2 & \multicolumn{1}{r}{908.0} & \cellcolor[rgb]{ .816,  .808,  .808}1.4 & \multicolumn{1}{r}{4,008.7} & \cellcolor[rgb]{ .816,  .808,  .808}6.3 & \multicolumn{1}{r}{806.7} & \cellcolor[rgb]{ .816,  .808,  .808}1.3 & \multicolumn{1}{r}{4,183.3} & \cellcolor[rgb]{ .816,  .808,  .808}6.5 \\
    soc-brightkite \citep{cho2011friendship} & \multicolumn{1}{c|}{\texttt{BRKT}} & \multicolumn{1}{r}{56,739} & \multicolumn{1}{r|}{212,945} & \multicolumn{1}{r}{24.8} & \multicolumn{1}{r}{\textcolor[rgb]{1,0,0}{428,202.2}} & \multicolumn{1}{r}{2,646.8} & \cellcolor[rgb]{ .816,  .808,  .808}161.8 & \multicolumn{1}{r}{4,010.4} & \cellcolor[rgb]{ .816,  .808,  .808}1.5 & \multicolumn{1}{r}{52,092.7} & \cellcolor[rgb]{ .816,  .808,  .808}19.7 & \multicolumn{1}{r}{3,051.6} & \cellcolor[rgb]{ .816,  .808,  .808}1.2 & \multicolumn{1}{r}{10,905.2} & \cellcolor[rgb]{ .816,  .808,  .808}4.1 \\
    soc-douban \citep{zafarani2014users} & \multicolumn{1}{c|}{\texttt{DOBN}} & \multicolumn{1}{r}{154,908} & \multicolumn{1}{r|}{327,162} & \multicolumn{1}{r}{222.7} & \multicolumn{1}{r}{O.O.T.} & \multicolumn{1}{r}{11,498.2} & \cellcolor[rgb]{ .816,  .808,  .808}N/A & \multicolumn{1}{r}{19,463.8} & \cellcolor[rgb]{ .816,  .808,  .808}1.7 & \multicolumn{1}{r}{\textcolor[rgb]{1,0,0}{716,854.2}} & \cellcolor[rgb]{ .816,  .808,  .808}62.3 & \multicolumn{1}{r}{12,066.0} & \cellcolor[rgb]{ .816,  .808,  .808}1.0 & \multicolumn{1}{r}{39,370.9} & \cellcolor[rgb]{ .816,  .808,  .808}3.4 \\
    web-sk-2005 \citep{boldi2004ubicrawler} & \multicolumn{1}{c|}{\texttt{WBSK}} & \multicolumn{1}{r}{121,422} & \multicolumn{1}{r|}{334,419} & \multicolumn{1}{r}{81.8} & \multicolumn{1}{r}{O.O.T.} & \multicolumn{1}{r}{15,502.6} & \cellcolor[rgb]{ .816,  .808,  .808}N/A & \multicolumn{1}{r}{20,462.5} & \cellcolor[rgb]{ .816,  .808,  .808}1.3 & \multicolumn{1}{r}{49,036.2} & \cellcolor[rgb]{ .816,  .808,  .808}3.2 & \multicolumn{1}{r}{15,579.9} & \cellcolor[rgb]{ .816,  .808,  .808}1.0 & \multicolumn{1}{r}{142,323.8} & \cellcolor[rgb]{ .816,  .808,  .808}9.2 \\
    soc-slashdot \citep{leskovec2009community} & \multicolumn{1}{c|}{\texttt{SLDT}} & \multicolumn{1}{r}{70,068} & \multicolumn{1}{r|}{358,647} & \multicolumn{1}{r}{85.6} & \multicolumn{1}{r}{O.O.T.} & \multicolumn{1}{r}{11,078.2} & \cellcolor[rgb]{ .816,  .808,  .808}N/A & \multicolumn{1}{r}{13,945.1} & \cellcolor[rgb]{ .816,  .808,  .808}1.3 & \multicolumn{1}{r}{234,054.6} & \cellcolor[rgb]{ .816,  .808,  .808}21.1 & \multicolumn{1}{r}{14,774.5} & \cellcolor[rgb]{ .816,  .808,  .808}1.3 & \multicolumn{1}{r}{87,821.8} & \cellcolor[rgb]{ .816,  .808,  .808}7.9 \\
    soc-Slashdot0811 \citep{rossi2015network} & \multicolumn{1}{c|}{\texttt{S811}} & \multicolumn{1}{r}{77,360} & \multicolumn{1}{r|}{469,180} & \multicolumn{1}{r}{153.4} & \multicolumn{1}{r}{O.O.T.} & \multicolumn{1}{r}{23,058.1} & \cellcolor[rgb]{ .816,  .808,  .808}N/A & \multicolumn{1}{r}{28,006.7} & \cellcolor[rgb]{ .816,  .808,  .808}1.2 & \multicolumn{1}{r}{\textcolor[rgb]{1,0,0}{495,328.5}} & \cellcolor[rgb]{ .816,  .808,  .808}21.5 & \multicolumn{1}{r}{30,376.9} & \cellcolor[rgb]{ .816,  .808,  .808}1.3 & \multicolumn{1}{r}{195,020.0} & \cellcolor[rgb]{ .816,  .808,  .808}8.5 \\
    ca-dblp-2010 \citep{BoVWFI} & \multicolumn{1}{c|}{\texttt{DBLP}} & \multicolumn{1}{r}{226,413} & \multicolumn{1}{r|}{716,460} & \multicolumn{1}{r}{843.5} & \multicolumn{1}{r}{O.O.T.} & \multicolumn{1}{r}{106,916.5} & \cellcolor[rgb]{ .816,  .808,  .808}N/A & \multicolumn{1}{r}{144,800.4} & \cellcolor[rgb]{ .816,  .808,  .808}1.4 & \multicolumn{1}{r}{O.O.T.} & \cellcolor[rgb]{ .816,  .808,  .808}N/A & \multicolumn{1}{r}{106,896.5} & \cellcolor[rgb]{ .816,  .808,  .808}1.0 & \multicolumn{1}{r}{\textcolor[rgb]{1,0,0}{758,760.6}} & \cellcolor[rgb]{ .816,  .808,  .808}7.1 \\
    soc-gowalla \citep{cho2011friendship} & \multicolumn{1}{c|}{\texttt{GWLL}} & \multicolumn{1}{r}{196,591} & \multicolumn{1}{r|}{950,327} & \multicolumn{1}{r}{1,228.4} & \multicolumn{1}{r}{O.O.T.} & \multicolumn{1}{r}{111,211.3} & \cellcolor[rgb]{ .816,  .808,  .808}N/A & \multicolumn{1}{r}{145,938.2} & \cellcolor[rgb]{ .816,  .808,  .808}1.3 & \multicolumn{1}{r}{O.O.T.} & \cellcolor[rgb]{ .816,  .808,  .808}N/A & \multicolumn{1}{r}{150,299.8} & \cellcolor[rgb]{ .816,  .808,  .808}1.4 & \multicolumn{1}{r}{\textcolor[rgb]{1,0,0}{724,347.2}} & \cellcolor[rgb]{ .816,  .808,  .808}6.6 \\
    soc-delicious \citep{zafarani2014users} & \multicolumn{1}{c|}{\texttt{DLCS}} & \multicolumn{1}{r}{536,108} & \multicolumn{1}{r|}{1,365,961} & \multicolumn{1}{r}{5,578.9} & \multicolumn{1}{r}{O.O.T.} & \multicolumn{1}{r}{\textcolor[rgb]{1,0,0}{269,148.5}} & \cellcolor[rgb]{ .816,  .808,  .808}N/A & \multicolumn{1}{r}{\textcolor[rgb]{1,0,0}{543,063.2}} & \cellcolor[rgb]{ .816,  .808,  .808}2.0 & \multicolumn{1}{r}{O.O.T.} & \cellcolor[rgb]{ .816,  .808,  .808}N/A & \multicolumn{1}{r}{\textcolor[rgb]{1,0,0}{307,863.9}} & \cellcolor[rgb]{ .816,  .808,  .808}1.1 & \multicolumn{1}{r}{O.O.T.} & \cellcolor[rgb]{ .816,  .808,  .808}N/A \\
    soc-youtube \citep{mislove-2007-socialnetworks} & \multicolumn{1}{c|}{\texttt{YOTB}} & \multicolumn{1}{r}{495,957} & \multicolumn{1}{r|}{1,936,748} & \multicolumn{1}{r}{7,974.7} & \multicolumn{1}{r}{O.O.T.} & \multicolumn{1}{r}{\textcolor[rgb]{1,0,0}{1,265,763.6}} & \cellcolor[rgb]{ .816,  .808,  .808}N/A & \multicolumn{1}{r}{O.O.T.} & \cellcolor[rgb]{ .816,  .808,  .808}N/A & \multicolumn{1}{r}{O.O.T.} & \cellcolor[rgb]{ .816,  .808,  .808}N/A & \multicolumn{1}{r}{O.O.T.} & \cellcolor[rgb]{ .816,  .808,  .808}N/A & \multicolumn{1}{r}{O.O.T.} & \cellcolor[rgb]{ .816,  .808,  .808}N/A \\
    soc-flickr \citep{rossi2014pmc-www} & \multicolumn{1}{c|}{\texttt{FLKR}} & \multicolumn{1}{r}{513,969} & \multicolumn{1}{r|}{3,190,452} & \multicolumn{1}{r}{12,655.1} & \multicolumn{1}{r}{O.O.T.} & \multicolumn{1}{r}{O.O.T.} & \cellcolor[rgb]{ .816,  .808,  .808}N/A & \multicolumn{1}{r}{O.O.T.} & \cellcolor[rgb]{ .816,  .808,  .808}N/A & \multicolumn{1}{r}{O.O.T.} & \cellcolor[rgb]{ .816,  .808,  .808}N/A & \multicolumn{1}{r}{O.O.T.} & \cellcolor[rgb]{ .816,  .808,  .808}N/A & \multicolumn{1}{r}{O.O.T.} & \cellcolor[rgb]{ .816,  .808,  .808}N/A \\
    soc-lastfm \citep{konstas2009social} & \multicolumn{1}{c|}{\texttt{LSFM}} & \multicolumn{1}{r}{1,191,805} & \multicolumn{1}{r|}{4,519,330} & \multicolumn{1}{r}{46,011.2} & \multicolumn{1}{r}{O.O.T.} & \multicolumn{1}{r}{O.O.T.} & \cellcolor[rgb]{ .816,  .808,  .808}N/A & \multicolumn{1}{r}{O.O.T.} & \cellcolor[rgb]{ .816,  .808,  .808}N/A & \multicolumn{1}{r}{O.O.T.} & \cellcolor[rgb]{ .816,  .808,  .808}N/A & \multicolumn{1}{r}{O.O.T.} & \cellcolor[rgb]{ .816,  .808,  .808}N/A & \multicolumn{1}{r}{O.O.T.} & \cellcolor[rgb]{ .816,  .808,  .808}N/A \bigstrut[b]\\
    \hline
    \hline
    \multicolumn{4}{c|}{Average Speedup} & -     & -     & -     & 32.3  & -     & 1.4   & -     & 9.6   & -     & 1.3   & -     & 4.4 \bigstrut\\
    \hline
    \end{tabular}%
    }
	\end{center}
\end{table*}
\endgroup

\clearpage

{

\begin{multicols}{2}
\begingroup
\section{Node Removals and Filter Effectiveness (Supplementing~\S~\ref{sec:experiments:ablation})}\label{appx:mechanism_breakdown}

\Cref{tab:mechanism_breakdown_poly1,tab:mechanism_breakdown_poly5,tab:mechanism_breakdown_poly10,tab:mechanism_breakdown_exp2,tab:mechanism_breakdown_exp5,tab:mechanism_breakdown_exp10} show how \ours processes each input node and how often local filters avoid recomputing distances for the nodes that remain.

\paragraph{How are nodes removed?}
Each input node contributes to exactly one of four counts.
GF $h=1$ and GF $h=2$ count removals for which the global filter certifies the update at one or two hops, respectively.
LF counts removals that trigger local filtering.
FB combines nodes removed in fallback batches with those assigned their final coreness when peeling stops.
For example, the $541$ nodes under FB for \texttt{GGLE} in \cref{tab:mechanism_breakdown_poly10} comprise $524$ batch removals and $17$ final assignments.
The percentages in these four columns use $|V|$ as the denominator.

\paragraph{How often do local filters succeed?}
A single removal can trigger local checks for many remaining nodes.
The two rightmost columns give the percentages of these candidate nodes first certified at $h=1$ or $h=2$, counting a node again each time it is a candidate.
On \texttt{GGLE}, the $21$ LF removals in \cref{tab:mechanism_breakdown_poly10} produced $8{,}151$ such cases.
The one-hop filter resolved $1{,}856$ ($22.8\%$) and the two-hop filter resolved another $385$ ($4.7\%$).
The percentages can sum to less than $100\%$ because some candidates require recomputation and others are disconnected from the removed node.

\paragraph{How does decay affect filtering?}
On each of the 20 graphs with results for all six DDFs, the global filters certified more removals under $f^{\mathrm{poly}}_{10}$ than under $f^{\mathrm{poly}}_1$ and more under $f^{\mathrm{exp}}_{10}$ than under $f^{\mathrm{exp}}_2$.
Filter success also varies during peeling. On \texttt{WKVT} with $f^{\mathrm{poly}}_{10}$, the one-hop global filter succeeded on every attempt during the first $20\%$ of peeling and on half of the attempts during the last $20\%$ (\cref{sec:experiments:ablation}).

\paragraph{How do removal counts relate to runtime?}
A fallback batch shares one recomputation across multiple removals.
On Pokec-320K with $f^{\mathrm{poly}}_1$, fallback batches removed $250{,}083$ nodes ($78.2\%$ of the input), excluding the $40{,}036$ nodes assigned at termination.
Batch recomputation accounted for only $6.9\%$ of runtime (\cref{tab:proceedings_wall_clock} in Appendix~\ref{appx:proceedings_wall_clock}).
\par\endgroup
\end{multicols}

\begingroup
\setlength{\tabcolsep}{4pt}
\renewcommand{\arraystretch}{0.7}
\begin{table*}[t!]
{
\begin{center}
\caption{We report the breakdown of node removals by different mechanisms for the DDF $f^{\mathrm{poly}}_{1}$. The first four columns list the dataset, abbreviation, $|V|$, and $|E|$ in the same order as the runtime tables. The columns GF $h=1$, GF $h=2$, LF, and FB report the count and percentage over the total number of nodes $|V|$, of the node removals by global filter with $h=1$, global filter with $h=2$, local filters, and fallback computation, respectively. The rightmost columns, LF $h=1$ and LF $h=2$, report the percentage over the remaining nodes classified by the local filter, when any local filter is hit. Rows marked O.O.T. did not finish for this DDF.}
\label{tab:mechanism_breakdown_poly1}
\resizebox{\linewidth}{!}{%
\begin{tabular}{lcrrrrrrrr}
\hline
Dataset & Abbr. & $|V|$ & $|E|$ & GF $h=1$ & GF $h=2$ & LF & FB & LF $h=1$ & LF $h=2$ \\
\hline
\hline
\texttt{web-polblogs} & \texttt{PBLG} & 643 & 2,280 & 84 (13.1\%) & 5 (0.8\%) & 1 (0.2\%) & 553 (86.0\%) & 99.3\% & 0.7\% \\
\texttt{web-google} & \texttt{GGLE} & 1,299 & 2,773 & 214 (16.5\%) & 2 (0.2\%) & 2 (0.2\%) & 1,081 (83.2\%) & 98.2\% & 0.5\% \\
\texttt{soc-wiki-Vote} & \texttt{WKVT} & 889 & 2,914 & 79 (8.9\%) & 12 (1.3\%) & 1 (0.1\%) & 797 (89.7\%) & 100.0\% & 0.0\% \\
\texttt{web-edu} & \texttt{WEDU} & 3,031 & 6,474 & 254 (8.4\%) & 0 (0.0\%) & 0 (0.0\%) & 2,777 (91.6\%) & 0.0\% & 0.0\% \\
\texttt{web-BerkStan} & \texttt{BKST} & 12,305 & 19,500 & 2,463 (20.0\%) & 90 (0.7\%) & 22 (0.2\%) & 9,730 (79.1\%) & 81.0\% & 11.6\% \\
\texttt{web-webbase-2001} & \texttt{WBBS} & 16,062 & 25,593 & 1,098 (6.8\%) & 4 (0.0\%) & 0 (0.0\%) & 14,960 (93.1\%) & 0.0\% & 0.0\% \\
\texttt{web-spam} & \texttt{SPAM} & 4,767 & 37,375 & 970 (20.3\%) & 97 (2.0\%) & 24 (0.5\%) & 3,676 (77.1\%) & 99.2\% & 0.7\% \\
\texttt{web-indochina-2004} & \texttt{IDCN} & 11,358 & 47,606 & 630 (5.5\%) & 0 (0.0\%) & 0 (0.0\%) & 10,728 (94.5\%) & 0.0\% & 0.0\% \\
\texttt{ca-CondMat} & \texttt{CDMT} & 21,363 & 91,286 & 3,020 (14.1\%) & 11 (0.1\%) & 80 (0.4\%) & 18,252 (85.4\%) & 98.5\% & 1.3\% \\
\texttt{soc-epinions} & \texttt{EPNN} & 26,588 & 100,120 & 4,117 (15.5\%) & 56 (0.2\%) & 39 (0.1\%) & 22,376 (84.2\%) & 99.6\% & 0.4\% \\
\texttt{ca-HepPh} & \texttt{HPPH} & 11,203 & 117,618 & 1,701 (15.2\%) & 15 (0.1\%) & 48 (0.4\%) & 9,439 (84.3\%) & 98.7\% & 1.1\% \\
\texttt{ca-AstroPh} & \texttt{ASPH} & 17,903 & 196,972 & 2,898 (16.2\%) & 60 (0.3\%) & 146 (0.8\%) & 14,799 (82.7\%) & 99.3\% & 0.7\% \\
\texttt{soc-brightkite} & \texttt{BRKT} & 56,739 & 212,945 & 8,514 (15.0\%) & 259 (0.5\%) & 188 (0.3\%) & 47,778 (84.2\%) & 99.7\% & 0.3\% \\
\texttt{soc-douban} & \texttt{DOBN} & 154,908 & 327,162 & 11,845 (7.6\%) & 5 (0.0\%) & 75 (0.0\%) & 142,983 (92.3\%) & 99.7\% & 0.3\% \\
\texttt{web-sk-2005} & \texttt{WBSK} & 121,422 & 334,419 & 27,726 (22.8\%) & 2,144 (1.8\%) & 1,739 (1.4\%) & 89,813 (74.0\%) & 99.7\% & 0.1\% \\
\texttt{soc-slashdot} & \texttt{SLDT} & 70,068 & 358,647 & 9,915 (14.2\%) & 446 (0.6\%) & 54 (0.1\%) & 59,653 (85.1\%) & 100.0\% & 0.0\% \\
\texttt{soc-Slashdot0811} & \texttt{S811} & 77,360 & 469,180 & 10,414 (13.5\%) & 587 (0.8\%) & 39 (0.1\%) & 66,320 (85.7\%) & 100.0\% & 0.0\% \\
\texttt{ca-dblp-2010} & \texttt{DBLP} & 226,413 & 716,460 & 34,849 (15.4\%) & 22 (0.0\%) & 480 (0.2\%) & 191,062 (84.4\%) & 97.8\% & 1.9\% \\
\texttt{soc-gowalla} & \texttt{GWLL} & 196,591 & 950,327 & 22,392 (11.4\%) & 914 (0.5\%) & 1,907 (1.0\%) & 171,378 (87.2\%) & 99.9\% & 0.1\% \\
\texttt{soc-delicious} & \texttt{DLCS} & 536,108 & 1,365,961 & 56,557 (10.5\%) & 2,152 (0.4\%) & 880 (0.2\%) & 476,519 (88.9\%) & 99.8\% & 0.2\% \\
\texttt{soc-youtube} & \texttt{YOTB} & 495,957 & 1,936,748 & 67,703 (13.7\%) & 2,309 (0.5\%) & 2,849 (0.6\%) & 423,096 (85.3\%) & 99.9\% & 0.1\% \\
\texttt{soc-flickr} & \texttt{FLKR} & 513,969 & 3,190,452 & 80,328 (15.6\%) & 336 (0.1\%) & 1,019 (0.2\%) & 432,286 (84.1\%) & 99.9\% & 0.1\% \\
\texttt{soc-lastfm} & \texttt{LSFM} & 1,191,805 & 4,519,330 & 86,726 (7.3\%) & 173 (0.0\%) & 1,135 (0.1\%) & 1,103,771 (92.6\%) & 100.0\% & 0.0\% \\
\hline
\end{tabular}%
}
\end{center}
}
\end{table*}
\endgroup

\begingroup
\setlength{\tabcolsep}{4pt}
\renewcommand{\arraystretch}{0.7}
\begin{table*}[t!]
{
\begin{center}
\caption{We report the breakdown of node removals by different mechanisms for the DDF $f^{\mathrm{poly}}_{5}$. The first four columns list the dataset, abbreviation, $|V|$, and $|E|$ in the same order as the runtime tables. The columns GF $h=1$, GF $h=2$, LF, and FB report the count and percentage over the total number of nodes $|V|$, of the node removals by global filter with $h=1$, global filter with $h=2$, local filters, and fallback computation, respectively. The rightmost columns, LF $h=1$ and LF $h=2$, report the percentage over the remaining nodes classified by the local filter, when any local filter is hit. Rows marked O.O.T. did not finish for this DDF.}
\label{tab:mechanism_breakdown_poly5}
\resizebox{\linewidth}{!}{%
\begin{tabular}{lcrrrrrrrr}
\hline
Dataset & Abbr. & $|V|$ & $|E|$ & GF $h=1$ & GF $h=2$ & LF & FB & LF $h=1$ & LF $h=2$ \\
\hline
\hline
\texttt{web-polblogs} & \texttt{PBLG} & 643 & 2,280 & 285 (44.3\%) & 59 (9.2\%) & 6 (0.9\%) & 293 (45.6\%) & 90.2\% & 8.7\% \\
\texttt{web-google} & \texttt{GGLE} & 1,299 & 2,773 & 701 (54.0\%) & 12 (0.9\%) & 19 (1.5\%) & 567 (43.6\%) & 25.0\% & 2.2\% \\
\texttt{soc-wiki-Vote} & \texttt{WKVT} & 889 & 2,914 & 499 (56.1\%) & 219 (24.6\%) & 15 (1.7\%) & 156 (17.5\%) & 94.8\% & 5.2\% \\
\texttt{web-edu} & \texttt{WEDU} & 3,031 & 6,474 & 667 (22.0\%) & 1 (0.0\%) & 2 (0.1\%) & 2,361 (77.9\%) & 0.0\% & 0.0\% \\
\texttt{web-BerkStan} & \texttt{BKST} & 12,305 & 19,500 & 9,659 (78.5\%) & 714 (5.8\%) & 462 (3.8\%) & 1,470 (11.9\%) & 31.5\% & 13.4\% \\
\texttt{web-webbase-2001} & \texttt{WBBS} & 16,062 & 25,593 & 9,192 (57.2\%) & 145 (0.9\%) & 25 (0.2\%) & 6,700 (41.7\%) & 46.4\% & 0.0\% \\
\texttt{web-spam} & \texttt{SPAM} & 4,767 & 37,375 & 2,861 (60.0\%) & 1,283 (26.9\%) & 36 (0.8\%) & 587 (12.3\%) & 97.2\% & 2.6\% \\
\texttt{web-indochina-2004} & \texttt{IDCN} & 11,358 & 47,606 & 6,250 (55.0\%) & 13 (0.1\%) & 4 (0.0\%) & 5,091 (44.8\%) & 5.0\% & 4.0\% \\
\texttt{ca-CondMat} & \texttt{CDMT} & 21,363 & 91,286 & 15,829 (74.1\%) & 1,111 (5.2\%) & 3,106 (14.5\%) & 1,317 (6.2\%) & 98.3\% & 1.5\% \\
\texttt{soc-epinions} & \texttt{EPNN} & 26,588 & 100,120 & 17,395 (65.4\%) & 6,414 (24.1\%) & 1,205 (4.5\%) & 1,574 (5.9\%) & 99.8\% & 0.2\% \\
\texttt{ca-HepPh} & \texttt{HPPH} & 11,203 & 117,618 & 7,541 (67.3\%) & 1,372 (12.2\%) & 1,086 (9.7\%) & 1,204 (10.7\%) & 98.5\% & 1.1\% \\
\texttt{ca-AstroPh} & \texttt{ASPH} & 17,903 & 196,972 & 10,957 (61.2\%) & 4,036 (22.5\%) & 777 (4.3\%) & 2,133 (11.9\%) & 99.4\% & 0.5\% \\
\texttt{soc-brightkite} & \texttt{BRKT} & 56,739 & 212,945 & 35,968 (63.4\%) & 10,426 (18.4\%) & 3,641 (6.4\%) & 6,704 (11.8\%) & 99.8\% & 0.2\% \\
\texttt{soc-douban} & \texttt{DOBN} & 154,908 & 327,162 & 65,898 (42.5\%) & 86 (0.1\%) & 3,083 (2.0\%) & 85,841 (55.4\%) & 99.8\% & 0.1\% \\
\texttt{web-sk-2005} & \texttt{WBSK} & 121,422 & 334,419 & 102,648 (84.5\%) & 3,680 (3.0\%) & 2,168 (1.8\%) & 12,926 (10.6\%) & 45.8\% & 9.5\% \\
\texttt{soc-slashdot} & \texttt{SLDT} & 70,068 & 358,647 & 36,076 (51.5\%) & 19,135 (27.3\%) & 767 (1.1\%) & 14,090 (20.1\%) & 100.0\% & 0.0\% \\
\texttt{soc-Slashdot0811} & \texttt{S811} & 77,360 & 469,180 & 39,997 (51.7\%) & 23,002 (29.7\%) & 382 (0.5\%) & 13,979 (18.1\%) & 100.0\% & 0.0\% \\
\texttt{ca-dblp-2010} & \texttt{DBLP} & 226,413 & 716,460 & 172,236 (76.1\%) & 1,150 (0.5\%) & 18,707 (8.3\%) & 34,320 (15.2\%) & 97.3\% & 1.9\% \\
\texttt{soc-gowalla} & \texttt{GWLL} & 196,591 & 950,327 & 104,537 (53.2\%) & 47,878 (24.4\%) & 13,532 (6.9\%) & 30,644 (15.6\%) & 99.9\% & 0.1\% \\
\texttt{soc-delicious} & \texttt{DLCS} & 536,108 & 1,365,961 & 359,209 (67.0\%) & 20,675 (3.9\%) & 43,323 (8.1\%) & 112,901 (21.1\%) & 99.8\% & 0.2\% \\
\texttt{soc-youtube} & \texttt{YOTB} & 495,957 & 1,936,748 & 272,265 (54.9\%) & 78,203 (15.8\%) & 37,072 (7.5\%) & 108,417 (21.9\%) & 99.9\% & 0.1\% \\
\texttt{soc-flickr} & \texttt{FLKR} & 513,969 & 3,190,452 & 401,764 (78.2\%) & 71,122 (13.8\%) & 18,668 (3.6\%) & 22,415 (4.4\%) & 99.9\% & 0.1\% \\
\texttt{soc-lastfm} & \texttt{LSFM} & 1,191,805 & 4,519,330 & \multicolumn{6}{c}{O.O.T.} \\
\hline
\end{tabular}%
}
\end{center}
}
\end{table*}
\endgroup

\begingroup
\setlength{\tabcolsep}{4pt}
\renewcommand{\arraystretch}{0.7}
\begin{table*}[t!]
{
\begin{center}
\caption{We report the breakdown of node removals by different mechanisms for the DDF $f^{\mathrm{poly}}_{10}$. The first four columns list the dataset, abbreviation, $|V|$, and $|E|$ in the same order as the runtime tables. The columns GF $h=1$, GF $h=2$, LF, and FB report the count and percentage over the total number of nodes $|V|$, of the node removals by global filter with $h=1$, global filter with $h=2$, local filters, and fallback computation, respectively. The rightmost columns, LF $h=1$ and LF $h=2$, report the percentage over the remaining nodes classified by the local filter, when any local filter is hit. O.O.T. denotes a timeout. The dash for \texttt{YOTB} indicates unavailable profiling data (Appendix~\ref{appx:empirical_memory}).}
\label{tab:mechanism_breakdown_poly10}
\resizebox{\linewidth}{!}{%
\begin{tabular}{lcrrrrrrrr}
\hline
Dataset & Abbr. & $|V|$ & $|E|$ & GF $h=1$ & GF $h=2$ & LF & FB & LF $h=1$ & LF $h=2$ \\
\hline
\hline
\texttt{web-polblogs} & \texttt{PBLG} & 643 & 2,280 & 326 (50.7\%) & 70 (10.9\%) & 7 (1.1\%) & 240 (37.3\%) & 79.5\% & 16.4\% \\
\texttt{web-google} & \texttt{GGLE} & 1,299 & 2,773 & 724 (55.7\%) & 13 (1.0\%) & 21 (1.6\%) & 541 (41.6\%) & 22.8\% & 4.7\% \\
\texttt{soc-wiki-Vote} & \texttt{WKVT} & 889 & 2,914 & 508 (57.1\%) & 218 (24.5\%) & 17 (1.9\%) & 146 (16.4\%) & 92.4\% & 6.5\% \\
\texttt{web-edu} & \texttt{WEDU} & 3,031 & 6,474 & 1,973 (65.1\%) & 1 (0.0\%) & 3 (0.1\%) & 1,054 (34.8\%) & 0.0\% & 0.0\% \\
\texttt{web-BerkStan} & \texttt{BKST} & 12,305 & 19,500 & 9,948 (80.8\%) & 718 (5.8\%) & 466 (3.8\%) & 1,173 (9.5\%) & 27.7\% & 12.3\% \\
\texttt{web-webbase-2001} & \texttt{WBBS} & 16,062 & 25,593 & 10,644 (66.3\%) & 143 (0.9\%) & 31 (0.2\%) & 5,244 (32.6\%) & 16.9\% & 1.2\% \\
\texttt{web-spam} & \texttt{SPAM} & 4,767 & 37,375 & 2,911 (61.1\%) & 1,406 (29.5\%) & 55 (1.2\%) & 395 (8.3\%) & 92.0\% & 1.9\% \\
\texttt{web-indochina-2004} & \texttt{IDCN} & 11,358 & 47,606 & 8,853 (77.9\%) & 23 (0.2\%) & 8 (0.1\%) & 2,474 (21.8\%) & 12.7\% & 2.0\% \\
\texttt{ca-CondMat} & \texttt{CDMT} & 21,363 & 91,286 & 16,229 (76.0\%) & 1,026 (4.8\%) & 3,692 (17.3\%) & 416 (1.9\%) & 95.4\% & 2.9\% \\
\texttt{soc-epinions} & \texttt{EPNN} & 26,588 & 100,120 & 17,845 (67.1\%) & 6,505 (24.5\%) & 1,819 (6.8\%) & 419 (1.6\%) & 98.8\% & 0.8\% \\
\texttt{ca-HepPh} & \texttt{HPPH} & 11,203 & 117,618 & 7,369 (65.8\%) & 1,139 (10.2\%) & 1,376 (12.3\%) & 1,319 (11.8\%) & 96.4\% & 2.1\% \\
\texttt{ca-AstroPh} & \texttt{ASPH} & 17,903 & 196,972 & 11,274 (63.0\%) & 4,370 (24.4\%) & 1,219 (6.8\%) & 1,040 (5.8\%) & 98.1\% & 1.0\% \\
\texttt{soc-brightkite} & \texttt{BRKT} & 56,739 & 212,945 & 37,580 (66.2\%) & 12,867 (22.7\%) & 5,890 (10.4\%) & 402 (0.7\%) & 99.1\% & 0.7\% \\
\texttt{soc-douban} & \texttt{DOBN} & 154,908 & 327,162 & 110,236 (71.2\%) & 8,538 (5.5\%) & 34,787 (22.5\%) & 1,347 (0.9\%) & 99.8\% & 0.1\% \\
\texttt{web-sk-2005} & \texttt{WBSK} & 121,422 & 334,419 & 101,483 (83.6\%) & 3,441 (2.8\%) & 2,149 (1.8\%) & 14,349 (11.8\%) & 35.6\% & 9.1\% \\
\texttt{soc-slashdot} & \texttt{SLDT} & 70,068 & 358,647 & 38,255 (54.6\%) & 29,520 (42.1\%) & 1,296 (1.8\%) & 997 (1.4\%) & 99.8\% & 0.2\% \\
\texttt{soc-Slashdot0811} & \texttt{S811} & 77,360 & 469,180 & 41,486 (53.6\%) & 33,961 (43.9\%) & 725 (0.9\%) & 1,188 (1.5\%) & 99.9\% & 0.1\% \\
\texttt{ca-dblp-2010} & \texttt{DBLP} & 226,413 & 716,460 & 185,789 (82.1\%) & 2,076 (0.9\%) & 31,591 (14.0\%) & 6,957 (3.1\%) & 88.1\% & 3.9\% \\
\texttt{soc-gowalla} & \texttt{GWLL} & 196,591 & 950,327 & 109,152 (55.5\%) & 49,907 (25.4\%) & 19,931 (10.1\%) & 17,601 (9.0\%) & 99.2\% & 0.6\% \\
\texttt{soc-delicious} & \texttt{DLCS} & 536,108 & 1,365,961 & 413,357 (77.1\%) & 42,078 (7.8\%) & 75,417 (14.1\%) & 5,256 (1.0\%) & 99.1\% & 0.6\% \\
\texttt{soc-youtube} & \texttt{YOTB} & 495,957 & 1,936,748 & \multicolumn{6}{c}{--} \\
\texttt{soc-flickr} & \texttt{FLKR} & 513,969 & 3,190,452 & \multicolumn{6}{c}{O.O.T.} \\
\texttt{soc-lastfm} & \texttt{LSFM} & 1,191,805 & 4,519,330 & \multicolumn{6}{c}{O.O.T.} \\
\hline
\end{tabular}%
}
\end{center}
}
\end{table*}
\endgroup

\begingroup
\setlength{\tabcolsep}{4pt}
\renewcommand{\arraystretch}{0.7}
\begin{table*}[t!]
{
\begin{center}
\caption{We report the breakdown of node removals by different mechanisms for the DDF $f^{\mathrm{exp}}_{2}$. The first four columns list the dataset, abbreviation, $|V|$, and $|E|$ in the same order as the runtime tables. The columns GF $h=1$, GF $h=2$, LF, and FB report the count and percentage over the total number of nodes $|V|$, of the node removals by global filter with $h=1$, global filter with $h=2$, local filters, and fallback computation, respectively. The rightmost columns, LF $h=1$ and LF $h=2$, report the percentage over the remaining nodes classified by the local filter, when any local filter is hit. Rows marked O.O.T. did not finish for this DDF.}
\label{tab:mechanism_breakdown_exp2}
\resizebox{\linewidth}{!}{%
\begin{tabular}{lcrrrrrrrr}
\hline
Dataset & Abbr. & $|V|$ & $|E|$ & GF $h=1$ & GF $h=2$ & LF & FB & LF $h=1$ & LF $h=2$ \\
\hline
\hline
\texttt{web-polblogs} & \texttt{PBLG} & 643 & 2,280 & 127 (19.8\%) & 15 (2.3\%) & 0 (0.0\%) & 501 (77.9\%) & 0.0\% & 0.0\% \\
\texttt{web-google} & \texttt{GGLE} & 1,299 & 2,773 & 502 (38.6\%) & 7 (0.5\%) & 2 (0.2\%) & 788 (60.7\%) & 96.9\% & 2.2\% \\
\texttt{soc-wiki-Vote} & \texttt{WKVT} & 889 & 2,914 & 284 (31.9\%) & 93 (10.5\%) & 9 (1.0\%) & 503 (56.6\%) & 99.7\% & 0.3\% \\
\texttt{web-edu} & \texttt{WEDU} & 3,031 & 6,474 & 293 (9.7\%) & 0 (0.0\%) & 0 (0.0\%) & 2,738 (90.3\%) & 0.0\% & 0.0\% \\
\texttt{web-BerkStan} & \texttt{BKST} & 12,305 & 19,500 & 8,432 (68.5\%) & 569 (4.6\%) & 289 (2.3\%) & 3,015 (24.5\%) & 65.7\% & 19.7\% \\
\texttt{web-webbase-2001} & \texttt{WBBS} & 16,062 & 25,593 & 5,421 (33.8\%) & 64 (0.4\%) & 9 (0.1\%) & 10,568 (65.8\%) & 77.5\% & 0.1\% \\
\texttt{web-spam} & \texttt{SPAM} & 4,767 & 37,375 & 1,654 (34.7\%) & 262 (5.5\%) & 24 (0.5\%) & 2,827 (59.3\%) & 99.2\% & 0.7\% \\
\texttt{web-indochina-2004} & \texttt{IDCN} & 11,358 & 47,606 & 1,397 (12.3\%) & 4 (0.0\%) & 0 (0.0\%) & 9,957 (87.7\%) & 0.0\% & 0.0\% \\
\texttt{ca-CondMat} & \texttt{CDMT} & 21,363 & 91,286 & 9,480 (44.4\%) & 86 (0.4\%) & 895 (4.2\%) & 10,902 (51.0\%) & 98.4\% & 1.4\% \\
\texttt{soc-epinions} & \texttt{EPNN} & 26,588 & 100,120 & 12,478 (46.9\%) & 825 (3.1\%) & 594 (2.2\%) & 12,691 (47.7\%) & 99.7\% & 0.3\% \\
\texttt{ca-HepPh} & \texttt{HPPH} & 11,203 & 117,618 & 5,064 (45.2\%) & 201 (1.8\%) & 624 (5.6\%) & 5,314 (47.4\%) & 98.9\% & 1.0\% \\
\texttt{ca-AstroPh} & \texttt{ASPH} & 17,903 & 196,972 & 6,497 (36.3\%) & 300 (1.7\%) & 609 (3.4\%) & 10,497 (58.6\%) & 99.5\% & 0.4\% \\
\texttt{soc-brightkite} & \texttt{BRKT} & 56,739 & 212,945 & 23,930 (42.2\%) & 2,309 (4.1\%) & 1,986 (3.5\%) & 28,514 (50.3\%) & 99.8\% & 0.2\% \\
\texttt{soc-douban} & \texttt{DOBN} & 154,908 & 327,162 & 44,137 (28.5\%) & 28 (0.0\%) & 1,260 (0.8\%) & 109,483 (70.7\%) & 99.8\% & 0.2\% \\
\texttt{web-sk-2005} & \texttt{WBSK} & 121,422 & 334,419 & 75,405 (62.1\%) & 3,097 (2.6\%) & 2,321 (1.9\%) & 40,599 (33.4\%) & 95.2\% & 3.1\% \\
\texttt{soc-slashdot} & \texttt{SLDT} & 70,068 & 358,647 & 22,312 (31.8\%) & 2,967 (4.2\%) & 506 (0.7\%) & 44,283 (63.2\%) & 100.0\% & 0.0\% \\
\texttt{soc-Slashdot0811} & \texttt{S811} & 77,360 & 469,180 & 21,359 (27.6\%) & 3,003 (3.9\%) & 294 (0.4\%) & 52,704 (68.1\%) & 100.0\% & 0.0\% \\
\texttt{ca-dblp-2010} & \texttt{DBLP} & 226,413 & 716,460 & 130,751 (57.7\%) & 548 (0.2\%) & 8,386 (3.7\%) & 86,728 (38.3\%) & 97.9\% & 1.8\% \\
\texttt{soc-gowalla} & \texttt{GWLL} & 196,591 & 950,327 & 61,367 (31.2\%) & 8,710 (4.4\%) & 11,309 (5.8\%) & 115,205 (58.6\%) & 99.9\% & 0.1\% \\
\texttt{soc-delicious} & \texttt{DLCS} & 536,108 & 1,365,961 & 204,002 (38.1\%) & 8,309 (1.5\%) & 9,752 (1.8\%) & 314,045 (58.6\%) & 99.8\% & 0.2\% \\
\texttt{soc-youtube} & \texttt{YOTB} & 495,957 & 1,936,748 & 203,148 (41.0\%) & 23,822 (4.8\%) & 32,586 (6.6\%) & 236,401 (47.7\%) & 99.9\% & 0.1\% \\
\texttt{soc-flickr} & \texttt{FLKR} & 513,969 & 3,190,452 & 250,410 (48.7\%) & 5,979 (1.2\%) & 9,258 (1.8\%) & 248,322 (48.3\%) & 99.9\% & 0.1\% \\
\texttt{soc-lastfm} & \texttt{LSFM} & 1,191,805 & 4,519,330 & \multicolumn{6}{c}{O.O.T.} \\
\hline
\end{tabular}%
}
\end{center}
}
\end{table*}
\endgroup

\begingroup
\setlength{\tabcolsep}{4pt}
\renewcommand{\arraystretch}{0.7}
\begin{table*}[t!]
{
\begin{center}
\caption{We report the breakdown of node removals by different mechanisms for the DDF $f^{\mathrm{exp}}_{5}$. The first four columns list the dataset, abbreviation, $|V|$, and $|E|$ in the same order as the runtime tables. The columns GF $h=1$, GF $h=2$, LF, and FB report the count and percentage over the total number of nodes $|V|$, of the node removals by global filter with $h=1$, global filter with $h=2$, local filters, and fallback computation, respectively. The rightmost columns, LF $h=1$ and LF $h=2$, report the percentage over the remaining nodes classified by the local filter, when any local filter is hit. Rows marked O.O.T. did not finish for this DDF.}
\label{tab:mechanism_breakdown_exp5}
\resizebox{\linewidth}{!}{%
\begin{tabular}{lcrrrrrrrr}
\hline
Dataset & Abbr. & $|V|$ & $|E|$ & GF $h=1$ & GF $h=2$ & LF & FB & LF $h=1$ & LF $h=2$ \\
\hline
\hline
\texttt{web-polblogs} & \texttt{PBLG} & 643 & 2,280 & 276 (42.9\%) & 52 (8.1\%) & 4 (0.6\%) & 311 (48.4\%) & 86.2\% & 12.7\% \\
\texttt{web-google} & \texttt{GGLE} & 1,299 & 2,773 & 728 (56.0\%) & 15 (1.2\%) & 6 (0.5\%) & 550 (42.3\%) & 33.1\% & 3.6\% \\
\texttt{soc-wiki-Vote} & \texttt{WKVT} & 889 & 2,914 & 414 (46.6\%) & 195 (21.9\%) & 8 (0.9\%) & 272 (30.6\%) & 99.4\% & 0.6\% \\
\texttt{web-edu} & \texttt{WEDU} & 3,031 & 6,474 & 458 (15.1\%) & 1 (0.0\%) & 1 (0.0\%) & 2,571 (84.8\%) & 0.0\% & 0.0\% \\
\texttt{web-BerkStan} & \texttt{BKST} & 12,305 & 19,500 & 9,573 (77.8\%) & 716 (5.8\%) & 392 (3.2\%) & 1,624 (13.2\%) & 36.0\% & 16.1\% \\
\texttt{web-webbase-2001} & \texttt{WBBS} & 16,062 & 25,593 & 7,508 (46.7\%) & 78 (0.5\%) & 21 (0.1\%) & 8,455 (52.6\%) & 62.4\% & 0.0\% \\
\texttt{web-spam} & \texttt{SPAM} & 4,767 & 37,375 & 2,447 (51.3\%) & 744 (15.6\%) & 25 (0.5\%) & 1,551 (32.5\%) & 99.2\% & 0.8\% \\
\texttt{web-indochina-2004} & \texttt{IDCN} & 11,358 & 47,606 & 5,488 (48.3\%) & 14 (0.1\%) & 3 (0.0\%) & 5,853 (51.5\%) & 14.2\% & 0.0\% \\
\texttt{ca-CondMat} & \texttt{CDMT} & 21,363 & 91,286 & 15,157 (70.9\%) & 788 (3.7\%) & 2,912 (13.6\%) & 2,506 (11.7\%) & 98.6\% & 1.3\% \\
\texttt{soc-epinions} & \texttt{EPNN} & 26,588 & 100,120 & 16,707 (62.8\%) & 3,877 (14.6\%) & 1,096 (4.1\%) & 4,908 (18.5\%) & 99.8\% & 0.2\% \\
\texttt{ca-HepPh} & \texttt{HPPH} & 11,203 & 117,618 & 7,477 (66.7\%) & 1,363 (12.2\%) & 924 (8.2\%) & 1,439 (12.8\%) & 99.1\% & 0.9\% \\
\texttt{ca-AstroPh} & \texttt{ASPH} & 17,903 & 196,972 & 9,905 (55.3\%) & 2,021 (11.3\%) & 733 (4.1\%) & 5,244 (29.3\%) & 99.6\% & 0.4\% \\
\texttt{soc-brightkite} & \texttt{BRKT} & 56,739 & 212,945 & 35,902 (63.3\%) & 9,917 (17.5\%) & 3,442 (6.1\%) & 7,478 (13.2\%) & 99.8\% & 0.2\% \\
\texttt{soc-douban} & \texttt{DOBN} & 154,908 & 327,162 & 97,228 (62.8\%) & 302 (0.2\%) & 13,337 (8.6\%) & 44,041 (28.4\%) & 99.8\% & 0.1\% \\
\texttt{web-sk-2005} & \texttt{WBSK} & 121,422 & 334,419 & 103,550 (85.3\%) & 4,833 (4.0\%) & 1,963 (1.6\%) & 11,076 (9.1\%) & 44.1\% & 14.3\% \\
\texttt{soc-slashdot} & \texttt{SLDT} & 70,068 & 358,647 & 35,878 (51.2\%) & 17,022 (24.3\%) & 752 (1.1\%) & 16,416 (23.4\%) & 100.0\% & 0.0\% \\
\texttt{soc-Slashdot0811} & \texttt{S811} & 77,360 & 469,180 & 38,773 (50.1\%) & 16,298 (21.1\%) & 380 (0.5\%) & 21,909 (28.3\%) & 100.0\% & 0.0\% \\
\texttt{ca-dblp-2010} & \texttt{DBLP} & 226,413 & 716,460 & 182,337 (80.5\%) & 1,350 (0.6\%) & 23,215 (10.3\%) & 19,511 (8.6\%) & 97.6\% & 1.8\% \\
\texttt{soc-gowalla} & \texttt{GWLL} & 196,591 & 950,327 & 101,975 (51.9\%) & 46,513 (23.7\%) & 13,411 (6.8\%) & 34,692 (17.6\%) & 99.9\% & 0.1\% \\
\texttt{soc-delicious} & \texttt{DLCS} & 536,108 & 1,365,961 & 373,764 (69.7\%) & 25,052 (4.7\%) & 49,548 (9.2\%) & 87,744 (16.4\%) & 99.8\% & 0.2\% \\
\texttt{soc-youtube} & \texttt{YOTB} & 495,957 & 1,936,748 & 285,711 (57.6\%) & 84,731 (17.1\%) & 38,108 (7.7\%) & 87,407 (17.6\%) & 99.9\% & 0.1\% \\
\texttt{soc-flickr} & \texttt{FLKR} & 513,969 & 3,190,452 & 392,277 (76.3\%) & 48,894 (9.5\%) & 18,549 (3.6\%) & 54,249 (10.6\%) & 99.9\% & 0.1\% \\
\texttt{soc-lastfm} & \texttt{LSFM} & 1,191,805 & 4,519,330 & \multicolumn{6}{c}{O.O.T.} \\
\hline
\end{tabular}%
}
\end{center}
}
\end{table*}
\endgroup

\clearpage
\begingroup
\setlength{\tabcolsep}{4pt}
\renewcommand{\arraystretch}{0.7}
\begin{table*}[t!]
{
\begin{center}
\caption{We report the breakdown of node removals by different mechanisms for the DDF $f^{\mathrm{exp}}_{10}$. The first four columns list the dataset, abbreviation, $|V|$, and $|E|$ in the same order as the runtime tables. The columns GF $h=1$, GF $h=2$, LF, and FB report the count and percentage over the total number of nodes $|V|$, of the node removals by global filter with $h=1$, global filter with $h=2$, local filters, and fallback computation, respectively. The rightmost columns, LF $h=1$ and LF $h=2$, report the percentage over the remaining nodes classified by the local filter, when any local filter is hit. O.O.T. denotes a timeout. The dash for \texttt{YOTB} indicates unavailable profiling data (Appendix~\ref{appx:empirical_memory}).}
\label{tab:mechanism_breakdown_exp10}
\resizebox{\linewidth}{!}{%
\begin{tabular}{lcrrrrrrrr}
\hline
Dataset & Abbr. & $|V|$ & $|E|$ & GF $h=1$ & GF $h=2$ & LF & FB & LF $h=1$ & LF $h=2$ \\
\hline
\hline
\texttt{web-polblogs} & \texttt{PBLG} & 643 & 2,280 & 322 (50.1\%) & 79 (12.3\%) & 7 (1.1\%) & 235 (36.5\%) & 89.8\% & 9.0\% \\
\texttt{web-google} & \texttt{GGLE} & 1,299 & 2,773 & 747 (57.5\%) & 15 (1.2\%) & 13 (1.0\%) & 524 (40.3\%) & 11.1\% & 2.3\% \\
\texttt{soc-wiki-Vote} & \texttt{WKVT} & 889 & 2,914 & 440 (49.5\%) & 210 (23.6\%) & 10 (1.1\%) & 229 (25.8\%) & 98.7\% & 1.3\% \\
\texttt{web-edu} & \texttt{WEDU} & 3,031 & 6,474 & 610 (20.1\%) & 1 (0.0\%) & 3 (0.1\%) & 2,417 (79.7\%) & 0.0\% & 0.0\% \\
\texttt{web-BerkStan} & \texttt{BKST} & 12,305 & 19,500 & 9,695 (78.8\%) & 711 (5.8\%) & 456 (3.7\%) & 1,443 (11.7\%) & 29.0\% & 14.0\% \\
\texttt{web-webbase-2001} & \texttt{WBBS} & 16,062 & 25,593 & 9,461 (58.9\%) & 140 (0.9\%) & 25 (0.2\%) & 6,436 (40.1\%) & 40.1\% & 0.0\% \\
\texttt{web-spam} & \texttt{SPAM} & 4,767 & 37,375 & 2,747 (57.6\%) & 1,050 (22.0\%) & 28 (0.6\%) & 942 (19.8\%) & 99.0\% & 0.9\% \\
\texttt{web-indochina-2004} & \texttt{IDCN} & 11,358 & 47,606 & 6,037 (53.2\%) & 14 (0.1\%) & 4 (0.0\%) & 5,303 (46.7\%) & 3.3\% & 9.3\% \\
\texttt{ca-CondMat} & \texttt{CDMT} & 21,363 & 91,286 & 15,908 (74.5\%) & 1,280 (6.0\%) & 2,949 (13.8\%) & 1,226 (5.7\%) & 98.3\% & 1.5\% \\
\texttt{soc-epinions} & \texttt{EPNN} & 26,588 & 100,120 & 17,214 (64.7\%) & 5,579 (21.0\%) & 1,141 (4.3\%) & 2,654 (10.0\%) & 99.6\% & 0.2\% \\
\texttt{ca-HepPh} & \texttt{HPPH} & 11,203 & 117,618 & 7,644 (68.2\%) & 1,427 (12.7\%) & 965 (8.6\%) & 1,167 (10.4\%) & 99.0\% & 1.0\% \\
\texttt{ca-AstroPh} & \texttt{ASPH} & 17,903 & 196,972 & 10,727 (59.9\%) & 3,083 (17.2\%) & 733 (4.1\%) & 3,360 (18.8\%) & 99.5\% & 0.4\% \\
\texttt{soc-brightkite} & \texttt{BRKT} & 56,739 & 212,945 & 36,477 (64.3\%) & 11,512 (20.3\%) & 3,518 (6.2\%) & 5,232 (9.2\%) & 99.8\% & 0.2\% \\
\texttt{soc-douban} & \texttt{DOBN} & 154,908 & 327,162 & 110,614 (71.4\%) & 8,604 (5.6\%) & 31,803 (20.5\%) & 3,887 (2.5\%) & 99.9\% & 0.1\% \\
\texttt{web-sk-2005} & \texttt{WBSK} & 121,422 & 334,419 & 106,313 (87.6\%) & 4,471 (3.7\%) & 2,095 (1.7\%) & 8,543 (7.0\%) & 35.8\% & 12.2\% \\
\texttt{soc-slashdot} & \texttt{SLDT} & 70,068 & 358,647 & 36,206 (51.7\%) & 21,919 (31.3\%) & 765 (1.1\%) & 11,178 (16.0\%) & 100.0\% & 0.0\% \\
\texttt{soc-Slashdot0811} & \texttt{S811} & 77,360 & 469,180 & 40,016 (51.7\%) & 25,069 (32.4\%) & 375 (0.5\%) & 11,900 (15.4\%) & 100.0\% & 0.0\% \\
\texttt{ca-dblp-2010} & \texttt{DBLP} & 226,413 & 716,460 & 190,557 (84.2\%) & 2,722 (1.2\%) & 29,886 (13.2\%) & 3,248 (1.4\%) & 95.4\% & 2.3\% \\
\texttt{soc-gowalla} & \texttt{GWLL} & 196,591 & 950,327 & 104,923 (53.4\%) & 47,866 (24.3\%) & 13,483 (6.9\%) & 30,319 (15.4\%) & 99.9\% & 0.1\% \\
\texttt{soc-delicious} & \texttt{DLCS} & 536,108 & 1,365,961 & 390,765 (72.9\%) & 40,760 (7.6\%) & 53,586 (10.0\%) & 50,997 (9.5\%) & 99.8\% & 0.2\% \\
\texttt{soc-youtube} & \texttt{YOTB} & 495,957 & 1,936,748 & \multicolumn{6}{c}{--} \\
\texttt{soc-flickr} & \texttt{FLKR} & 513,969 & 3,190,452 & \multicolumn{6}{c}{O.O.T.} \\
\texttt{soc-lastfm} & \texttt{LSFM} & 1,191,805 & 4,519,330 & \multicolumn{6}{c}{O.O.T.} \\
\hline
\end{tabular}%
}
\end{center}
}
\end{table*}
\endgroup

}

\begingroup
\subsection{Filter Effectiveness throughout Peeling}\label{appx:filter_stages}
\begin{multicols}{2}
Does the one-hop global filter succeed less often as peeling progresses?
We recorded filter checks on ten graphs for each of the six DDFs.
We assign each batch to a stage based on the fraction of nodes already removed when the batch begins.
The early, middle, and late stages cover $[0,20\%)$, $[20\%,80\%)$, and $[80\%,100\%)$, respectively.

For each graph and stage, we divide the number of successful one-hop global filter checks by the number of attempts.
For example, on \texttt{WKVT} with $f^{\mathrm{poly}}_{10}$, the filter succeeded on $178/178$, $313/531$, and $17/34$ attempts across the three stages (\cref{sec:experiments:ablation}).

A stage can pass without a single check, for example when fallback removes the remaining nodes in batches. In that case the hit rate is undefined.
Of the $60$ graph--DDF pairs, $37$ had attempts in both the early and late stages. All $37$ also had attempts in the middle stage.
\end{multicols}

\begin{table}[H]
\centering\small
\caption{One-hop global filter hit rates by peeling stage. Each row uses the same graphs for all three medians. The last column counts graphs with a lower late-stage than early-stage hit rate.}\label{tab:filter_stages}
\begin{tabular}{lrrrrr}
\toprule
& Graphs with & \multicolumn{3}{c}{Median hit rate (\%)} & Lower rate \\
\cmidrule(lr){3-5}
DDF & comparable rates & Early & Middle & Late & late in peeling \\
\midrule
$f^{\mathrm{poly}}_1$ & 0 & -- & -- & -- & -- \\
$f^{\mathrm{poly}}_5$ & 9 & 98.0 & 72.9 & 69.0 & 9/9 \\
$f^{\mathrm{poly}}_{10}$ & 10 & 100.0 & 73.3 & 81.5 & 9/10 \\
$f^{\mathrm{exp}}_2$ & 2 & 97.1 & 93.8 & 91.2 & 1/2 \\
$f^{\mathrm{exp}}_5$ & 7 & 97.0 & 88.2 & 63.8 & 6/7 \\
$f^{\mathrm{exp}}_{10}$ & 9 & 97.9 & 72.1 & 65.0 & 9/9 \\
\bottomrule
\end{tabular}
\end{table}

\Cref{tab:filter_stages} shows that the hit rate fell from the early to the late stage in $34$ of the $37$ comparable cases.
The decline need not be monotonic. For $f^{\mathrm{poly}}_{10}$, the median rose from $73.3\%$ in the middle stage to $81.5\%$ in the late stage, still below the initial $100\%$.
\par\endgroup

\clearpage

\twocolumn
{

\begin{algorithm}[t!]
\small
\caption{\textsc{Sampling-Approx}}
\label{algo:sampling_approx}
\begin{algorithmic}[1]
\Require Graph $G=(V,E)$, DDF $f$, sampling rate $r$, seed $\sigma$, batch threshold $p_{\mathrm{FB}}$, refresh radius $h_{\mathrm{app}}$
\Ensure Approximate coreness $\widehat c(v)$ for each $v\in V$
\State $A\gets V$
\State Sample $R$ from $A$ using $r,\sigma$ and run BFS from each $s\in R$
\While{$A\ne\emptyset$}
  \State $k\gets\min_{v\in A}\widehat d(v)$
  \State $B\gets\{v\in A\mid\widehat d(v)\le k\}$
  \While{$B\ne\emptyset$}
    \State $\widehat c(v)\gets k$ for all $v\in B$
    \If{$B=A$} \State \Return $\widehat c$ \EndIf
    \If{$|B|\ge p_{\mathrm{FB}}|A|$}
      \State $A\gets A\setminus B$
      \State Resample $R$ and rebuild all BFS vectors on $G[A]$
    \Else
      \For{$v\in B$}
        \State $A\gets A\setminus\{v\}$
        \For{$s\in R\setminus\{v\}$ with $\delta_s(v)\le h_{\mathrm{app}}$}
          \State Refresh $\delta_s$ by BFS on $G[A]$
        \EndFor
        \If{$v\in R$}
          \State Remove $v$ and its vector from the sample
          \If{$A\setminus R\ne\emptyset$}
            \State Add the smallest-ID node in $A\setminus R$ to $R$
            \State Run BFS from the new sample on $G[A]$
          \EndIf
        \EndIf
      \EndFor
    \EndIf
    \State $B\gets\{v\in A\mid\widehat d(v)\le k\}$
  \EndWhile
\EndWhile
\State \Return $\widehat c$
\end{algorithmic}
\end{algorithm}

\begingroup
\section{Approximate Decomposition (Supplementing~\S~\ref{sec:experiments:scalability})}\label{appx:approx_methods}
Computing exact $f$-degrees from scratch requires distances from every node to all other reachable nodes. \textsc{Sampling-Approx} instead runs BFS from a sample of nodes and uses each search to estimate the $f$-degrees of all active nodes (\cref{algo:sampling_approx}).

\subsection{Sampling-Based Approximation}
\paragraph{Estimating $f$-degrees.}
Let $A$ be the set of active nodes. To draw a sample $R$, we shuffle the sorted node IDs in $A$ and take the first $q=\lceil r|A|\rceil$. We use seed $\sigma$ initially and derive each subsequent seed from $\sigma$ and the number of rebuilds.
For each $s\in R$, we run BFS on $G[A]$ and store the distance $\delta_s(v)$ to each active node $v$. Scaling the sampled contributions gives the estimate
\[
  \widehat d(v)=\frac{|A|}{|R|}\sum_{s\in R\setminus\{v\}} f(\delta_s(v)).
\]
We update the sum whenever a sampled node or its distance vector changes and apply the current factor $|A|/|R|$ when evaluating $\widehat d(v)$.

\paragraph{Updating the sample and distances.}
If a peeling round removes at least a fraction $p_{\mathrm{FB}}$ of the active nodes, we draw a fresh sample from the remaining nodes and rebuild all sampled distance vectors.
For smaller batches, we remove nodes one at a time.
After removing $v$, we rerun BFS from each surviving sampled node $s$ whose stored distance $\delta_s(v)$ is at most $h_{\mathrm{app}}$. We reuse the other vectors.
If $v$ belongs to $R$, we replace it with the unsampled active node of smallest ID and run BFS from that node. If none remains, the sample shrinks.

\paragraph{Time and space.}
The initial $q$ searches take $O(q(n+m))$ time. Storing one length-$n$ vector per sampled node takes $O(qn)$ space. With a fixed number of workers, total space is $O(rn^2+n+m)$ and remains quadratic for fixed $r$.

\subsection{Sampling Accuracy and Efficiency}
{
\begin{table}[t!]
\begingroup
\color{black}
\arrayrulecolor{black}
\centering
\setlength{\tabcolsep}{3pt}
\caption{Sampling with $f^{\mathrm{poly}}_1$ and $r=1\%$. Times are in seconds. SU is exact time divided by sampling time. Pearson, Spearman, and relative $\ell_1$ error compare sampled and exact coreness.}
\label{tab:approx_summary}
\resizebox{\linewidth}{!}{%
\begin{tabular}{lrrrrrrr}
\hline
Dataset & $|V|$ & Exact (s) & Approx. (s) & SU & Pearson & Spearman & Rel.~L1 \\
\hline
\texttt{GWLL} & 197K & 8,848.5 & 338.2 & $26.2\times$ & 0.999 & 0.988 & 0.010 \\
\texttt{DBLP} & 226K & 7,388.5 & 199.7 & $37.0\times$ & 1.000 & 0.984 & 0.003 \\
\texttt{YOTB} & 496K & 49,461.0 & 1,800.2 & $27.5\times$ & 0.999 & 0.978 & 0.013 \\
\texttt{FLKR} & 514K & 64,132.3 & 2,550.2 & $25.1\times$ & 0.992 & 0.919 & 0.026 \\
\texttt{DLCS} & 536K & 35,782.4 & 1,505.5 & $23.8\times$ & 1.000 & 0.982 & 0.007 \\
\hline
\end{tabular}
}

\arrayrulecolor{black}
\endgroup
\end{table}
}

We sample $1\%$ of the active nodes at each rebuild ($r=0.01$) and use $\sigma=1$, $p_{\mathrm{FB}}=0.01$, and $h_{\mathrm{app}}=2$.
\Cref{tab:approx_summary} compares sampling with exact \ours on the five largest graphs where both methods finished under $f^{\mathrm{poly}}_1$. Sampling was $23.8\times$--$37.0\times$ faster, with Spearman correlations of $.919$--$.988$ between approximate and exact coreness.

\Cref{tab:approx_poly1,tab:approx_poly5,tab:approx_poly10,tab:approx_exp2,tab:approx_exp5,tab:approx_exp10} report results for all six DDFs. O.O.T. and O.O.M. indicate runs that exceeded the time or memory limit, respectively. A dash denotes an unavailable comparison.
\par\endgroup

\begin{table*}[t!]
{
\centering
\tiny
\renewcommand{\arraystretch}{0.82}
\setlength{\tabcolsep}{8pt}
\caption{Per-dataset \textsc{Sampling-Approx} results for $f^{\mathrm{poly}}_{1}$. Exact time is the BiFiPeel running time reported in the corresponding manuscript table; SU is BiFiPeel time divided by approximate time.}
\label{tab:approx_poly1}
\resizebox{\textwidth}{!}{%
\begin{tabular}{llrrrrrr}
\hline
Dataset & Abbr. & BiFiPeel (s) & Approx. (s) & SU & Pearson & Spearman & Rel. L1 \\
\hline
web-polblogs & \texttt{PBLG} & 0.039 & 0.003 & 14.7 & 0.950 & 0.758 & 0.086 \\
web-google & \texttt{GGLE} & 0.109 & 0.006 & 19.3 & 0.870 & 0.854 & 0.051 \\
soc-wiki-Vote & \texttt{WKVT} & 0.061 & 0.006 & 10.8 & 0.887 & 0.772 & 0.042 \\
web-edu & \texttt{WEDU} & 0.266 & 0.008 & 33.8 & 0.997 & 0.974 & 0.013 \\
web-BerkStan & \texttt{BKST} & 10.094 & 0.178 & 56.7 & 0.987 & 0.852 & 0.024 \\
web-webbase-2001 & \texttt{WBBS} & 6.293 & 0.089 & 70.8 & 0.989 & 0.896 & 0.027 \\
web-spam & \texttt{SPAM} & 6.527 & 0.128 & 51.2 & 0.992 & 0.934 & 0.011 \\
web-indochina-2004 & \texttt{IDCN} & 4.333 & 0.067 & 64.5 & 0.993 & 0.993 & 0.048 \\
ca-CondMat & \texttt{CDMT} & 52.2 & 0.981 & 53.2 & 0.997 & 0.947 & 0.003 \\
soc-epinions & \texttt{EPNN} & 73.3 & 1.291 & 56.8 & 0.996 & 0.904 & 0.026 \\
ca-HepPh & \texttt{HPPH} & 28.5 & 0.499 & 57.2 & 0.995 & 0.953 & 0.006 \\
ca-AstroPh & \texttt{ASPH} & 91.6 & 3.530 & 25.9 & 0.998 & 0.958 & 0.004 \\
soc-brightkite & \texttt{BRKT} & 373.4 & 10.0 & 37.3 & 0.996 & 0.971 & 0.026 \\
soc-douban & \texttt{DOBN} & 1,178.1 & 63.5 & 18.6 & 0.993 & 0.949 & 0.002 \\
web-sk-2005 & \texttt{WBSK} & 2,414.1 & 65.8 & 36.7 & 0.994 & 0.969 & 0.015 \\
soc-slashdot & \texttt{SLDT} & 743.3 & 40.9 & 18.2 & 0.996 & 0.885 & 0.021 \\
soc-Slashdot0811 & \texttt{S811} & 1,094.0 & 109.6 & 10.0 & 0.997 & 0.939 & 0.021 \\
ca-dblp-2010 & \texttt{DBLP} & 7,388.5 & 199.7 & 37.0 & 1.000 & 0.984 & 0.003 \\
soc-gowalla & \texttt{GWLL} & 8,848.5 & 338.2 & 26.2 & 0.999 & 0.988 & 0.010 \\
soc-delicious & \texttt{DLCS} & 35,782.4 & 1,505.5 & 23.8 & 1.000 & 0.982 & 0.007 \\
soc-youtube & \texttt{YOTB} & 49,461.0 & 1,800.2 & 27.5 & 0.999 & 0.978 & 0.013 \\
soc-flickr & \texttt{FLKR} & 64,132.3 & 2,550.2 & 25.1 & 0.992 & 0.919 & 0.026 \\
soc-lastfm & \texttt{LSFM} & 199,691.8 & O.O.M. & -- & -- & -- & -- \\
\hline
\end{tabular}%
}
}
\end{table*}
\begin{table*}[t!]
{
\centering
\tiny
\renewcommand{\arraystretch}{0.82}
\setlength{\tabcolsep}{8pt}
\caption{Per-dataset \textsc{Sampling-Approx} results for $f^{\mathrm{poly}}_{5}$. Exact time is the BiFiPeel running time reported in the corresponding manuscript table; SU is BiFiPeel time divided by approximate time.}
\label{tab:approx_poly5}
\resizebox{\textwidth}{!}{%
\begin{tabular}{llrrrrrr}
\hline
Dataset & Abbr. & BiFiPeel (s) & Approx. (s) & SU & Pearson & Spearman & Rel. L1 \\
\hline
web-polblogs & \texttt{PBLG} & 0.176 & 0.004 & 42.4 & 0.682 & 0.731 & 0.879 \\
web-google & \texttt{GGLE} & 0.306 & 0.007 & 42.6 & 0.131 & 0.337 & 0.924 \\
soc-wiki-Vote & \texttt{WKVT} & 0.460 & 0.006 & 78.0 & 0.782 & 0.798 & 0.811 \\
web-edu & \texttt{WEDU} & 0.681 & 0.009 & 80.0 & 0.184 & 0.415 & 0.485 \\
web-BerkStan & \texttt{BKST} & 37.285 & 0.279 & 133.4 & 0.160 & 0.427 & 0.959 \\
web-webbase-2001 & \texttt{WBBS} & 37.584 & 0.238 & 158.2 & 0.964 & 0.786 & 0.357 \\
web-spam & \texttt{SPAM} & 54.705 & 1.985 & 27.6 & 0.913 & 0.928 & 0.459 \\
web-indochina-2004 & \texttt{IDCN} & 32.457 & 0.140 & 232.2 & 0.305 & 0.497 & 0.630 \\
ca-CondMat & \texttt{CDMT} & 268.9 & 9.007 & 29.9 & 0.904 & 0.914 & 0.419 \\
soc-epinions & \texttt{EPNN} & 577.7 & 28.2 & 20.5 & 0.883 & 0.946 & 0.190 \\
ca-HepPh & \texttt{HPPH} & 220.4 & 8.439 & 26.1 & 0.718 & 0.926 & 0.609 \\
ca-AstroPh & \texttt{ASPH} & 759.3 & 138.1 & 5.5 & 0.940 & 0.932 & 0.311 \\
soc-brightkite & \texttt{BRKT} & 2,427.0 & 290.8 & 8.3 & 0.935 & 0.942 & 0.333 \\
soc-douban & \texttt{DOBN} & 4,634.7 & 848.7 & 5.5 & 0.935 & 0.890 & 0.258 \\
web-sk-2005 & \texttt{WBSK} & 15,009.6 & 35.8 & 418.9 & 0.262 & 0.338 & 0.811 \\
soc-slashdot & \texttt{SLDT} & 9,434.5 & 8,058.9 & 1.2 & 0.970 & 0.973 & 0.177 \\
soc-Slashdot0811 & \texttt{S811} & 20,672.9 & 17,799.1 & 1.2 & 0.971 & 0.970 & 0.179 \\
ca-dblp-2010 & \texttt{DBLP} & 44,360.4 & 967.2 & 45.9 & 0.881 & 0.948 & 0.247 \\
soc-gowalla & \texttt{GWLL} & 112,326.1 & 13,302.1 & 8.4 & 0.991 & 0.980 & 0.079 \\
soc-delicious & \texttt{DLCS} & 209,478.5 & 52,411.2 & 4.0 & 0.973 & 0.958 & 0.083 \\
soc-youtube & \texttt{YOTB} & 899,281.2 & 81,693.3 & 11.0 & 0.990 & 0.939 & 0.207 \\
soc-flickr & \texttt{FLKR} & 1,526,157.7 & 609,244.3 & 2.5 & 0.966 & 0.983 & 0.204 \\
soc-lastfm & \texttt{LSFM} & O.O.T. & O.O.M. & -- & -- & -- & -- \\
\hline
\end{tabular}%
}
}
\end{table*}
\begin{table*}[t!]
{
\centering
\tiny
\renewcommand{\arraystretch}{0.82}
\setlength{\tabcolsep}{8pt}
\caption{Per-dataset \textsc{Sampling-Approx} results for $f^{\mathrm{poly}}_{10}$. SU is the exact time from \cref{tab:time_poly_10} divided by the sampling time. For \texttt{YOTB}, we compare sampling with an earlier exact run whose scores were not retained (Appendix~\ref{appx:empirical_memory}).}
\label{tab:approx_poly10}
\resizebox{\textwidth}{!}{%
\begin{tabular}{llrrrrrr}
\hline
Dataset & Abbr. & BiFiPeel (s) & Approx. (s) & SU & Pearson & Spearman & Rel. L1 \\
\hline
web-polblogs & \texttt{PBLG} & 0.194 & 0.003 & 65.2 & 0.008 & 0.433 & 0.986 \\
web-google & \texttt{GGLE} & 0.321 & 0.008 & 40.7 & 0.062 & 0.223 & 1.000 \\
soc-wiki-Vote & \texttt{WKVT} & 0.471 & 0.010 & 49.0 & 0.689 & 0.784 & 0.999 \\
web-edu & \texttt{WEDU} & 1.400 & 0.007 & 212.8 & 0.225 & 0.145 & 0.995 \\
web-BerkStan & \texttt{BKST} & 36.762 & 0.232 & 158.3 & 0.101 & 0.282 & 1.000 \\
web-webbase-2001 & \texttt{WBBS} & 39.070 & 0.223 & 175.2 & 0.127 & 0.395 & 0.919 \\
web-spam & \texttt{SPAM} & 55.596 & 0.579 & 96.1 & 0.712 & 0.807 & 0.976 \\
web-indochina-2004 & \texttt{IDCN} & 45.035 & 0.152 & 296.1 & 0.135 & 0.053 & 0.997 \\
ca-CondMat & \texttt{CDMT} & 310.8 & 3.806 & 81.7 & 0.494 & 0.650 & 0.995 \\
soc-epinions & \texttt{EPNN} & 633.9 & 37.006 & 17.1 & 0.644 & 0.784 & 0.963 \\
ca-HepPh & \texttt{HPPH} & 222.3 & 2.179 & 102.0 & 0.878 & 0.732 & 0.783 \\
ca-AstroPh & \texttt{ASPH} & 875.6 & 135.449 & 6.5 & 0.745 & 0.805 & 0.977 \\
soc-brightkite & \texttt{BRKT} & 3,542.3 & 866.798 & 4.1 & 0.519 & 0.760 & 1.208 \\
soc-douban & \texttt{DOBN} & 12,032.8 & 3,530.9 & 3.4 & 0.546 & 0.788 & 1.209 \\
web-sk-2005 & \texttt{WBSK} & 9,956.3 & 33.6 & 296.4 & -0.025 & 0.044 & 0.999 \\
soc-slashdot & \texttt{SLDT} & 17,544.0 & 8,687.3 & 2.0 & 0.663 & 0.854 & 0.774 \\
soc-Slashdot0811 & \texttt{S811} & 34,232.7 & 20,591.2 & 1.7 & 0.665 & 0.856 & 0.769 \\
ca-dblp-2010 & \texttt{DBLP} & 206,285.2 & 417.9 & 493.6 & 0.280 & 0.448 & 0.997 \\
soc-gowalla & \texttt{GWLL} & 193,726.4 & 24,753.1 & 7.8 & 0.704 & 0.815 & 0.628 \\
soc-delicious & \texttt{DLCS} & 445,547.4 & 54,921.5 & 8.1 & 0.455 & 0.662 & 0.874 \\
soc-youtube & \texttt{YOTB} & 1,997,951.5 & 287,223.2 & 7.0 & -- & -- & -- \\
soc-flickr & \texttt{FLKR} & O.O.T. & O.O.T. & -- & -- & -- & -- \\
soc-lastfm & \texttt{LSFM} & O.O.T. & O.O.M. & -- & -- & -- & -- \\
\hline
\end{tabular}%
}
}
\end{table*}
\begin{table*}[t!]
{
\centering
\tiny
\renewcommand{\arraystretch}{0.82}
\setlength{\tabcolsep}{8pt}
\caption{Per-dataset \textsc{Sampling-Approx} results for $f^{\mathrm{exp}}_{2}$. Exact time is the BiFiPeel running time reported in the corresponding manuscript table; SU is BiFiPeel time divided by approximate time.}
\label{tab:approx_exp2}
\resizebox{\textwidth}{!}{%
\begin{tabular}{llrrrrrr}
\hline
Dataset & Abbr. & BiFiPeel (s) & Approx. (s) & SU & Pearson & Spearman & Rel. L1 \\
\hline
web-polblogs & \texttt{PBLG} & 0.071 & 0.004 & 18.8 & 0.911 & 0.715 & 0.177 \\
web-google & \texttt{GGLE} & 0.231 & 0.007 & 33.4 & 0.925 & 0.898 & 0.140 \\
soc-wiki-Vote & \texttt{WKVT} & 0.247 & 0.006 & 41.5 & 0.909 & 0.908 & 0.060 \\
web-edu & \texttt{WEDU} & 0.313 & 0.008 & 39.8 & 0.996 & 0.973 & 0.045 \\
web-BerkStan & \texttt{BKST} & 28.822 & 0.274 & 105.2 & 0.961 & 0.951 & 0.399 \\
web-webbase-2001 & \texttt{WBBS} & 23.977 & 0.213 & 112.3 & 0.980 & 0.984 & 0.103 \\
web-spam & \texttt{SPAM} & 13.223 & 0.302 & 43.8 & 0.988 & 0.968 & 0.023 \\
web-indochina-2004 & \texttt{IDCN} & 10.355 & 0.079 & 131.2 & 0.981 & 0.454 & 0.028 \\
ca-CondMat & \texttt{CDMT} & 152.4 & 4.521 & 33.7 & 0.996 & 0.984 & 0.014 \\
soc-epinions & \texttt{EPNN} & 228.3 & 6.606 & 34.6 & 0.993 & 0.965 & 0.183 \\
ca-HepPh & \texttt{HPPH} & 93.5 & 3.457 & 27.0 & 0.971 & 0.983 & 0.037 \\
ca-AstroPh & \texttt{ASPH} & 215.8 & 19.8 & 10.9 & 0.997 & 0.983 & 0.019 \\
soc-brightkite & \texttt{BRKT} & 1,178.1 & 133.3 & 8.8 & 0.986 & 0.964 & 0.225 \\
soc-douban & \texttt{DOBN} & 3,347.8 & 461.9 & 7.2 & 0.964 & 0.918 & 0.119 \\
web-sk-2005 & \texttt{WBSK} & 5,908.7 & 66.5 & 88.8 & 0.981 & 0.981 & 0.197 \\
soc-slashdot & \texttt{SLDT} & 1,760.6 & 427.4 & 4.1 & 0.995 & 0.969 & 0.112 \\
soc-Slashdot0811 & \texttt{S811} & 2,291.1 & 903.4 & 2.5 & 0.997 & 0.956 & 0.099 \\
ca-dblp-2010 & \texttt{DBLP} & 23,454.7 & 1,106.5 & 21.2 & 0.994 & 0.974 & 0.024 \\
soc-gowalla & \texttt{GWLL} & 26,547.0 & 3,455.7 & 7.7 & 0.994 & 0.921 & 0.121 \\
soc-delicious & \texttt{DLCS} & 99,093.7 & 10,279.0 & 9.6 & 0.993 & 0.945 & 0.076 \\
soc-youtube & \texttt{YOTB} & 411,818.3 & 130,836.6 & 3.1 & 0.996 & 0.971 & 0.135 \\
soc-flickr & \texttt{FLKR} & 148,678.5 & 39,504.2 & 3.8 & 0.996 & 0.976 & 0.154 \\
soc-lastfm & \texttt{LSFM} & O.O.T. & O.O.M. & -- & -- & -- & -- \\
\hline
\end{tabular}%
}
}
\end{table*}
\begin{table*}[t!]
{
\centering
\tiny
\renewcommand{\arraystretch}{0.82}
\setlength{\tabcolsep}{8pt}
\caption{Per-dataset \textsc{Sampling-Approx} results for $f^{\mathrm{exp}}_{5}$. Exact time is the BiFiPeel running time reported in the corresponding manuscript table; SU is BiFiPeel time divided by approximate time.}
\label{tab:approx_exp5}
\resizebox{\textwidth}{!}{%
\begin{tabular}{llrrrrrr}
\hline
Dataset & Abbr. & BiFiPeel (s) & Approx. (s) & SU & Pearson & Spearman & Rel. L1 \\
\hline
web-polblogs & \texttt{PBLG} & 0.176 & 0.003 & 52.3 & 0.856 & 0.856 & 0.589 \\
web-google & \texttt{GGLE} & 0.314 & 0.006 & 56.0 & 0.460 & 0.649 & 0.717 \\
soc-wiki-Vote & \texttt{WKVT} & 0.387 & 0.007 & 51.8 & 0.895 & 0.908 & 0.592 \\
web-edu & \texttt{WEDU} & 0.476 & 0.008 & 58.9 & 0.960 & 0.777 & 0.120 \\
web-BerkStan & \texttt{BKST} & 37.949 & 0.219 & 173.7 & 0.405 & 0.588 & 0.910 \\
web-webbase-2001 & \texttt{WBBS} & 31.073 & 0.231 & 134.6 & 0.992 & 0.855 & 0.242 \\
web-spam & \texttt{SPAM} & 34.097 & 0.480 & 71.0 & 0.968 & 0.915 & 0.245 \\
web-indochina-2004 & \texttt{IDCN} & 28.554 & 0.142 & 201.7 & 0.813 & 0.890 & 0.454 \\
ca-CondMat & \texttt{CDMT} & 248.9 & 9.977 & 24.9 & 0.974 & 0.966 & 0.126 \\
soc-epinions & \texttt{EPNN} & 419.3 & 30.4 & 13.8 & 0.963 & 0.968 & 0.356 \\
ca-HepPh & \texttt{HPPH} & 201.2 & 8.222 & 24.5 & 0.951 & 0.974 & 0.190 \\
ca-AstroPh & \texttt{ASPH} & 485.4 & 89.1 & 5.4 & 0.988 & 0.981 & 0.066 \\
soc-brightkite & \texttt{BRKT} & 2,369.6 & 329.3 & 7.2 & 0.975 & 0.960 & 0.553 \\
soc-douban & \texttt{DOBN} & 7,434.0 & 1,127.6 & 6.6 & 0.964 & 0.926 & 0.439 \\
web-sk-2005 & \texttt{WBSK} & 15,639.6 & 36.6 & 427.8 & 0.846 & 0.648 & 0.685 \\
soc-slashdot & \texttt{SLDT} & 7,991.6 & 3,858.1 & 2.1 & 0.971 & 0.967 & 0.194 \\
soc-Slashdot0811 & \texttt{S811} & 13,173.3 & 9,631.9 & 1.4 & 0.973 & 0.968 & 0.188 \\
ca-dblp-2010 & \texttt{DBLP} & 39,406.4 & 1,750.6 & 22.5 & 0.959 & 0.966 & 0.259 \\
soc-gowalla & \texttt{GWLL} & 110,142.2 & 17,163.2 & 6.4 & 0.986 & 0.990 & 0.110 \\
soc-delicious & \texttt{DLCS} & 217,898.5 & 65,130.0 & 3.3 & 0.970 & 0.968 & 0.110 \\
soc-youtube & \texttt{YOTB} & 1,020,900.0 & 441,978.9 & 2.3 & 0.970 & 0.979 & 0.266 \\
soc-flickr & \texttt{FLKR} & 707,813.0 & 484,948.3 & 1.5 & 0.967 & 0.987 & 0.246 \\
soc-lastfm & \texttt{LSFM} & O.O.T. & O.O.M & -- & -- & -- & -- \\
\hline
\end{tabular}%
}
}
\end{table*}

\begin{table*}[t!]
{
\centering
\tiny
\renewcommand{\arraystretch}{0.82}
\setlength{\tabcolsep}{8pt}
\caption{Per-dataset \textsc{Sampling-Approx} results for $f^{\mathrm{exp}}_{10}$. SU is the exact time from \cref{tab:time_exp_10} divided by the sampling time. For \texttt{YOTB}, we compare sampling with an earlier exact run whose scores were not retained (Appendix~\ref{appx:empirical_memory}).}
\label{tab:approx_exp10}
\resizebox{\textwidth}{!}{%
\begin{tabular}{llrrrrrr}
\hline
Dataset & Abbr. & BiFiPeel (s) & Approx. (s) & SU & Pearson & Spearman & Rel. L1 \\
\hline
web-polblogs & \texttt{PBLG} & 0.221 & 0.003 & 72.1 & 0.726 & 0.879 & 0.530 \\
web-google & \texttt{GGLE} & 0.330 & 0.006 & 53.8 & 0.248 & 0.432 & 0.979 \\
soc-wiki-Vote & \texttt{WKVT} & 0.418 & 0.008 & 53.0 & 0.778 & 0.887 & 0.621 \\
web-edu & \texttt{WEDU} & 0.614 & 0.009 & 65.2 & 0.384 & 0.618 & 0.711 \\
web-BerkStan & \texttt{BKST} & 38.885 & 0.214 & 181.4 & 0.173 & 0.361 & 0.991 \\
web-webbase-2001 & \texttt{WBBS} & 38.133 & 0.249 & 153.3 & 0.984 & 0.768 & 0.331 \\
web-spam & \texttt{SPAM} & 48.837 & 0.753 & 64.8 & 0.956 & 0.934 & 0.326 \\
web-indochina-2004 & \texttt{IDCN} & 32.015 & 0.173 & 185.0 & 0.569 & 0.817 & 0.708 \\
ca-CondMat & \texttt{CDMT} & 270.2 & 15.8 & 17.1 & 0.930 & 0.932 & 0.345 \\
soc-epinions & \texttt{EPNN} & 546.0 & 27.8 & 19.7 & 0.891 & 0.952 & 0.291 \\
ca-HepPh & \texttt{HPPH} & 218.0 & 3.740 & 58.3 & 0.982 & 0.961 & 0.403 \\
ca-AstroPh & \texttt{ASPH} & 641.1 & 137.6 & 4.7 & 0.967 & 0.965 & 0.176 \\
soc-brightkite & \texttt{BRKT} & 2,646.8 & 881.6 & 3.0 & 0.921 & 0.975 & 0.611 \\
soc-douban & \texttt{DOBN} & 11,498.2 & 2,299.0 & 5.0 & 0.834 & 0.921 & 0.503 \\
web-sk-2005 & \texttt{WBSK} & 15,502.6 & 32.9 & 470.6 & 0.464 & 0.382 & 0.927 \\
soc-slashdot & \texttt{SLDT} & 11,078.2 & 7,315.2 & 1.5 & 0.954 & 0.980 & 0.205 \\
soc-Slashdot0811 & \texttt{S811} & 23,058.1 & 15,479.0 & 1.5 & 0.955 & 0.977 & 0.204 \\
ca-dblp-2010 & \texttt{DBLP} & 106,916.5 & 1,317.0 & 81.2 & 0.847 & 0.879 & 0.581 \\
soc-gowalla & \texttt{GWLL} & 111,211.3 & 25,553.0 & 4.4 & 0.984 & 0.991 & 0.157 \\
soc-delicious & \texttt{DLCS} & 269,148.5 & 82,938.1 & 3.2 & 0.943 & 0.959 & 0.168 \\
soc-youtube & \texttt{YOTB} & 1,265,763.6 & 171,420.1 & 7.4 & -- & -- & -- \\
soc-flickr & \texttt{FLKR} & O.O.T. & O.O.T. & -- & -- & -- & -- \\
soc-lastfm & \texttt{LSFM} & O.O.T. & O.O.M. & -- & -- & -- & -- \\
\hline
\end{tabular}%
}
}
\end{table*}
\begingroup
\subsection{Sources of Sampling Error}
Two sources of error can change the peeling order. First, under steep decay, a few nearby nodes can account for much of the $f$-degree. A sample that misses them can underestimate the score. Second, a deletion can change shortest paths from a sampled node beyond the refresh radius, leaving its stored distances out of date.

For applications that rank nodes, Pearson correlation alone can be misleading. On \texttt{IDCN} with $f^{\mathrm{exp}}_2$, Pearson correlation is $.981$, yet Spearman rank correlation is only $.454$ (\cref{tab:approx_exp2}).

For steep decay, see the alternative in \cref{appx:truncation}.
\par\endgroup
\clearpage
}
\onecolumn
\begingroup
\subsection{Bounded-Hop Truncation}\label{appx:truncation}
Under steep decay, missing even one nearby node can substantially change the estimated $f$-degree.
Truncation retains every contribution within $H$ hops and sets all others to zero.
As in \cref{sec:experiments:scalability}, we compute exact coreness for $f_H(d)=f(d)\mathbf{1}\{d\le H\}$ and use it to approximate coreness for $f$.

\begin{multicols}{2}
\paragraph{Which nodes need updates?}
We peel nodes in batches at the current coreness level. Before deleting each batch, we run a multi-source BFS from the batch to depth $H$.
We then remove the batch and recompute the $f_H$-degrees of surviving nodes reached by this search, using BFS to depth $H$ in the remaining graph.
A node outside the search radius cannot lose a path of length at most $H$ through a removed node. Since deletions cannot shorten distances, its $f_H$-degree is unchanged.

\paragraph{How much can a score change?}
On an $n$-node graph, truncation satisfies
\[
0\le c(v;f,G)-c(v;f_H,G)\le (n-1)f(H+1).
\]
Indeed, in any induced subgraph, each node loses at most $n-1$ contributions, each at most $f(H+1)$.
Thus, the original core containing $v$ at its highest level still meets the degree requirement after lowering that level by this bound. Conversely, every $(k,f_H)$-core meets the $(k,f)$ degree requirement.
This bound allows nodes with close scores to change order.
\end{multicols}

\begin{table}[H]
\centering
\small
\setlength{\tabcolsep}{5pt}
\caption{Spearman correlation with full-range exact coreness. For each DDF, we compare three truncation radii with $1\%$ sampling (Sample, from \cref{tab:approx_poly1,tab:approx_exp5,tab:approx_poly10}). Values of $1.0000$ are rounded. Dashes mark runs that exceeded the $1{,}800$-second limit in all three repetitions.}
\label{tab:truncation_radii}
\begin{tabular}{@{}l*{12}{r}@{}}
\toprule
& \multicolumn{4}{c}{$f^{\mathrm{poly}}_1$} & \multicolumn{4}{c}{$f^{\mathrm{exp}}_5$} & \multicolumn{4}{c}{$f^{\mathrm{poly}}_{10}$} \\
\cmidrule(lr){2-5}\cmidrule(lr){6-9}\cmidrule(l){10-13}
Dataset & $H=2$ & $H=3$ & $H=4$ & Sample & $H=2$ & $H=3$ & $H=4$ & Sample & $H=2$ & $H=3$ & $H=4$ & Sample \\
\midrule
\texttt{PBLG} & .5338 & .5580 & .5964 & .758 & .9808 & .9991 & .9999 & .856 & .9999 & 1.0000 & 1.0000 & .433 \\
\texttt{GGLE} & .4144 & .5731 & .6771 & .854 & .9124 & .9834 & .9984 & .649 & .9997 & .9999 & 1.0000 & .223 \\
\texttt{WKVT} & .5134 & .6005 & .6686 & .772 & .9734 & .9976 & 1.0000 & .908 & .9999 & 1.0000 & 1.0000 & .784 \\
\texttt{BKST} & .2088 & .3333 & .4527 & .852 & .8490 & .9539 & .9891 & .588 & .9975 & .9994 & .9999 & .282 \\
\texttt{HPPH} & .4746 & .5314 & .5590 & .953 & .9612 & .9978 & 1.0000 & .974 & .9999 & 1.0000 & 1.0000 & .732 \\
\texttt{EPNN} & .4824 & .5473 & .5712 & .904 & .9587 & .9968 & -- & .968 & .9968 & .9997 & -- & .784 \\
\bottomrule
\end{tabular}
\end{table}

\begin{multicols}{2}
\paragraph{When does a small radius suffice?}
In \cref{tab:truncation_radii}, two-hop truncation achieves a Spearman correlation of at least $.9968$ on all six graphs under $f^{\mathrm{poly}}_{10}$.
Under $f^{\mathrm{poly}}_1$, even four-hop truncation falls short of sampling on every graph.
For $f^{\mathrm{exp}}_5$, increasing $H$ from two to three improves the correlation on all six graphs, most notably on \texttt{BKST} (from $.8490$ to $.9539$).

\paragraph{Cost of increasing the radius.}
A larger radius can expand both the set of nodes that may require updates and the search from each such node.
On \texttt{HPPH} with $f^{\mathrm{exp}}_5$, increasing $H$ from two to three raises the correlation from $.9612$ to $.9978$, while median runtime over three runs with 20 workers rises from $2.93$ to $89.9$ seconds.
At four hops, runtime reaches $568$ seconds for a further gain of about $.002$ in correlation.
\end{multicols}

\begin{table}[H]
\centering
\small
\caption{Two-hop truncation with $f^{\mathrm{poly}}_{10}$ on larger graphs. We report median algorithm time over three runs with 20 workers. A dash indicates that no matching full-range exact scores were available for comparison.}
\label{tab:truncation_scale}
\begin{tabular}{@{}lrrrr@{}}
\toprule
Dataset & Nodes & Edges & Runtime (s) & Spearman \\
\midrule
\texttt{DLCS} & 536,108 & 1,365,961 & 153.2 & .987 \\
\texttt{YOTB} & 495,957 & 1,936,748 & 2,379.9 & -- \\
Pokec-320K & 320,000 & 5,391,626 & 2,149.7 & -- \\
Pokec-640K & 640,000 & 12,609,464 & 8,638.6 & -- \\
\bottomrule
\end{tabular}
\end{table}

\begin{multicols}{2}
\paragraph{Ranking accuracy on Delicious.}
On \texttt{DLCS} with $f^{\mathrm{poly}}_{10}$, two-hop truncation achieves a correlation of $.987$, compared with $.662$ for sampling (\cref{tab:truncation_delicious}).
Both correlations use scores from the same full-range exact run ($70.7$ hours).
The $123.8$-hour exact runtime in \cref{tab:truncation_delicious} comes from a separate run reported in \cref{tab:time_poly_10}.
We use the recorded runtimes for context because the three methods were timed in separate experiments.

\paragraph{Scalability on Pokec.}
Two-hop truncation finishes in $35.8$ minutes on Pokec-320K and $2.4$ hours on Pokec-640K (\cref{tab:truncation_scale}).
These times measure exact decomposition for the truncated DDF. For both Pokec graphs and \texttt{YOTB}, we can assess runtime only, since we lack matching full-range scores for $f^{\mathrm{poly}}_{10}$.
\end{multicols}
\par\endgroup

\clearpage
\begingroup
\subsection{Scalability on Pokec}\label{appx:pokec}
\begin{multicols}{2}
We examine how the runtime and memory requirements of decomposition change as the input graph grows (\cref{fig:scala_pokec}).
We used snowball sampling on \texttt{soc-pokec} with random seed $42$, doubling the number of nodes at each step from $10{,}000$ to $1{,}280{,}000$.
The time limit was seven days per run.

We used the slowly decaying $f^{\mathrm{poly}}_1$ for all three methods. For \textsc{Sampling-Approx}, we sampled $1\%$ of the nodes with random seed $1$, giving $100$ sampled targets initially on Pokec-10K and $6{,}400$ on Pokec-640K.
The truncation experiments in Appendix~\ref{appx:truncation} use a different DDF, $f^{\mathrm{poly}}_{10}$.
\end{multicols}

\begin{table}[H]
\centering\small
\caption{Runtime in seconds on Pokec subgraphs with $f^{\mathrm{poly}}_1$, including initialization. O.O.T. indicates that the run exceeded seven days. A dash indicates that no timing is reported.}\label{tab:pokec_times}
\begin{tabular}{rrrrr}
\toprule
Nodes & Edges & Naive peeling & \ours & \textsc{Sampling-Approx}\\
\midrule
10,000 & 104,083 & 293.50 & 15.22 & 2.41 \\
20,000 & 267,135 & 7,230.31 & 160.73 & 26.32 \\
40,000 & 529,545 & 116,059.95 & 1,206.68 & 182.98 \\
80,000 & 1,022,406 & O.O.T. & 7,518.13 & 860.77 \\
160,000 & 2,267,729 & -- & 66,511.94 & 6,091.26 \\
320,000 & 5,391,626 & -- & 499,030.86 & 39,748.09 \\
640,000 & 12,609,464 & -- & O.O.T. & 200,131.69 \\
\bottomrule
\end{tabular}
\end{table}

\begin{multicols}{2}
\paragraph{How far does each method scale?}
As shown in \cref{tab:pokec_times}, the largest subgraphs completed within the time limit have $40{,}000$ nodes for naive peeling, $320{,}000$ for \ours, and $640{,}000$ for \textsc{Sampling-Approx}.
On the $1{,}280{,}000$-node subgraph, \textsc{Sampling-Approx} ran out of memory.

For sampling, \cref{tab:pokec_times} reports the algorithm timer throughout. At $10{,}000$--$80{,}000$ nodes, \cref{fig:scala_pokec} uses elapsed process time, which includes additional overhead of less than one second per run.
\end{multicols}

\begin{table}[H]
\centering\small
\caption{Runtime breakdown and peak memory for the largest completed Pokec runs. Incremental updates include distance refreshes. Other time includes batch removal and bookkeeping. Times are rounded independently.}\label{tab:pokec_resources}
\begin{tabular}{lrrr}
\toprule
& \ours & \multicolumn{2}{c}{\textsc{Sampling-Approx}}\\
\cmidrule(lr){3-4}
& Pokec-320K & Pokec-320K & Pokec-640K \\
\midrule
Initialization (s) & 14,580.2 & 150.7 & 743.1 \\
Incremental updates (s) & 449,364.8 & 39,179.1 & 197,397.6 \\
Batch recomputation (s) & 34,286.3 & 401.9 & 1,931.8 \\
Other time (s) & 799.5 & 16.4 & 59.2 \\
\midrule
Total runtime (s) & 499,030.9 & 39,748.1 & 200,131.7 \\
Peak memory (MB) & 4,443 & 11,230 & 39,299 \\
\bottomrule
\end{tabular}
\end{table}

\begin{multicols}{2}
\paragraph{Where does sampling save time?}
On Pokec-320K, sampling reduced runtime from $5.8$ days to $11.0$ hours (\cref{tab:pokec_resources}).
Most of the savings came from incremental updates. For the exact run, this category includes the filter checks reported separately in Appendix~\ref{appx:proceedings_wall_clock}.

\paragraph{What limits further scaling?}
Sampling used about $2.5$ times as much peak memory as exact decomposition on Pokec-320K. At a fixed sampling rate, doubling the node count doubles both the number of sampled targets and the length of each distance vector. The sampled distance state therefore grows quadratically.
\end{multicols}
\par\endgroup

\clearpage

\onecolumn
\begingroup
\setlength{\multicolsep}{7pt}
\section{DDF Selection and Label-Free Ensembles (Supplementing~\S~\ref{sec:experiments:evidence})}\label{appx:ddf_sensitivity}

\subsection{Sensitivity to the Selected Decay Rate}
\begin{multicols}{2}
After tuning, how much does the precise decay rate matter?
For each setting in \cref{tab:proceedings_ddf_sensitivity}, we keep the selected DDF family fixed and decrease or increase its parameter by $5\%$ without retuning.
For example, if tuning selects $f^{\mathrm{poly}}_5$, we also evaluate $f^{\mathrm{poly}}_{4.75}$ and $f^{\mathrm{poly}}_{5.25}$.
For exponential decay, we perturb the base in the same way.

\Cref{tab:ddf_sensitivity_downstream} shows that the mean Spearman correlation with the original ranking is at least $.977$ in every comparison.
On four of the five tasks, even the less favorable perturbation outperforms the strongest baseline on average.
For influence maximization, decreasing the rate yields a spread gain of $5.18\%$, just below the best baseline's $5.19\%$.
\end{multicols}

\begin{table}[H]
  \centering
  \small
  \setlength{\tabcolsep}{7pt}
  \caption{Performance and ranking stability after perturbing the selected decay rate. The best baseline is the strongest of $k$-truss, $k$-clique, and tuned $(k,h)$-cores for each task. Gains and planted-subgraph AUROC are percentages. Lower is better only for landmark error.}
  \label{tab:ddf_sensitivity_downstream}
  \resizebox{\textwidth}{!}{
  \begin{tabular}{lccccccc}
    \toprule
    \multirow{2}[2]{*}{Task} & \multicolumn{5}{c}{Downstream performance} & \multicolumn{2}{c}{Spearman $\rho$} \\
    \cmidrule(lr){2-6}\cmidrule(lr){7-8}
    & Selected & $-5\%$ & $+5\%$ & Worse of two & Best baseline & $-5\%$ & $+5\%$ \\
    \midrule
    Influence corr. (IC; \cref{tab:influence_IC}) & .897 & .895 & .895 & .895 & .850 & .997 & .995 \\
    Influence maximization (\cref{tab:influence_pipeline}) & 5.51 & 5.18 & 5.39 & 5.18 & 5.19 & .994 & .995 \\
    Planted dense subgraph (\cref{tab:dense_subgraph_ER}) & 84.87 & 84.81 & 84.88 & 84.81 & 83.32 & .997 & .999 \\
    Real dense-subgraph discovery (\cref{tab:dense_subgraph_pipeline}) & 2.82 & 2.77 & 2.77 & 2.77 & 1.50 & .991 & .991 \\
    Landmark error (\cref{tab:landmark_avg}) & .117 & .117 & .117 & .117 & .152 & .977 & .988 \\
    \bottomrule
  \end{tabular}}
\end{table}

\subsection{Expanding the Candidate Set}
\begin{multicols}{2}
To test whether a broader search improves performance, we expand the six DDFs in \cref{sec:experiments:setup} to 20, using polynomial exponents $1,2,\ldots,10$ and exponential bases $1.5,2,3,\ldots,10$.
We use the same tuning and held-out data for both sets.

The first two columns of results in \cref{tab:ddf_grid_ensemble} show modest gains on five of the six metrics. For example, mean IC correlation increases from $.8970$ to $.9015$, while planted-subgraph AUROC changes from $.8487$ to $.8483$.
The six-DDF set thus offers similar performance with fewer decompositions. In a subset of the influence identification experiments, we also used Bayesian optimization to search over continuous decay rates. The gains were small, and each new rate required another decomposition.
\end{multicols}

\begin{table}[H]
  \centering
  \small
  \caption{Mean held-out performance with task-specific tuning and label-free ensembles. Spread gain is relative to unrestricted RR-greedy. Average-degree gain is relative to the default tie-break. Planted-subgraph AUROC is on a $0$--$1$ scale. Lower is better only for landmark error.}
  \label{tab:ddf_grid_ensemble}
  \setlength{\tabcolsep}{4pt}
  \begin{tabular}{@{}lrrrrrrrr@{}}
    \toprule
    Task and metric &
    \multicolumn{2}{c}{Tuned DDFs} &
    \multicolumn{3}{c}{Normalized-score ensemble} &
    \multicolumn{3}{c@{}}{Rank-percentile ensemble} \\
    \cmidrule(lr){2-3}\cmidrule(lr){4-6}\cmidrule(l){7-9}
    & Six $f$ & 20 $f$ &
    Six $h$ & Six $f$ & 20 $f$ &
    Six $h$ & Six $f$ & 20 $f$ \\
    \midrule
    IC Spearman & .8970 & .9015 & .7172 & .8116 & .8106 & .7620 & .8503 & .8456 \\
    SIR Spearman & .8676 & .8735 & .7178 & .7850 & .7827 & .7629 & .8108 & .8062 \\
    IM spread gain (\%) & 5.51 & 5.61 & 3.15 & 4.84 & 4.81 & 2.81 & 4.54 & 4.33 \\
    Planted DSD AUROC & .8487 & .8483 & .8422 & .8491 & .8500 & .8423 & .8494 & .8502 \\
    Real DSD avg. degree gain (\%) & 2.82 & 2.95 & $-.55$ & .17 & .16 & $-.41$ & .54 & .53 \\
    Landmark relative error & .1171 & .1163 & .2417 & .2287 & .2273 & .2457 & .2280 & .2276 \\
    \bottomrule
  \end{tabular}
\end{table}

\subsection{Combining DDFs without Labels}
\begin{multicols}{2}
Without task labels, we combine rankings using two rules.
The normalized-score ensemble in \cref{tab:ddf_ensemble_summary} divides each score by the maximum for that DDF on the graph, leaving all-zero scores unchanged.
The rank-percentile ensemble instead converts scores to percentile ranks, assigning tied nodes their average rank.
We average within each DDF family and give the two families equal weight. For comparison, we apply each rule to six equally weighted hop thresholds.

With either rule, the six-DDF ensemble outperforms the corresponding ensemble of six hop thresholds on all six metrics in \cref{tab:ddf_grid_ensemble}.
Expanding either DDF ensemble to 20 functions changes little. For six DDFs, averaging ranks yields higher IC and SIR correlations, whereas averaging normalized scores yields a larger spread gain.
The value of supervision also varies by task. The normalized-score ensemble nearly matches tuning on planted-subgraph AUROC, but tuning reduces landmark error from $.2287$ to $.1171$.
\end{multicols}
\par\endgroup
\clearpage

\begin{multicols}{2}
\section{The Number of Unique Coreness Values (Supplementing \S~\ref{sec:experiments:evidence})}\label{appx:num_unique_coreness}

\begingroup
\Cref{tab:proceedings_unique_coreness} in Appendix~\ref{appx:proceedings_unique_coreness} reports the largest number of distinct coreness values each model assigns on each graph.
\Cref{tab:unique_coreness} gives the counts for all six hop thresholds and all six DDFs.
On every graph, each of the four steeply decaying DDFs ($f^{\mathrm{poly}}_5$, $f^{\mathrm{poly}}_{10}$, $f^{\mathrm{exp}}_5$, and $f^{\mathrm{exp}}_{10}$) yields more distinct scores than any tested hop threshold.
The slowly decaying $f^{\mathrm{poly}}_1$ falls below the maximum for $(k,h)$-cores on all ten graphs.

On \texttt{IDCN}, for example, the count rises from $31$ at $h=1$ to $224$ at $h=3$, then falls to $51$ at $h=6$.
Increasing the polynomial exponent from $1$ to $5$ to $10$ yields $85$, $797$, and $993$ distinct scores, respectively.
The case study in \cref{tab:idcn_case_study} shows how $f^{\mathrm{poly}}_5$ distinguishes nodes with the same $(k,h)$-coreness but different simulated influence.
\par\endgroup
\end{multicols}

\begingroup
\setlength{\tabcolsep}{11pt}
\renewcommand{\arraystretch}{.7}
\begin{table*}[t!]
  \centering
  \caption{\uline{Q3: Realisticness of $(k, f)$-cores.}
   We report the number of unique coreness values produced by each core model.
   The proposed $(k, f)$-cores overall generated more unique coreness values than $(k, h)$-cores.}
  \label{tab:unique_coreness}%
  \begin{adjustbox}{width=\linewidth}
    \begin{tabular}{c|cccccc|cccccc}
    \hline
    {\multirow{2}[2]{*}{\shortstack{Data-\\set}}} & \multicolumn{6}{c|}{$(k, h)$-cores}           & \multicolumn{6}{c}{$(k, f)$-cores \textit{(proposed)}} \bigstrut[t]\\
          & $h{=}1$ & $h{=}2$ & $h{=}3$ & $h{=}4$ & $h{=}5$ & $h{=}6$ & {\small$f^{\mathrm{poly}}_{1}$} & {\small $f^{\mathrm{poly}}_{5}$} & {\small $f^{\mathrm{poly}}_{10}$} & {\small $f^{\mathrm{exp}}_{2}$} & {\small $f^{\mathrm{exp}}_{5}$} & {\small $f^{\mathrm{exp}}_{10}$} \bigstrut[b]\\
    \hline
    \hline
    \texttt{PBLG} & 12    & 70    & 106   & 64    & 47    & 19    & 39    & 250   & 288   & 81    & 190   & 247 \bigstrut[t]\\
    \texttt{GGLE} & 14    & 32    & 58    & 60    & 73    & 48    & 32    & 259   & 272   & 124   & 235   & 261 \\
    \texttt{WKVT} & 9    & 77    & 182   & 151   & 73    & 42    & 47    & 447   & 500   & 180   & 363   & 416 \\
    \texttt{WEDU} & 13    & 45    & 66    & 18    & 10    & 8     & 30    & 101   & 157   & 41    & 80    & 116 \\
    \texttt{BKST} & 8     & 41    & 71    & 117   & 227   & 295   & 260   & 2,842 & 1,102 & 1,789 & 2,814 & 2,990 \\
    \texttt{WBBS} & 17    & 112   & 289   & 251   & 192   & 76    & 42    & 848   & 1,132 & 397   & 791   & 975 \\
    \texttt{SPAM} & 35    & 482   & 992   & 584   & 305   & 133   & 298   & 2,313 & 2,915 & 790   & 1,638 & 2,115 \\
    \texttt{IDCN} & 31    & 98    & 224   & 155   & 94    & 51    & 85    & 797   & 993   & 146   & 608   & 836 \\
    \texttt{CDMT} & 21    & 200   & 1,211 & 3,453 & 3,244 & 1,707 & 588   & 7,056 & 9,183 & 2,910 & 7,061 & 8,582 \\
    \texttt{EPNN} & 32    & 578   & 2,984 & 5,136 & 3,785 & 1,975 & 1,066 & 10,472 & 12,200 & 4,357 & 10,147 & 12,326 \bigstrut\\
    \hline
    \end{tabular}%
    \end{adjustbox}
\vspace{2mm}
\end{table*}%
\endgroup

\clearpage

\clearpage

\begingroup
\section{Influence Identification and Maximization (Supplementing \S~\ref{sec:experiments:evidence})}\label{appx:influence_other_models}

\begin{multicols}{2}
\paragraph{Which configurations identify influential nodes?}
For each graph and diffusion probability, we select the hop threshold $h$ and the DDF $f$ that maximize Spearman correlation with simulated influence on the sampled $5\%$ of nodes.
We repeat this selection for five samples of labeled nodes.
With ten graphs and ten probabilities per graph, this gives $500$ selections per model family under each diffusion model.
See \cref{tab:influence_IC} for IC and \cref{tab:influence_SIR} in Appendix~\ref{appx:proceedings_sir} for SIR~\citep{kermack1927contribution}.

\Cref{tab:influence_selection_frequency} lists the three most frequent choices in each family.
The same three steeply decaying DDFs account for $496$ of $500$ selections under IC ($99.2\%$) and $448$ under SIR ($89.6\%$).
The most frequent choice shifts from $f^{\mathrm{poly}}_5$ under IC to $f^{\mathrm{poly}}_{10}$ under SIR.
Among hop thresholds, $h=1$ is the most frequent choice under both models.

\end{multicols}
\par\endgroup
\begingroup
{
\setlength{\tabcolsep}{5pt}
\renewcommand{\arraystretch}{.9}
\begin{table}[H]
  \centering
  \caption{The three most frequently selected configurations in each family for influence identification under each diffusion model (\cref{tab:influence_IC,tab:influence_SIR}). Percentages are shares of all selections within the family.}
  \begin{adjustbox}{max width=\linewidth}
    \begin{tabular}{c|p{0.38\linewidth}|p{0.38\linewidth}}
    \hline
    Diffusion model & $(k,f)$-SS selected DDFs & $(k,h)$-SS selected thresholds \bigstrut\\
    \hline
    \hline
    IC & $f^{\mathrm{poly}}_{5}$ (50.6\%), $f^{\mathrm{poly}}_{10}$ (29.8\%), $f^{\mathrm{exp}}_{10}$ (18.8\%) & $h=1$ (48.2\%), $h=3$ (24.0\%), $h=2$ (23.2\%) \bigstrut[t]\\
    SIR & $f^{\mathrm{poly}}_{10}$ (41.4\%), $f^{\mathrm{poly}}_{5}$ (33.6\%), $f^{\mathrm{exp}}_{10}$ (14.6\%) & $h=1$ (57.0\%), $h=3$ (19.4\%), $h=2$ (15.4\%) \bigstrut[b]\\
    \hline
    \end{tabular}
  \end{adjustbox}
  \label{tab:influence_selection_frequency}
\end{table}
}
\endgroup

\begin{multicols}{2}

\paragraph{When does candidate filtering improve spread?}
For influence maximization, we use the scores to restrict the candidate pool to the top $30\%$ of nodes before running RR-greedy. This algorithm uses reverse-reachable (RR) samples to estimate the spread of candidate seed sets.
\Cref{tab:influence_pipeline_by_dataset_prob_b5,tab:influence_pipeline_by_dataset_prob_b10,tab:influence_pipeline_by_dataset_prob_b20} break down the averages in \cref{tab:influence_pipeline} by graph and IC activation probability $p$ for seed budgets $b=5$, $10$, and $20$, respectively.
Each entry gives the percentage change in held-out spread relative to unrestricted RR-greedy, averaged over five random seeds.

Filtering with tuned $(k,f)$-cores improves mean spread in $80$, $83$, and $88$ of the $100$ graph--probability combinations at the three respective budgets.
The size of the gain varies considerably. With $b=10$ and $p=.01$, filtering increases spread by $80.19\%$ on \texttt{WBBS} but decreases it by $15.80\%$ on \texttt{CDMT}.
The mean spread gain of tuned $(k,f)$-cores over unrestricted RR-greedy exceeds that of tuned $(k,h)$-cores by less than $0.4$ percentage points at each budget. Appendix~\ref{appx:paired_bootstrap} compares these differences across tasks.

\paragraph{How does the sampling budget affect filtering?}
We varied the number of selection samples on all ten graphs while keeping the $5{,}000$ validation and $20{,}000$ evaluation samples fixed.

For $b=10$, the mean gain from $(k,f)$-core filtering falls from $6.08\%$ with $2{,}000$ selection samples to $0.03\%$ with $20{,}000$.
At $100{,}000$ samples, unrestricted RR-greedy achieves slightly higher mean spread at all three seed budgets, with filtering gains of $-0.62\%$, $-0.98\%$, and $-0.87\%$, respectively.
Thus, candidate filtering was most useful when greedy selection relied on relatively few samples.
\end{multicols}
\clearpage
\begingroup
{
\setlength{\tabcolsep}{6pt}
\renewcommand{\arraystretch}{.8}
\begin{table*}[t!]
  \centering
  \fontsize{5.8}{6.1}\selectfont
  \caption{\uline{Q3-E\ref{evid:influence}: High-influence indicators.}
  Dataset- and IC-probability-level end-to-end influence-maximization results for seed budget $b=5$.
  Values are held-out RR spread improvements over the unrestricted RR-greedy baseline at the 30\% candidate-pool ratio, averaged over five random seeds.
  Bold and underline mark the best and second-best values in each row, respectively.}
  \begin{adjustbox}{width=\textwidth}
  \begin{tabular}{cc|cc|cc@{\hspace{6pt}}cc|cc|cc}
  \hline
    \multirow{2}[2]{*}{Data} & \multirow{2}[2]{*}{$p$} & \multicolumn{2}{c|}{Fixed baselines} & \multicolumn{2}{c}{Semi-supervised} & \multirow{2}[2]{*}{Data} & \multirow{2}[2]{*}{$p$} & \multicolumn{2}{c|}{Fixed baselines} & \multicolumn{2}{c}{Semi-supervised} \\
     &  & $k$-truss & $k$-clique & $(k,h)$ & $(k,f)$ &  &  & $k$-truss & $k$-clique & $(k,h)$ & $(k,f)$ \\
  \hline
  \hline
    \texttt{PBLG} & $.01$ & -1.79\% & -1.79\% & \textbf{8.38\%} & \uline{6.03\%} & \texttt{PBLG} & $.06$ & \uline{0.00\%} & \uline{0.00\%} & \textbf{0.16\%} & -0.41\% \\
    \texttt{PBLG} & $.02$ & 1.63\% & 1.63\% & \uline{4.48\%} & \textbf{6.72\%} & \texttt{PBLG} & $.07$ & 0.00\% & 0.00\% & \textbf{0.83\%} & \uline{0.65\%} \\
    \texttt{PBLG} & $.03$ & 0.00\% & 0.00\% & \uline{0.51\%} & \textbf{0.58\%} & \texttt{PBLG} & $.08$ & \textbf{0.00\%} & \textbf{0.00\%} & \uline{-0.15\%} & -0.50\% \\
    \texttt{PBLG} & $.04$ & 0.00\% & 0.00\% & \uline{1.61\%} & \textbf{2.97\%} & \texttt{PBLG} & $.09$ & \textbf{0.19\%} & \textbf{0.19\%} & \uline{0.14\%} & 0.00\% \\
    \texttt{PBLG} & $.05$ & 0.00\% & 0.00\% & \uline{0.90\%} & \textbf{1.96\%} & \texttt{PBLG} & $.10$ & \uline{0.74\%} & \uline{0.74\%} & 0.56\% & \textbf{1.01\%} \\[1pt]
    \texttt{GGLE} & $.01$ & 1.39\% & 1.39\% & \textbf{7.43\%} & \uline{7.19\%} & \texttt{GGLE} & $.06$ & 0.00\% & 0.00\% & \uline{0.34\%} & \textbf{1.52\%} \\
    \texttt{GGLE} & $.02$ & 9.96\% & 9.96\% & \uline{11.12\%} & \textbf{13.00\%} & \texttt{GGLE} & $.07$ & 1.93\% & 1.93\% & \uline{4.66\%} & \textbf{5.02\%} \\
    \texttt{GGLE} & $.03$ & \uline{19.08\%} & \uline{19.08\%} & 16.83\% & \textbf{19.85\%} & \texttt{GGLE} & $.08$ & 0.00\% & 0.00\% & \textbf{4.42\%} & \uline{1.86\%} \\
    \texttt{GGLE} & $.04$ & -0.14\% & -0.14\% & \textbf{8.14\%} & \uline{3.03\%} & \texttt{GGLE} & $.09$ & 0.00\% & 0.00\% & \uline{2.21\%} & \textbf{5.12\%} \\
    \texttt{GGLE} & $.05$ & 0.00\% & 0.00\% & \uline{13.38\%} & \textbf{14.01\%} & \texttt{GGLE} & $.10$ & 0.00\% & 0.00\% & \textbf{1.59\%} & \uline{0.38\%} \\[1pt]
    \texttt{WKVT} & $.01$ & 8.26\% & 8.26\% & \textbf{12.44\%} & \uline{9.82\%} & \texttt{WKVT} & $.06$ & 0.00\% & 0.00\% & \uline{0.21\%} & \textbf{0.29\%} \\
    \texttt{WKVT} & $.02$ & 5.09\% & 5.09\% & \textbf{13.98\%} & \uline{13.14\%} & \texttt{WKVT} & $.07$ & \uline{0.00\%} & \uline{0.00\%} & \textbf{0.65\%} & -0.12\% \\
    \texttt{WKVT} & $.03$ & \textbf{8.55\%} & \textbf{8.55\%} & \uline{5.52\%} & 4.04\% & \texttt{WKVT} & $.08$ & \uline{0.00\%} & \uline{0.00\%} & \textbf{0.41\%} & -0.06\% \\
    \texttt{WKVT} & $.04$ & 5.52\% & 5.52\% & \textbf{6.30\%} & \uline{5.95\%} & \texttt{WKVT} & $.09$ & 0.00\% & 0.00\% & \textbf{0.95\%} & \uline{0.66\%} \\
    \texttt{WKVT} & $.05$ & 0.00\% & 0.00\% & \textbf{1.22\%} & \uline{0.38\%} & \texttt{WKVT} & $.10$ & \uline{0.20\%} & \textbf{0.30\%} & -0.31\% & -0.47\% \\[1pt]
    \texttt{WEDU} & $.01$ & \textbf{-1.86\%} & \textbf{-1.86\%} & -8.70\% & \uline{-7.19\%} & \texttt{WEDU} & $.06$ & \uline{4.56\%} & \uline{4.56\%} & 3.44\% & \textbf{7.23\%} \\
    \texttt{WEDU} & $.02$ & \textbf{6.69\%} & \textbf{6.69\%} & -3.63\% & \uline{0.47\%} & \texttt{WEDU} & $.07$ & 0.36\% & 0.36\% & \textbf{2.52\%} & \uline{1.11\%} \\
    \texttt{WEDU} & $.03$ & -0.62\% & -0.62\% & \textbf{13.54\%} & \uline{6.75\%} & \texttt{WEDU} & $.08$ & \uline{0.16\%} & \uline{0.16\%} & \textbf{0.42\%} & 0.00\% \\
    \texttt{WEDU} & $.04$ & -1.10\% & -1.10\% & \textbf{6.58\%} & \uline{4.57\%} & \texttt{WEDU} & $.09$ & -1.29\% & -1.29\% & \textbf{1.64\%} & \uline{0.76\%} \\
    \texttt{WEDU} & $.05$ & 4.02\% & 4.02\% & \uline{4.39\%} & \textbf{8.81\%} & \texttt{WEDU} & $.10$ & -2.19\% & -2.19\% & \uline{-1.18\%} & \textbf{-0.09\%} \\[1pt]
    \texttt{BKST} & $.01$ & -32.68\% & -32.68\% & \textbf{-20.86\%} & \uline{-22.04\%} & \texttt{BKST} & $.06$ & 36.56\% & 36.56\% & \uline{49.19\%} & \textbf{59.28\%} \\
    \texttt{BKST} & $.02$ & -14.57\% & -14.57\% & \textbf{10.10\%} & \uline{7.77\%} & \texttt{BKST} & $.07$ & 1.58\% & 1.58\% & \uline{6.24\%} & \textbf{8.10\%} \\
    \texttt{BKST} & $.03$ & \textbf{14.95\%} & \textbf{14.95\%} & \uline{9.51\%} & 8.31\% & \texttt{BKST} & $.08$ & -1.78\% & -1.78\% & \textbf{11.17\%} & \uline{6.86\%} \\
    \texttt{BKST} & $.04$ & \uline{61.69\%} & \uline{61.69\%} & \textbf{67.53\%} & \textbf{67.53\%} & \texttt{BKST} & $.09$ & 14.55\% & 14.55\% & \textbf{44.37\%} & \uline{21.32\%} \\
    \texttt{BKST} & $.05$ & -3.66\% & -3.66\% & \textbf{67.17\%} & \uline{49.13\%} & \texttt{BKST} & $.10$ & -4.72\% & -4.72\% & \uline{4.59\%} & \textbf{6.10\%} \\[1pt]
    \texttt{WBBS} & $.01$ & \textbf{6.77\%} & \textbf{6.77\%} & 3.71\% & \uline{6.60\%} & \texttt{WBBS} & $.06$ & 0.00\% & 0.00\% & \uline{1.58\%} & \textbf{1.62\%} \\
    \texttt{WBBS} & $.02$ & \uline{47.03\%} & \uline{47.03\%} & 42.90\% & \textbf{74.93\%} & \texttt{WBBS} & $.07$ & \uline{0.00\%} & \uline{0.00\%} & -0.37\% & \textbf{0.69\%} \\
    \texttt{WBBS} & $.03$ & \uline{6.42\%} & \uline{6.42\%} & \textbf{8.01\%} & 5.85\% & \texttt{WBBS} & $.08$ & \uline{1.07\%} & \uline{1.07\%} & 0.83\% & \textbf{1.34\%} \\
    \texttt{WBBS} & $.04$ & 9.06\% & 9.06\% & \uline{11.63\%} & \textbf{13.53\%} & \texttt{WBBS} & $.09$ & 0.00\% & 0.00\% & \uline{0.44\%} & \textbf{0.58\%} \\
    \texttt{WBBS} & $.05$ & 8.76\% & 8.76\% & \uline{9.64\%} & \textbf{12.33\%} & \texttt{WBBS} & $.10$ & 0.00\% & 0.00\% & \uline{1.51\%} & \textbf{1.70\%} \\[1pt]
    \texttt{SPAM} & $.01$ & 4.55\% & 4.55\% & \textbf{6.52\%} & \uline{5.93\%} & \texttt{SPAM} & $.06$ & \textbf{0.18\%} & \textbf{0.18\%} & \uline{0.14\%} & 0.04\% \\
    \texttt{SPAM} & $.02$ & 0.11\% & 0.05\% & \uline{0.41\%} & \textbf{0.56\%} & \texttt{SPAM} & $.07$ & \textbf{0.26\%} & \textbf{0.26\%} & \uline{-0.08\%} & -0.40\% \\
    \texttt{SPAM} & $.03$ & \textbf{0.44\%} & \textbf{0.44\%} & 0.37\% & \uline{0.41\%} & \texttt{SPAM} & $.08$ & \textbf{0.12\%} & \textbf{0.12\%} & \uline{-0.10\%} & -0.40\% \\
    \texttt{SPAM} & $.04$ & \uline{0.11\%} & \textbf{0.12\%} & 0.09\% & 0.04\% & \texttt{SPAM} & $.09$ & \textbf{0.06\%} & \textbf{0.06\%} & \uline{-0.26\%} & -0.43\% \\
    \texttt{SPAM} & $.05$ & \uline{0.18\%} & \textbf{0.20\%} & -0.02\% & 0.00\% & \texttt{SPAM} & $.10$ & \textbf{0.16\%} & \textbf{0.16\%} & \uline{-0.19\%} & -0.48\% \\[1pt]
    \texttt{IDCN} & $.01$ & \textbf{13.75\%} & \textbf{13.75\%} & -4.66\% & \uline{5.80\%} & \texttt{IDCN} & $.06$ & \textbf{0.00\%} & \textbf{0.00\%} & \textbf{0.00\%} & \textbf{0.00\%} \\
    \texttt{IDCN} & $.02$ & 4.97\% & 4.97\% & \uline{7.20\%} & \textbf{12.90\%} & \texttt{IDCN} & $.07$ & \uline{0.00\%} & \uline{0.00\%} & -0.66\% & \textbf{0.14\%} \\
    \texttt{IDCN} & $.03$ & 0.00\% & 0.00\% & \textbf{5.17\%} & \uline{3.70\%} & \texttt{IDCN} & $.08$ & 0.00\% & 0.00\% & \textbf{0.49\%} & \uline{0.18\%} \\
    \texttt{IDCN} & $.04$ & \textbf{0.00\%} & \textbf{0.00\%} & -4.80\% & \uline{-3.94\%} & \texttt{IDCN} & $.09$ & \uline{0.00\%} & \uline{0.00\%} & \uline{0.00\%} & \textbf{0.11\%} \\
    \texttt{IDCN} & $.05$ & \uline{0.00\%} & \uline{0.00\%} & \textbf{0.59\%} & -0.77\% & \texttt{IDCN} & $.10$ & 0.00\% & 0.00\% & \textbf{0.61\%} & \uline{0.05\%} \\[1pt]
    \texttt{CDMT} & $.01$ & -20.86\% & -20.86\% & \uline{-6.33\%} & \textbf{-2.33\%} & \texttt{CDMT} & $.06$ & -0.02\% & -0.02\% & \textbf{0.28\%} & \uline{0.17\%} \\
    \texttt{CDMT} & $.02$ & \uline{30.75\%} & \uline{30.75\%} & 25.31\% & \textbf{31.31\%} & \texttt{CDMT} & $.07$ & \uline{0.06\%} & \uline{0.06\%} & \textbf{0.07\%} & 0.04\% \\
    \texttt{CDMT} & $.03$ & \uline{0.64\%} & \uline{0.64\%} & \textbf{5.68\%} & \textbf{5.68\%} & \texttt{CDMT} & $.08$ & 0.02\% & 0.02\% & \uline{0.04\%} & \textbf{0.09\%} \\
    \texttt{CDMT} & $.04$ & \textbf{1.51\%} & \textbf{1.51\%} & \uline{0.82\%} & \uline{0.82\%} & \texttt{CDMT} & $.09$ & 0.07\% & 0.07\% & \uline{0.12\%} & \textbf{0.16\%} \\
    \texttt{CDMT} & $.05$ & 0.24\% & 0.24\% & \uline{0.48\%} & \textbf{0.50\%} & \texttt{CDMT} & $.10$ & \textbf{0.10\%} & \textbf{0.10\%} & 0.02\% & \uline{0.03\%} \\[1pt]
    \texttt{EPNN} & $.01$ & \textbf{28.25\%} & \textbf{28.25\%} & \uline{4.21\%} & \uline{4.21\%} & \texttt{EPNN} & $.06$ & 0.02\% & 0.02\% & \uline{0.03\%} & \textbf{0.04\%} \\
    \texttt{EPNN} & $.02$ & \uline{0.23\%} & \uline{0.23\%} & \textbf{0.28\%} & \textbf{0.28\%} & \texttt{EPNN} & $.07$ & \textbf{0.07\%} & \textbf{0.07\%} & -0.01\% & \uline{0.03\%} \\
    \texttt{EPNN} & $.03$ & \textbf{0.31\%} & \textbf{0.31\%} & 0.23\% & \uline{0.27\%} & \texttt{EPNN} & $.08$ & -0.02\% & -0.02\% & \textbf{0.02\%} & \uline{0.01\%} \\
    \texttt{EPNN} & $.04$ & 0.00\% & 0.00\% & \textbf{0.04\%} & \uline{0.03\%} & \texttt{EPNN} & $.09$ & \textbf{-0.01\%} & \textbf{-0.01\%} & \textbf{-0.01\%} & \textbf{-0.01\%} \\
    \texttt{EPNN} & $.05$ & \uline{-0.02\%} & \uline{-0.02\%} & \textbf{-0.01\%} & \uline{-0.02\%} & \texttt{EPNN} & $.10$ & \uline{-0.03\%} & \uline{-0.03\%} & \textbf{-0.02\%} & \uline{-0.03\%} \\[1pt]
  \hline
  \end{tabular}%
  \end{adjustbox}
  \label{tab:influence_pipeline_by_dataset_prob_b5}%
\end{table*}%

\begin{table*}[t!]
  \centering
  \fontsize{5.8}{6.1}\selectfont
  \caption{\uline{Q3-E\ref{evid:influence}: High-influence indicators.}
  Dataset- and IC-probability-level end-to-end influence-maximization results for seed budget $b=10$.
  Values are held-out RR spread improvements over the unrestricted RR-greedy baseline at the 30\% candidate-pool ratio, averaged over five random seeds.
  Bold and underline mark the best and second-best values in each row, respectively.}
  \begin{adjustbox}{width=\textwidth}
  \begin{tabular}{cc|cc|cc@{\hspace{6pt}}cc|cc|cc}
  \hline
    \multirow{2}[2]{*}{Data} & \multirow{2}[2]{*}{$p$} & \multicolumn{2}{c|}{Fixed baselines} & \multicolumn{2}{c}{Semi-supervised} & \multirow{2}[2]{*}{Data} & \multirow{2}[2]{*}{$p$} & \multicolumn{2}{c|}{Fixed baselines} & \multicolumn{2}{c}{Semi-supervised} \\
     &  & $k$-truss & $k$-clique & $(k,h)$ & $(k,f)$ &  &  & $k$-truss & $k$-clique & $(k,h)$ & $(k,f)$ \\
  \hline
  \hline
    \texttt{PBLG} & $.01$ & 9.82\% & 9.82\% & \textbf{13.64\%} & \uline{11.54\%} & \texttt{PBLG} & $.06$ & \uline{0.14\%} & \uline{0.14\%} & 0.08\% & \textbf{0.35\%} \\
    \texttt{PBLG} & $.02$ & \textbf{8.51\%} & \textbf{8.51\%} & \uline{7.88\%} & 7.50\% & \texttt{PBLG} & $.07$ & 1.28\% & 1.28\% & \textbf{1.85\%} & \uline{1.67\%} \\
    \texttt{PBLG} & $.03$ & \uline{3.01\%} & \uline{3.01\%} & 2.74\% & \textbf{3.30\%} & \texttt{PBLG} & $.08$ & \uline{0.87\%} & \uline{0.87\%} & 0.63\% & \textbf{1.10\%} \\
    \texttt{PBLG} & $.04$ & 0.83\% & 0.83\% & \uline{1.97\%} & \textbf{3.04\%} & \texttt{PBLG} & $.09$ & \textbf{1.15\%} & \textbf{1.15\%} & \uline{0.65\%} & \uline{0.65\%} \\
    \texttt{PBLG} & $.05$ & 0.00\% & 0.00\% & \uline{0.29\%} & \textbf{1.90\%} & \texttt{PBLG} & $.10$ & \textbf{0.85\%} & \textbf{0.85\%} & 0.43\% & \uline{0.76\%} \\[1pt]
    \texttt{GGLE} & $.01$ & 4.72\% & 4.72\% & \textbf{5.55\%} & \uline{5.53\%} & \texttt{GGLE} & $.06$ & \uline{0.95\%} & \uline{0.95\%} & -0.98\% & \textbf{6.16\%} \\
    \texttt{GGLE} & $.02$ & \uline{6.87\%} & \uline{6.87\%} & 1.04\% & \textbf{7.12\%} & \texttt{GGLE} & $.07$ & -0.41\% & -0.41\% & \textbf{4.47\%} & \uline{2.66\%} \\
    \texttt{GGLE} & $.03$ & \uline{15.85\%} & \uline{15.85\%} & \textbf{18.12\%} & 15.67\% & \texttt{GGLE} & $.08$ & 2.90\% & 2.90\% & \textbf{6.73\%} & \uline{5.12\%} \\
    \texttt{GGLE} & $.04$ & -0.65\% & -0.65\% & \textbf{3.86\%} & \uline{3.48\%} & \texttt{GGLE} & $.09$ & 2.46\% & 2.46\% & \textbf{6.04\%} & \uline{4.66\%} \\
    \texttt{GGLE} & $.05$ & 2.71\% & 2.71\% & \textbf{18.32\%} & \uline{11.83\%} & \texttt{GGLE} & $.10$ & 0.58\% & 0.58\% & \uline{2.78\%} & \textbf{3.59\%} \\[1pt]
    \texttt{WKVT} & $.01$ & \textbf{5.08\%} & \textbf{5.08\%} & \uline{4.74\%} & 2.97\% & \texttt{WKVT} & $.06$ & 0.64\% & 0.64\% & \textbf{1.05\%} & \uline{1.01\%} \\
    \texttt{WKVT} & $.02$ & \uline{9.83\%} & \uline{9.83\%} & \textbf{12.17\%} & 9.24\% & \texttt{WKVT} & $.07$ & 1.07\% & 1.07\% & \uline{1.44\%} & \textbf{1.45\%} \\
    \texttt{WKVT} & $.03$ & \textbf{6.92\%} & \textbf{6.92\%} & 2.53\% & \uline{4.45\%} & \texttt{WKVT} & $.08$ & \textbf{1.02\%} & 0.81\% & 0.45\% & \uline{0.90\%} \\
    \texttt{WKVT} & $.04$ & \textbf{2.90\%} & \textbf{2.90\%} & 1.32\% & \uline{1.39\%} & \texttt{WKVT} & $.09$ & \textbf{0.35\%} & \textbf{0.35\%} & -0.12\% & \uline{0.08\%} \\
    \texttt{WKVT} & $.05$ & 1.67\% & 1.67\% & \uline{1.89\%} & \textbf{3.21\%} & \texttt{WKVT} & $.10$ & \textbf{0.75\%} & \uline{0.74\%} & -0.14\% & -0.68\% \\[1pt]
    \texttt{WEDU} & $.01$ & -0.48\% & -0.48\% & \uline{1.01\%} & \textbf{1.80\%} & \texttt{WEDU} & $.06$ & -5.65\% & -5.65\% & \textbf{2.36\%} & \uline{0.56\%} \\
    \texttt{WEDU} & $.02$ & \textbf{12.34\%} & \textbf{12.34\%} & 7.14\% & \uline{8.53\%} & \texttt{WEDU} & $.07$ & -2.67\% & -2.67\% & \uline{0.01\%} & \textbf{3.60\%} \\
    \texttt{WEDU} & $.03$ & -2.90\% & -2.90\% & \textbf{5.67\%} & \uline{2.94\%} & \texttt{WEDU} & $.08$ & -2.21\% & -2.21\% & \uline{1.84\%} & \textbf{2.44\%} \\
    \texttt{WEDU} & $.04$ & -1.03\% & -1.03\% & \textbf{7.03\%} & \uline{6.89\%} & \texttt{WEDU} & $.09$ & -6.46\% & -6.46\% & \uline{-0.90\%} & \textbf{1.09\%} \\
    \texttt{WEDU} & $.05$ & 5.09\% & 5.09\% & \uline{8.26\%} & \textbf{8.38\%} & \texttt{WEDU} & $.10$ & -3.63\% & -3.63\% & \uline{0.58\%} & \textbf{1.58\%} \\[1pt]
    \texttt{BKST} & $.01$ & \textbf{18.71\%} & \textbf{18.71\%} & 0.86\% & \uline{13.10\%} & \texttt{BKST} & $.06$ & 22.89\% & 22.89\% & \uline{26.81\%} & \textbf{36.69\%} \\
    \texttt{BKST} & $.02$ & 4.90\% & 4.90\% & \textbf{17.83\%} & \uline{16.88\%} & \texttt{BKST} & $.07$ & 1.60\% & 1.60\% & \textbf{31.39\%} & \uline{13.97\%} \\
    \texttt{BKST} & $.03$ & \uline{4.51\%} & \uline{4.51\%} & \textbf{7.52\%} & -2.15\% & \texttt{BKST} & $.08$ & -1.68\% & -1.68\% & \uline{10.77\%} & \textbf{17.58\%} \\
    \texttt{BKST} & $.04$ & 27.22\% & 27.22\% & \uline{42.62\%} & \textbf{43.64\%} & \texttt{BKST} & $.09$ & 9.85\% & 9.85\% & \uline{14.94\%} & \textbf{22.21\%} \\
    \texttt{BKST} & $.05$ & 48.45\% & 48.45\% & \uline{49.98\%} & \textbf{57.99\%} & \texttt{BKST} & $.10$ & -2.83\% & -2.83\% & \textbf{5.21\%} & \uline{2.50\%} \\[1pt]
    \texttt{WBBS} & $.01$ & 64.01\% & 64.01\% & \uline{69.53\%} & \textbf{80.19\%} & \texttt{WBBS} & $.06$ & 2.39\% & 2.39\% & \uline{6.12\%} & \textbf{8.14\%} \\
    \texttt{WBBS} & $.02$ & -8.68\% & -8.68\% & \textbf{-0.57\%} & \uline{-1.91\%} & \texttt{WBBS} & $.07$ & 1.95\% & 1.95\% & \uline{2.91\%} & \textbf{3.23\%} \\
    \texttt{WBBS} & $.03$ & 9.59\% & 9.59\% & \uline{12.47\%} & \textbf{13.19\%} & \texttt{WBBS} & $.08$ & \uline{2.57\%} & \uline{2.57\%} & 1.82\% & \textbf{2.83\%} \\
    \texttt{WBBS} & $.04$ & 13.35\% & 13.35\% & \uline{13.50\%} & \textbf{13.79\%} & \texttt{WBBS} & $.09$ & \uline{2.95\%} & \uline{2.95\%} & \textbf{3.07\%} & 2.39\% \\
    \texttt{WBBS} & $.05$ & 11.98\% & 11.98\% & \uline{13.16\%} & \textbf{16.62\%} & \texttt{WBBS} & $.10$ & -0.39\% & -0.39\% & \uline{3.42\%} & \textbf{3.91\%} \\[1pt]
    \texttt{SPAM} & $.01$ & \textbf{6.16\%} & \textbf{6.16\%} & 1.37\% & \uline{3.39\%} & \texttt{SPAM} & $.06$ & \uline{0.16\%} & \textbf{0.17\%} & -0.07\% & -0.21\% \\
    \texttt{SPAM} & $.02$ & 0.69\% & 0.73\% & \textbf{1.42\%} & \uline{0.90\%} & \texttt{SPAM} & $.07$ & \uline{0.12\%} & \textbf{0.13\%} & -0.24\% & -0.57\% \\
    \texttt{SPAM} & $.03$ & \textbf{0.35\%} & \textbf{0.35\%} & 0.19\% & \uline{0.34\%} & \texttt{SPAM} & $.08$ & \textbf{0.08\%} & \textbf{0.08\%} & \uline{-0.17\%} & -0.52\% \\
    \texttt{SPAM} & $.04$ & \uline{0.03\%} & \textbf{0.08\%} & \uline{0.03\%} & -0.13\% & \texttt{SPAM} & $.09$ & \uline{0.18\%} & \textbf{0.20\%} & -0.18\% & -0.46\% \\
    \texttt{SPAM} & $.05$ & \textbf{0.11\%} & \uline{0.09\%} & -0.06\% & -0.31\% & \texttt{SPAM} & $.10$ & \textbf{0.01\%} & \textbf{0.01\%} & \uline{-0.30\%} & -0.77\% \\[1pt]
    \texttt{IDCN} & $.01$ & \uline{15.94\%} & \uline{15.94\%} & \textbf{21.34\%} & 4.59\% & \texttt{IDCN} & $.06$ & \uline{1.53\%} & \uline{1.53\%} & \textbf{2.30\%} & \uline{1.53\%} \\
    \texttt{IDCN} & $.02$ & 31.16\% & 31.16\% & \uline{36.99\%} & \textbf{40.78\%} & \texttt{IDCN} & $.07$ & \uline{-0.01\%} & \uline{-0.01\%} & \textbf{0.74\%} & \textbf{0.74\%} \\
    \texttt{IDCN} & $.03$ & \uline{5.55\%} & \uline{5.55\%} & 1.02\% & \textbf{8.84\%} & \texttt{IDCN} & $.08$ & 0.00\% & 0.00\% & \textbf{0.17\%} & \uline{0.08\%} \\
    \texttt{IDCN} & $.04$ & 2.71\% & 2.71\% & \textbf{3.28\%} & \uline{2.92\%} & \texttt{IDCN} & $.09$ & \uline{-0.07\%} & \uline{-0.07\%} & -0.16\% & \textbf{0.03\%} \\
    \texttt{IDCN} & $.05$ & \uline{0.69\%} & \uline{0.69\%} & 0.62\% & \textbf{1.06\%} & \texttt{IDCN} & $.10$ & \uline{0.32\%} & \uline{0.32\%} & \uline{0.32\%} & \textbf{0.57\%} \\[1pt]
    \texttt{CDMT} & $.01$ & -26.69\% & -26.69\% & \uline{-17.64\%} & \textbf{-15.80\%} & \texttt{CDMT} & $.06$ & 0.15\% & 0.15\% & \uline{0.48\%} & \textbf{0.57\%} \\
    \texttt{CDMT} & $.02$ & 17.29\% & 17.29\% & \uline{22.86\%} & \textbf{24.10\%} & \texttt{CDMT} & $.07$ & 0.10\% & 0.10\% & \textbf{0.19\%} & \uline{0.11\%} \\
    \texttt{CDMT} & $.03$ & \textbf{4.53\%} & \textbf{4.53\%} & 3.82\% & \uline{4.37\%} & \texttt{CDMT} & $.08$ & 0.01\% & 0.01\% & \uline{0.09\%} & \textbf{0.19\%} \\
    \texttt{CDMT} & $.04$ & \uline{0.31\%} & \uline{0.31\%} & \textbf{0.73\%} & \textbf{0.73\%} & \texttt{CDMT} & $.09$ & 0.11\% & 0.11\% & \uline{0.14\%} & \textbf{0.17\%} \\
    \texttt{CDMT} & $.05$ & 0.24\% & 0.24\% & \textbf{0.75\%} & \uline{0.69\%} & \texttt{CDMT} & $.10$ & \textbf{-0.03\%} & \textbf{-0.03\%} & -0.13\% & \uline{-0.10\%} \\[1pt]
    \texttt{EPNN} & $.01$ & \textbf{10.79\%} & \textbf{10.79\%} & \uline{4.14\%} & \uline{4.14\%} & \texttt{EPNN} & $.06$ & \textbf{0.01\%} & \textbf{0.01\%} & \textbf{0.01\%} & \uline{-0.02\%} \\
    \texttt{EPNN} & $.02$ & \textbf{1.48\%} & \textbf{1.48\%} & \uline{1.34\%} & \uline{1.34\%} & \texttt{EPNN} & $.07$ & \textbf{0.05\%} & \textbf{0.05\%} & -0.01\% & \uline{0.01\%} \\
    \texttt{EPNN} & $.03$ & -0.02\% & -0.02\% & \uline{0.04\%} & \textbf{0.06\%} & \texttt{EPNN} & $.08$ & \textbf{0.03\%} & \textbf{0.03\%} & \uline{0.00\%} & -0.01\% \\
    \texttt{EPNN} & $.04$ & \uline{-0.01\%} & \uline{-0.01\%} & \textbf{0.04\%} & \textbf{0.04\%} & \texttt{EPNN} & $.09$ & \uline{0.00\%} & \uline{0.00\%} & \textbf{0.01\%} & \uline{0.00\%} \\
    \texttt{EPNN} & $.05$ & \textbf{0.01\%} & \textbf{0.01\%} & -0.02\% & \uline{-0.01\%} & \texttt{EPNN} & $.10$ & \textbf{0.00\%} & \textbf{0.00\%} & \textbf{0.00\%} & \uline{-0.02\%} \\[1pt]
  \hline
  \end{tabular}%
  \end{adjustbox}
  \label{tab:influence_pipeline_by_dataset_prob_b10}%
\end{table*}%

\begin{table*}[t!]
  \centering
  \fontsize{5.8}{6.1}\selectfont
  \caption{\uline{Q3-E\ref{evid:influence}: High-influence indicators.}
  Dataset- and IC-probability-level end-to-end influence-maximization results for seed budget $b=20$.
  Values are held-out RR spread improvements over the unrestricted RR-greedy baseline at the 30\% candidate-pool ratio, averaged over five random seeds.
  Bold and underline mark the best and second-best values in each row, respectively.}
  \begin{adjustbox}{width=\textwidth}
  \begin{tabular}{cc|cc|cc@{\hspace{6pt}}cc|cc|cc}
  \hline
    \multirow{2}[2]{*}{Data} & \multirow{2}[2]{*}{$p$} & \multicolumn{2}{c|}{Fixed baselines} & \multicolumn{2}{c}{Semi-supervised} & \multirow{2}[2]{*}{Data} & \multirow{2}[2]{*}{$p$} & \multicolumn{2}{c|}{Fixed baselines} & \multicolumn{2}{c}{Semi-supervised} \\
     &  & $k$-truss & $k$-clique & $(k,h)$ & $(k,f)$ &  &  & $k$-truss & $k$-clique & $(k,h)$ & $(k,f)$ \\
  \hline
  \hline
    \texttt{PBLG} & $.01$ & \uline{9.33\%} & \uline{9.33\%} & 9.09\% & \textbf{9.94\%} & \texttt{PBLG} & $.06$ & \textbf{2.78\%} & \uline{2.60\%} & 2.27\% & 2.33\% \\
    \texttt{PBLG} & $.02$ & \textbf{8.17\%} & \textbf{8.17\%} & 4.92\% & \uline{7.32\%} & \texttt{PBLG} & $.07$ & 1.52\% & \uline{1.55\%} & 1.19\% & \textbf{2.04\%} \\
    \texttt{PBLG} & $.03$ & \textbf{6.70\%} & \uline{6.19\%} & 2.59\% & 4.61\% & \texttt{PBLG} & $.08$ & \textbf{2.35\%} & \uline{2.33\%} & 1.81\% & 2.20\% \\
    \texttt{PBLG} & $.04$ & \textbf{3.30\%} & \uline{3.29\%} & 2.98\% & 2.99\% & \texttt{PBLG} & $.09$ & \uline{0.96\%} & \uline{0.96\%} & 0.70\% & \textbf{1.00\%} \\
    \texttt{PBLG} & $.05$ & \textbf{2.76\%} & \uline{2.70\%} & 1.46\% & 1.50\% & \texttt{PBLG} & $.10$ & \uline{0.70\%} & \textbf{0.82\%} & -0.22\% & 0.51\% \\[1pt]
    \texttt{GGLE} & $.01$ & 5.48\% & 5.48\% & \uline{6.93\%} & \textbf{8.04\%} & \texttt{GGLE} & $.06$ & 3.33\% & 3.33\% & \uline{4.28\%} & \textbf{5.91\%} \\
    \texttt{GGLE} & $.02$ & \textbf{14.88\%} & \textbf{14.88\%} & 11.81\% & \uline{14.57\%} & \texttt{GGLE} & $.07$ & 1.99\% & 1.99\% & \textbf{6.43\%} & \uline{6.00\%} \\
    \texttt{GGLE} & $.03$ & \uline{10.80\%} & \uline{10.80\%} & 5.92\% & \textbf{11.41\%} & \texttt{GGLE} & $.08$ & \uline{3.13\%} & \uline{3.13\%} & \textbf{3.23\%} & 2.93\% \\
    \texttt{GGLE} & $.04$ & \uline{5.91\%} & \uline{5.91\%} & 4.98\% & \textbf{7.85\%} & \texttt{GGLE} & $.09$ & \uline{1.83\%} & \uline{1.83\%} & -0.10\% & \textbf{2.70\%} \\
    \texttt{GGLE} & $.05$ & 6.51\% & 6.51\% & \uline{8.51\%} & \textbf{10.06\%} & \texttt{GGLE} & $.10$ & 1.34\% & 1.34\% & \uline{1.82\%} & \textbf{3.71\%} \\[1pt]
    \texttt{WKVT} & $.01$ & \uline{5.91\%} & 5.68\% & \textbf{7.18\%} & 5.87\% & \texttt{WKVT} & $.06$ & \textbf{1.98\%} & 1.80\% & 1.60\% & \uline{1.82\%} \\
    \texttt{WKVT} & $.02$ & 8.44\% & 8.78\% & \uline{11.52\%} & \textbf{12.45\%} & \texttt{WKVT} & $.07$ & \uline{3.41\%} & \textbf{3.67\%} & 2.30\% & 1.96\% \\
    \texttt{WKVT} & $.03$ & \uline{7.40\%} & \textbf{7.94\%} & 7.16\% & 7.35\% & \texttt{WKVT} & $.08$ & \textbf{2.77\%} & \uline{2.61\%} & 1.36\% & 1.41\% \\
    \texttt{WKVT} & $.04$ & \uline{6.06\%} & \textbf{6.09\%} & 4.36\% & 5.06\% & \texttt{WKVT} & $.09$ & \uline{2.17\%} & \textbf{2.23\%} & 1.65\% & 1.45\% \\
    \texttt{WKVT} & $.05$ & 2.43\% & \uline{2.45\%} & \textbf{3.10\%} & 1.49\% & \texttt{WKVT} & $.10$ & \textbf{2.02\%} & \uline{1.95\%} & 0.81\% & 0.58\% \\[1pt]
    \texttt{WEDU} & $.01$ & -0.88\% & -0.88\% & \uline{0.86\%} & \textbf{4.04\%} & \texttt{WEDU} & $.06$ & -7.95\% & -7.95\% & \textbf{7.86\%} & \uline{5.78\%} \\
    \texttt{WEDU} & $.02$ & \textbf{9.47\%} & \textbf{9.47\%} & \uline{8.26\%} & 7.03\% & \texttt{WEDU} & $.07$ & -3.76\% & -3.76\% & \uline{3.77\%} & \textbf{6.79\%} \\
    \texttt{WEDU} & $.03$ & 8.20\% & 8.20\% & \uline{13.56\%} & \textbf{17.07\%} & \texttt{WEDU} & $.08$ & -9.10\% & -9.10\% & \textbf{4.50\%} & \uline{3.40\%} \\
    \texttt{WEDU} & $.04$ & 1.87\% & 1.87\% & \uline{8.71\%} & \textbf{14.71\%} & \texttt{WEDU} & $.09$ & -12.40\% & -12.40\% & \uline{4.81\%} & \textbf{5.27\%} \\
    \texttt{WEDU} & $.05$ & -0.12\% & -0.12\% & \uline{14.77\%} & \textbf{15.43\%} & \texttt{WEDU} & $.10$ & -13.58\% & -13.58\% & \textbf{3.35\%} & \uline{2.87\%} \\[1pt]
    \texttt{BKST} & $.01$ & \uline{-3.39\%} & \uline{-3.39\%} & -8.12\% & \textbf{5.32\%} & \texttt{BKST} & $.06$ & -4.19\% & -4.19\% & \uline{-2.67\%} & \textbf{4.74\%} \\
    \texttt{BKST} & $.02$ & \uline{4.66\%} & \uline{4.66\%} & \textbf{5.84\%} & -0.25\% & \texttt{BKST} & $.07$ & -0.86\% & -0.86\% & \uline{19.35\%} & \textbf{20.41\%} \\
    \texttt{BKST} & $.03$ & \uline{-0.96\%} & \uline{-0.96\%} & \textbf{20.70\%} & -4.27\% & \texttt{BKST} & $.08$ & -8.93\% & -8.93\% & \textbf{11.87\%} & \uline{9.68\%} \\
    \texttt{BKST} & $.04$ & \textbf{17.60\%} & \textbf{17.60\%} & 8.45\% & \uline{16.44\%} & \texttt{BKST} & $.09$ & 3.35\% & 3.35\% & \uline{27.19\%} & \textbf{27.33\%} \\
    \texttt{BKST} & $.05$ & 3.63\% & 3.63\% & \textbf{7.74\%} & \uline{7.44\%} & \texttt{BKST} & $.10$ & \textbf{4.04\%} & \textbf{4.04\%} & 2.41\% & \uline{3.36\%} \\[1pt]
    \texttt{WBBS} & $.01$ & 6.76\% & 6.76\% & \textbf{26.75\%} & \uline{19.97\%} & \texttt{WBBS} & $.06$ & \uline{4.15\%} & \uline{4.15\%} & 4.06\% & \textbf{7.25\%} \\
    \texttt{WBBS} & $.02$ & 9.46\% & 9.46\% & \uline{14.98\%} & \textbf{15.31\%} & \texttt{WBBS} & $.07$ & 4.81\% & 4.81\% & \textbf{5.75\%} & \uline{4.83\%} \\
    \texttt{WBBS} & $.03$ & \uline{6.96\%} & \uline{6.96\%} & 6.64\% & \textbf{11.14\%} & \texttt{WBBS} & $.08$ & \textbf{4.50\%} & \textbf{4.50\%} & \uline{4.16\%} & 3.34\% \\
    \texttt{WBBS} & $.04$ & 13.06\% & 13.06\% & \uline{14.51\%} & \textbf{17.49\%} & \texttt{WBBS} & $.09$ & 2.53\% & 2.53\% & \uline{3.37\%} & \textbf{3.70\%} \\
    \texttt{WBBS} & $.05$ & 4.04\% & 4.04\% & \uline{4.38\%} & \textbf{4.56\%} & \texttt{WBBS} & $.10$ & 0.18\% & 0.18\% & \uline{1.16\%} & \textbf{1.27\%} \\[1pt]
    \texttt{SPAM} & $.01$ & 7.69\% & \uline{8.58\%} & \textbf{9.12\%} & 8.04\% & \texttt{SPAM} & $.06$ & \uline{0.02\%} & \textbf{0.05\%} & -0.24\% & -0.40\% \\
    \texttt{SPAM} & $.02$ & 1.60\% & 1.70\% & \textbf{1.82\%} & \uline{1.71\%} & \texttt{SPAM} & $.07$ & \textbf{0.15\%} & \uline{0.11\%} & -0.09\% & -0.49\% \\
    \texttt{SPAM} & $.03$ & \textbf{0.65\%} & \uline{0.64\%} & 0.39\% & 0.42\% & \texttt{SPAM} & $.08$ & \uline{0.08\%} & \textbf{0.12\%} & -0.18\% & -0.63\% \\
    \texttt{SPAM} & $.04$ & \uline{0.18\%} & \textbf{0.22\%} & 0.03\% & -0.06\% & \texttt{SPAM} & $.09$ & \uline{0.04\%} & \textbf{0.08\%} & -0.25\% & -0.65\% \\
    \texttt{SPAM} & $.05$ & \uline{0.24\%} & \textbf{0.25\%} & -0.14\% & -0.25\% & \texttt{SPAM} & $.10$ & \uline{-0.20\%} & \textbf{-0.19\%} & -0.24\% & -0.94\% \\[1pt]
    \texttt{IDCN} & $.01$ & 12.46\% & 12.46\% & \uline{14.33\%} & \textbf{14.65\%} & \texttt{IDCN} & $.06$ & 1.66\% & 1.66\% & \textbf{2.60\%} & \uline{1.67\%} \\
    \texttt{IDCN} & $.02$ & \uline{12.95\%} & \uline{12.95\%} & \textbf{13.54\%} & 12.11\% & \texttt{IDCN} & $.07$ & \uline{0.13\%} & \uline{0.13\%} & -0.05\% & \textbf{1.21\%} \\
    \texttt{IDCN} & $.03$ & \uline{6.78\%} & \uline{6.78\%} & 5.90\% & \textbf{12.22\%} & \texttt{IDCN} & $.08$ & \uline{0.20\%} & \uline{0.20\%} & \uline{0.20\%} & \textbf{0.62\%} \\
    \texttt{IDCN} & $.04$ & \uline{3.27\%} & \uline{3.27\%} & \uline{3.27\%} & \textbf{3.71\%} & \texttt{IDCN} & $.09$ & \uline{0.63\%} & \uline{0.63\%} & 0.38\% & \textbf{0.67\%} \\
    \texttt{IDCN} & $.05$ & \uline{1.89\%} & \uline{1.89\%} & \uline{1.89\%} & \textbf{2.66\%} & \texttt{IDCN} & $.10$ & \uline{0.45\%} & \uline{0.45\%} & \textbf{0.72\%} & 0.31\% \\[1pt]
    \texttt{CDMT} & $.01$ & \textbf{14.50\%} & \textbf{14.50\%} & \uline{9.25\%} & 2.20\% & \texttt{CDMT} & $.06$ & 0.38\% & 0.38\% & \uline{0.68\%} & \textbf{0.69\%} \\
    \texttt{CDMT} & $.02$ & 19.42\% & 19.42\% & \uline{21.18\%} & \textbf{22.15\%} & \texttt{CDMT} & $.07$ & \uline{0.35\%} & \uline{0.35\%} & \textbf{0.38\%} & \uline{0.35\%} \\
    \texttt{CDMT} & $.03$ & 4.06\% & 4.06\% & \uline{5.54\%} & \textbf{6.72\%} & \texttt{CDMT} & $.08$ & \uline{0.17\%} & \uline{0.17\%} & 0.11\% & \textbf{0.26\%} \\
    \texttt{CDMT} & $.04$ & 0.75\% & 0.75\% & \textbf{1.21\%} & \uline{0.87\%} & \texttt{CDMT} & $.09$ & \textbf{0.21\%} & \textbf{0.21\%} & 0.12\% & \uline{0.17\%} \\
    \texttt{CDMT} & $.05$ & \textbf{0.16\%} & \textbf{0.16\%} & 0.02\% & \uline{0.15\%} & \texttt{CDMT} & $.10$ & \textbf{0.07\%} & \textbf{0.07\%} & \uline{-0.03\%} & -0.04\% \\[1pt]
    \texttt{EPNN} & $.01$ & \uline{2.49\%} & \uline{2.49\%} & \textbf{2.68\%} & \textbf{2.68\%} & \texttt{EPNN} & $.06$ & \textbf{0.17\%} & \textbf{0.17\%} & \uline{0.06\%} & 0.01\% \\
    \texttt{EPNN} & $.02$ & \textbf{0.29\%} & \textbf{0.29\%} & \uline{0.09\%} & \uline{0.09\%} & \texttt{EPNN} & $.07$ & \textbf{0.15\%} & \textbf{0.15\%} & 0.03\% & \uline{0.06\%} \\
    \texttt{EPNN} & $.03$ & \uline{0.10\%} & \uline{0.10\%} & -0.01\% & \textbf{0.14\%} & \texttt{EPNN} & $.08$ & \textbf{0.06\%} & \textbf{0.06\%} & \uline{0.00\%} & \uline{0.00\%} \\
    \texttt{EPNN} & $.04$ & \uline{0.03\%} & \uline{0.03\%} & \textbf{0.07\%} & -0.04\% & \texttt{EPNN} & $.09$ & \textbf{0.04\%} & \textbf{0.04\%} & \uline{0.03\%} & 0.01\% \\
    \texttt{EPNN} & $.05$ & \uline{0.02\%} & \uline{0.02\%} & \uline{0.02\%} & \textbf{0.04\%} & \texttt{EPNN} & $.10$ & \textbf{0.08\%} & \textbf{0.08\%} & 0.00\% & \uline{0.03\%} \\[1pt]
  \hline
  \end{tabular}%
  \end{adjustbox}
  \label{tab:influence_pipeline_by_dataset_prob_b20}%
\end{table*}%
}
\endgroup

\clearpage
\begingroup
\section{Dense-Subgraph Discovery (Supplementing \S~\ref{sec:experiments:evidence})}\label{appx:dense_subgraph_details}
\begin{multicols}{2}
\paragraph{How does coreness guide peeling?}
In the planted-subgraph experiment (\cref{tab:dense_subgraph_ER}), we rank nodes by score. In the real-graph experiment (\cref{tab:dense_subgraph_pipeline}), the score only breaks ties.
We run Charikar peeling on the training graph, always removing a node of minimum current degree.
Among tied nodes, we remove the one with the lowest score computed on the initial training graph. We break remaining ties by removing the smallest node ID first. The default uses node IDs alone to break degree ties.
For output ratio $r$, we keep the last $\lceil r|V|\rceil$ nodes.

\paragraph{Which configurations does validation select?}
We report the eight graphs in \cref{tab:dense_subgraph_pipeline_by_dataset} with complete results for five random edge splits. Each split assigns $70\%$ of edges to training, $10\%$ to validation, and $20\%$ to testing.
For each split and output ratio ($5\%$, $10\%$, or $20\%$), we choose the configuration in each family whose output has the highest validation-edge density. At a fixed output size, this also maximizes validation average degree.

Across the $120$ selections per family, $f^{\mathrm{poly}}_5$ and $f^{\mathrm{poly}}_1$ are the two most frequent DDFs (\cref{tab:dense_subgraph_selection_frequency}).
Several configurations tie for the highest validation density in $50$ cases for DDFs and $49$ for hop thresholds. We resolve ties by taking the lexicographically last configuration name. This matters for interpreting the counts. Of the $47$ selections of $f^{\mathrm{poly}}_5$, only $8$ are outright wins.
\end{multicols}
\par\endgroup

\begingroup
{
\setlength{\tabcolsep}{6pt}
\renewcommand{\arraystretch}{.9}
\begin{table}[H]
  \centering
  \caption{The three most frequently selected configurations in each family for dense-subgraph discovery (\cref{tab:dense_subgraph_pipeline}). Percentages are shares of all selections within the family.}
  \begin{adjustbox}{max width=\linewidth}
    \begin{tabular}{p{0.43\linewidth}|p{0.43\linewidth}}
    \hline
    $(k,f)$-SS selected DDFs & $(k,h)$-SS selected thresholds \bigstrut\\
    \hline
    \hline
    $f^{\mathrm{poly}}_{5}$ (39.2\%), $f^{\mathrm{poly}}_{1}$ (30.8\%), $f^{\mathrm{poly}}_{10}$ (15.0\%) &
    $h=6$ (43.3\%), $h=1$ (20.0\%), $h=2$ (17.5\%) \bigstrut\\
    \hline
    \end{tabular}%
  \label{tab:dense_subgraph_selection_frequency}%
  \end{adjustbox}
\end{table}
}
\endgroup

\begin{multicols}{2}
\paragraph{How do gains vary across graphs and output sizes?}
For each split, we compute the percentage change in test average degree relative to the default tie-break. \Cref{tab:dense_subgraph_pipeline_by_dataset} averages these changes over splits, and \cref{tab:dense_subgraph_pipeline} averages across graphs.

The mean gain for tuned $(k,f)$-cores is largest at the smallest output size. It falls from $3.82\%$ at $r=5\%$ to $2.78\%$ at $10\%$ and $1.86\%$ at $20\%$.
The gains are positive on six, five, and six of the eight graphs, respectively.
On \texttt{BKST}, the gain peaks at $18.97\%$ for $r=10\%$. On \texttt{WEDU}, the default yields higher test average degree at all three sizes.
\end{multicols}

\begingroup
{
\setlength{\tabcolsep}{25pt}
\renewcommand{\arraystretch}{.85}
\begin{table}[H]
  \centering
  \caption{\uline{Q3-E\ref{evid:dense_subgraph}: Dense-subgraph detectors.}
  Dataset-level end-to-end dense-subgraph discovery results.
  Values are percentage changes in held-out test average degree relative to degree-primary Charikar peeling with the default tie-break, averaged over five random edge splits.
  Bold and underline mark the best and second-best values in each row, respectively.}
  \begin{adjustbox}{width=\textwidth}
    \begin{tabular}{cc|cc|cc}
    \hline
    \multirow{2}[2]{*}{\shortstack{Data-\\set}} & \multirow{2}[2]{*}{\shortstack{Output\\ratio}} & \multicolumn{2}{c|}{Fixed baselines} & \multicolumn{2}{c}{Semi-supervised} \bigstrut[t]\\
          &       & $k$-truss & $k$-clique & $(k,h)$ & $(k,f)$ \bigstrut[b]\\
    \hline
    \hline
    \texttt{PBLG} & 5\% & \uline{-1.66\%} & \textbf{-0.03\%} & -2.22\% & -1.88\% \bigstrut[t]\\
    \texttt{PBLG} & 10\% & \textbf{0.83\%} & \textbf{0.83\%} & -0.36\% & \uline{0.01\%} \\
    \texttt{PBLG} & 20\% & -0.13\% & -0.13\% & \uline{-0.11\%} & \textbf{0.33\%} \\
    \hline
    \texttt{GGLE} & 5\% & -0.55\% & -0.55\% & \uline{4.69\%} & \textbf{7.55\%} \\
    \texttt{GGLE} & 10\% & -1.63\% & -1.63\% & \uline{-0.76\%} & \textbf{0.26\%} \\
    \texttt{GGLE} & 20\% & -0.43\% & -0.43\% & \uline{0.71\%} & \textbf{1.23\%} \\
    \hline
    \texttt{WKVT} & 5\% & -1.80\% & -1.80\% & \uline{6.67\%} & \textbf{8.80\%} \\
    \texttt{WKVT} & 10\% & -4.05\% & -4.49\% & \uline{-0.09\%} & \textbf{4.63\%} \\
    \texttt{WKVT} & 20\% & -2.21\% & -2.21\% & \uline{1.77\%} & \textbf{1.83\%} \\
    \hline
    \texttt{WEDU} & 5\% & \textbf{0.06\%} & \textbf{0.06\%} & \uline{-0.24\%} & \uline{-0.24\%} \\
    \texttt{WEDU} & 10\% & -4.26\% & -4.26\% & \textbf{0.00\%} & \uline{-1.86\%} \\
    \texttt{WEDU} & 20\% & -13.99\% & -13.99\% & \textbf{-0.18\%} & \uline{-2.85\%} \\
    \hline
    \texttt{BKST} & 5\% & -11.11\% & -11.11\% & \uline{11.56\%} & \textbf{12.98\%} \\
    \texttt{BKST} & 10\% & -6.60\% & -6.60\% & \uline{3.93\%} & \textbf{18.97\%} \\
    \texttt{BKST} & 20\% & -22.90\% & -22.90\% & \uline{8.53\%} & \textbf{13.76\%} \\
    \hline
    \texttt{WBBS} & 5\% & \uline{0.67\%} & \uline{0.67\%} & 0.60\% & \textbf{2.99\%} \\
    \texttt{WBBS} & 10\% & -1.83\% & -1.83\% & \textbf{0.26\%} & \uline{-0.37\%} \\
    \texttt{WBBS} & 20\% & \textbf{4.58\%} & \textbf{4.58\%} & \uline{0.78\%} & 0.50\% \\
    \hline
    \texttt{SPAM} & 5\% & \textbf{0.18\%} & \uline{0.03\%} & -0.02\% & 0.02\% \\
    \texttt{SPAM} & 10\% & \uline{-0.09\%} & \textbf{0.04\%} & -0.17\% & \uline{-0.09\%} \\
    \texttt{SPAM} & 20\% & -0.33\% & -0.35\% & \uline{0.09\%} & \textbf{0.14\%} \\
    \hline
    \texttt{IDCN} & 5\% & -0.47\% & -0.16\% & \textbf{0.41\%} & \uline{0.39\%} \\
    \texttt{IDCN} & 10\% & -0.84\% & -0.43\% & \uline{0.35\%} & \textbf{0.65\%} \\
    \texttt{IDCN} & 20\% & -1.94\% & -1.94\% & \textbf{-0.09\%} & \uline{-0.10\%} \bigstrut[b]\\
    \hline
    \end{tabular}%
  \label{tab:dense_subgraph_pipeline_by_dataset}%
    \end{adjustbox}
\end{table}%
}
\endgroup

\clearpage
\begingroup
\section{Shortest-Path Landmark Selection (Supplementing \S~\ref{sec:experiments:evidence})}\label{appx:landmark_details}
\begin{multicols}{2}
\paragraph{How do we select and evaluate landmarks?}
For each graph and budget $b$, we rank nodes by score and select the top $b$ as landmarks. We use ten seeded shuffles to break ties.
For each of five samples of $5{,}000$ reachable node pairs, we choose the configuration in each family with the lowest mean relative error across the ten shuffles. We resolve equal errors by taking the lexicographically first configuration name.

All methods share the held-out pairs in \cref{tab:proceedings_landmark_pairs} in Appendix~\ref{appx:proceedings_landmark_details}. We exclude every pair used for tuning at any budget or seed.
Only landmarks reachable from both endpoints contribute to the distance bounds in that appendix. We omit a pair if no such landmark exists. In these experiments, every retained pair had a valid estimate for every landmark set evaluated in \cref{tab:landmark_avg}.

\paragraph{Which configurations minimize tuning error?}
The ten graphs, five budgets, and five tuning samples yield $250$ selections per family (\cref{tab:landmark_selection_frequency}).
The slowly decaying $f^{\mathrm{poly}}_1$ accounts for $191$ selections ($76.4\%$), while $h=5$ and $h=6$ together account for $206$ ($82.4\%$).
Both choices give distant nodes a role in the ranking. This may help identify landmarks that provide useful distance bounds for pairs across the graph.
\end{multicols}
\par\endgroup

\begingroup
{
\setlength{\tabcolsep}{6pt}
\renewcommand{\arraystretch}{.9}
\begin{table}[H]
  \centering
  \caption{The three most frequently selected configurations in each family for landmark selection (\cref{tab:landmark_avg}). Percentages are shares of all selections within the family.}
  \begin{adjustbox}{max width=\linewidth}
    \begin{tabular}{p{0.43\linewidth}|p{0.43\linewidth}}
    \hline
    $(k,f)$-SS selected DDFs & $(k,h)$-SS selected thresholds \bigstrut\\
    \hline
    \hline
    $f^{\mathrm{poly}}_{1}$ (76.4\%), $f^{\mathrm{exp}}_{2}$ (13.6\%), $f^{\mathrm{exp}}_{5}$ (10.0\%) &
    $h=6$ (62.0\%), $h=5$ (20.4\%), $h=4$ (9.2\%) \bigstrut\\
    \hline
    \end{tabular}%
  \label{tab:landmark_selection_frequency}%
  \end{adjustbox}
\end{table}
}
\endgroup

\begingroup
\paragraph{How does accuracy vary with the landmark budget?}
\Cref{tab:landmark_by_budget} groups the results of \cref{tab:landmark_avg} by budget instead of by graph. Tuned $(k,f)$-cores yield the lowest mean relative error at every budget. Their error decreases from $.141$ with five landmarks to $.096$ with one hundred.

\begin{table}[H]
\centering\small
\caption{Mean relative distance-estimation error across ten graphs by landmark budget (lower is better). Bold and underlined values indicate the lowest and second-lowest errors in each row.}\label{tab:landmark_by_budget}
\begin{tabular}{rcccc}
\toprule
& \multicolumn{2}{c}{Fixed baselines} & \multicolumn{2}{c}{Semi-supervised}\\
\cmidrule(lr){2-3}\cmidrule(lr){4-5}
Landmarks & $k$-truss & $k$-clique & $(k,h)$ & $(k,f)$ \\
\midrule
5 & .238 & .236 & \uline{.169} & \textbf{.141} \\
10 & .245 & .241 & \uline{.163} & \textbf{.126} \\
20 & .242 & .239 & \uline{.156} & \textbf{.118} \\
50 & .211 & .208 & \uline{.141} & \textbf{.105} \\
100 & .195 & .193 & \uline{.128} & \textbf{.096} \\
\midrule
Avg. & .226 & .224 & \uline{.152} & \textbf{.117} \\
\bottomrule
\end{tabular}
\end{table}
\par\endgroup

\begingroup
\section{Comparisons across Downstream Tasks (Supplementing \S~\ref{sec:experiments:evidence})}\label{appx:paired_bootstrap}

\begin{multicols}{2}
\paragraph{Does the same decay function work across tasks?}
The most frequent choices in \cref{tab:proceedings_ddf_selection} in Appendix~\ref{appx:proceedings_ddf_sensitivity} differ by task.
Influence identification favors steep decay (Appendix~\ref{appx:influence_other_models}), whereas landmark selection favors slow decay (Appendix~\ref{appx:landmark_details}). In dense-subgraph discovery both occur frequently, and several configurations often tie on the validation edges (Appendix~\ref{appx:dense_subgraph_details}).

\paragraph{How consistent are the gains over tuned $(k,h)$-cores?}
In \cref{tab:proceedings_paired_differences} (Appendix~\ref{appx:proceedings_paired_bootstrap}), the paired $95\%$ intervals include zero for influence maximization at every seed budget and for real dense-subgraph discovery pooled across output sizes.
For landmarks, the interval lies below zero, indicating lower error with tuned $(k,f)$-cores.
For planted dense subgraphs (\cref{tab:dense_subgraph_ER}), we resample paired test graphs within each setting. Nine of the twelve AUROC intervals favor $(k,f)$-cores, one favors $(k,h)$-cores, and two include zero.

\paragraph{When does peeling improve on raw $f$-degree?}
We compare coreness with the initial $f$-degree computed before peeling, using the same task-specific tuning budgets.
Raw $f$-degree yields higher mean IC correlation ($.933$ versus $.897$), spread gain ($6.95\%$ versus $5.51\%$), and planted-subgraph AUROC ($.941$ versus $.849$).
Degree and PageRank also exceed $(k,f)$-coreness on planted-subgraph AUROC ($.908$ and $.883$, respectively).

For real dense-subgraph discovery, peeling increases the mean gain in test average degree from $-.52\%$ to $2.82\%$. For landmark selection, it reduces mean relative error from $.211$ to $.117$.
\end{multicols}
\par\endgroup

\end{document}